%% file: main_arxiv.tex
\documentclass[acmtog,nonacm,screen]{acmart}

\usepackage{multirow}
\usepackage{siunitx}
\usepackage{subcaption}
\usepackage{mathtools}
\usepackage{xspace}
\usepackage{enumitem}
\usepackage{algorithm}
\usepackage{algorithmic}
\usepackage{tcolorbox}

\acmJournal{TOG}

\input{macro}
\begin{document}

\title{AutoLight: Automating Scene Lighting from a Single Target Image}

\author{Yunfan Zeng}
\affiliation{
  \institution{The Hong Kong University of Science and Technology}
  \country{Hong Kong SAR, China}
}
\email{yzengbm@connect.ust.hk}

\author{Luyan Cao}
\affiliation{
  \institution{LIGHTSPEED}
  \country{China}
}
\email{luyancao@lightspeed-studios.com}

\author{Yiting Lin}
\affiliation{
  \institution{Huazhong University of Science and Technology}
  \country{China}
}
\email{M202476991@hust.edu.cn}

\author{Tuo Chen}
\affiliation{
  \institution{Tsinghua University}
  \country{China}
}
\email{ct23@mails.tsinghua.edu.cn}

\author{Kai Yan}
\affiliation{
  \institution{LIGHTSPEED}
  \country{China}
}
\email{kyan8@uci.edu}

\author{Pedro V. Sander}
\affiliation{
  \institution{The Hong Kong University of Science and Technology}
  \country{Hong Kong SAR, China}
}
\email{psander@cse.ust.hk}

\author{Kui Wu}
\affiliation{
  \institution{LIGHTSPEED}
  \country{USA}
}
\email{kwwu@lightspeed-studios.com}

\input{tex/abstract}



\input{figures/fig_teaser}

\maketitle

\input{tex/intro}
\input{tex/related}
\input{tex/task_pipeline}
\input{tex/rendering_model}
\input{tex/refinement}
\input{tex/insert}
\input{tex/reduce}
\input{tex/results}
\input{tex/discussion}

\bibliographystyle{ACM-Reference-Format}
\bibliography{main}

\appendix
\input{tex/supp_body}

\input{figures/fig_gallery}
\input{figures/fig_gallery_ai}
\clearpage
\input{figures/fig_gen_target}
\input{figures/tab_agent}

\end{document}

%% file: macro.tex
\newcommand{\method}{\textsc{AutoLight}\xspace}
\newcommand{\proxy}{\mathbf{P}}
\newcommand{\response}{\mathbf{F}}
\newcommand{\display}{\mathbf{D}}
\newcommand{\loss}{\mathcal{L}}

\newcommand{\target}{\mathbf{c}^{\mathrm{target}}}
\newcommand{\capture}{\mathbf{L}}
\newcommand{\residual}{\mathbf{r}}
\newcommand{\score}{\zeta}

\newsavebox{\rowlabelbox}
\newcommand{\rowlabel}[2]{\sbox{\rowlabelbox}{#1}\rotatebox{90}{\makebox[\ht\rowlabelbox][c]{#2}}}

\AtBeginDocument{%
}

%% file: tex/abstract.tex
\begin{abstract}
Lighting a 3D scene is slow, iterative work demanding expertise and artistic judgment. Large image models now light images convincingly, suggesting a shortcut: let an image model light a rendered view of the unlit scene, then recover lights that reproduce it. But the image model returns pixels, not lights.
We present \method, a differentiable lighting optimizer that recovers local lights and global lighting in the renderer's own light types, so artists can keep editing them. Because the target relights the scene's own frame, the view and geometry stay largely unchanged, which makes single-image recovery practical. Since the renderer is not differentiable, we construct a differentiable proxy in display space by measuring the renderer's response to light.
Gradient descent refines the light parameters but cannot create or remove a light, so we interleave this refinement with inserting lights where illumination is missing and removing redundant ones. Reduction trades fidelity to the target against light count, keeping the set compact instead of fitting the target's artifacts.
Across eight views of four scenes from a game in production, the recovered lights closely match ground-truth lighting and reproduce AI-generated targets, in one to three minutes per view. %
\end{abstract}

%% file: figures/fig_teaser.tex
\newcommand{\teaserlabel}[2]{\raisebox{\depth}[0pt][0pt]{\fboxsep=0pt\colorbox{black!65}{\textcolor{white}{%
 \fontsize{#1}{#1}\selectfont\rule[-0.36em]{0pt}{1.26em}\hskip0.5em #2\hskip0.5em}}}}

\begin{teaserfigure}
  \centering
  \setlength{\tabcolsep}{1pt}
  \newcommand{\teaserV}{\dimexpr(\textwidth-6.556pt)/4\relax}
  \newcommand{\teaserW}{\dimexpr(\textwidth-6.556pt)*3/8+1.278pt\relax}
  \newcommand{\teasers}{\dimexpr(\linewidth-1pt)/2\relax}
  \begin{tabular}{@{}ccc@{}}
  \leavevmode{\setbox0\hbox{\includegraphics[width=\teaserW]{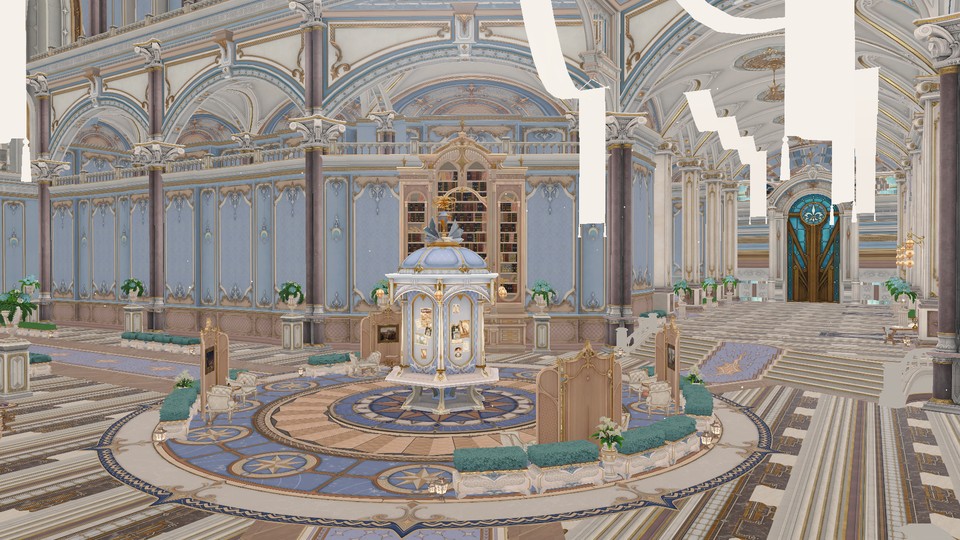}}\dimen0=\wd0
 \box0\llap{\makebox[\dimen0][l]{\teaserlabel{8}{(a) Unlit scene}}}} &
  \leavevmode{\setbox0\hbox{\includegraphics[width=\teaserW]{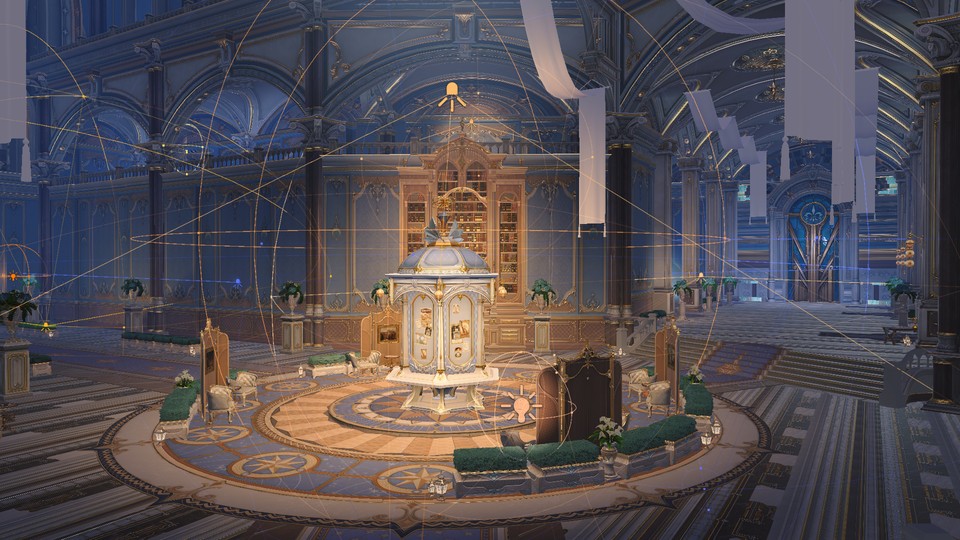}}\dimen0=\wd0
 \box0\llap{\makebox[\dimen0][l]{\teaserlabel{8}{(b) Ours}}}} &
  \begin{minipage}[b]{\teaserV}\offinterlineskip
   \leavevmode{\setbox0\hbox{\includegraphics[width=\linewidth]{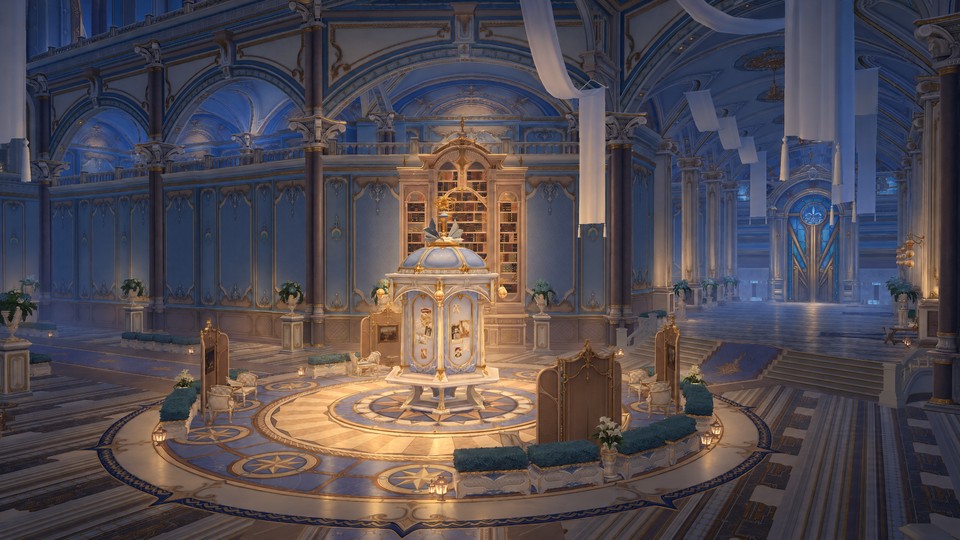}}\dimen0=\wd0
 \box0\llap{\makebox[\dimen0][l]{\teaserlabel{8}{(c) Target}}}}\\[1pt]
   \hbox{\leavevmode{\setbox0\hbox{\includegraphics[width=\teasers]{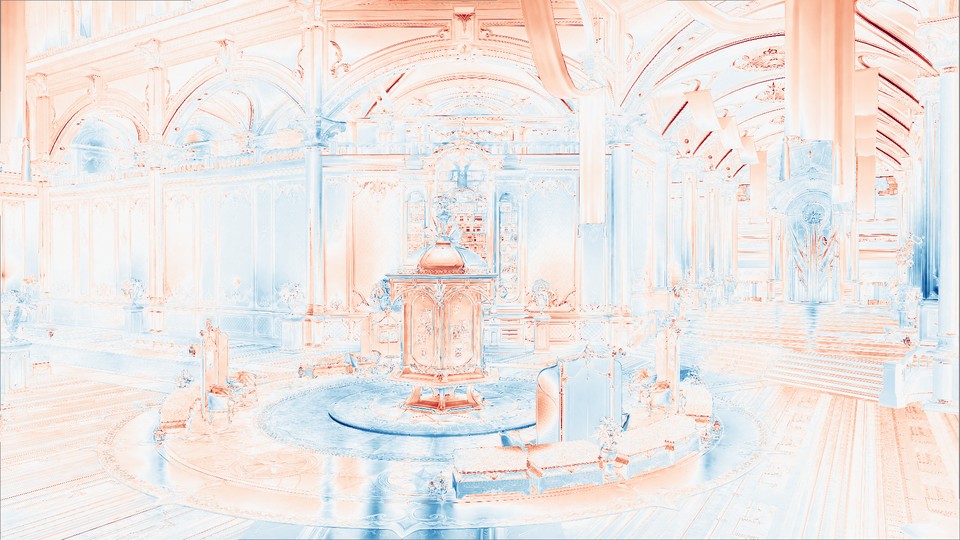}}\dimen0=\wd0
 \box0\llap{\makebox[\dimen0][l]{\teaserlabel{6}{(d) Difference}}}}\hskip1pt%
   \leavevmode{\setbox0\hbox{\includegraphics[width=\teasers]{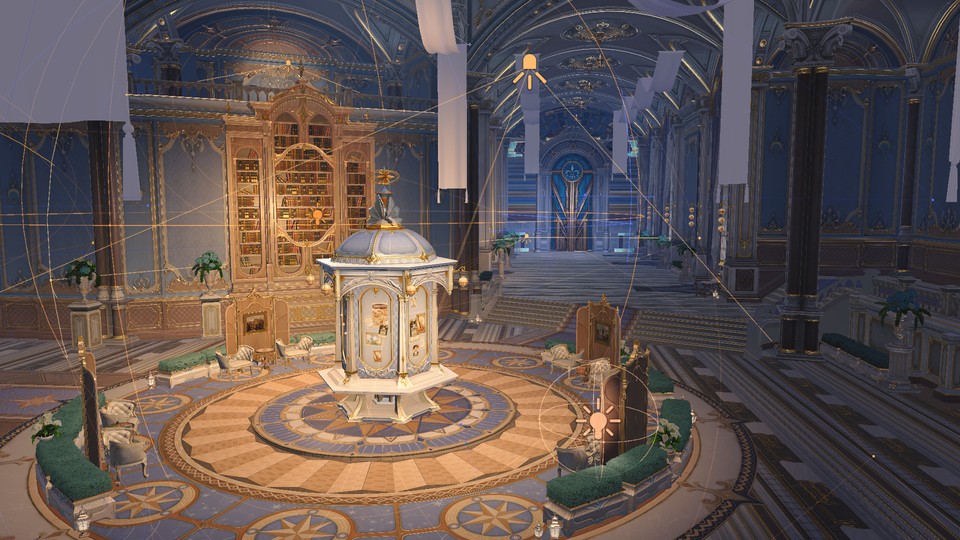}}\dimen0=\wd0
 \box0\llap{\makebox[\dimen0][l]{\teaserlabel{6}{(e) Another view}}}}}
  \end{minipage}
  \end{tabular}
  \caption{\method lights a 3D scene automatically from a single image. From the unlit frame (a), it recovers $10$ native point and spot lights and the global lighting (b, with the lights visualized). They reproduce the target (c), which a large image model generated from the unlit frame; (d) shows the remaining difference, colored as in \autoref{fig:ai-gallery}c. As part of the 3D scene, the lighting result can be observed from any other view (e).}
  \Description{Five labeled images of a palace hall with a pavilion at its center. Two large images of the same view: the unlit frame, and the scene rendered with the lights recovered by our method, the lights visualized as light icons and range outlines. Beside them, the target lit by a large image model, and below it, side by side, a heat map of the difference between our rendering and the target and the recovered lighting rendered from another camera.}
  \label{fig:teaser}
\end{teaserfigure}

%% file: tex/intro.tex
\section{Introduction}
\label{sec:intro}

Lighting is a powerful tool for artists: it establishes mood, reveals geometry, and guides the viewer's attention. It is also difficult and time-consuming to author. Artists must understand how a renderer's light types, attenuation, and shadows interact under real-time performance constraints, while making artistic decisions about contrast, color, and visual hierarchy. Lighting therefore remains highly iterative: artists repeatedly place lights, render the scene, evaluate the result, and refine the setup, often spending days on a single environment. Large image models, meanwhile, have become remarkably effective at editing image illumination, suggesting a shortcut: let the image model decide how the scene should look, then recover the lights that reproduce it. Yet these models produce pixels, not lights, so turning their output into an editable lighting configuration inside a production renderer is still manual work.
We therefore consider the following workflow. We begin with a 3D scene with geometry, materials, and a camera but no lighting, and render that single view into a framebuffer with the production renderer. We then pass the unlit frame to a large image model, guided by the artist's prompt or style reference, and it returns a lit image of the same view. Our method then constructs a set of editable lights in the 3D scene whose rendering reproduces that lit image. 

Unfortunately, this workflow suffers from three problems. First, recovering lights by optimization needs gradients of the rendered image with respect to the lights, which a production renderer does not provide. Second, the lit image lies in display space, often after a color transform of tone mapping and color grading that cannot be inverted, and it is not a consistent rendering of the input scene: image models hallucinate detail, displace edges, and alter apparent materials, which no lighting can reproduce. Third, because the scene starts unlit, we do not know how many lights are needed, what type they are, or where to place them, and gradients alone can neither create nor remove a light. A practical solution must therefore recover the continuous light parameters and the discrete lighting structure together, without overfitting the lit image's artifacts.

We present \method, a differentiable lighting optimizer for production renderers that closes this loop.
From the unlit scene and the lit target, it recovers local point and spot lights and the global lighting in the renderer's own light types, so an artist can continue editing them.
Our key insight is that differentiating through a production renderer does not require reimplementing its shaders.
We sample and render the scene under basis lights from many directions with the renderer itself, to construct a differentiable rendering proxy.
Because the proxy predicts the framebuffer after the renderer's color transform, we compare it directly with the target in display space, after aligning the target to the scene.
Gradients can only refine existing lights, so we interleave refinement with insertion: we propose lights as hypotheses where the target shows illumination the current lights do not explain, then reduce them after refinement, when each light's contribution is settled, by dropping or merging redundant ones.
Each reduction is decided by a criterion that trades fidelity to the target against the number of lights, keeping the light set compact rather than spending lights on the target's artifacts.

We evaluate \method on eight views of four scenes from a game developed on Unity.
We use targets produced by hand-authored lights as ground truth to validate the method, as well as targets generated by a large image model to demonstrate the method in production.
On both kinds of targets, our method closely reproduces the target's lighting design in about one to three minutes per view.
We also compare with a large language model (LLM) agent that operates the engine and edits the lighting directly to recover the target.
Our approach takes far less time and uses no tokens while achieving substantially better agreement with the target.

%% file: tex/related.tex
\input{figures/fig_pipeline}

\section{Related Work}
\label{sec:related}

\paragraph{Differentiable and inverse rendering.}
Differentiable renderers provide derivatives of rendered images with respect to scene parameters for rasterization~\cite{liu2019softras,laine2020nvdiffrast} and path tracing~\cite{li2018redner,nimierdavid2019mitsuba2,zhang2020psdr}.
Many inverse rendering methods use them to recover lighting and materials from photographs~\cite{azinovic2019inverse,wu2023fipt,lin2025iris}, working in linear space or after inverting the camera's color transform~\cite{lin2025iris}.
Production renderers, in contrast, are generally not differentiable themselves.
For them, gradients can be estimated by stochastic finite differences~\cite{deliot2024stochastic} or from a local surrogate of the loss learned online~\cite{fischer2024zerograds}, but the renderer then stays in the loop at every step.
Like our method, Neural Render Proxies~\cite{disney2026neuralproxy} replace a production renderer with a differentiable proxy.
They target a path tracer and train a per-scene network to model light transport.
We instead target the rasterizer of a game engine, and build the proxy explicitly from its own renderings, to model surface material response.

\paragraph{Precomputed and measured light transport.}
Precomputed radiance transfer (PRT) represents how a scene transfers incident light to outgoing radiance in a compact basis~\cite{sloan2002prt,ng2003allfrequency,tsai2006srbf} or a neural network~\cite{rainer2022neuralprt}, mostly for distant illumination; local radiance transfer~\cite{kristensen2005local} extends PRT to local lights by precomputing the transfer of lights placed at many positions.
Other methods capture a real scene under many light directions and relight it by combining the captures~\cite{debevec2000reflectance,masselus2004smooth,xu2018relighting}.
Deep-framebuffer relighting caches the surfaces that a production renderer sees from a fixed camera and re-executes translated light shaders on them~\cite{pellacini2005lpics,ragankelley2007lightspeed}.
Gradients of precomputed lighting are also established~\cite{annen2004shgradients}, but with respect to position, to extrapolate the incident lighting from one point across an object.
Like these methods, our proxy is built from the scene's response to light, but it measures that response in images rendered by the production renderer itself, without reimplementing its material shaders, and is differentiable with respect to the lighting parameters.

\paragraph{Lighting estimation and relighting from images.}
Single-image lighting estimation recovers the lighting of a photograph, as parametric light sources~\cite{gardner2019parametric,weber2022editable,li2022physicallybased} or as per-pixel lighting lobes~\cite{li2020inverse}, to insert virtual objects or edit the lighting. Image relighting methods change the lighting of a photograph directly, with parametric control over sources designated by an image mask~\cite{magar2025lightlab} or placed in a coarse 3D reconstruction from monocular estimates~\cite{careaga2025relighting}.
Both work on the photograph rather than produce lights for a 3D scene.

\paragraph{Lighting design and optimization.}
Lighting design seeks light parameters that produce a desired appearance.
Early systems fit the intensities and colors of lights at fixed positions to an artist's painting~\cite{schoeneman1993painting}, fit general light parameters to painted effects with the renderer as a black box~\cite{pellacini2007paint}, or, without a target image, choose the lights that best convey the objects' shape under a perceptual image-quality metric~\cite{shacked2001automatic}; recent methods optimize the lights with gradients from adjoint light tracing~\cite{lipp2024adjoint} or a neural proxy~\cite{disney2026neuralproxy}.
In these methods, the user decides how many lights there are, and the optimization adjusts their parameters.
Lighting with Paint~\cite{pellacini2007paint} leaves the choice of when to add a light to the artist, so that the optimization needs no discrete search over the number of lights, and adjoint light tracing~\cite{lipp2024adjoint} leaves the selection of lights to future mixed-integer optimization.
LightOpt~\cite{chen2026lightopt} removes, merges, and adds lights, in order to simplify an existing light set for real-time rendering while preserving the illumination of the original lights.
Its target is the irradiance of the existing lights, which is well-defined and accurate.
We instead start from an unlit scene and recover its lights, including their number, from a single display-space image, which the lights of the scene may not be able to reproduce exactly.

%% file: figures/fig_pipeline.tex
\begin{figure*}[t]
  \centering
  \includegraphics[width=\textwidth]{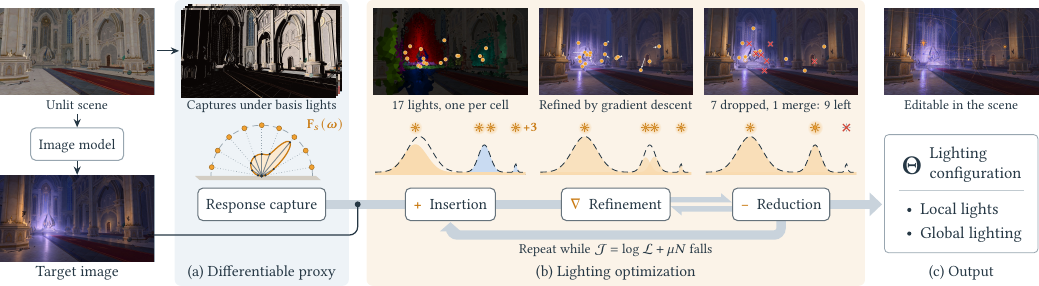}
  \Description{A pipeline from left to right. On the left, the unlit frame of a cathedral hall, an image model, and the generated target lit in violet. (a) Differentiable proxy: a stack of renderings of the hall under different basis lights, and below it a schematic of one shading point with basis lights as dots on a dashed hemisphere, a spoke from the point to each measured response, and a smooth response lobe through the spokes' tips. (b) Lighting optimization: three renderings of the hall with the lights drawn as dots, after the first insertion over colored cells, after refinement with arrows showing how lights moved, and after reduction with crosses for dropped lights and arrows for merges; under each, a one-dimensional schematic of the lights against a dashed target. The steps sit on one arrow that runs into the output; between refinement and reduction it splits into two thinner half arrows pointing opposite ways, since the two iterate for multiple steps, and a loop runs from reduction back to insertion, labeled with the criterion that ends the cycles; the target joins the arrow before insertion. (c) Output: the hall with the recovered lights visualized, and a card naming the lighting configuration Theta, which holds local lights and global lighting.}
  \caption{Overview of \method, shown on Palace~4. (a)~Renderings of the unlit scene under known basis lights give a differentiable proxy of the renderer (\autoref{sec:proxy}). (b)~Against the target image, the optimization inserts lights (\autoref{sec:insert}), refines them, and reduces them by dropping or merging redundant ones (\autoref{sec:reduce}), in cycles; within a cycle, refinement and reduction iterate for multiple steps (paired arrows). The schematics show these steps in one dimension, against the target (dashed). (c)~The output is the lighting configuration~$\Theta$, editable in the scene.}
  \label{fig:pipeline}
\end{figure*}

%% file: tex/task_pipeline.tex
\section{Problem Overview}
\label{sec:task-pipeline}

\paragraph{Problem statement.}
Given an unlit 3D scene and a target image from a fixed camera view, we seek a lighting configuration whose rendering from that view matches the target.
Geometry, materials, and the camera are given and fixed; only the lighting is unknown.

We optimize two lighting groups native to the renderer, with their own parameters: \emph{local lights}, i.e.\ point and spot lights, and \emph{global lighting}, i.e.\ ambient light, fog, and the main directional light.
Each local light $l$ has an RGB radiant intensity $\mathbf{I}_l$ that combines color and brightness, a position $\mathbf{x}_l$, a range $\rho_l$, an attenuation smoothness $\kappa_l$, and, for spot lights, a direction $\mathbf{d}_l$ and inner and outer cone angles $\alpha^{\mathrm{in}}_l$ and $\alpha^{\mathrm{out}}_l$.
For global lighting, the ambient light $\Theta^{\mathrm{amb}}$ is a \emph{trilight} with separate colors for sky, horizon, and ground, the main directional light $\Theta^{\mathrm{main}}$ is given by its direction and RGB intensity, and the fog $\Theta^{\mathrm{fog}}$ by its color, with its geometry given and fixed.
The complete lighting configuration is $\Theta=\{\Theta^{\mathrm{amb}},\Theta^{\mathrm{fog}},\Theta^{\mathrm{main}}\}\cup\{\theta_l\}_{l=1}^{N^{\mathrm{light}}}$, where $N^{\mathrm{light}}$ is the number of local lights and $\theta_l=(\mathbf{I}_l,\mathbf{x}_l,\rho_l,\kappa_l,\mathbf{d}_l,\alpha^{\mathrm{in}}_l,\alpha^{\mathrm{out}}_l)$ holds the parameters of light $l$.

\paragraph{Method overview.}

\autoref{fig:pipeline} outlines our inverse-rendering-based optimization, and \autoref{alg:overview} in the appendix gives its pseudocode.
We first build a differentiable light-transport proxy of the non-differentiable production renderer (\autoref{sec:proxy}), once per scene and camera view; it predicts the rendering and its gradient for a given configuration $\Theta$.

Against the target image, we then optimize the lighting by gradient descent: each epoch predicts the rendering for the current $\Theta$, measures the loss to the target (\autoref{eq:objective}), backpropagates gradients, and updates the parameters with Adam~\cite{kingma2015adam}.
We call this optimization loop \emph{refinement} (\autoref{sec:refinement}).
Because refinement cannot make the discrete decisions to add or remove lights, we interleave it with two steps: \emph{insertion} (\autoref{sec:insert}) proposes local lights as hypotheses where the prediction is darker than the target, and \emph{reduction} (\autoref{sec:reduce}) judges them, dropping or merging redundant ones.

Before the first insertion, we fit the global lighting alone.
Since the local lights added later can only add light, we fit it as a lower envelope of the target rather than to the target itself, by quantile regression~\cite{koenker1978regression} at the $2\%$ quantile, which tolerates noise in the target; what the global lighting leaves out then appears to insertion as missing illumination.

These three steps form a \emph{cycle} (\autoref{fig:pipeline}b): insertion, refinement, and reduction.
Finding and judging the redundant lights takes more than one pass, so reduction runs as a sequence of \emph{reduction iterations}, each followed by refinement, until an iteration removes no light, which ends the cycle.

One cycle is rarely enough.
Each insertion places its lights before they are fitted, so neighboring sources can end up sharing one light.
After a cycle, the residual may reveal sources that still need a light, but whether another cycle helps shows only once it has run.
We therefore run at most four cycles, as further cycles have diminishing effect, and stop earlier when an insertion adds no light or a cycle does not improve the result (\autoref{sec:cycles}); one final refinement then completes the optimization.

%% file: tex/rendering_model.tex
\section{Differentiable Light-Transport Proxy}
\label{sec:proxy}

The production renderer does not provide gradients of the rendered image with respect to the light parameters, so we build a differentiable proxy that approximates the production renderer's behavior.
To build the proxy, we sample shading points on visible surfaces, capture their response to basis lights (\autoref{sec:measurements}), and interpolate the responses into a continuous response function $\response$ of the light direction (\autoref{sec:representation}) for each shading point.
Unlike conventional precomputed radiance transfer (PRT)~\cite{sloan2002prt}, $\response$ is measured rather than simulated and captures only the material response, without visibility or indirect illumination.
We measure the response instead of reimplementing the renderer's entire shading, and take only a few lighting formulas from it, such as light attenuation (\autoref{sec:forward}).
A measurement approximates any material effect that reaches the final image, including ones that require extra effort to reimplement, such as semi-transparent glass.
It also carries over to other renderers more easily: a port replaces only these formulas, not the renderer's entire shading pipeline (\autoref{sec:extensions}).
We then add shadows (\autoref{sec:visibility}), assemble the lighting formula (\autoref{sec:forward}), and apply the color transform (\autoref{sec:display}) to complete the proxy.

\input{figures/fig_capture}

\subsection{Shading Points and Response Capture}
\label{sec:measurements}

Since we fit a single view, we model only the surfaces visible from that view. 
We sample \emph{shading points} from the view's depth buffer and reduce them with weighted sample elimination~\cite{yuksel2015sample}, which spreads them evenly over the visible surfaces in 3D.
Every value at a shading point is read at the pixel that the point projects to.
To measure how these surfaces respond to light, we illuminate them with one known light at a time: a white point or directional \emph{basis light} $q$ with intensity $I_q$, with color transform and all other effects disabled.
Each resulting linear-space image, a \emph{capture} (\autoref{fig:capture}a--d), records the radiance of each shading point $s$ as $\capture_{s,q}$; we then move the light to the next direction and repeat for all basis directions.

We capture two sets of basis lights from the same $N^{\mathrm{basis}}$ directions, spread evenly over the full sphere on a Fibonacci spiral: directional lights, which model the main light, and point lights, which model the local lights.
We capture the two separately because the renderer shades the main light and the local lights through separate paths.
The directional set lights the scene from each direction, and the point set places a point light in each direction, far enough that $99\%$ of the shading points see it within $5^\circ$ of its nominal direction, and with a range that reaches every point.

A capture also includes surface emission and distance attenuation of the basis light.
Therefore, we perform an additional capture with all lights off to measure the emitted radiance $\mathbf{L}^{\mathrm{emit}}_s$, and use the distance attenuation formula from the renderer to compute the attenuation factor $A^{\mathrm{dist}}_{s,q}$.
Then, by canceling out these factors, the response to unit white incident radiance from that direction is
\begin{equation}
 \response_{s,q}={(\capture_{s,q}-\mathbf{L}^{\mathrm{emit}}_s)} / {(I_q\,A^{\mathrm{dist}}_{s,q})}.
 \label{eq:basis-response}
\end{equation}
This response $\response_{s,q}$ includes texture, shading, and the cosine term; we can then combine it with a local light representation to compute the response to an arbitrary light from the same direction.
Similarly, we capture the responses $\response^{\mathrm{sky}}$, $\response^{\mathrm{hor}}$, and $\response^{\mathrm{gnd}}$ to the three colors of the ambient trilight.

\subsection{Response Representation}
\label{sec:representation}

The basis lights sample the response at discrete directions, allowing us to reconstruct a continuous \emph{response function} at every shading point. It should capture highlights and be differentiable with respect to the light direction, so we interpolate the measured responses with a cubic polyharmonic spline.
With $\boldsymbol{\omega}\in S^2$ the unit direction from shading point $s$ toward a light, and $\boldsymbol{\omega}_{s,q}$ the \emph{basis direction} from that point toward basis light $q$, the RGB response function is
\begin{equation}
 \response_s(\boldsymbol{\omega})=\max\Bigl(
 \sum_{q=1}^{N^{\mathrm{basis}}}\boldsymbol{\lambda}_{s,q}\,
 \|\boldsymbol{\omega}-\boldsymbol{\omega}_{s,q}\|^3
 +[1,\boldsymbol{\omega}^{\top}]\,\mathbf{B}_s,\,0\Bigr),
 \label{eq:polyharmonic}
\end{equation}
where the coefficients $\boldsymbol{\lambda}_{s,q}\in\mathbb{R}^{1\times3}$ and $\mathbf{B}_s\in\mathbb{R}^{4\times3}$ interpolate the measured responses $\response_{s,q}$ of \autoref{eq:basis-response}, as in standard polyharmonic spline interpolation~\cite{carr2001rbf}.
The interpolation error therefore arises only between basis directions and generally decreases as we add basis lights, up to the limit of floating-point precision; we use $N^{\mathrm{basis}}=256$ (\autoref{sec:ablation}).
We denote by $\response^{\mathrm{main}}$ and $\response^{\mathrm{local}}$ the response functions interpolated from the directional and the point basis lights, which give the response to the main light and to the local lights, respectively.

\subsection{Shadow Visibility}
\label{sec:visibility}

Since the responses are captured without shadows, we add the visibility of each light separately: $V_l\in[0,1]$ for a local light $l$ at a shading point, and $V^{\mathrm{main}}$ for the main light.
Shadows are costly in real-time rendering, so game engines favor local lights without shadows; in our experiments, we therefore enable shadows only for the main light and set $V_l=1$ for every local light, although the proxy also supports shadows of local lights.
We adopt the depth test from real-time global illumination methods, which store radial depth in every direction around a point~\cite{mcguire2017probes}, and render a depth cubemap at each shading point (\autoref{fig:capture}e).
A local light is visible if it is closer than the stored depth in its direction, and the main light if its direction is unobstructed.
To obtain gradients near shadow boundaries, we filter both tests over directions with a Gaussian of $3^\circ$ standard deviation, similar to soft visibility in differentiable rasterization~\cite{liu2019softras}.

\subsection{Predicted Radiance}
\label{sec:forward}

At a shading point, the predicted linear radiance sums the emission and the contributions of ambient light, main light, and $N^{\mathrm{light}}$ local lights, attenuates them by fog transmittance $\tau$, and adds the light scattered by fog $\mathbf{L}^{\mathrm{fog}}$,
\begin{equation}
\proxy(\Theta)=
 \tau\left[
 \mathbf{L}^{\mathrm{emit}}+
 \mathbf{L}^{\mathrm{amb}}+
 \mathbf{L}^{\mathrm{main}}+
 \sum_{l=1}^{N^{\mathrm{light}}}\mathbf{L}_l
 \right]+\mathbf{L}^{\mathrm{fog}}.
 \label{eq:forward}
\end{equation}

A local light $l$ at position $\mathbf{x}_l$ with RGB radiant intensity $\mathbf{I}_l$ illuminates the shading point at $\mathbf{x}$ from the direction $\boldsymbol{\omega}_l=(\mathbf{x}_l-\mathbf{x})/\|\mathbf{x}_l-\mathbf{x}\|$ and contributes
\begin{equation}
 \mathbf{L}_l=
 V_l\,A^{\mathrm{dist}}_l\,A^{\mathrm{cone}}_l
 \left[\response^{\mathrm{local}}(\boldsymbol{\omega}_l)\odot\mathbf{I}_l\right],
 \label{eq:local}
\end{equation}
with the visibility $V_l$ and the renderer's own distance and cone attenuations $A^{\mathrm{dist}}_l$ and $A^{\mathrm{cone}}_l$.
The main directional light, with RGB intensity $\mathbf{I}^{\mathrm{main}}$, contributes in the same way through $\response^{\mathrm{main}}$, with its visibility $V^{\mathrm{main}}$ but without attenuation.
The ambient light contributes $\mathbf{L}^{\mathrm{amb}}$ by weighting the responses $\response^{\mathrm{sky}}$, $\response^{\mathrm{hor}}$, and $\response^{\mathrm{gnd}}$ by its three colors.
\autoref{sup:lighting} gives the lighting formulas that the proxy takes from the renderer.
Our method does not depend on these particular formulas: given any other renderer, we can simply use its own formulas; \autoref{sec:extensions} shows an example.

\subsection{Color Transform}
\label{sec:display}

The target is a displayed image: it lies in the \emph{display space}, after the renderer's color transform of tone mapping, color grading with a lookup table (LUT), and encoding.
We compare the prediction with the target in this space rather than in linear radiance, for two reasons.
First, a generated target exists only as a displayed image, so a comparison in linear radiance would require mapping it back through the inverse of the transform, which does not exist: the transform clips values and mixes the color channels, and a generated target may contain colors that no input produces.
Second, an artist judges lighting as it is displayed, whereas a comparison in linear radiance would weight every error by the absolute radiance, so that the dark parts of a scene, which often carry much of its lighting design, would contribute almost nothing to the loss.

We therefore map the predicted radiance $\proxy$ forward, through a differentiable reimplementation $\display:\mathbb{R}^3_{\ge0}\to[0,1]^3$ of the transform: the displayed prediction $\display(\proxy(\Theta))$ is the final output of the proxy, which we compare with the target as given.
$\display$ follows the renderer's tone-mapping, color-grading, and encoding equations, with the same scene parameters and, where the scene uses one, its authored color LUT.
The renderer bakes this chain into a finite-resolution lookup table; $\display$ instead evaluates the continuous operations directly, reproducing the same mapping without the table's quantization.
Its gradient vanishes beyond its clipping limits, where more light no longer changes the displayed value, so saturated points no longer pull a light brighter during refinement.

%% file: figures/fig_capture.tex
\begin{figure*}[t]
 \centering
 \setlength{\tabcolsep}{1pt}
 \begin{tabular}{@{}ccccc@{}}
  \includegraphics[height=0.114\textwidth]{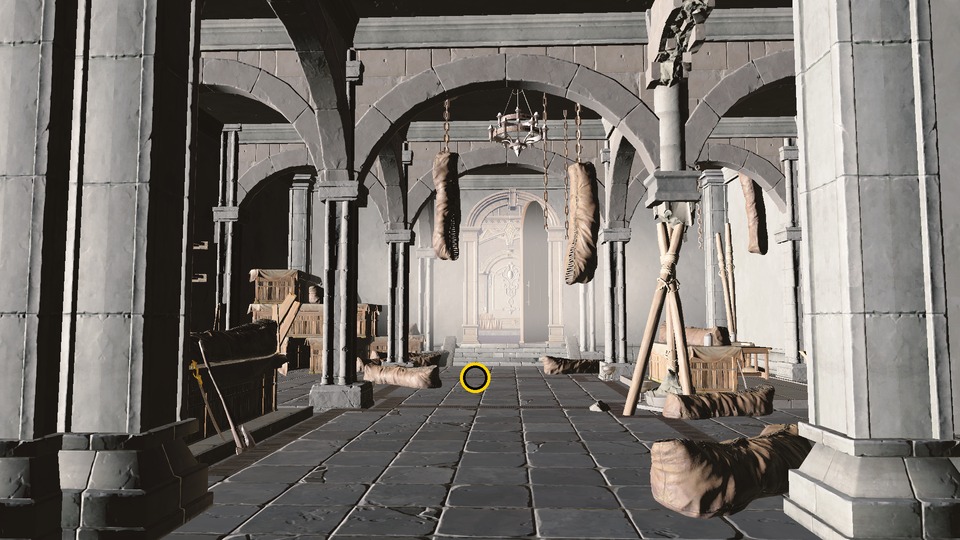} &
  \includegraphics[height=0.114\textwidth]{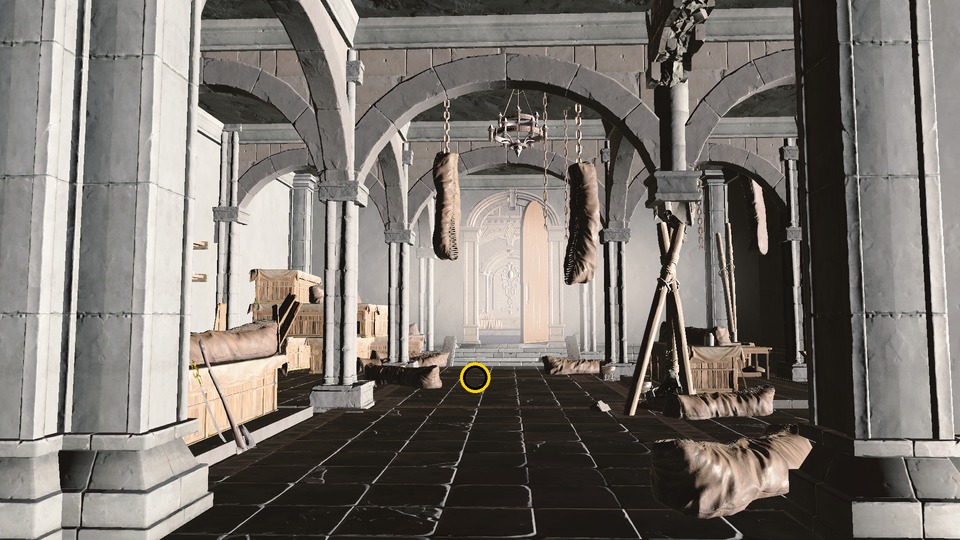} &
  \includegraphics[height=0.114\textwidth]{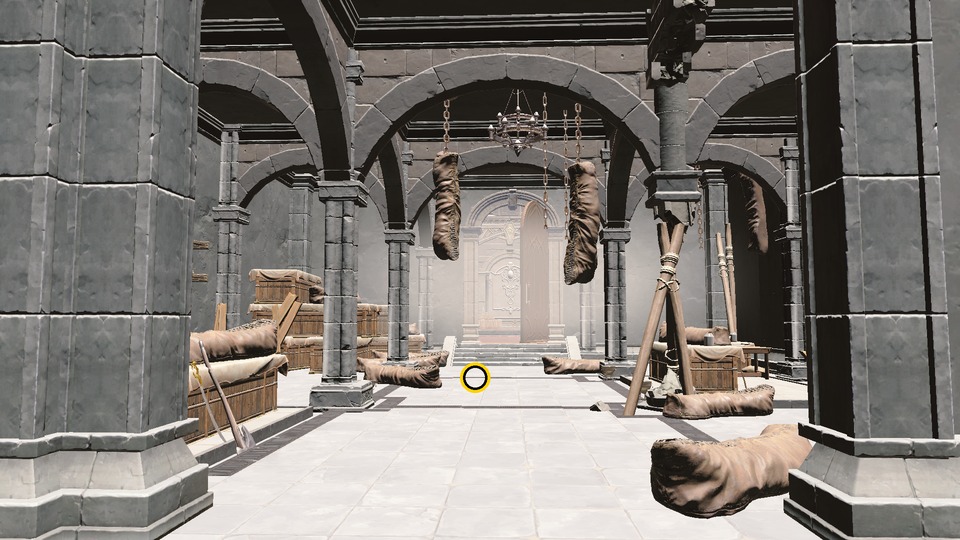} &
  \includegraphics[height=0.114\textwidth]{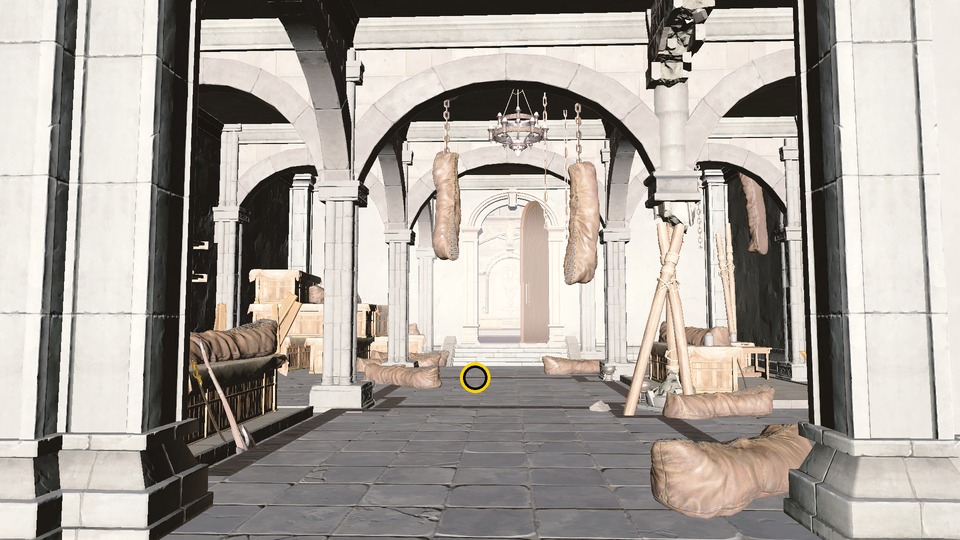} &
  \includegraphics[height=0.114\textwidth]{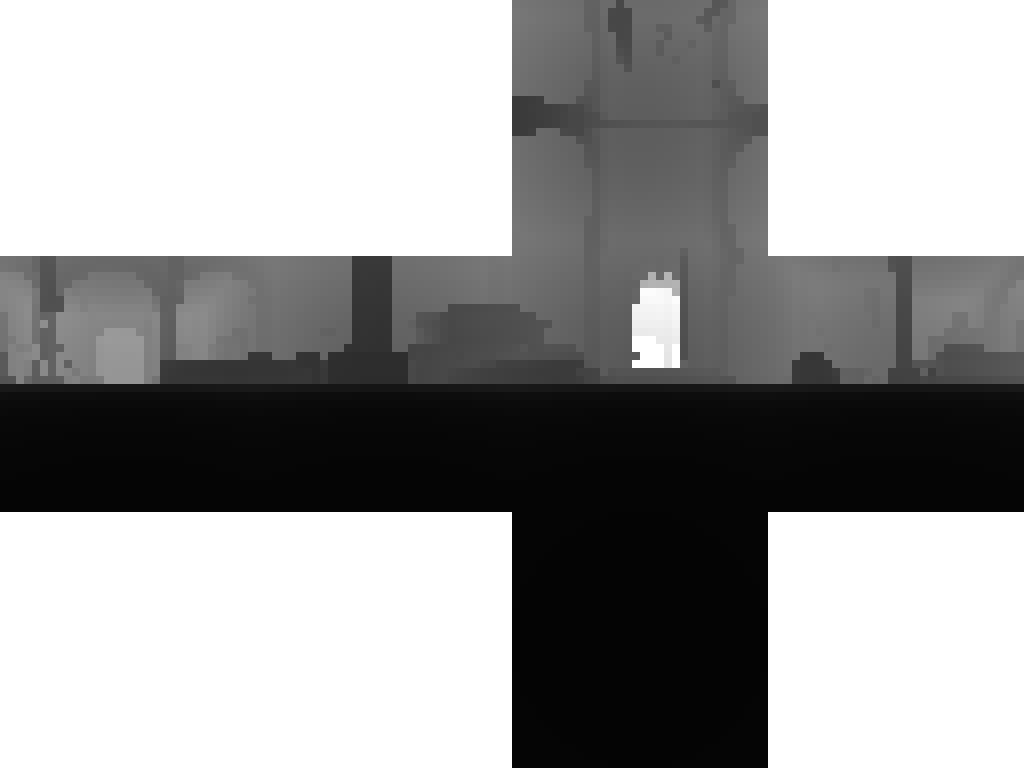}\\
  \small (a) From the left & \small (b) From the right & \small (c) From above & \small (d) From behind & \small (e) Depth cubemap
 \end{tabular}
 \Description{Five images in a row. The first four are renderings of a vaulted storage hall with hanging sacks, each lit by a single white light from the left, the right, above, or behind the camera; a yellow ring marks a point on the floor in the middle of the hall. The fifth is a blocky grayscale depth cubemap of 32 by 32 texels per face, unfolded as a cross, with four side faces in a row showing the columns and arches around the point, the vault above, and the floor below; near surfaces are dark.}
 \caption{An example of the response capture, on Palace~3. (a)--(d)~Captures under single basis lights (\autoref{sec:measurements}). (e)~The unfolded depth cubemap at the marked point; darker is nearer (\autoref{sec:visibility}).}
 \label{fig:capture}
\end{figure*}

%% file: tex/refinement.tex
\section{Refinement}
\label{sec:refinement}

Refinement fits the continuous parameters of the current configuration $\Theta$ to the target by gradient descent through the proxy, comparing the displayed prediction with the target at the shading points (\autoref{sec:objective}).
A generated target, unlike a target rendered by the renderer itself, may not show the scene exactly from the view it was made from, so we first align it to the scene (\autoref{sec:alignment}).

\subsection{Objective}
\label{sec:objective}
\label{sec:convergence}

The \emph{loss} that we minimize during refinement is a weighted mean squared error between the target and the displayed prediction over the $N^{\mathrm{point}}$ shading points,
\begin{equation}
 \loss(\Theta)=\frac{1}{N^{\mathrm{point}}}\sum_{s=1}^{N^{\mathrm{point}}}\loss_s(\Theta),\qquad
 \loss_s(\Theta)=\frac{\nu_s}{3}\bigl\|\residual_s(\Theta)\bigr\|_2^2,
 \label{eq:objective}
\end{equation}
where $\residual_s(\Theta)=\target_s-\display(\proxy_s(\Theta))$ is the \emph{residual} of configuration $\Theta$ at shading point $s$.
The weight $\nu_s$ expresses how reliably the target observes shading point $s$: $\nu_s=1$ for a target rendered by the renderer itself, and for a generated target, it is the confidence of the alignment (\autoref{sec:alignment}).

We minimize the loss with Adam, using a step size of $0.1$ or $0.01$ for the spotlight directions.
Each reduction iteration and each later insertion starts once the previous refinement has converged.
We call refinement converged when a line fit to the loss over the last $100$ epochs, since the last change of the light set, drops by less than $3\%$ per $100$ epochs; the test needs no margin, as later refinement and reduction can still correct a premature change.
The final refinement, which nothing corrects, uses a stricter test over the last $500$ epochs: the fitted line must drop by less than $0.3\%$ per $100$ epochs.

\subsection{Target Alignment}
\label{sec:alignment}

An image model does not reproduce the view it is given exactly: it may shift the whole image slightly, as if seen from a slightly different camera, and redraw objects a few pixels from where they are in the scene.
Either displacement makes the loss compare the prediction at a shading point with the target at another surface.
Before refinement, we therefore register each generated target to the view of the scene under white ambient light, which shows its geometry and materials without any lighting that could mislead the registration.

We find correspondences between this view and the target with a dense matcher~\cite{edstedt2024roma}.
From them, we first fit a correction of the camera, a small rotation, translation, and change of focal length, lifting the correspondences to 3D with the scene's depth, and then a smooth deformation on a coarse grid for the displacement that remains.
Both fits minimize a soft L1 loss on the residuals, as in optical flow~\cite{brox2004high}.
We resample the target with the corrected camera and deformation, and set $\nu_s$ to the matcher's confidence that shading point $s$ is visible in the target, and to zero where the resampled target does not cover it.
This confidence measures how well the target is registered, not whether its lighting is plausible.

%% file: tex/insert.tex
\section{Inserting Local Lights }
\label{sec:insert}

Because refinement can only adjust existing lights, we explicitly add lights where illumination is missing.
Each \emph{insertion iteration} divides the missing illumination into \emph{cells} (\autoref{sec:cells}) and creates one light for each cell that no existing light can account for (\autoref{sec:create}); \autoref{alg:insert} in the appendix gives its pseudocode.

\subsection{Finding Missing Illumination}
\label{sec:cells}

Illumination is missing where the prediction is darker than the target, at points with a positive residual $\residual_s(\Theta)$ (\autoref{eq:objective}); only the positive part $\residual^{+}_s(\Theta)=\max(\residual_s(\Theta),0)$ can be explained by adding light.
Noise in the target, proxy error, and small errors in the current lights leave residuals at every point, and a light inserted for them would only fit the error.
We therefore estimate the size of these errors, the \emph{noise level} $\sigma$, from the median absolute deviation (MAD) of the residuals' channel values at the points that the target observes ($\nu_s>0$), $\sigma=1.4826\,\mathrm{MAD}(\{\residual_s(\Theta)\})$, the common robust estimate of a standard deviation~\cite{rousseeuw1993alternatives}, and call a point \emph{under-lit} only if its mean residual across channels exceeds $\sigma$.

We group nearby under-lit points into clusters with DBSCAN~\cite{ester1996dbscan}.
DBSCAN has two parameters: the radius $\mathit{Eps}$ sets the widest gap across which two under-lit areas still join one cluster, and $\mathit{MinPts}$ is the minimum number of points that form a cluster.
We set both from one parameter, the \emph{clustering resolution} $\xi$: $\mathit{Eps}=\xi\sqrt{A}$, where $A$ is the area of the visible surface that the shading points cover, and $\mathit{MinPts}=\lceil N^{\mathrm{point}}\pi\mathit{Eps}^2/(2A)\rceil$, half the number of shading points expected within $\mathit{Eps}$, under the assumption that weighted sample elimination produces samples distributed uniformly on surfaces.
This parameterization makes the clustering independent of scene scale and the number of shading points; we use $\xi=0.03$ (\autoref{sec:ablation}).

A cluster may contain the illumination of several sources, such as a warm lamp next to a cool window, but each light has one color, so we partition each cluster into cells based on the color of the missing illumination.
The residual's color also carries the albedo and shading of the surface, which we largely remove by dividing the residual by the gain $\Delta\mathbf{D}_s(\Theta)=\display(\proxy_s(\Theta)+\bar{\response}^{\mathrm{local}}_s)-\display(\proxy_s(\Theta))$, the displayed change that unit white light adds at $s$, with $\bar{\response}^{\mathrm{local}}_s$ the point's response to local lights averaged over all directions; this gives the illumination $\mathbf{E}_s(\Theta)$ that best explains the residual,
\begin{equation}
 \mathbf{E}_s(\Theta)=\max\left(\frac{\Delta\mathbf{D}_s(\Theta)\odot\residual_s(\Theta)}{\Delta\mathbf{D}_s(\Theta)\odot\Delta\mathbf{D}_s(\Theta)+\boldsymbol{\epsilon}^2},\,0\right),
 \label{eq:illumination}
\end{equation}
computed per color channel as ridge regression~\cite{hoerl1970ridge}, with the regularizer $\epsilon_c=\sigma/\bar{E}$ in every channel $c$, where $\bar{E}$ is the median illumination at the under-lit points, estimated without regularization; $\sigma$ and $\bar{E}$ are both taken at the configuration where \autoref{eq:illumination} is evaluated.
The \emph{illumination color}, the direction of $\mathbf{E}_s(\Theta)$ in RGB, is therefore nearly constant over the points that one light illuminates, though not exactly: the estimate treats the color channels separately, while the color transform mixes them.
Starting from single points, we repeatedly coalesce the two adjacent pieces with the most similar illumination colors, until the colors of any two adjacent pieces differ by more than $15^\circ$, a tolerance for proxy and estimation errors, set empirically on ground-truth lights.
A piece with fewer than $\mathit{MinPts}$ points is too small to form a cell of its own: it joins the adjacent piece with the most similar color, or is dropped if none exists.
The resulting pieces are the cells.

In later iterations, many cells lie where an existing light is not yet fully fitted, for example because its position or range is slightly off, which leaves a fragmented residual.
Adding a light to such a cell would split one source between two lights, which reduction could undo only after refining both, at a runtime cost.
We therefore make an early judgment in insertion with a heuristic: if the existing local light that contributes most to a cell already adds at least as much to the displayed image there as the cell misses, that light alone could account for the cell, so we skip the cell and leave its error to the refinement of the existing lights.
That is, we skip a cell $\mathcal{C}$ if this light $l$ has $G_l\ge M$, with
\begin{equation*}
 M=\sum_{s\in\mathcal{C}}\nu_s\bigl\|\residual^{+}_s(\Theta)\bigr\|_2,\qquad
 G_l=\sum_{s\in\mathcal{C}}\nu_s\bigl\|\display(\proxy_s(\Theta))-\display(\proxy_s(\Theta_{\setminus l}))\bigr\|_2,
\end{equation*}
where $\Theta_{\setminus l}$ is the configuration without light $l$: $M$ sums the positive part of the residual over the cell, and $G_l$ the change of the displayed prediction when $l$ is switched off.

\subsection{Creating Lights}
\label{sec:create}

For each remaining cell $\mathcal{C}$, we create one light, a point light or a spot light.
Refinement adjusts the continuous parameters of a light but not its type, so insertion chooses the type and initializes the parameters close enough for refinement to take over.
To this end, we build a small set $\mathcal{K}$ of candidate lights for the cell and score each by the difference between the illumination it adds and the cell's missing illumination,
\begin{equation}
 \score_{\mathcal{C}}(\theta)=\sum_{s=1}^{N^{\mathrm{point}}}\nu_s\Bigl\|\residual^{+}_{\mathcal{C},s}(\Theta)-\bigl[\display(\proxy_s(\Theta\cup\{\theta\}))-\display(\proxy_s(\Theta))\bigr]\Bigr\|_2^2,
 \label{eq:leftover}
\end{equation}
where $\theta$ holds the parameters of a candidate light, $\Theta\cup\{\theta\}$ is the configuration with the candidate added, and $\residual^{+}_{\mathcal{C},s}(\Theta)$ equals $\residual^{+}_s(\Theta)$ inside the cell and zero elsewhere, so illumination that the candidate adds outside the cell also counts against it.

The candidates are placed along the direction from which the cell is most likely lit.
We search $128$ directions, fit a distant light from each direction to the cell's missing illumination by least squares, and keep the direction with the smallest fitting error.
Along this direction, we try point lights at several distances and ranges proportional to the cell size.
At the position of the best point light, we also try spot lights with several cone angles.
Each candidate takes the cell's illumination color, and we search for the brightness that minimizes $\score_{\mathcal{C}}$, up to the point where the color transform saturates and most lit points turn white.
Finally, we insert the candidate with the lowest score for each cell, and refinement then adjusts them together with all other lights.

%% file: tex/reduce.tex
\section{Light Set Reduction}
\label{sec:reduce}

Reduction evaluates light-insertion proposals and removes redundant ones using two operations: a \emph{drop} deletes a light, and a \emph{merge} replaces a group of lights with one.
An operation is applied only if it passes two tests (\autoref{sec:reduce-accept}): one over the whole image, which trades loss against light count, and one for each light it removes, which protects small distinct lights.
A reduction iteration proposes drop and merge candidates (\autoref{sec:reduce-candidates}), then tests them after refinement, first individually and then jointly, and applies the operations that pass (\autoref{sec:reduce-evaluate}); \autoref{alg:reduce} in the appendix gives its pseudocode.

\subsection{Acceptance Tests}
\label{sec:reduce-accept}

Both tests compare two configurations that start from the current configuration $\Theta$: the \emph{candidate} $\Theta_{\mathrm{cand},T}$, with an operation $T$ applied, and the \emph{baseline} $\Theta_{\mathrm{base}}$, without $T$.
More lights almost always fit the target better, including its artifacts, so the loss alone would keep nearly every light.
The first test therefore keeps the light set compact by trading loss against light count with the \emph{reduction criterion}
\begin{equation}
 \mathcal{J}(\Theta)=\log\loss(\Theta)+\mu N^{\mathrm{light}}(\Theta),
 \label{eq:count-preference}
\end{equation}
where $N^{\mathrm{light}}(\Theta)$ is the number of local lights and $\mu=0.05$; it requires $\mathcal{J}(\Theta_{\mathrm{cand},T})<\mathcal{J}(\Theta_{\mathrm{base}})$.
Unlike the refinement loss, $\mathcal{J}$ only compares configurations with different sets of lights and is not minimized by gradient descent.
The logarithm makes the trade-off scale-independent: dropping a light lowers $\mathcal{J}$ if the loss rises by less than $\mathrm{e}^{\mu}-1\approx5.1\%$, whatever the current loss, and a larger $\mu$ favors a more compact set (\autoref{fig:light-penalty}).

The second test, the \emph{per-light check}, is needed because $\mathcal{J}$ averages the loss over the whole image: a small but distinct light, such as a candle, affects few shading points, so removing it can lower $\mathcal{J}$ although a viewer would immediately notice.
For each light $l$ that $T$ removes, we therefore compare, at the points $l$ reaches, the loss the operation adds with the target brightness there.
Each point $s$ is weighted by the contribution of $l$,
\begin{equation}
w_{s,l}=\bigl\|\proxy_s(\Theta)-\proxy_s(\Theta_{\setminus l})\bigr\|_2,
 \label{eq:light-weight}
\end{equation}
the change in the linear prediction at $s$ when $l$ is switched off, and the check requires
\begin{equation}
 \phi_l=
 \frac{\sum_{s=1}^{N^{\mathrm{point}}} w_{s,l}\,\bigl(\loss_s(\Theta_{\mathrm{cand},T})-\loss_s(\Theta_{\mathrm{base}})\bigr)}
      {\sum_{s=1}^{N^{\mathrm{point}}} w_{s,l}\,\tfrac{\nu_s}{3}\bigl\|\target_s\bigr\|_2^2}\le\phi^{\mathrm{max}},
 \label{eq:member}
\end{equation}
where $\loss_s$ is the loss at shading point $s$ (\autoref{eq:objective}) and $\phi^{\mathrm{max}}=0.04$ (\autoref{sec:ablation}).
The empirically set bound $\phi^{\mathrm{max}}$ protects a light that nothing replaces whenever removing it increases the loss by more than $4\%$ of the target's squared brightness at the points it reaches, however dim the light is overall. 

\subsection{Candidate Operations}
\label{sec:reduce-candidates}

A light can be dropped when other lights can take over its contribution, such as when it is one of several lights in the same area or when it contributes only noise or texture to the target.
Whether the other lights can take over is shown only once they have been refined without it, so every light is a candidate for a drop, and the tests decide after refinement (\autoref{sec:reduce-evaluate}).
A light that reaches no shading point is removed at once, since removing it changes nothing.

Merges cover what drops cannot: when several lights each reproduce a different part of one source, none of them can be dropped, but one light can replace them all.
To find lights to merge, we use the fact that a single light has one color and a coherent footprint, so it can replace only nearby lights that need illumination of the same color.
We estimate this color from the target rather than from the color parameters of the lights, since these parameters are ambiguous where lights overlap.
As with the illumination color of a cell (\autoref{sec:cells}), we use the illumination estimate $\mathbf{E}_s$ of \autoref{eq:illumination}, which largely removes albedo and shading from the residual.
A cell, however, describes only the illumination that is still missing under the current configuration, whereas a merge concerns all the local illumination that the target requires where a light reaches.
We therefore evaluate the estimate at $\Theta_{\mathrm{global}}$, the current configuration without its local lights, and average it over the points that light $l$ reaches, weighted by its contribution $w_{s,l}$ (\autoref{eq:light-weight}).
The direction of this average is the \emph{target illumination color} of $l$:
\begin{equation}
\hat{\mathbf{e}}_l=\frac{\sum_{s=1}^{N^{\mathrm{point}}}w_{s,l}\,\mathbf{E}_s(\Theta_{\mathrm{global}})}{\bigl\|\sum_{s=1}^{N^{\mathrm{point}}}w_{s,l}\,\mathbf{E}_s(\Theta_{\mathrm{global}})\bigr\|_2}.
 \label{eq:light-color}
\end{equation}

We call two lights $l_1$ and $l_2$ compatible if $\arccos(\hat{\mathbf{e}}_{l_1}\cdot\hat{\mathbf{e}}_{l_2})\le15^\circ$, the same tolerance as for cells (\autoref{sec:cells}).
Each light forms a group with its nearby compatible lights, such that every pair in the group is compatible.
Two lights are nearby if the points they reach lie close together: for each light $l$, we compute the center of these points and their root-mean-square distance $r_l$ from it, both averaged over the points weighted by $w_{s,l}$. Two lights $l_1$ and $l_2$ are nearby if their centers are at most $3\,(r_{l_1}+r_{l_2})$ apart.
This bound only nominates groups; the fit below determines which of their lights a merge can replace.

To construct the merge candidate of a group, we replace its lights with one light that reproduces their combined contribution, built as in insertion (\autoref{sec:create}) and fitted for $30$ epochs with all other lights fixed.
Since different sources may share a color, compatibility is only a necessary condition for a merge.
We therefore apply the per-light check (\autoref{sec:reduce-accept}) to this candidate: lights of the group that fail it leave the group, and we refit the light to the rest.
Finally, a light can belong to several groups, but only one merge can take it.
Among the groups whose lights all pass, we therefore take the candidates in ascending order of $\mathcal{J}$ and skip any group that shares a light with one already taken.

\subsection{Evaluation and Update}
\label{sec:reduce-evaluate}

Right after an operation, the remaining lights have not yet adapted to it.
For each candidate operation $T$, we therefore first refine all lights of $\Theta_{\mathrm{cand},T}$ and then apply the acceptance tests (\autoref{sec:reduce-accept}).
A refined candidate cannot be compared with the unrefined configuration, however: refinement alone keeps lowering the loss, at times by as much as the $5.1\%$ one light is worth (\autoref{sec:reduce-accept}), which would confound refinement with reduction.
We therefore refine an unchanged copy of $\Theta$ as the baseline alongside the candidates, from the same state, and test each candidate against the baseline at the same epoch.
Because $\mathcal{J}$ uses the logarithm of the loss, its test depends only on the ratio of the candidate's loss to the baseline's.
To keep this refinement short, we stop refining each candidate once this ratio converges, even if the absolute losses have not, and test it at that epoch $e_T$; we refine the baseline until the last candidate has been tested.
We score each candidate that passes by $\Delta\mathcal{J}_T=\mathcal{J}(\Theta_{\mathrm{cand},T})-\mathcal{J}(\Theta_{\mathrm{base}})$, both at $e_T$.

Operations that pass individually can still fail together, such as two drops that each rely on the other light to cover for it.
Before applying them, we therefore test the passing operations together.
We select them as we selected the merge groups (\autoref{sec:reduce-candidates}), now among drops and merges and by their refined $\Delta\mathcal{J}_T$: in ascending order, skipping any that shares a light with an operation already taken.
We apply the selected operations to one configuration, refine it, and repeat the per-light check for every light removed.
Operations whose lights now fail are withdrawn, and the rest are refined and checked again, until every removed light passes.
We then apply the joint result or the best single operation, whichever has the lower $\Delta\mathcal{J}$, each against the baseline at the same epoch.
Reduction iterations repeat until no operation passes both tests.

\subsection{Ending the Search}
\label{sec:cycles}

Once reduction accepts no further operation, the cycle ends, and we compare its result with the best configuration so far using $\mathcal{J}$, the same criterion that reduction uses to judge its operations.
A cycle that does not lower $\mathcal{J}$ ends the search, but its lights are not simply discarded: its reduction may have removed or merged earlier lights for the worse, while the lights it created may still be needed.
We therefore add these lights to the best configuration so far, refine it, and reduce it by dropping only these lights, keeping each new light only if reduction cannot drop it.
After the last cycle, one final refinement runs to convergence (\autoref{sec:convergence}).
Finally, before exporting the result, we clean up and remove any light that has $90\%$ of its contribution $w_{s,l}$ (\autoref{eq:light-weight}) on three shading points or fewer, since so few points cannot determine its parameters.

%% file: tex/results.tex
\section{Experiments and Results}
\label{sec:results}

We evaluate our method in a real game production scenario: on scenes of a game in development, inside its production engine built on Unity 2022.3.
The optimizer runs in PyTorch on an NVIDIA GeForce RTX 5080 GPU and an AMD Ryzen 9 9950X CPU.
Each view uses $10{,}000$ shading points.

\paragraph{Datasets.}
We validate our method on eight camera views from four scenes with diverse lighting conditions and scene geometry, each with two targets.
For evaluation against known lighting, we manually design the lighting for each view by placing local lights in the scene and rendering it to serve as the target.
To showcase our method's capability in production scenarios, we also generate a target for each view using a large image model. An example of the generation prompt is shown in \autoref{sup:gen-target}.

\paragraph{Metrics.}
\label{sec:metrics}
We report the image error, the number of recovered lights, and the optimization runtime.
The image error is the mean squared difference between the target and the renderer's own rendering of the recovered lights, computed after image alignment for a generated target (\autoref{sec:alignment}).
The ablations report the loss (\autoref{eq:objective}) in its place, which needs no rendering by the renderer.
For targets with known lights, we also compare the recovered local-light radiance $\hat{\mathbf{L}}^{\mathrm{local}}$ at the shading points with the ground truth $\mathbf{L}^{\mathrm{local}}=\sum_l\mathbf{L}_l$ (\autoref{eq:forward}) in linear space.
We compare the combined radiance of all local lights rather than matching recovered lights to ground-truth lights one by one, since the target determines only the combined radiance, and splitting among individual lights is ambiguous.
Each light $l$ is then judged by how well $\hat{\mathbf{L}}^{\mathrm{local}}$ and $\mathbf{L}^{\mathrm{local}}$ agree on the points it reaches, weighted by $w_{s,l}$ (\autoref{eq:light-weight}),
\begin{equation}
 a_l=1-\frac{\sum_s w_{s,l}\,\bigl\|\hat{\mathbf{L}}^{\mathrm{local}}_s-\mathbf{L}^{\mathrm{local}}_s\bigr\|_1}{\sum_s w_{s,l}\,\bigl(\|\hat{\mathbf{L}}^{\mathrm{local}}_s\|_1+\|\mathbf{L}^{\mathrm{local}}_s\|_1\bigr)}.
 \label{eq:agreement}
\end{equation}
The \emph{coverage} averages $a_l$ over the ground-truth lights and the \emph{precision} over the recovered lights, so they reveal missed and spurious lights, respectively; the \emph{light agreement} $\eta$ is their harmonic mean.

\subsection{Lighting Recovery}
\label{sec:recovery}

We run our method on both targets for every view.
\autoref{tab:benchmark} lists the detailed metrics, and \autoref{fig:gt-gallery} and \autoref{fig:ai-gallery} show every view with each kind of target.

\paragraph{Ground-truth lighting.}
With known lights, we can judge the result by the lights themselves: the recovered lights mostly agree with the ground-truth lights, with an average light agreement of $0.915$, and their rendering differs little from the target (\autoref{fig:gt-gallery}).
The recovered lights also hold beyond the fitted view: from the two other cameras in each view (\autoref{fig:gt-gallery}d, e), which the optimization never sees, the average light agreement is $0.900$.

\paragraph{Generated targets.}
Without known lights, a generated target can only be judged by the image: on all eight views, the recovered lights reproduce the lighting design of the target (\autoref{fig:ai-gallery}b).
The remaining differences (\autoref{fig:ai-gallery}c) lie mostly in redrawn edges, which no lighting of the scene can reproduce, and in sharp reflections on polished floors, which are hard to recover (Palace~4, Madrigal~1).
Since the recovered lights are native lights in the scene, they can be rendered from any view (\autoref{fig:ai-gallery}d, e).
An artist may also try several lighting designs for the same view.
We demonstrate this by generating a second target in another style for two of the views, from the same input images with a different prompt.
The proxy depends only on the scene and the view, so it serves both targets, and only the optimization runs again; the recovered lights follow each target (\autoref{fig:ai-gallery}, bottom).
\input{figures/tab_benchmark}
\input{figures/fig_agent_comparison}

\paragraph{Runtime.}
\autoref{tab:performance} breaks down the runtime of our method by stage.
Capturing the proxy takes a few seconds and is done once per view.
Of the optimization, reduction takes more than half, because it refines each candidate operation before judging it (\autoref{sec:reduce-evaluate}).
On the Courtyard, the main light's shadow adds about $10\%$ to refinement time.

\input{figures/tab_performance}

\subsection{Comparison with an LLM Agent}
\label{sec:agent}

LLM agents can control a game engine through the Model Context Protocol (MCP), adding and editing lights, rendering the view, and inspecting the result in a loop, which makes them a possible alternative for this task.
We run GPT-6 Astra~\cite{openai2026astra} with high reasoning effort once on each of the sixteen targets; \autoref{fig:agent} shows two runs, and \autoref{tab:agent} lists every run beside ours.
Each task runs in a fresh session, without knowledge of our method: the agent receives the target image and the engine with the same unlit scene and camera, with full engine control, no tool restrictions, and no hints, and it stops when satisfied or after $30$ minutes.

On every view, the agent's light agreement is lower than ours ($0.692$ versus $0.915$ on average); its rendering of each generated target is farther from the target; and it places more lights ($17.3$ on average versus $11.9$ in the ground truth).
Its lighting is also coarse: its lights are often misplaced or reach too far or too little, and their colors sometimes differ from the target (\autoref{fig:agent}c).
It also uses nearly all of its $30$ minutes, whereas our method takes about one to three minutes, and each run uses $6.2$ million tokens on average, about \$9 at the model's standard API price.
Its transcripts show why: it places lights by inspecting the image and scene geometry and solves for some parameters with scripts it writes itself, but it adjusts the rest by hand; without image gradients, it learns the effect of changing a light parameter only by rendering each change.

\subsection{Ablation Studies}
\label{sec:ablation}
\input{figures/fig_basis}
\input{figures/fig_alignment}

\paragraph{Basis directions.}
More basis directions make the proxy more accurate, since its response function interpolates between them (\autoref{sec:representation}).
The error of the proxy's prediction for the ground-truth lights falls up to $512$ directions and rises again at $1024$, limited by the 32-bit floating-point precision used to evaluate the proxy (\autoref{fig:basis}a); the light agreement of the recovery follows the proxy's accuracy and changes little from $256$ on.
More directions cost mainly in the capture, whose time and size grow linearly with their number (\autoref{fig:basis}b), while the time per refinement epoch grows only slowly and the optimization runtime stays nearly constant up to $512$.
We use $256$ directions to balance proxy accuracy and capture efficiency.

\paragraph{Target alignment.}
An image model does not reproduce the view exactly, which alignment corrects before refinement (\autoref{sec:alignment}).
\autoref{fig:alignment}a--d shows an example of a generated target with visible displacement: its content lies about $1.5\%$ of the image width from the scene and, after alignment, on the edges of the scene.
How much such a displacement harms the recovered lights cannot be measured on a generated target, which has no ground-truth lights.
We therefore simulate the displacement on the ground-truth lighting: for each of the eight views, we render the ground-truth lights from a camera moved so that the image shifts by up to $6.6\%$ of its width, use this rendering as the target of the original view, and compare the lights recovered with and without alignment against the ground truth (\autoref{fig:alignment}e).
Without alignment, the light agreement falls steadily as the displacement grows, since the loss then compares the prediction at a shading point with the target at another surface.
With alignment, which recovers the known displacement to within $0.16$ pixels (median), it stays high over the whole range, at a small cost without displacement ($0.89$ against $0.92$), where resampling slightly changes the target.
On the eight generated targets of \autoref{tab:benchmark}, alignment has little to correct, as their prompt asks the image model to keep the camera: the aligned target covers all but $0.3$ to $0.4\%$ of the shading points, which lie at the edges of the frame and get zero weight, and the matcher's confidence at the other points has a median of $0.90$ to $0.98$, lower mainly along object silhouettes and in a few bright areas that the image model relit.

\paragraph{Clustering resolution.}
The clustering resolution $\xi$ (\autoref{sec:cells}) sets how many cells, and so how many lights, insertion proposes (\autoref{tab:insertion}).
Inserting more lights than the target needs helps the recovery, as more hypotheses make a wider search.
A smaller $\xi$ divides the missing illumination into more cells, separating neighboring sources into lights of their own; with a larger $\xi$, neighboring sources more often end up explained by one recovered light, and light agreement falls.
The wider search costs runtime, however, mostly in the first reduction, which must judge every inserted light, so below $\xi=0.03$ the agreement gains little for a steep rise in runtime.
We use $\xi=0.03$ to balance light agreement and runtime.

\input{figures/tab_insertion}

\paragraph{Light penalty.}
The penalty $\mu$ sets how much a light must lower the loss to be kept (\autoref{sec:reduce-accept}).
Without it, the generated target of the Storeroom is fitted with more small lights that explain texture and errors of the image rather than its lighting (\autoref{fig:light-penalty}a--c).
On the ground-truth lighting of the eight views, the number of recovered lights falls as $\mu$ grows: a small penalty keeps extra lights and lowers the precision, and a large one removes lights that the target needs and lowers the coverage (\autoref{fig:light-penalty}d).
We use $\mu=0.05$, where precision has stopped rising, and coverage has not yet begun to fall.

\input{figures/fig_light_penalty}
\input{figures/fig_check_ai}
\input{figures/tab_check_bound}
\input{figures/fig_progression}
\input{figures/fig_ue}
\input{figures/fig_scenesmith}

\paragraph{Per-light check.}
The check matters on generated targets but hardly on ground-truth lighting (\autoref{tab:check-bound}).
On the ground-truth lighting, the light agreement changes only slightly without the check.
On the generated targets, reduction without it keeps fewer than half of the lights, and the loss rises by about a quarter; the lights it removes include compact ones whose areas visibly go dark (\autoref{fig:check-ai}).
The difference lies in how much of the target no lighting can reproduce.
On a ground-truth target, the loss is small, so removing a needed light raises it far more than the light penalty allows, and the removal raises $\mathcal{J}$ and is rejected.
On a generated target, the error that no lighting can reproduce keeps the loss large, so removing a small light raises it by only a small fraction, and the removal still lowers $\mathcal{J}$ and is accepted; without the check, reduction then removes dozens of lights at once, mostly by merging.

On the generated targets, a smaller bound $\phi^{\mathrm{max}}$ keeps more lights and lowers the loss, while on the ground-truth lighting, the light agreement changes only slightly with the bound.
We use $\phi^{\mathrm{max}}=0.04$, which balances the number of lights against the details recovered from the generated targets.

\paragraph{Cycles.}
Later cycles complete what the first cycle leaves: on the eight ground-truth views, the light agreement rises from $0.864$ on average after the first cycle to $0.915$ at the end.
Once the first cycle's lights are refined, the residual stands out where a source has no light of its own or only one that fits it poorly (\autoref{fig:progression}); the next insertion proposes lights there, and after refinement, reduction removes only those that the other lights can replace.

\subsection{Extensions}
\label{sec:extensions}

Beyond the experiments above, our method extends to other renderers and scenes for various applications.

\paragraph{Alternative rendering engines.}
Our method is not strictly tied to one renderer, since the proxy mostly measures the renderer instead of reimplementing it.
In addition to previous experiments in Unity, we also demonstrate this in Unreal Engine~5.8 (UE), another widely used game engine.
Porting the method replaces only the few formulas it takes from the renderer, such as light attenuation, ambient lighting, and color transform; UE's shading reaches the proxy through the captures, and the optimization remains unchanged.
\autoref{fig:ue} shows two examples of light recovery.

\paragraph{Agent-generated scenes for robotics.}
Our method also applies to scenes generated for robot simulation, which we demonstrate in the furnished rooms of SceneSmith~\cite{pfaff2026scenesmith}.
We import three of its rooms into our engine, map their materials to the engine's standard materials, close each room with a matte ceiling, and let an image model produce a lit version of one view of each.
We then run our method on each target exactly as on the game views (\autoref{fig:scenesmith}).
The recovered lights reproduce each target's lighting design, and as native lights in the room, they remain consistent across every view a robot sees and can be further edited.

%% file: figures/tab_benchmark.tex
\begin{table}[t]
\caption{Results on ground-truth lighting and on generated targets for the same eight views. $N^{\mathrm{light}}_{\mathrm{GT}}$ is the number of ground-truth lights, $N^{\mathrm{light}}$ the number of recovered lights, $\eta$ the light agreement (\autoref{eq:agreement}), error the image error of the rendering in units of $10^{-3}$, and time the optimization runtime.}
\label{tab:benchmark}
\centering
\footnotesize
\setlength{\tabcolsep}{1.9pt}
\begin{tabular}{l S[table-format=2.1] S[table-format=2.1] S[table-format=1.3] S[table-format=1.3] S[table-format=3.0] S[table-format=2.1] S[table-format=1.2] S[table-format=3.0]}
\toprule
 & \multicolumn{5}{c}{Ground-truth lighting} & \multicolumn{3}{c}{Generated target}\\
\cmidrule(lr){2-6}\cmidrule(lr){7-9}
View & {$N^{\mathrm{light}}_{\mathrm{GT}}$} & {$N^{\mathrm{light}}$} & {$\eta$} & {Error} & {Time (s)} & {$N^{\mathrm{light}}$} & {Error} & {Time (s)}\\
\midrule
Palace 1   & 9 & 7 & 0.856 & 0.833 & 27 & 13 & 4.59 & 100\\
Palace 2   & 9 & 11 & 0.896 & 0.102 & 48 & 18 & 1.85 & 123\\
Palace 3   & 12 & 14 & 0.940 & 0.280 & 70 & 12 & 2.18 & 70\\
Palace 4   & 14 & 13 & 0.891 & 1.542 & 45 & 12 & 4.32 & 100\\
Madrigal 1 & 11 & 9 & 0.914 & 0.840 & 101 & 10 & 7.83 & 72\\
Madrigal 2 & 19 & 18 & 0.913 & 0.585 & 87 & 11 & 5.00 & 59\\
Storeroom  & 9 & 9 & 0.962 & 0.150 & 46 & 13 & 1.24 & 56\\
Courtyard  & 12 & 11 & 0.951 & 0.811 & 89 & 13 & 7.65 & 152\\
\midrule
Mean       & 11.9 & 11.5 & 0.915 & 0.643 & 64 & 12.8 & 4.33 & 92\\
\bottomrule
\end{tabular}
\end{table}

%% file: figures/fig_agent_comparison.tex
\begin{figure*}[t]
 \centering
 \setlength{\tabcolsep}{1pt}
  \begin{tabular}{rccccc}
  \rowlabel{\includegraphics[width=0.188\textwidth]{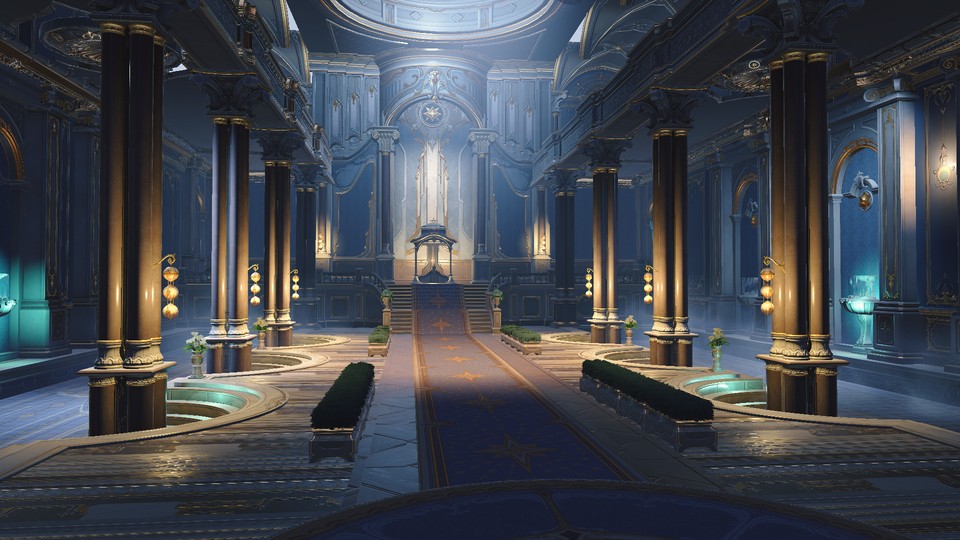}}{\small Madrigal 2} &
  \includegraphics[width=0.188\textwidth]{resources/gallery/agent_madrigal2_target.jpg} &
  \includegraphics[width=0.188\textwidth]{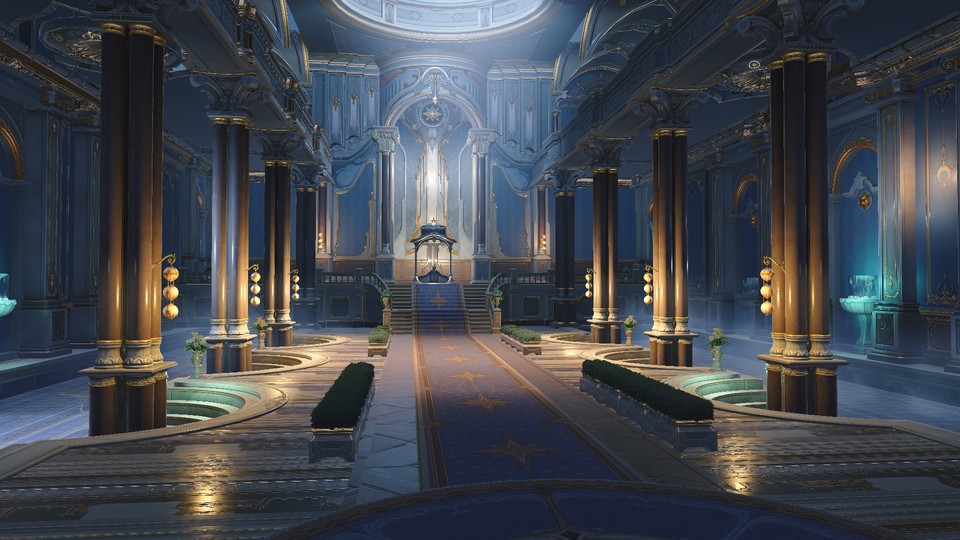} &
  \includegraphics[width=0.188\textwidth]{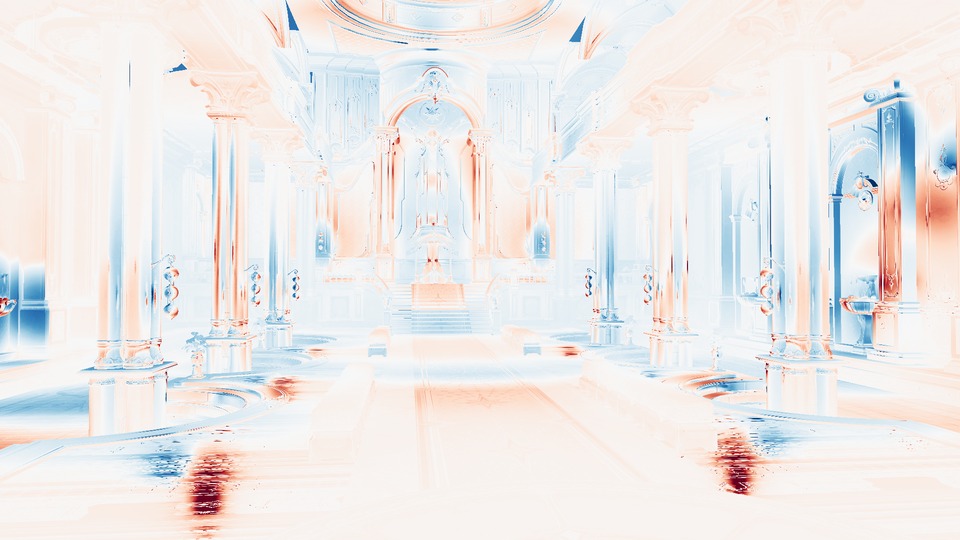} &
  \includegraphics[width=0.188\textwidth]{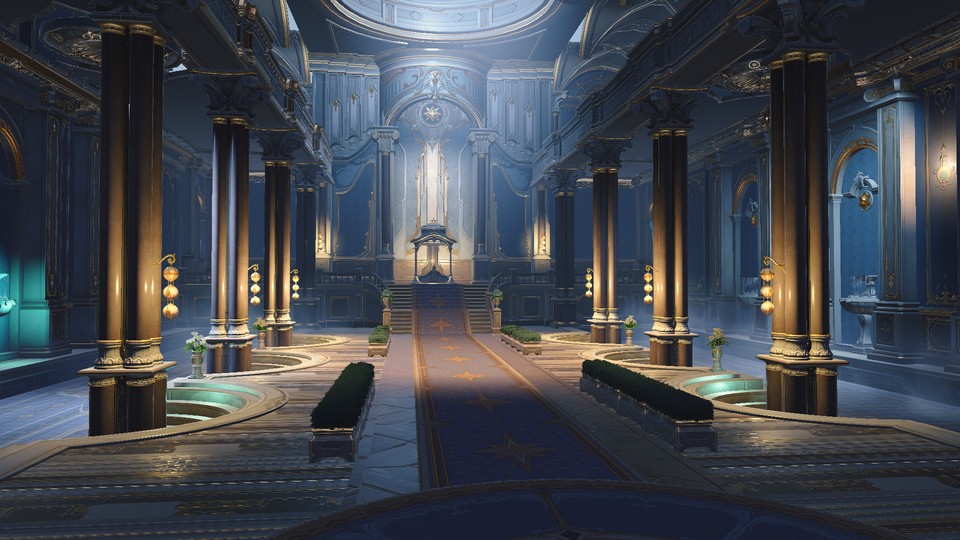} &
  \includegraphics[width=0.188\textwidth]{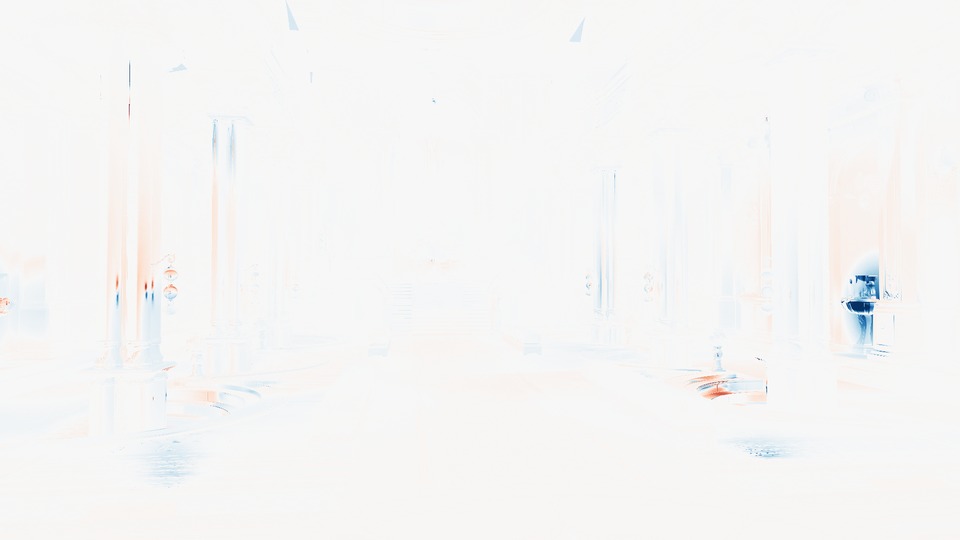}\\
  & & \footnotesize 32 lights, $\eta=0.630$, 1758\,s & & \footnotesize 18 lights, $\eta=0.913$, \textbf{87\,s ($\boldsymbol{20\times}$)} &\\[2pt]
  \rowlabel{\includegraphics[width=0.188\textwidth]{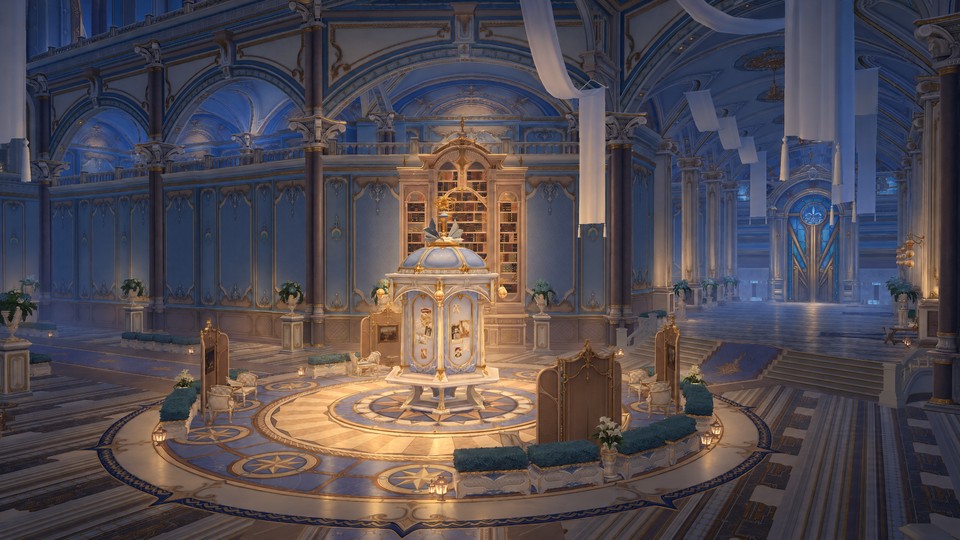}}{\small Madrigal 1, gen.} &
  \includegraphics[width=0.188\textwidth]{resources/gallery/agent_madrigal1_ai_target.jpg} &
  \includegraphics[width=0.188\textwidth]{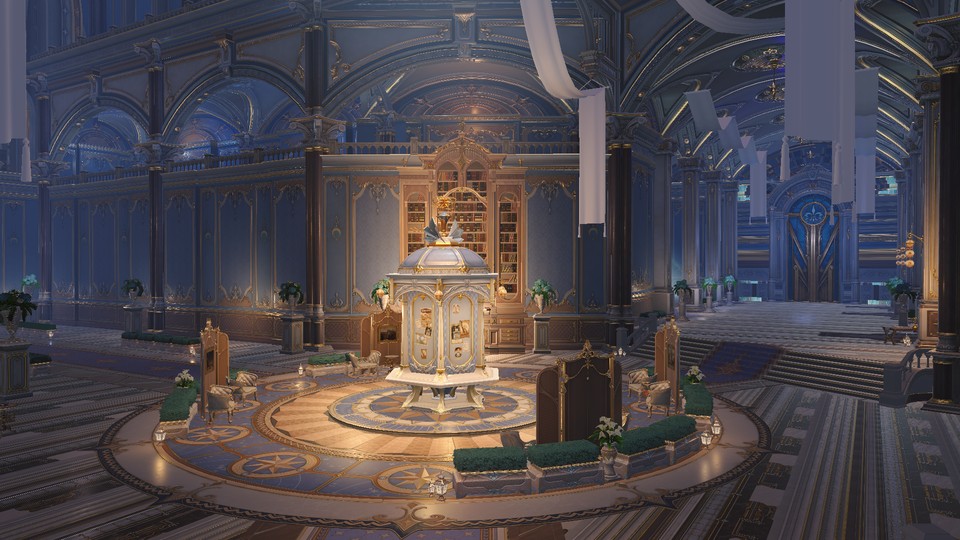} &
  \includegraphics[width=0.188\textwidth]{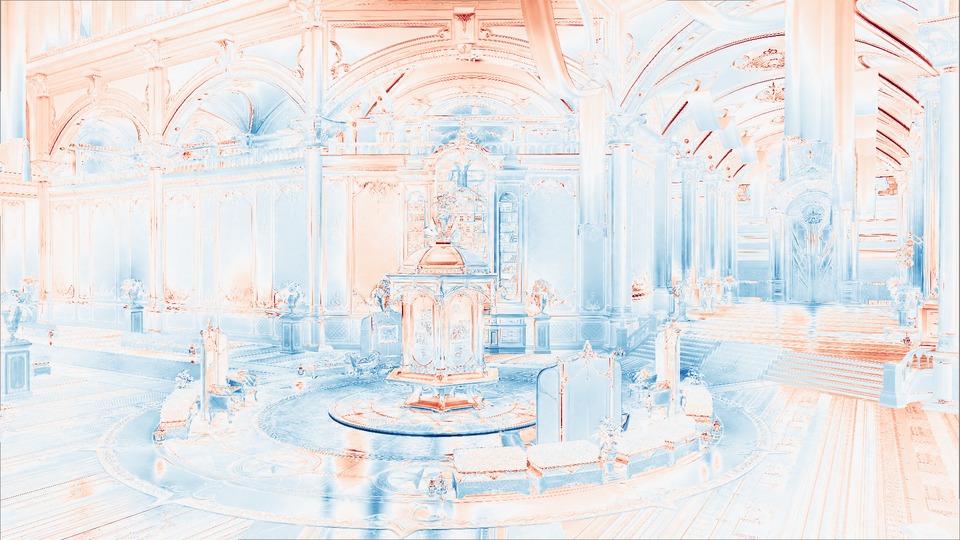} &
  \includegraphics[width=0.188\textwidth]{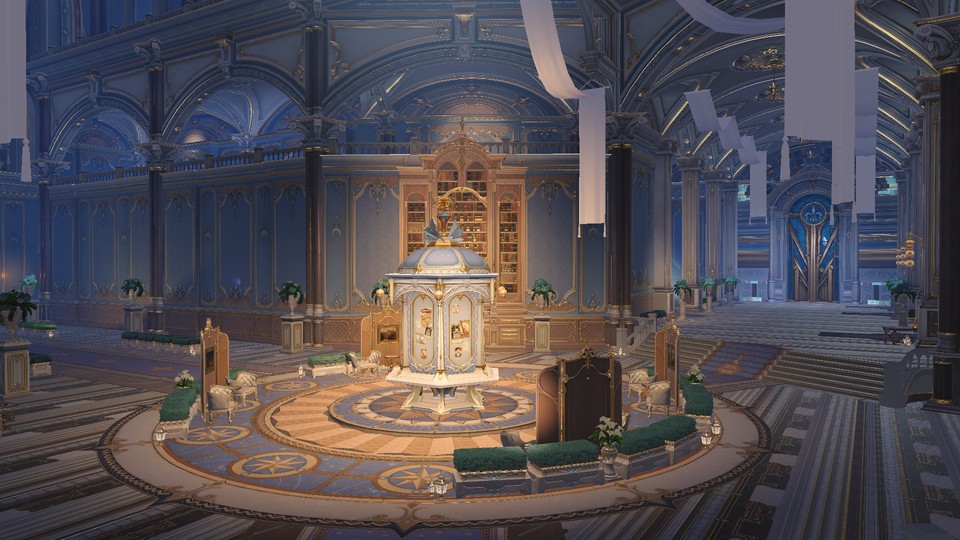} &
  \includegraphics[width=0.188\textwidth]{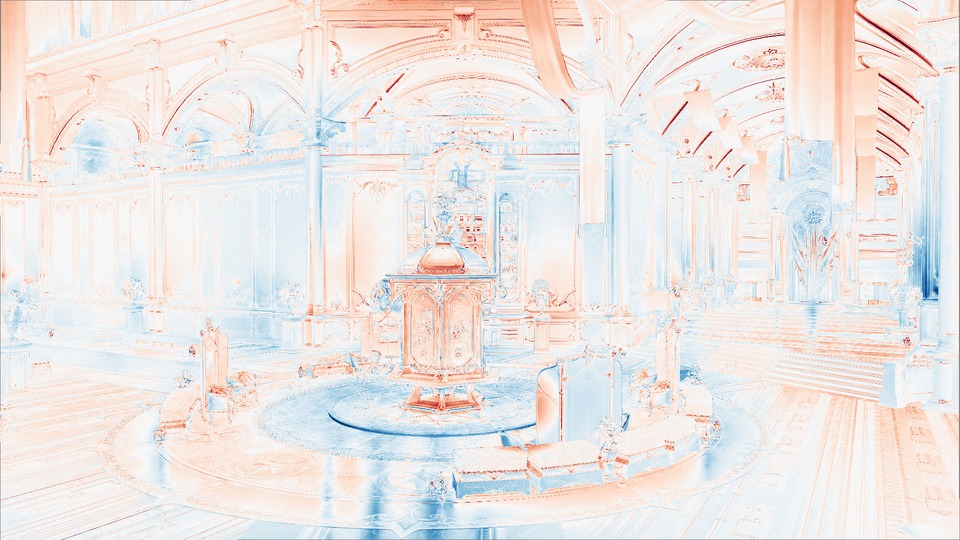}\\
  & & \footnotesize 42 lights, 1793\,s & & \footnotesize 10 lights, \textbf{72\,s ($\boldsymbol{25\times}$)} &\\[2pt]
  & \small (a) Target & \small (b) LLM agent & \small (c) Difference of (b) & \small (d) Ours & \small (e) Difference of (d)\\
 \end{tabular}
 \caption{Comparison with an LLM agent (GPT-6 Astra) that operates the game engine through MCP to light the scene, within $30$ minutes. (a)~The target: the ground-truth lighting of Madrigal~2 (top) and the generated target of Madrigal~1 (bottom). (b)~The agent's lights and (d)~ours, rendered by the renderer; below them, the number of lights, the light agreement $\eta$ where ground-truth lights exist, and the runtime. (c), (e)~Their differences from the target, as in \autoref{fig:ai-gallery}c; on a generated target, both are compared with the target aligned by our method. %
}
 \Description{Two rows of five images of game scenes: the target, the scene lit by an LLM agent, its difference from the target, the scene lit by our method, and its difference. The agent's differences show more structure, and it uses more lights; it takes about thirty minutes per target, while our method is 20 and 25 times faster.}
 \label{fig:agent}
\end{figure*}

%% file: figures/tab_performance.tex
\begin{table}[t]
\caption{Runtime per view on the ground-truth lighting, averaged over the eight views. Indented rows are parts of the stage above them.}
\label{tab:performance}
\centering
\footnotesize
\begin{tabular}{l S[table-format=2.1] l}
\toprule
Stage & {Time (s)} & Details\\
\midrule
\textbf{Proxy capture}, once per view & 8.1 & \\
\midrule
\textbf{Optimization} & 64.0 & \\
\quad Loading and export & 11.0 & \\
\quad Refinement & 9.1 & $1915$ epochs\\
\quad Insertion & 7.7 & $3.4$ iterations, $31$ lights added\\
\quad Reduction & 36.2 & $9.5$ iterations, $146$ operations\\
\bottomrule
\end{tabular}
\end{table}

%% file: figures/fig_basis.tex
\begin{figure}[t]
 \centering
 \setlength{\tabcolsep}{0pt}
 \begin{tabular}{cc}
  \includegraphics[width=0.49\columnwidth]{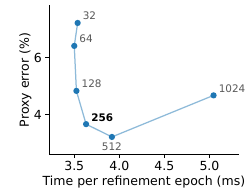} &
  \includegraphics[width=0.49\columnwidth]{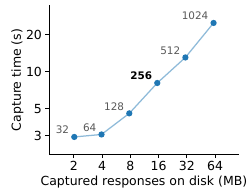}\\
  \small (a) Proxy error and epoch time & \small (b) Capture time and size\\
 \end{tabular}
 \caption{The number of basis directions of the proxy, from $32$ to $1024$ (labels; bold, the number we use). (a)~The relative error of the proxy's prediction for the ground-truth lights, $\|\display(\proxy(\Theta))-\target\|_2/\|\target\|_2$, over the shading points in display space, versus time per refinement epoch. (b)~The time to capture the proxy against the size of the captured responses on disk, on logarithmic axes. Each point is the mean over the eight views with ground-truth lighting.}
 \Description{Two scatter plots labeled with the number of basis directions, 32 to 1024. Left: the proxy error falls from 7.2 percent at 32 directions to 3.2 percent at 512 and rises to 4.7 percent at 1024, while the time per epoch grows only from 3.5 to 5.0 milliseconds. On logarithmic axes, the captured responses double with every doubling of the directions, from 2 to 62 megabytes, and the capture time grows from 3 to 25 seconds.}
 \label{fig:basis}
\end{figure}

%% file: figures/fig_alignment.tex
\begin{figure*}[t]
 \centering
 \setlength{\tabcolsep}{1pt}
  \begin{tabular}{ccccc}
  \includegraphics[width=0.192\textwidth]{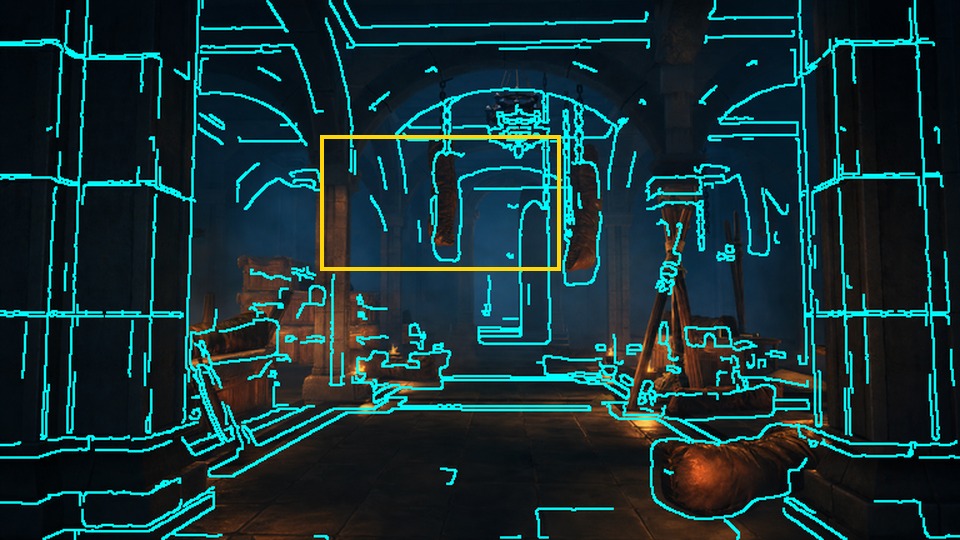} & \includegraphics[width=0.192\textwidth]{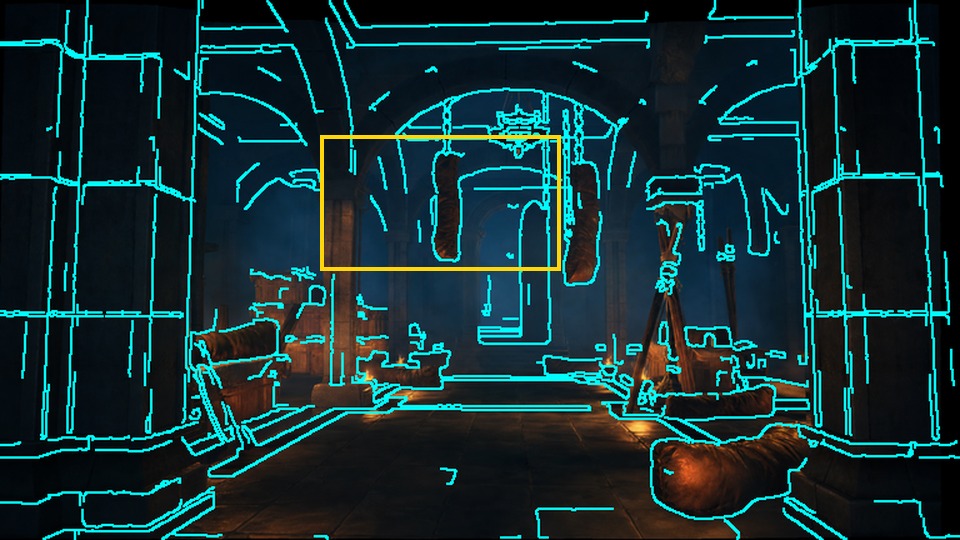} & \includegraphics[width=0.192\textwidth]{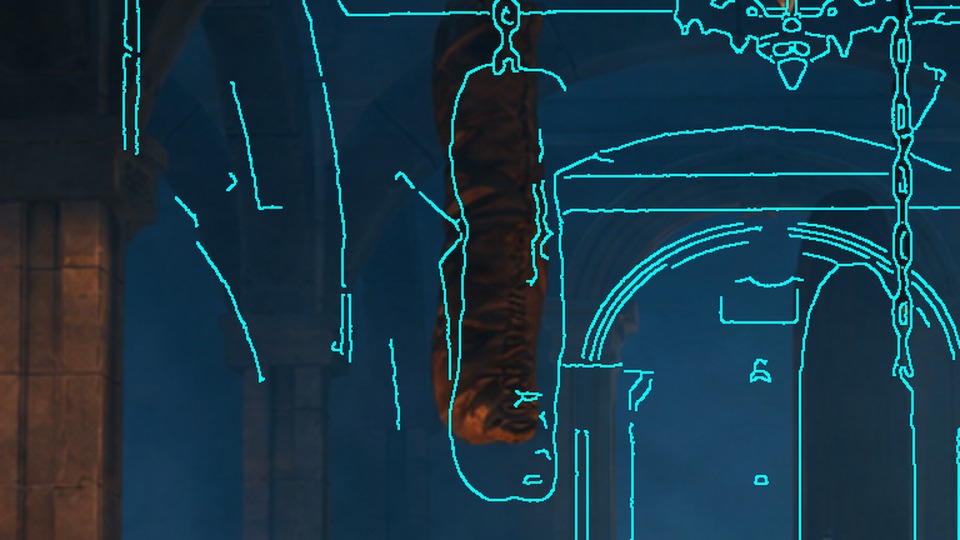} & \includegraphics[width=0.192\textwidth]{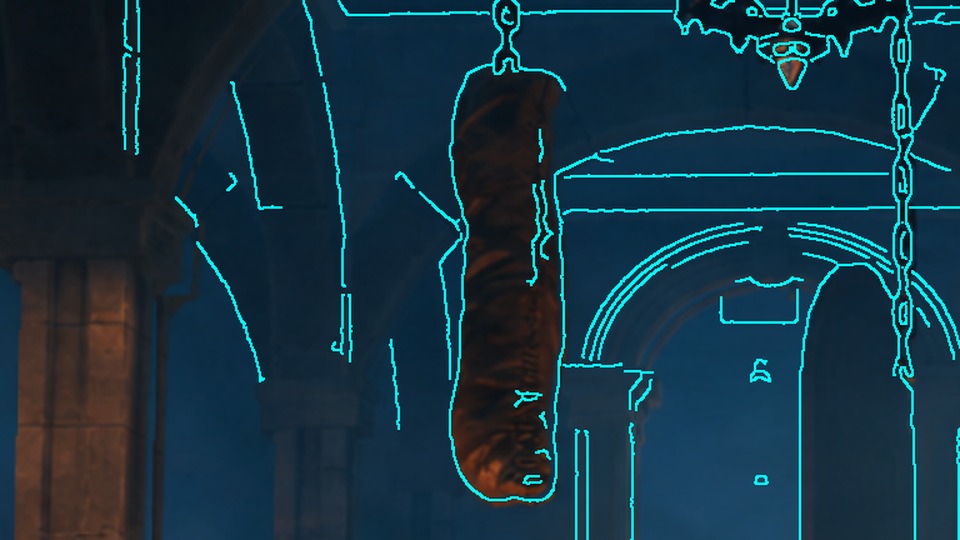} & \includegraphics[width=0.192\textwidth]{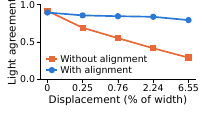}\\
  \small (a) Without alignment & \small (b) With alignment & \small (c) Inset of (a) & \small (d) Inset of (b) & \small (e) Light agreement\\
 \end{tabular}
 \caption{Target alignment. (a)--(d)~An example of a generated target with visible displacement: (a)~as given and (b)~after alignment, with the edges of the scene overlaid in cyan; (c) and (d) enlarge the boxed region. (e)~The light agreement without and with alignment on ground-truth lighting rendered from a moved camera, against the displacement, averaged over the eight views.}
 \Description{Four images of a dark palace hall and a line plot in one row. The images show the scene's edges drawn as thin cyan lines over a generated target, with a small box around a sack that hangs from the ceiling. Without alignment, the sack in the enlarged inset is offset from its cyan outline; with alignment, it lies inside the outline. The plot shows the light agreement against the displacement of a target rendered from a moved camera, in percent of the image width, from 0 to 6.55: without alignment, it falls from 0.92 to 0.29; with alignment, it falls from 0.89 to 0.79.}
 \label{fig:alignment}
\end{figure*}

%% file: figures/tab_insertion.tex
\begin{table}[t]
\caption{Insertion at the clustering resolution $\xi$, on the eight views with ground-truth lighting. Means over the views of the number of inserted lights, the light agreement $\eta$, the number of recovered lights ($11.9$ in the ground truth), the loss ($\times10^{-4}$), and the runtime.}
\label{tab:insertion}
\centering
\footnotesize
\begin{tabular}{cccccc}
\toprule
$\xi$ & Inserted & $\eta$ & $N^{\mathrm{light}}$ & Loss & Time (s)\\
\midrule
$0.01$ & $312$ & $0.933$ & $11.8$ & $3.00$ & $204$\\
$0.02$ & $70$ & $0.922$ & $12.6$ & $3.54$ & $82$\\
$0.03$ & $31$ & $0.915$ & $11.5$ & $4.33$ & $64$\\
$0.04$ & $20$ & $0.884$ & $10.0$ & $7.65$ & $41$\\
\bottomrule
\end{tabular}
\end{table}

%% file: figures/fig_light_penalty.tex
\begin{figure}[t]
 \centering
 \setlength{\tabcolsep}{1pt}
 \begin{tabular}{ccc}
  \includegraphics[width=0.325\columnwidth]{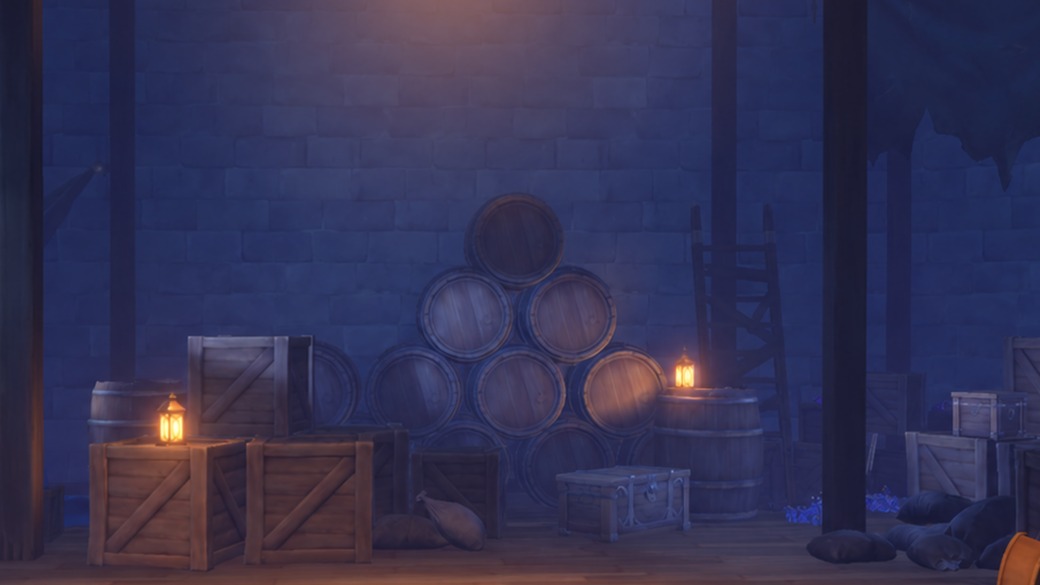} &
  \includegraphics[width=0.325\columnwidth]{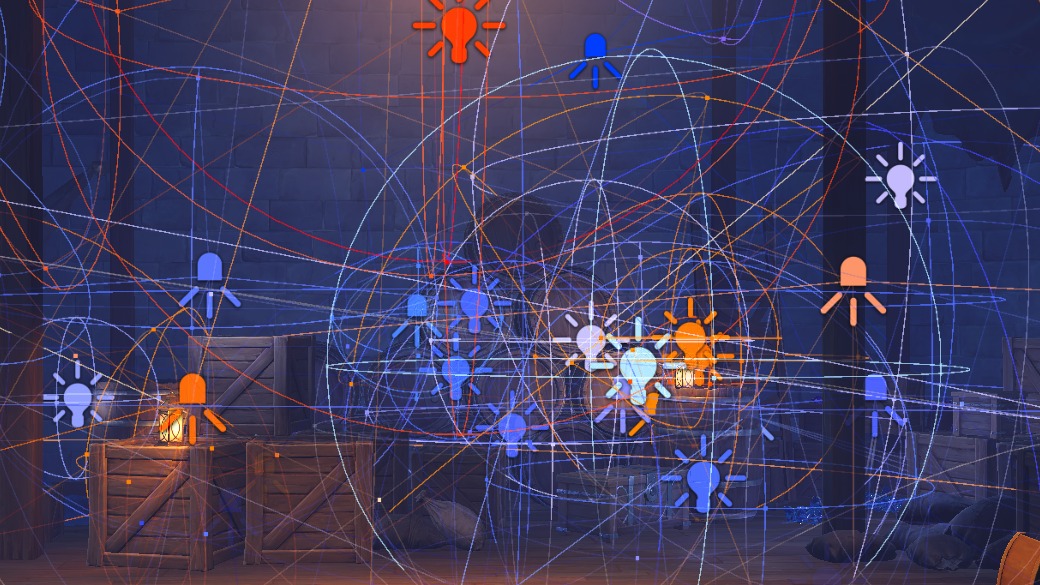} &
  \includegraphics[width=0.325\columnwidth]{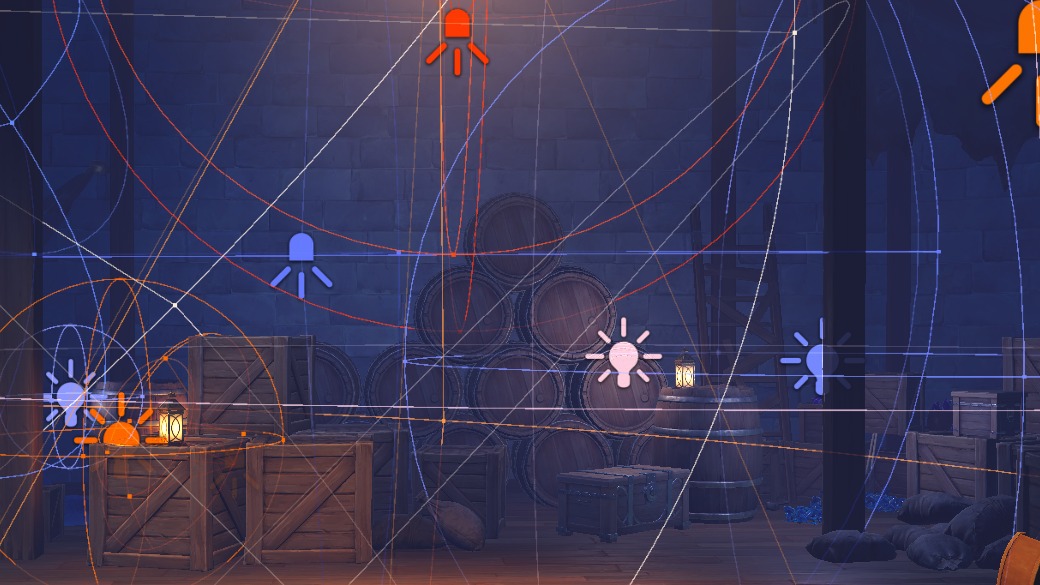}\\
  \small (a) Generated target & \small (b) $\mu=0$ & \small (c) $\mu=0.05$\\
 \end{tabular}\\[4pt]
 \includegraphics[width=\columnwidth]{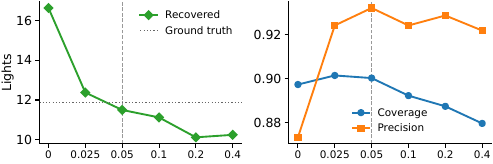}\\
 \small (d) Light penalty $\mu$\\
 \caption{The light penalty. (a)--(c)~Part of the generated target of the Storeroom and the lights recovered without and with the penalty, each drawn at its position: without it, many small lights fit the texture and errors of the generated image rather than its lighting. (d)~The mean number of recovered lights (dotted: ground truth) and the mean coverage and precision over the ground-truth lighting of the eight views against $\mu$.}
 \Description{Three crops of a storeroom: the generated target, a rendering with many small light icons without the penalty, and a rendering with a few light icons with it, above two line plots against the light penalty. Left, the mean number of recovered lights, which falls from about 17 without the penalty to about 12, near the ground truth of about 12, at a penalty of 0.05, and to about 10 at the largest penalties. Right, the mean coverage and precision: the precision is lower without the penalty, and the coverage falls as the penalty grows beyond 0.05.}
 \label{fig:light-penalty}
\end{figure}

%% file: figures/fig_check_ai.tex
\begin{figure}[t]
 \centering
 \setlength{\tabcolsep}{1pt}
  \begin{tabular}{rccc}
  \rowlabel{\includegraphics[width=0.31\columnwidth]{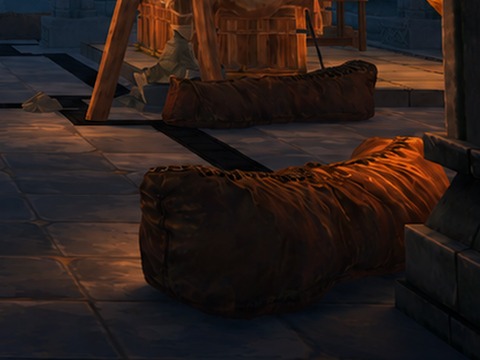}}{\small Palace 3} &
  \includegraphics[width=0.31\columnwidth]{resources/gallery/checkai_palace_benchmark_target.jpg} &
  \includegraphics[width=0.31\columnwidth]{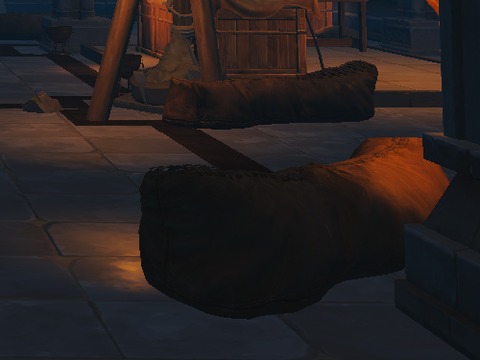} &
  \includegraphics[width=0.31\columnwidth]{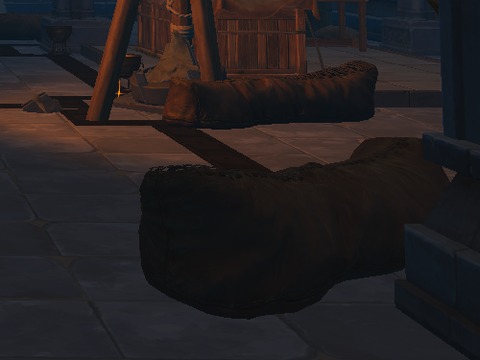}\\
  \rowlabel{\includegraphics[width=0.31\columnwidth]{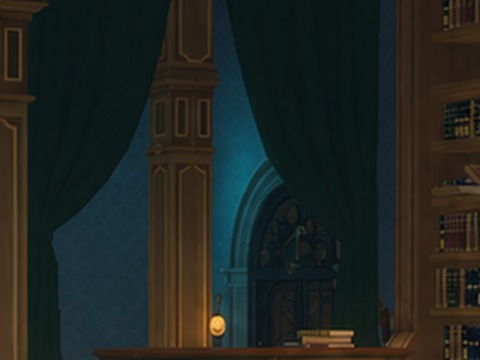}}{\small Palace 2} &
  \includegraphics[width=0.31\columnwidth]{resources/gallery/checkai_palace_poi2_target.jpg} &
  \includegraphics[width=0.31\columnwidth]{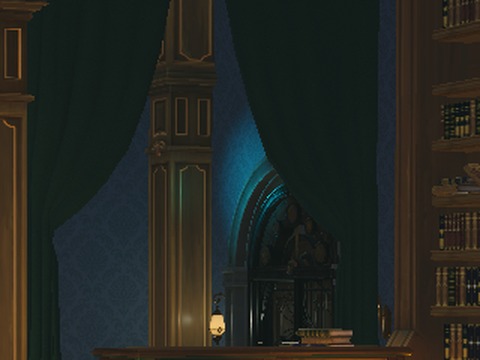} &
  \includegraphics[width=0.31\columnwidth]{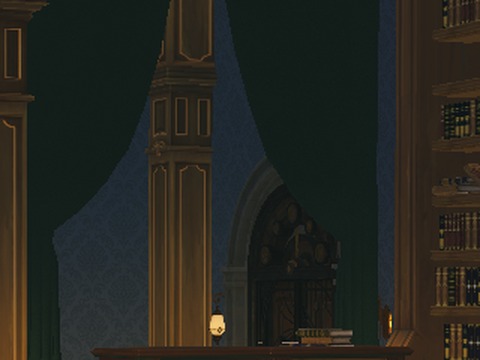}\\
    & \small (a) Generated target & \small (b) w/ per-light check & \small (c) w/o per-light check\\
 \end{tabular}
 \caption{The per-light check on generated targets. Crops of (a)~the generated target and of the rendering of the recovered lights (b)~with the per-light check and (c)~without it. Without the check, reduction removes compact lights that are clearly visible in the target.}
 \Description{Two rows of three crops of game scenes: the generated target, the rendering with the per-light check, in which small glows such as an orange glow on sacks and a cyan glow on an arched doorway are present, and the rendering without the check, in which these areas are dark.}
 \label{fig:check-ai}
\end{figure}

%% file: figures/tab_check_bound.tex
\begin{table}[t]
\caption{The bound $\phi^{\mathrm{max}}$ of the per-light check, and the check removed (off), on the eight views with ground-truth lighting and on their generated targets. Means over the views of the light agreement $\eta$, the number of recovered lights ($11.9$ in the ground truth), the loss $\loss$, and the runtime.}
\label{tab:check-bound}
\centering
\footnotesize
\setlength{\tabcolsep}{3pt}
\begin{tabular}{ccccccccc}
\toprule
 & \multicolumn{4}{c}{Ground-truth lighting} & \multicolumn{3}{c}{Generated target}\\
\cmidrule(lr){2-5}\cmidrule(lr){6-8}
$\phi^{\mathrm{max}}$ & $\eta$ & $N^{\mathrm{light}}$ & $\loss$ ($\times10^{-4}$) & Time (s) & $N^{\mathrm{light}}$ & $\loss$ ($\times10^{-3}$) & Time (s)\\
\midrule
$0.02$ & $0.901$ & $12.0$ & $4.78$ & $50$ & $15.0$ & $3.79$ & $92$\\
$0.04$ & $0.915$ & $11.5$ & $4.33$ & $64$ & $12.8$ & $3.96$ & $92$\\
$0.08$ & $0.905$ & $10.8$ & $4.91$ & $58$ & $9.9$ & $4.30$ & $83$\\
Off & $0.906$ & $11.1$ & $4.38$ & $66$ & $5.2$ & $4.94$ & $81$\\
\bottomrule
\end{tabular}
\end{table}

%% file: figures/fig_progression.tex
\begin{figure*}[p]
 \centering
 \setlength{\tabcolsep}{1pt}
  \begin{tabular}{ccccc}
  \includegraphics[width=0.192\textwidth]{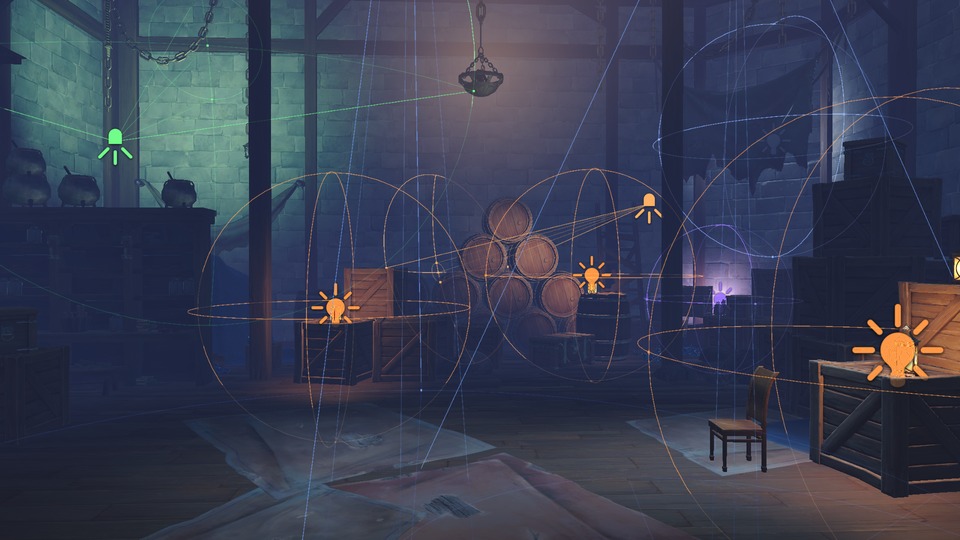} & \includegraphics[width=0.192\textwidth]{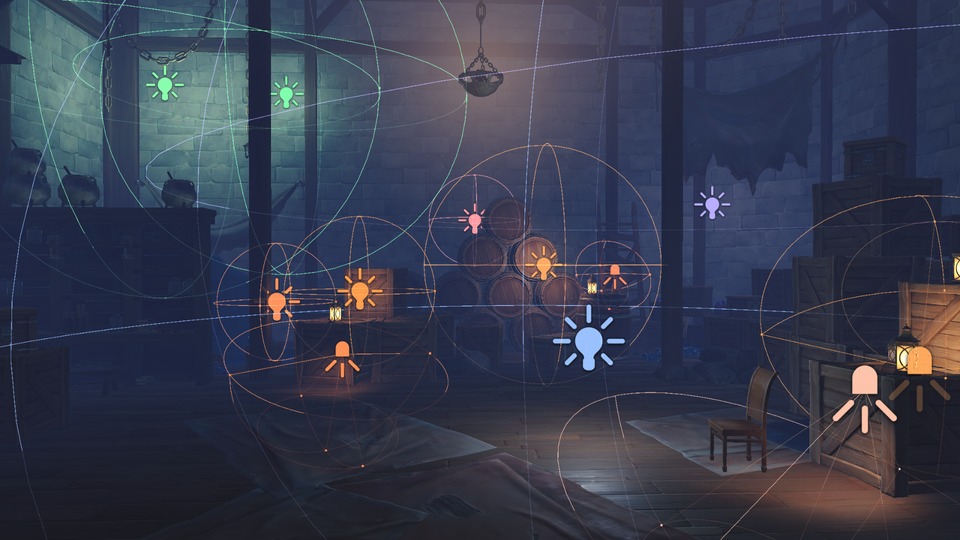} & \includegraphics[width=0.192\textwidth]{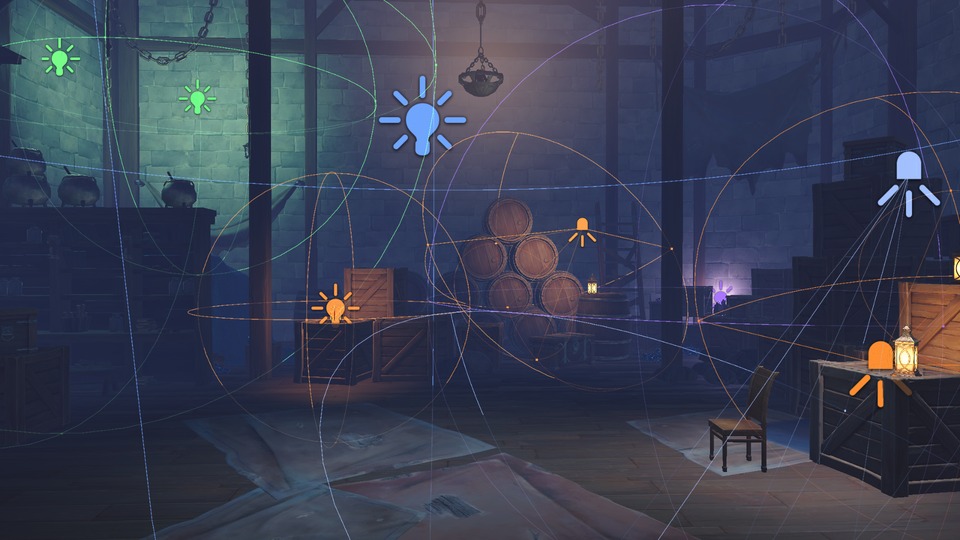} & \includegraphics[width=0.192\textwidth]{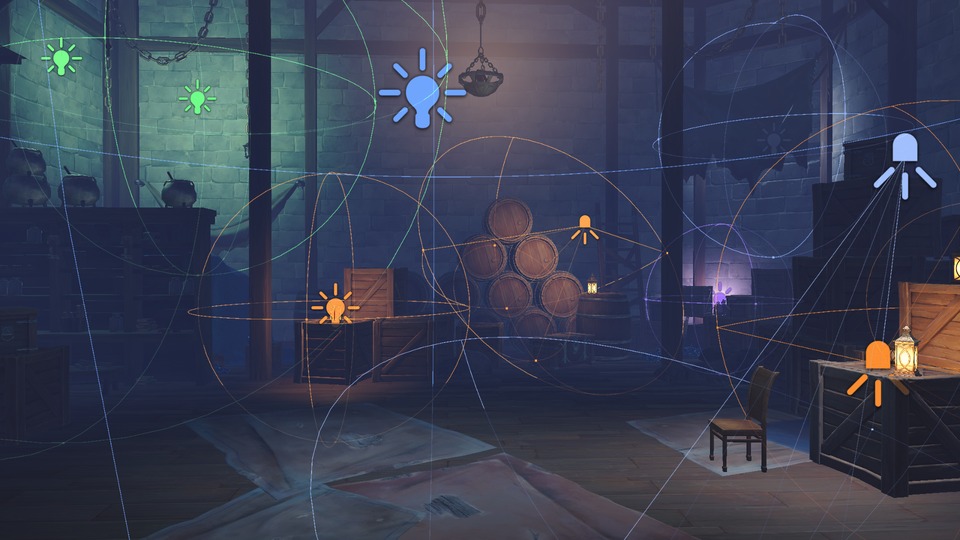} & \includegraphics[width=0.192\textwidth]{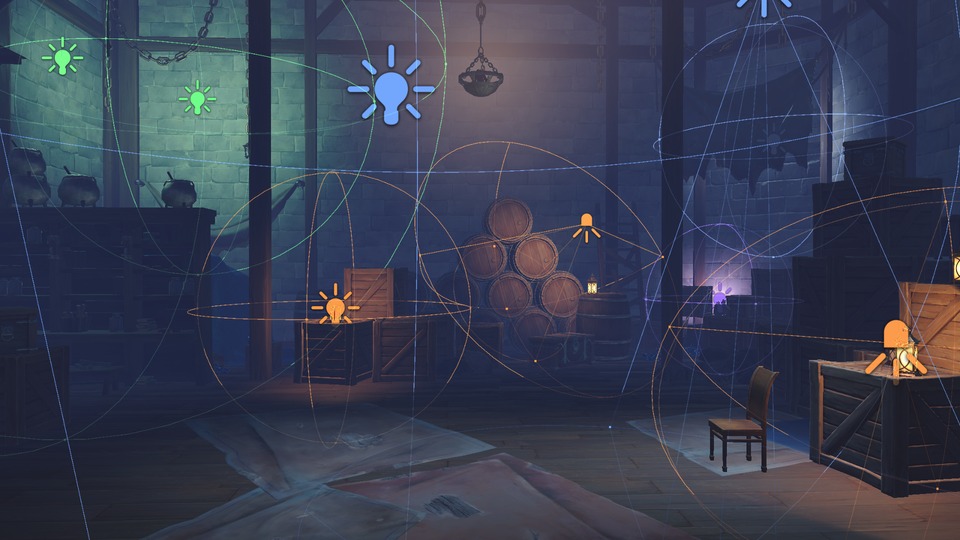}\\
  & \includegraphics[width=0.192\textwidth]{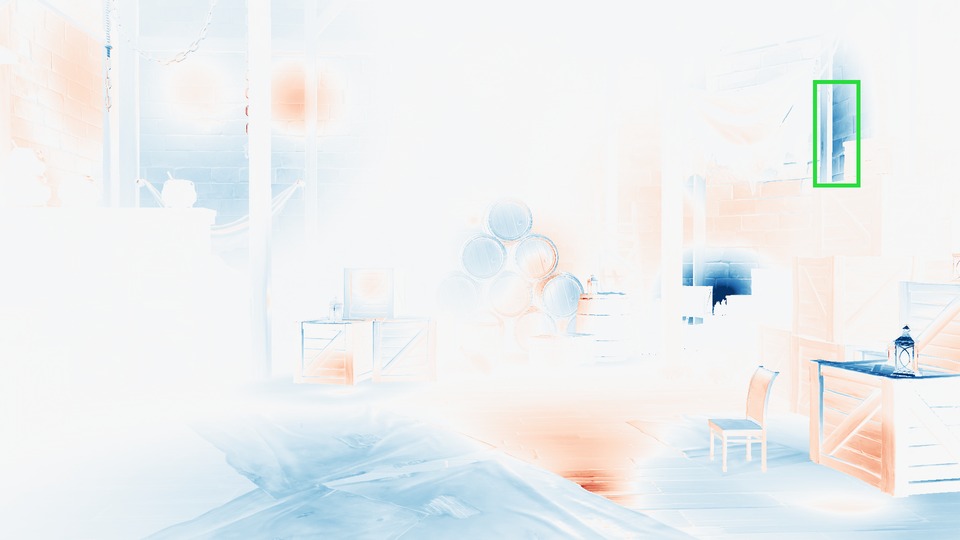} & \includegraphics[width=0.192\textwidth]{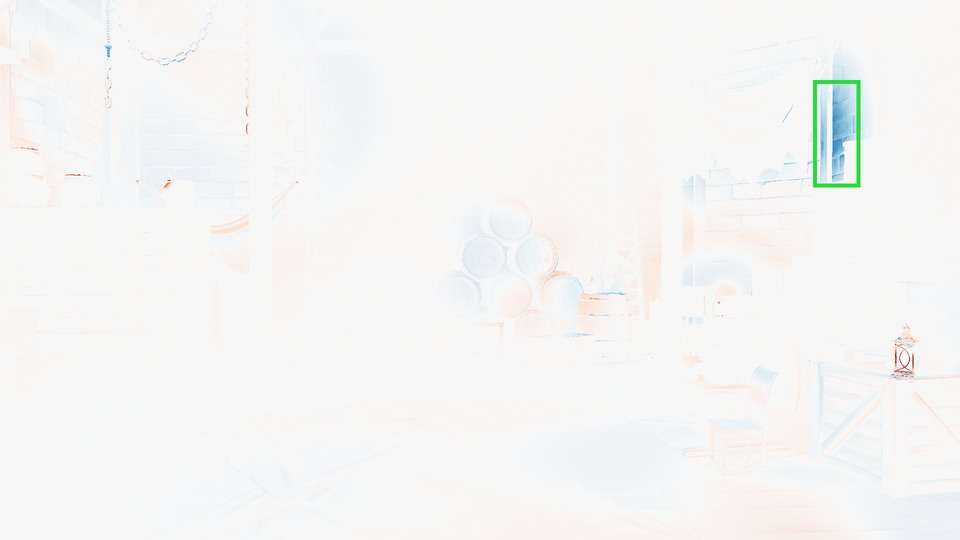} & \includegraphics[width=0.192\textwidth]{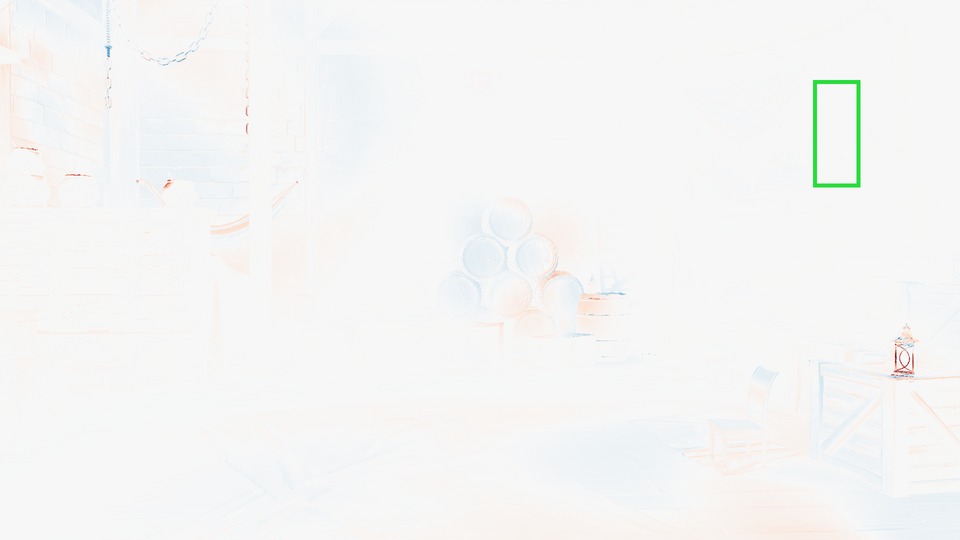} & \includegraphics[width=0.192\textwidth]{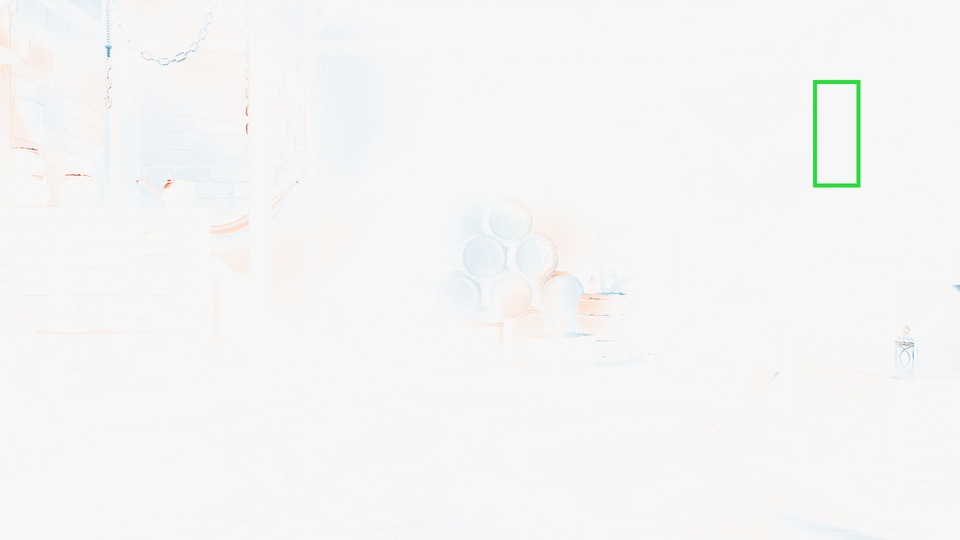}\\
  \small (a) Target & \small (b) First insertion & \small (c) Cycle 1 & \small (d) Cycle 2 & \small (e) Final\\
  \small 9 lights & \small 12, $\eta=0.656$ & \small 8, $\eta=0.884$ & \small 9, $\eta=0.950$ & \small 9, $\eta=0.962$\\
 \end{tabular}
 \caption{Insertion and reduction over the cycles on the ground-truth lighting of the Storeroom: (a)~the target, (b)~after the first insertion, the end of (c)~the first and (d)~the second cycle, and (e)~the final result after four cycles, with the number of lights and the light agreement $\eta$. Top: rendered with the lights drawn at their positions; bottom: the difference from the target, as in \autoref{fig:gt-gallery}c. The rectangle marks a source that receives a light of its own only in the second cycle.}
 \Description{Nine images of a storeroom in two rows. Above, five images with the lights drawn as icons: the target with its ground-truth lights, then the recovered lights right after the first insertion, at the end of the first cycle, at the end of the second cycle, and in the final result. Below the last four, their differences from the target, in which a green rectangle marks the wall beside a hanging hide at the upper right: it is blue, darker than the target, at the end of the first cycle and fades from the second cycle on.}
 \label{fig:progression}
\end{figure*}

%% file: figures/fig_ue.tex
\begin{figure*}[p]
 \centering
 \setlength{\tabcolsep}{1pt}
  \begin{tabular}{rcccc}
  \rowlabel{\includegraphics[width=0.228\textwidth]{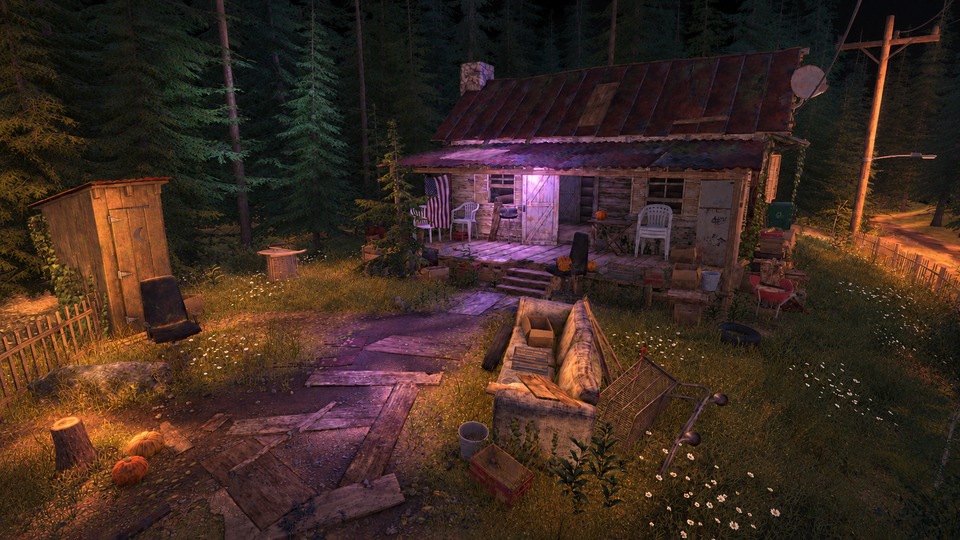}}{\small Cabin 1} &
  \includegraphics[width=0.228\textwidth]{resources/gallery/ue_poi2_target.jpg} &
  \includegraphics[width=0.228\textwidth]{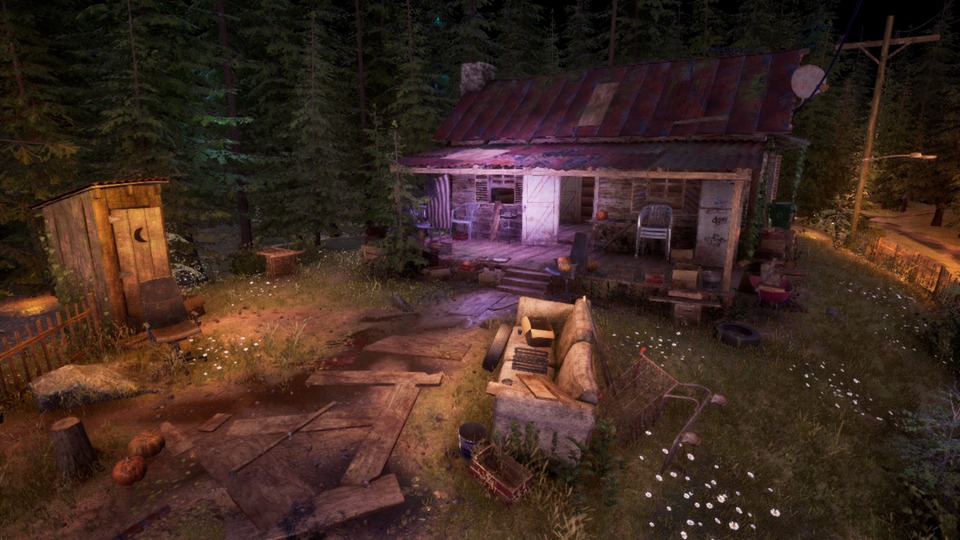} &
  \includegraphics[width=0.228\textwidth]{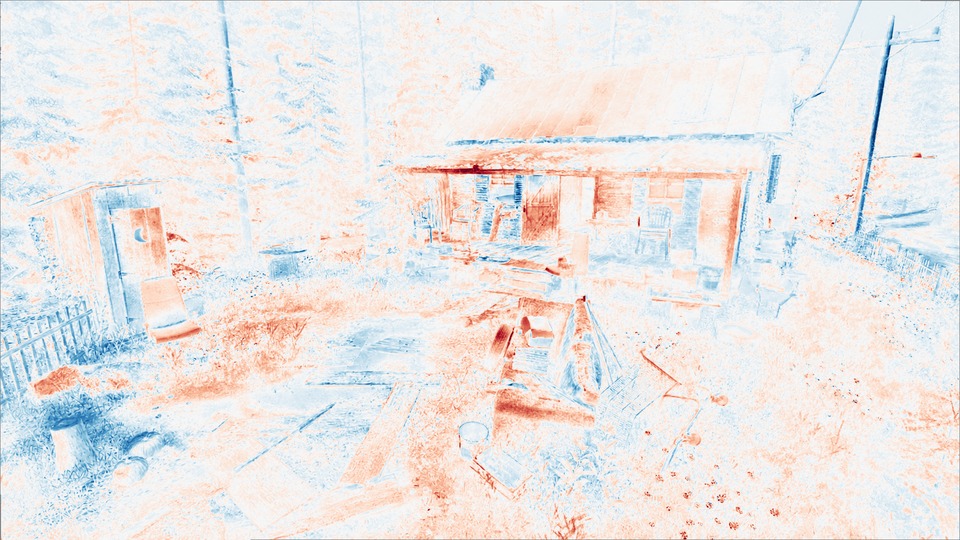} &
  \includegraphics[width=0.228\textwidth]{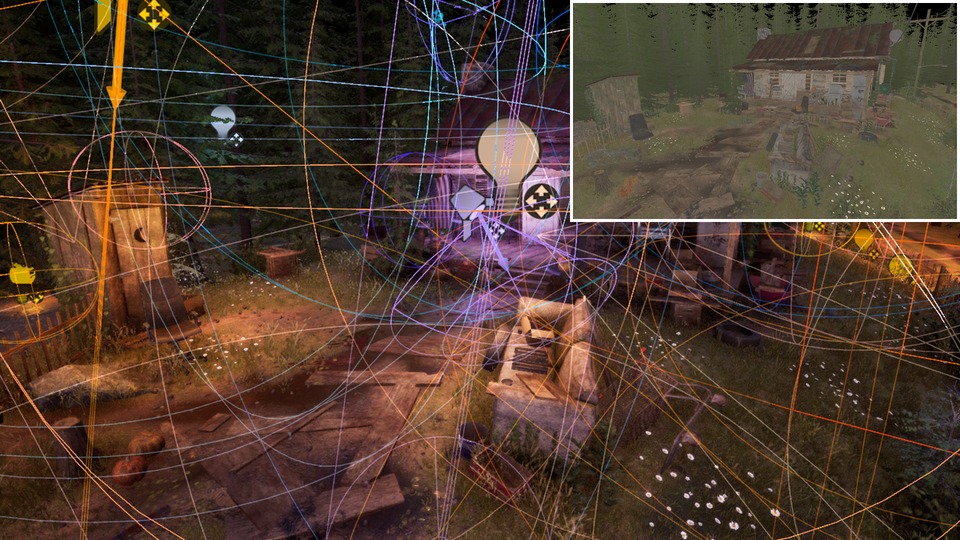}\\
  \rowlabel{\includegraphics[width=0.228\textwidth]{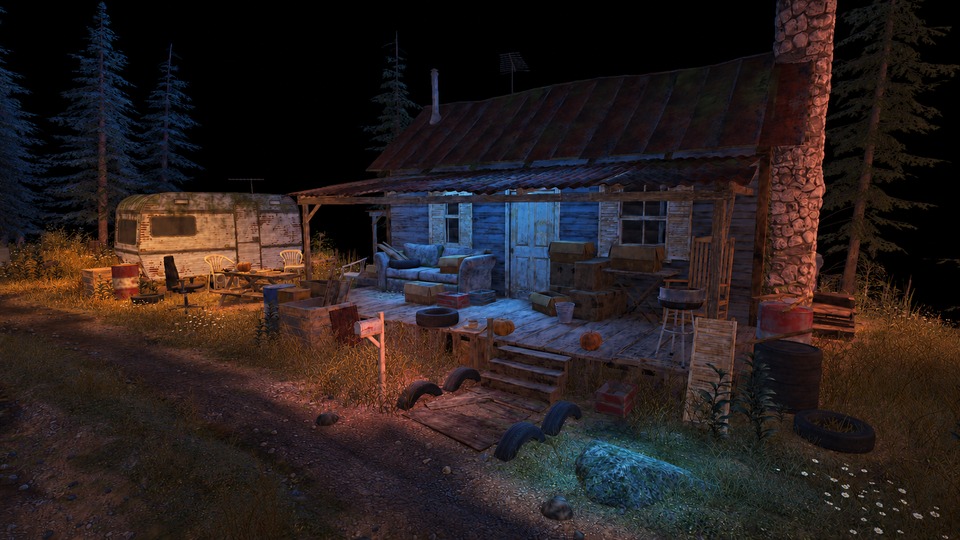}}{\small Cabin 2} &
  \includegraphics[width=0.228\textwidth]{resources/gallery/ue_poi3_target.jpg} &
  \includegraphics[width=0.228\textwidth]{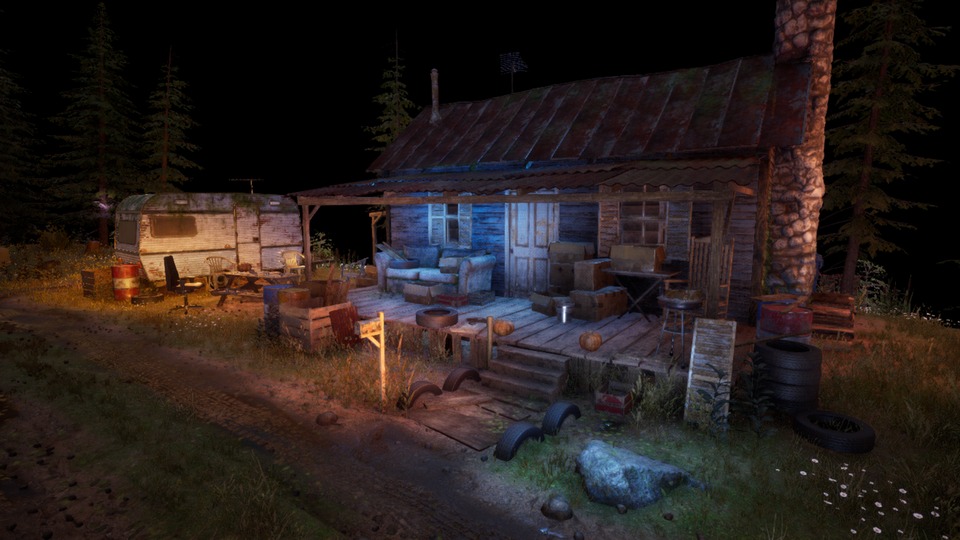} &
  \includegraphics[width=0.228\textwidth]{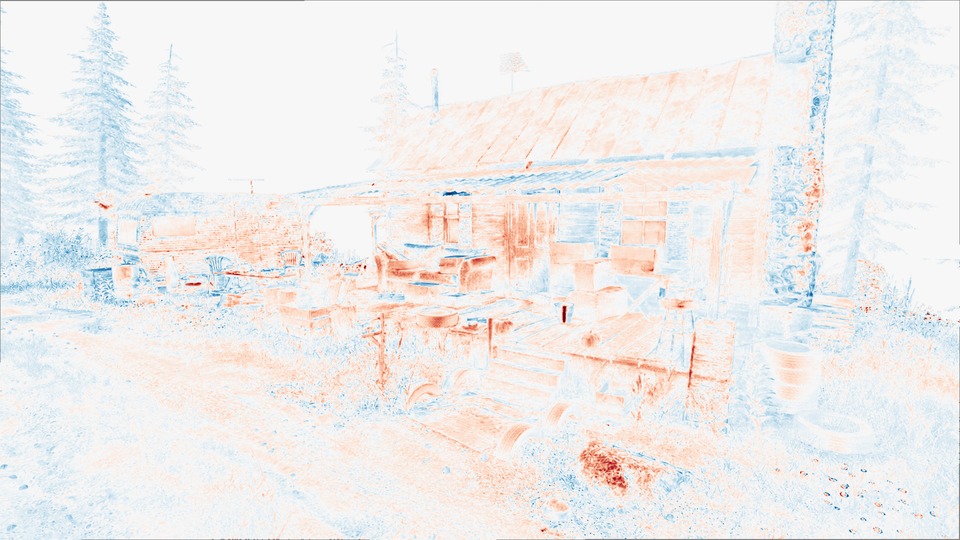} &
  \includegraphics[width=0.228\textwidth]{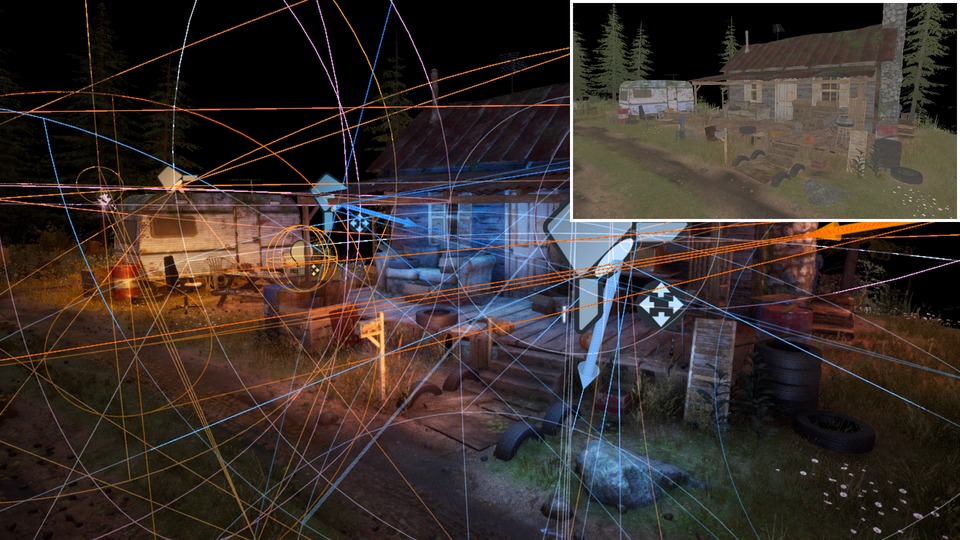}\\
  & \small (a) Target & \small (b) Ours & \small (c) Difference & \small (d) Visualization\\
 \end{tabular}
 \caption{Results in Unreal Engine (UE) on two views of one scene. (a)--(c)~as in \autoref{fig:ai-gallery} and (d)~as in \autoref{fig:ai-gallery}f.}
 \Description{Two rows of four images of a forest cabin at night, seen from two sides: the target that an image model lit; the Unreal Engine rendering of the recovered lights, which reproduces its lighting; a heat map of the difference between the two; and the recovered lighting visualized with light icons and range outlines in each light's color, with the unlit frame as an inset.}
 \label{fig:ue}
\end{figure*}

%% file: figures/fig_scenesmith.tex
\begin{figure*}[p]
 \centering
 \setlength{\tabcolsep}{1pt}
  \begin{tabular}{rcccc}
  \rowlabel{\includegraphics[width=0.228\textwidth]{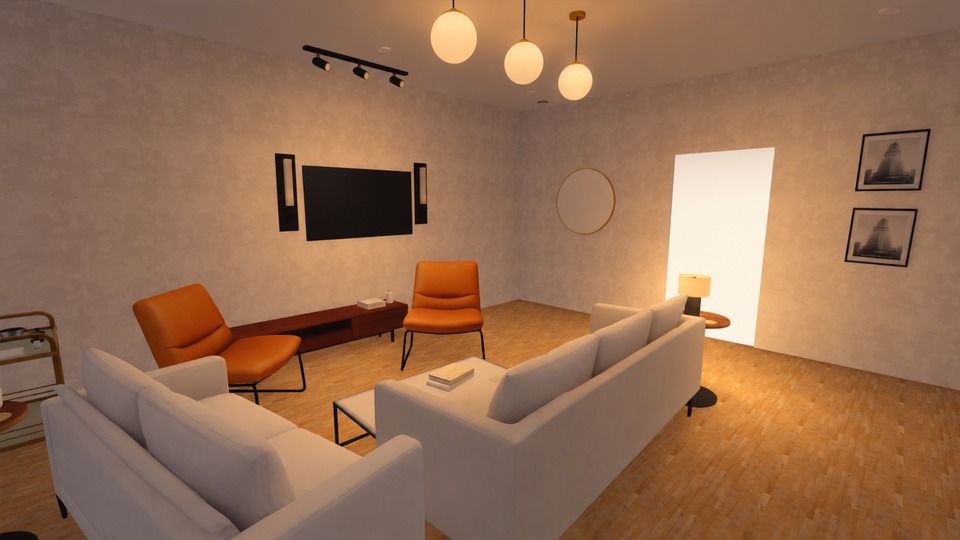}}{\small Living room} &
  \includegraphics[width=0.228\textwidth]{resources/gallery/selected_scenesmith_living_target.jpg} &
  \includegraphics[width=0.228\textwidth]{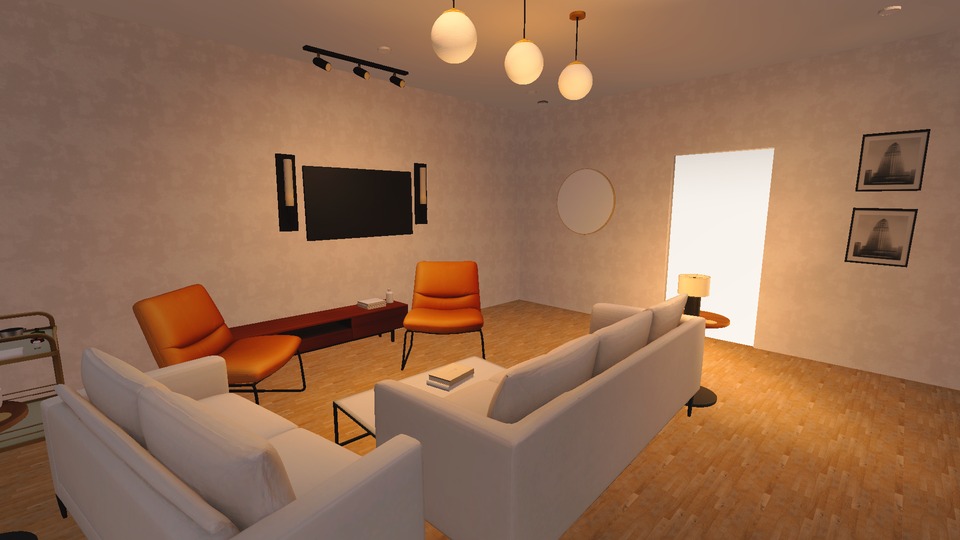} &
  \includegraphics[width=0.228\textwidth]{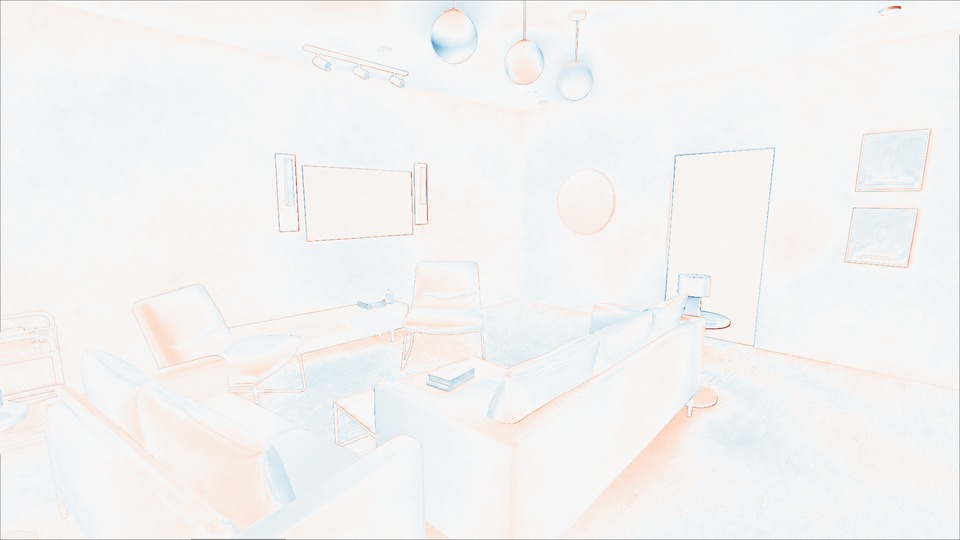} &
  \includegraphics[width=0.228\textwidth]{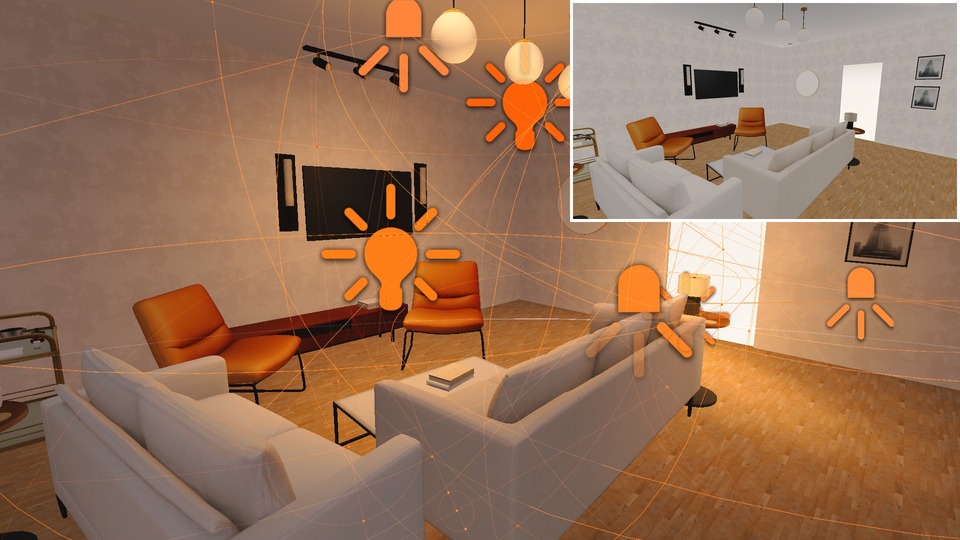}\\
  \rowlabel{\includegraphics[width=0.228\textwidth]{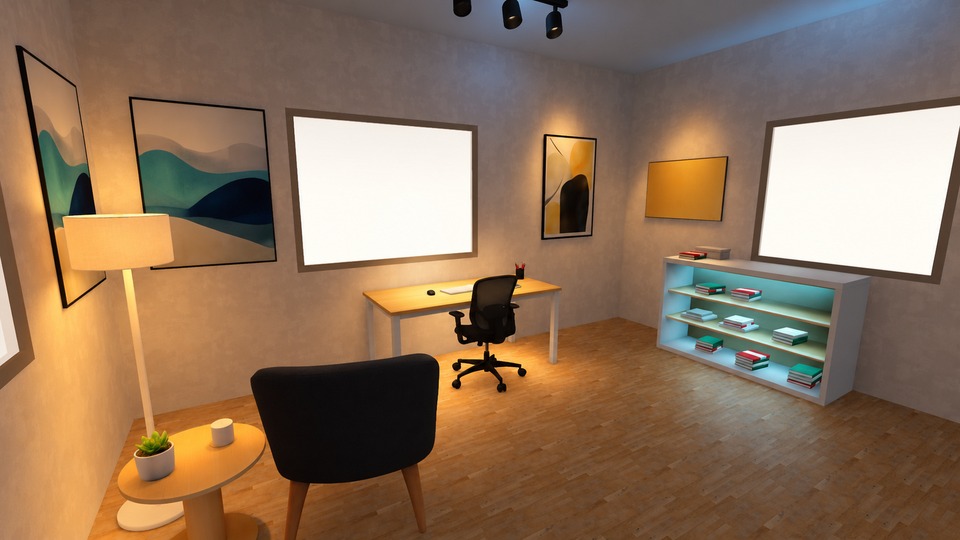}}{\small Office} &
  \includegraphics[width=0.228\textwidth]{resources/gallery/selected_scenesmith_office_target.jpg} &
  \includegraphics[width=0.228\textwidth]{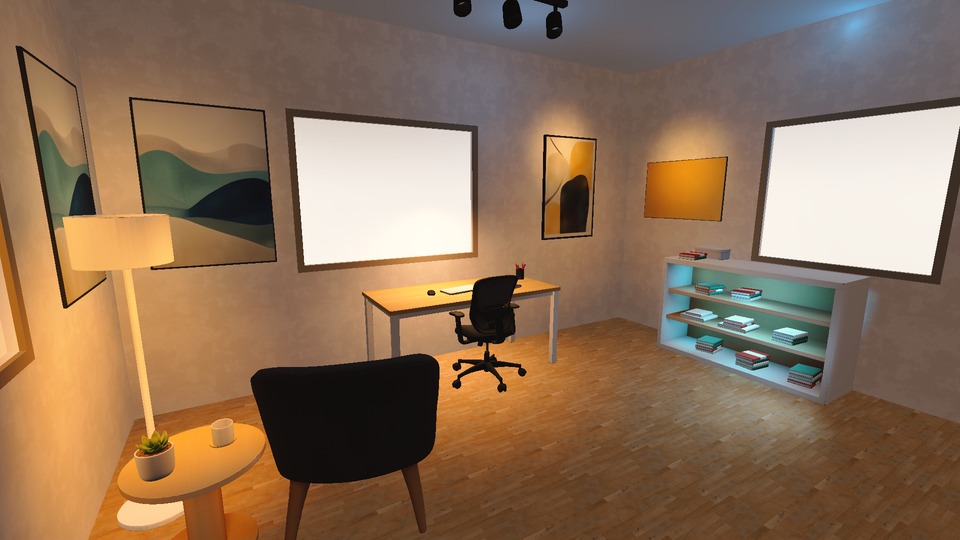} &
  \includegraphics[width=0.228\textwidth]{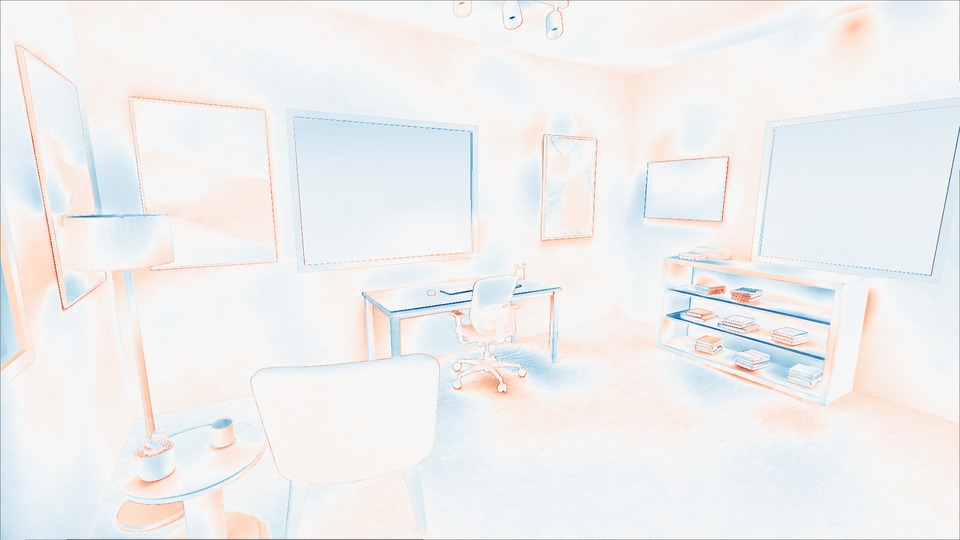} &
  \includegraphics[width=0.228\textwidth]{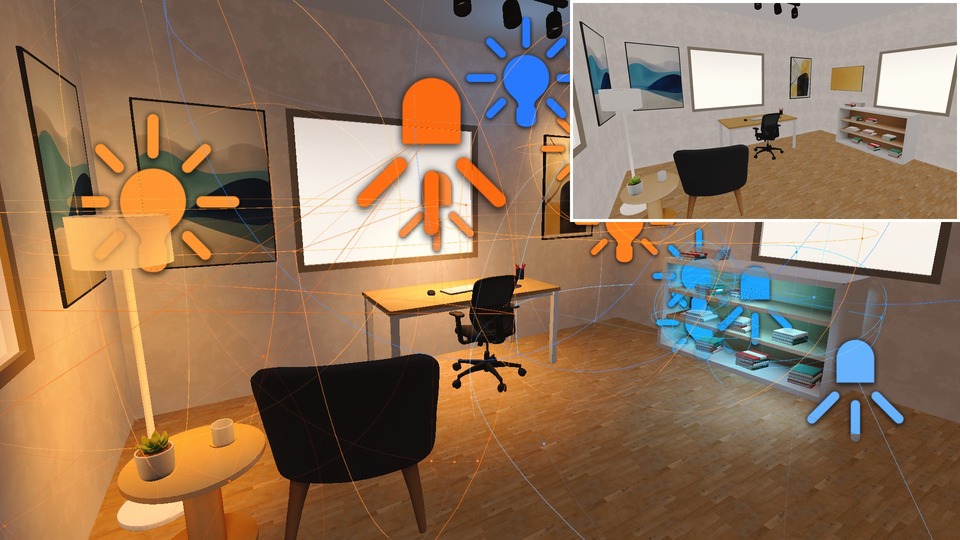}\\
  \rowlabel{\includegraphics[width=0.228\textwidth]{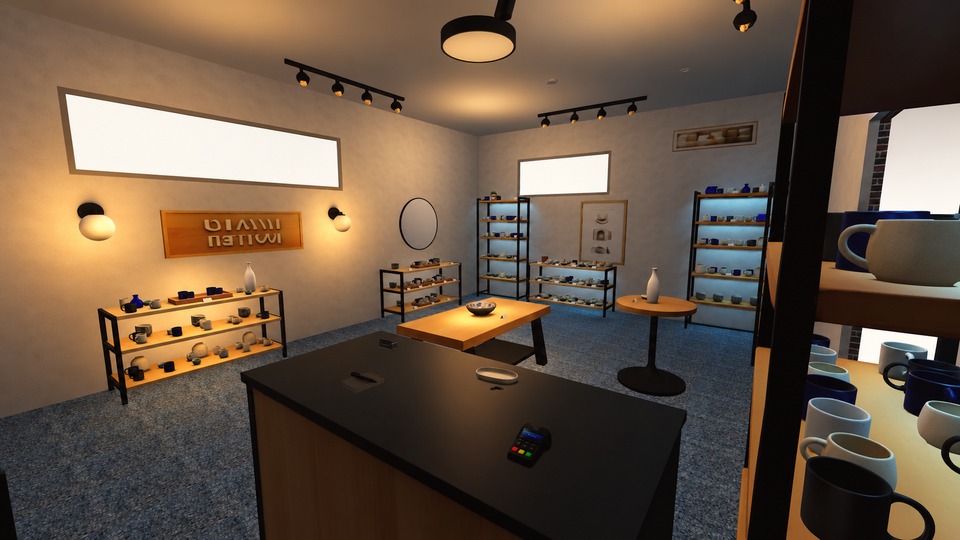}}{\small Pottery store} &
  \includegraphics[width=0.228\textwidth]{resources/gallery/selected_scenesmith_pottery_target.jpg} &
  \includegraphics[width=0.228\textwidth]{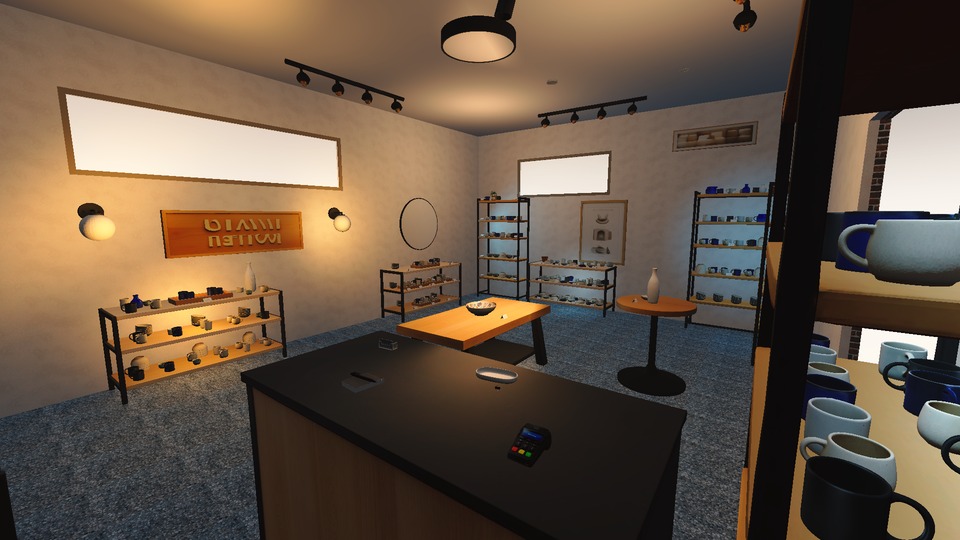} &
  \includegraphics[width=0.228\textwidth]{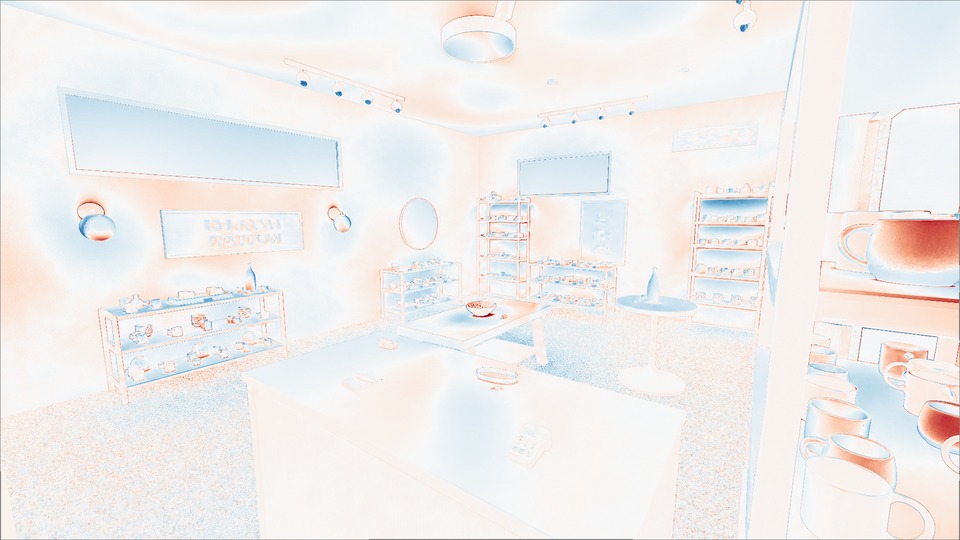} &
  \includegraphics[width=0.228\textwidth]{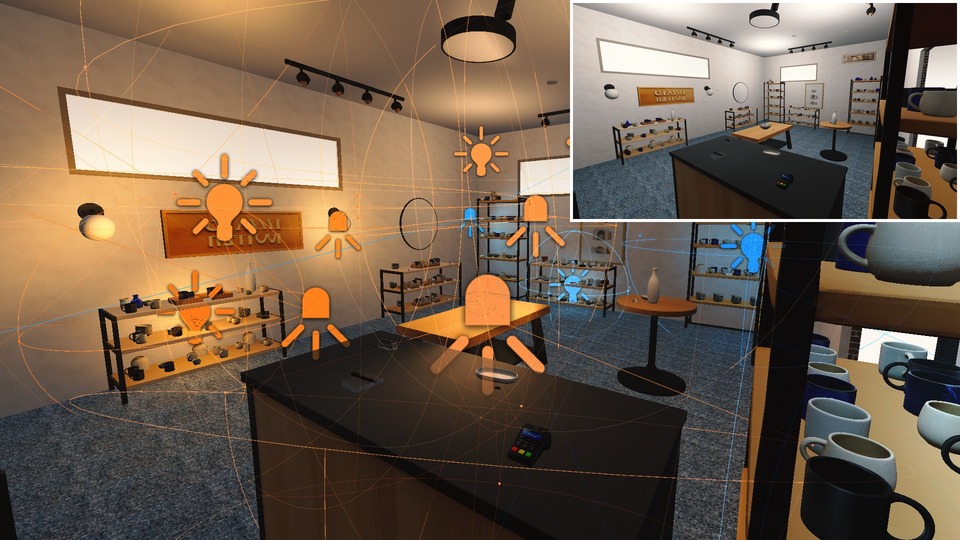}\\
  & \small (a) Target & \small (b) Ours & \small (c) Difference & \small (d) Visualization\\
 \end{tabular}
 \caption{Results on rooms generated by SceneSmith~\cite{pfaff2026scenesmith} for robotics. (a)--(c)~as in \autoref{fig:ai-gallery} and (d)~as in \autoref{fig:ai-gallery}f.}
 \Description{Three rows of four images of generated rooms, a living room, an office, and a pottery store, each closed with a ceiling: the target that an image model lit, warm in the living room, with warm lamp and desk light beside cool shelf light in the office, and with warm displays and cooler shelves in the pottery store; the rendering of the recovered lights, which closely matches it; a heat map of the difference between the two, which is mostly pale; and the recovered lights visualized as light icons and range outlines with the unlit frame as an inset.}
 \label{fig:scenesmith}
\end{figure*}

%% file: tex/discussion.tex
\section{Conclusion}
\label{sec:conclusion}

We presented \method, which recovers editable lights in an unlit 3D scene from a single target image by refining them through a differentiable proxy built from the renderer's own images, interleaved with light insertion and reduction.
On targets with known lighting, the recovered lights agree closely with the ground truth, and on generated targets, a compact set of native lights reproduces the target within minutes.

\paragraph{Limitations and future work.}
Our method does not support area lights or complex indirect lighting, which the proxy does not model.
Specular reflections are supported only to a degree: the response function resolves a highlight only down to the spacing of the basis directions, so it fails on sharper ones, such as the reflections on the polished floors in \autoref{fig:ai-gallery}.
It also cannot decide whether a light should cast shadows; this choice is made beforehand, and in our experiments only the main light casts them (\autoref{sec:visibility}).
The proxy already supports shadows of local lights, but casting them is a discrete choice that needs its own step, for example in reduction, and since each shadow adds to the cost of real-time rendering, the choice must weigh this cost against fidelity rather than follow the loss alone; we leave this to future work.
An LLM agent could understand what a generated target depicts and tell which of its effects the lights in the scene can produce; equipping it with our differentiable proxy would combine this semantic understanding with the pixel accuracy of gradient-based refinement.
We consider this an interesting direction for future work.
Our method lights one view at a time; optimizing over several views of a scene would reduce the ambiguity of a single image and could light a whole scene in one run.
But this requires consistency across generated targets at different views.

%% file: tex/supp_body.tex
\input{tex/supp_lighting}
\input{tex/supp_gen_target}
\input{tex/supp_agent}
\input{tex/supp_pseudocode}

%% file: tex/supp_lighting.tex
\section{Lighting Formulas}
\label{sup:lighting}

This section provides the formulas that the proxy reimplements from the renderer we use.

The predicted radiance (\autoref{sec:forward}) sums the contributions of the local lights, the main light, and the ambient light, and applies fog.
\autoref{eq:local} gives the local-light term; here we provide the formulas for these terms from the renderer: local light attenuation, the main-light and ambient terms, and fog.

A local light $l$ at a distance $d_l=\|\mathbf{x}_l-\mathbf{x}\|$ from the shading point at $\mathbf{x}$ is attenuated with distance as
\begin{equation}
 A^{\mathrm{dist}}_l=\frac{\kappa_l}{d_l^2+\kappa_l}\,\max\Bigl(1-\frac{d_l^4}{\rho_l^4},\,0\Bigr)^2.
\end{equation}
The first factor follows the inverse square of the distance from the light and levels off near it, within a distance set by the smoothness $\kappa_l$; the second smoothly brings the light to zero at its range $\rho_l$.
For the point basis lights of the capture, which lie at one distance $d$ from the centroid of the shading points, we set the range to $4(d+r^{\max})$, with $r^{\max}$ being the largest distance of a shading point from the centroid, so that this second factor stays within $1\%$ of one at every shading point.
A spot light with direction $\mathbf{d}_l$ also fades from its inner cone angle $\alpha^{\mathrm{in}}_l$ to its outer cone angle $\alpha^{\mathrm{out}}_l$,
\begin{equation}
 A^{\mathrm{cone}}_l=\operatorname{clamp}\Bigl(\frac{-\mathbf{d}_l^{\mathsf T}\boldsymbol{\omega}_l-\cos(\alpha^{\mathrm{out}}_l/2)}{\cos(\alpha^{\mathrm{in}}_l/2)-\cos(\alpha^{\mathrm{out}}_l/2)},\,0,\,1\Bigr)^2,
\end{equation}
where $\boldsymbol{\omega}_l$ is the direction from the shading point toward the light; $A^{\mathrm{cone}}_l=1$ for a point light.

The main directional light, with RGB intensity $\mathbf{I}^{\mathrm{main}}$, direction $\boldsymbol{\omega}^{\mathrm{main}}$ toward the light, and visibility $V^{\mathrm{main}}$, contributes through the directional responses without attenuation,
\begin{equation}
\mathbf{L}^{\mathrm{main}}=V^{\mathrm{main}}\,\bigl[\response^{\mathrm{main}}(\boldsymbol{\omega}^{\mathrm{main}})\odot\mathbf{I}^{\mathrm{main}}\bigr].
\end{equation}

The ambient responses come from two captures: one with white ambient light and one with a different primary color for the sky, horizon, and ground. The response is a base color scaled by a weight for each trilight color, which the two captures determine.
The ambient light weights these responses by the trilight colors $\mathbf{c}^{\mathrm{sky}}$, $\mathbf{c}^{\mathrm{hor}}$, and $\mathbf{c}^{\mathrm{gnd}}$ of $\Theta^{\mathrm{amb}}$,
\begin{equation}
\mathbf{L}^{\mathrm{amb}}=\response^{\mathrm{sky}}\odot\mathbf{c}^{\mathrm{sky}}+\response^{\mathrm{hor}}\odot\mathbf{c}^{\mathrm{hor}}+\response^{\mathrm{gnd}}\odot\mathbf{c}^{\mathrm{gnd}}.
\end{equation}

For the fog, we reimplement the renderer's exponential height fog as a differentiable function.
The fog transmits a fraction $\tau$ of the radiance along the view ray and adds $\mathbf{L}^{\mathrm{fog}}=(1-\tau)\,\mathbf{c}^{\mathrm{fog}}$ in its place.
It has two layers $i\in\{1,2\}$, each with a density $\delta_i$, a height falloff $f_i$, start and end heights $y^{\mathrm{start}}_i$ and $y^{\mathrm{end}}_i$, start and end distances $t^{\mathrm{start}}_i$ and $t^{\mathrm{end}}_i$, and a maximum opacity $o_i$.
For a shading point at distance $t$ from the camera and height $\Delta y$ above it, layer $i$ transmits
\begin{equation}
 \begin{aligned}
  \tau_i&=\max\bigl(1-o_i,\ e^{-\beta\,\delta_i^2\,t_i\,h_i}\bigr),\\
  t_i&=\min\bigl(\max(t-t^{\mathrm{start}}_i,\,0),\,t^{\mathrm{end}}_i\bigr),\\
  h_i&=e^{-k_i(y^{\mathrm{cam}}-y^{\mathrm{start}}_i)}\,\frac{1-e^{-k_i\Delta y}}{k_i\,\Delta y},\qquad k_i=f_i^2/y^{\mathrm{end}}_i,
 \end{aligned}
\end{equation}
where $\beta=0.0025$ is the renderer's constant, $t_i$ is the length of the view ray inside the layer, $y^{\mathrm{cam}}$ is the camera height, and $h_i$ averages the density's decay with height along the ray, tending to $e^{-k_i(y^{\mathrm{cam}}-y^{\mathrm{start}}_i)}$ as $\Delta y\to0$.
The fog transmits $\tau=\min(\tau_1,\tau_2)$, and its color blends a base, a near, and a second color,
\begin{equation}
 \begin{aligned}
  \mathbf{c}^{\mathrm{fog}}&=b\,\bigl(1+\gamma\,(\mathbf{v}^{\mathsf T}\boldsymbol{\omega}^{\mathrm{main}})^2\bigr)\,\bar{\mathbf{c}},\\
  \bar{\mathbf{c}}&=(1-u_2)\bigl((1-u_1)\,\mathbf{c}^{\mathrm{base}}+u_1\,\mathbf{c}^{\mathrm{near}}\bigr)+u_2\,\mathbf{c}^{\mathrm{second}},
 \end{aligned}
\end{equation}
with the weights $u_1=a^{\mathrm{near}}e^{-\beta\,\delta_1^2\,t_1}$, which favors the near color close to the camera, and $u_2=a^{\mathrm{second}}(1-\tau_2)$, where $a^{\mathrm{near}}$ and $a^{\mathrm{second}}$ are the opacities of the near and second colors, $b$ is the brightness, $\gamma$ is the strength of the renderer's simulated lighting of the fog, and $\mathbf{v}$ is the view direction.
Of these quantities, we optimize only the three colors $\mathbf{c}^{\mathrm{base}}$, $\mathbf{c}^{\mathrm{near}}$, and $\mathbf{c}^{\mathrm{second}}$, which form $\Theta^{\mathrm{fog}}$; all other fog parameters keep the scene's values.
Hence, $\tau$, $u_1$, and $u_2$ are fixed at each shading point, and $\mathbf{L}^{\mathrm{fog}}$ is linear in the three colors; through the simulated lighting, it also depends on the main light's direction $\boldsymbol{\omega}^{\mathrm{main}}$, which is optimized with the main light.

%% file: tex/supp_gen_target.tex
\section{Generating a Target}
\label{sup:gen-target}

For a given view, we generate a target with a large image model (\autoref{sec:results}), as an artist would in the production scenario.
In \autoref{fig:gen-target}, we give an example of this process.
The model receives four images rendered by the renderer from the view's camera (\autoref{fig:gen-target}a--d): the unlit frame, darkened so that it shows the scene before lighting, and its normals, its depth, and its response to one white light near the camera, which help the model read the shapes and materials that the unlit frame alone leaves ambiguous.
The prompt first describes these images and then the lighting design of the view.
It asks the model to keep every object, material, and the camera, and to change only the lighting and the atmosphere, so that the target remains a lit version of the same scene.
\autoref{fig:gen-target}f--i shows the targets that different image models generate from these inputs.
Due to the randomness of image generation, it sometimes requires multiple tries to produce a satisfying result.

%% file: tex/supp_agent.tex
\section{Every Run of the LLM Agent}
\label{sup:agent}

\autoref{sec:agent} compares our method with an LLM agent that lights the scene by operating the engine.
\autoref{tab:agent} lists every agent run alongside ours.

%% file: tex/supp_pseudocode.tex
\section{Pseudocode}
\label{app:pseudocode}

\autoref{alg:overview} gives the control flow of the overall optimization (\autoref{sec:task-pipeline}), \autoref{alg:insert} of one insertion iteration (\autoref{sec:insert}), and \autoref{alg:reduce} of one reduction iteration (\autoref{sec:reduce}); the sections of the main text describe each step.

\noindent\begin{minipage}{\columnwidth}
\input{figures/alg_overview}
\input{figures/alg_insert}
\input{figures/alg_reduce}
\end{minipage}

%% file: figures/alg_overview.tex
\begin{algorithm}[H]
\caption{Overview of \method pipeline}
\label{alg:overview}
\begin{algorithmic}[1]
 \STATE build the light-transport proxy $\proxy$ \COMMENT{Sec.~\ref{sec:proxy}}
 \STATE $\Theta\gets$ global lighting fitted as a lower envelope of the target; no local lights
 \STATE $\Theta_{\mathrm{best}}\gets\Theta$
 \FOR{cycle $c=1$ \TO $4$}
  \STATE $\Theta\gets\textsc{Insert}(\Theta)$ \COMMENT{Alg.~\ref{alg:insert}}
  \IF{insertion added no light}
   \STATE \textbf{break}
  \ENDIF
  \STATE refine $\Theta$ until converged \COMMENT{Sec.~\ref{sec:refinement}}
  \REPEAT
   \STATE $\Theta\gets\textsc{Reduce}(\Theta)$ \COMMENT{Alg.~\ref{alg:reduce}}
   \STATE refine $\Theta$ until converged
  \UNTIL{reduction accepts no operation}
  \IF{$c=1$ \textbf{or} $\mathcal{J}(\Theta)<\mathcal{J}(\Theta_{\mathrm{best}})$}
   \STATE $\Theta_{\mathrm{best}}\gets\Theta$
  \ELSE
   \STATE add to $\Theta_{\mathrm{best}}$ the lights of this cycle that reduction cannot drop; \textbf{break}
  \ENDIF
 \ENDFOR
 \STATE refine $\Theta_{\mathrm{best}}$ until converged
 \RETURN $\Theta_{\mathrm{best}}$
\end{algorithmic}
\end{algorithm}

%% file: figures/alg_insert.tex
\begin{algorithm}[H]
\caption{One insertion iteration, $\textsc{Insert}(\Theta)$}
\label{alg:insert}
\begin{algorithmic}[1]
 \STATE $\mathcal{U}\gets$ the under-lit points \COMMENT{Sec.~\ref{sec:cells}}
 \STATE cells $\gets$ the clusters of $\mathcal{U}$, each split by illumination color
 \FORALL{cells $\mathcal{C}$}
  \IF{an existing light can already account for $\mathcal{C}$}
   \STATE \textbf{continue} \COMMENT{left to refinement}
  \ENDIF
  \STATE $\mathcal{K}\gets$ candidate point and spot lights for $\mathcal{C}$ \COMMENT{Sec.~\ref{sec:create}}
  \STATE add the candidate in $\mathcal{K}$ with the lowest $\score_{\mathcal{C}}$ to $\Theta$ \COMMENT{Eq.~\ref{eq:leftover}}
 \ENDFOR
 \RETURN $\Theta$
\end{algorithmic}
\end{algorithm}

%% file: figures/alg_reduce.tex
\begin{algorithm}[H]
\caption{One reduction iteration, $\textsc{Reduce}(\Theta)$}
\label{alg:reduce}
\begin{algorithmic}[1]
 \STATE $\mathcal{T}\gets$ every drop and merge \COMMENT{Sec.~\ref{sec:reduce-candidates}}
 \STATE refine each candidate beside the baseline \COMMENT{Sec.~\ref{sec:reduce-evaluate}}
 \STATE $\mathcal{A}\gets$ the operations that pass both tests \COMMENT{Sec.~\ref{sec:reduce-accept}}
 \IF{$\mathcal{A}=\varnothing$}
  \RETURN $\Theta_{\mathrm{base}}$
 \ENDIF
 \STATE $\Theta_{\mathcal{A}}\gets$ the disjoint operations of $\mathcal{A}$, tested jointly
 \RETURN $\Theta_{\mathcal{A}}$ or the best single candidate, whichever has the lower $\Delta\mathcal{J}$
\end{algorithmic}
\end{algorithm}

%% file: figures/fig_gallery.tex
\begin{figure*}[p]
 \centering
 \setlength{\tabcolsep}{1pt}
  \begin{tabular}{rcccccc}
  \rowlabel{\includegraphics[width=0.158\textwidth]{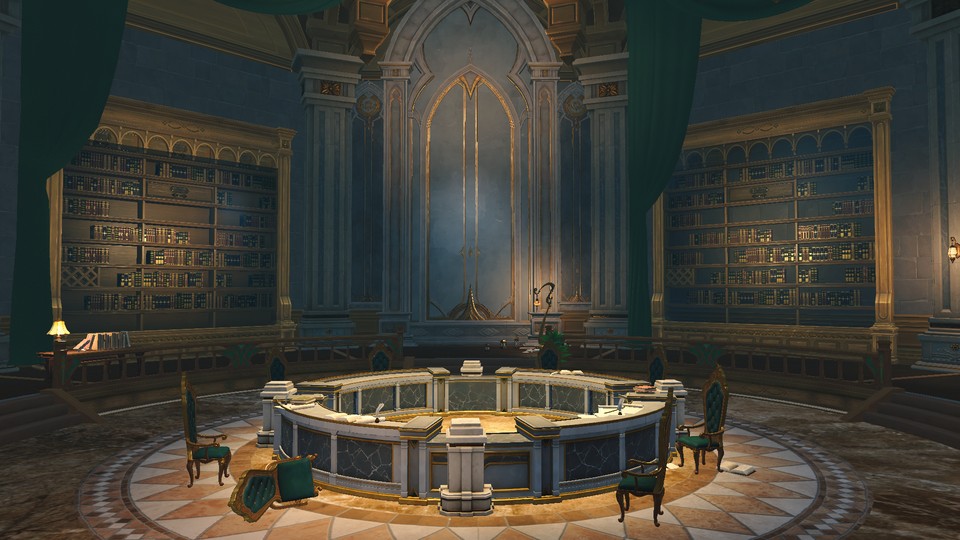}}{\footnotesize Palace 1} &
  \includegraphics[width=0.158\textwidth]{resources/gallery/palace_poi1_gt_target.jpg} &
  \includegraphics[width=0.158\textwidth]{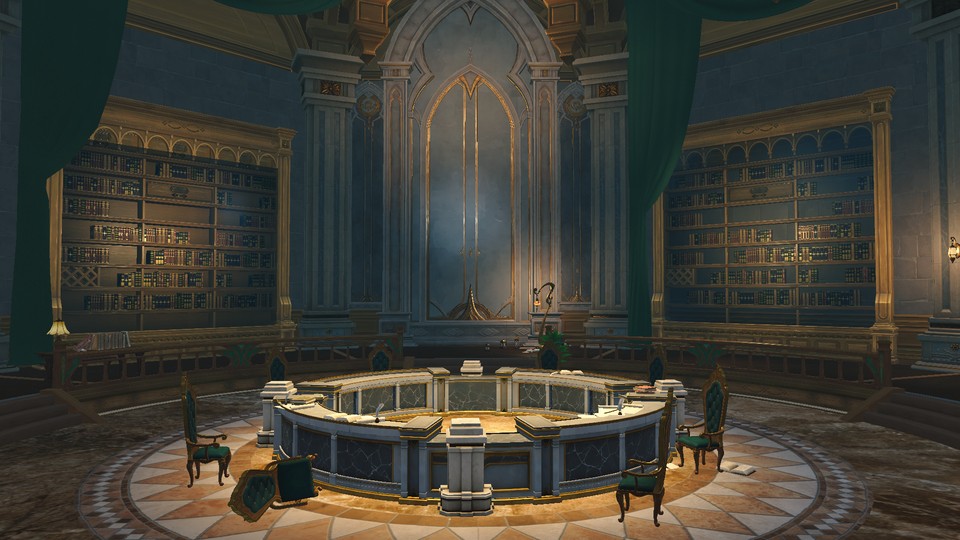} &
  \includegraphics[width=0.158\textwidth]{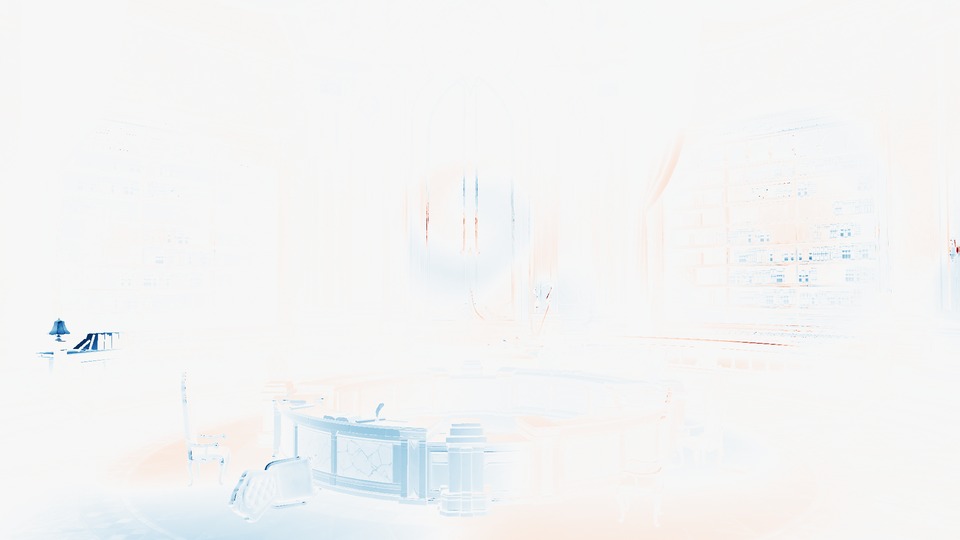} &
  \includegraphics[width=0.158\textwidth]{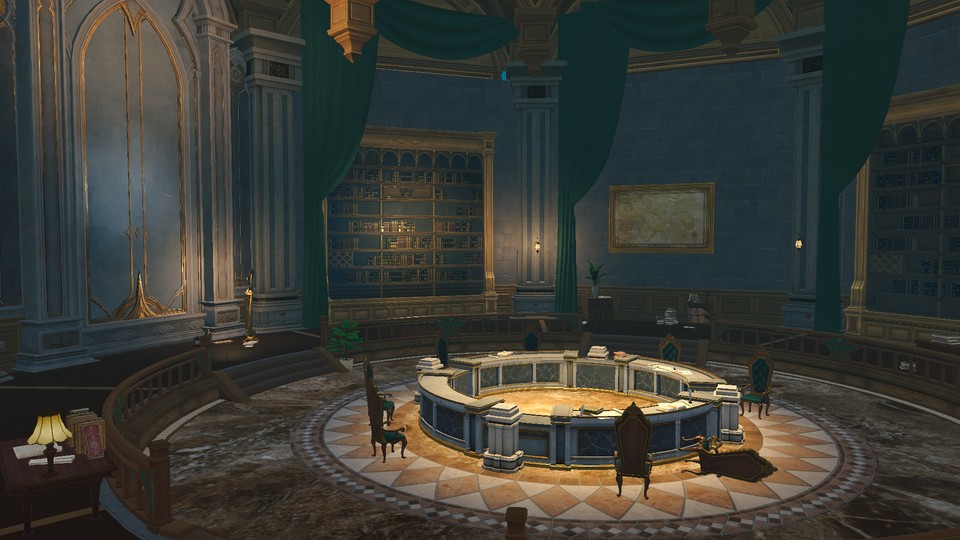} &
  \includegraphics[width=0.158\textwidth]{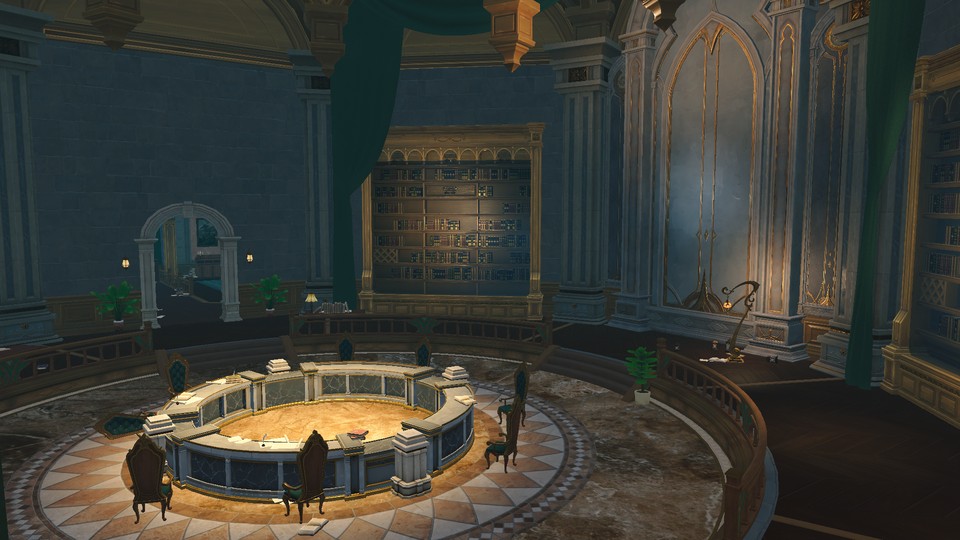} &
  \includegraphics[width=0.158\textwidth]{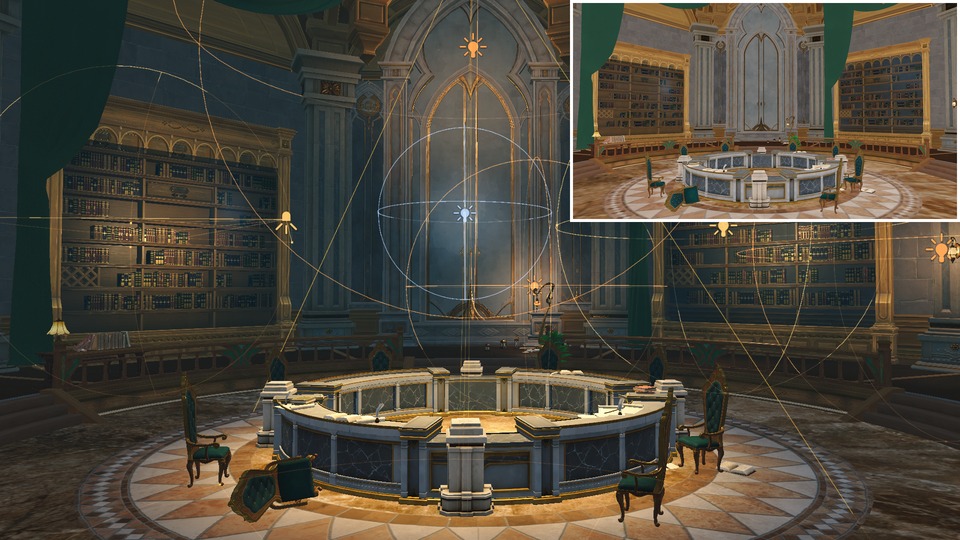}\\
  \rowlabel{\includegraphics[width=0.158\textwidth]{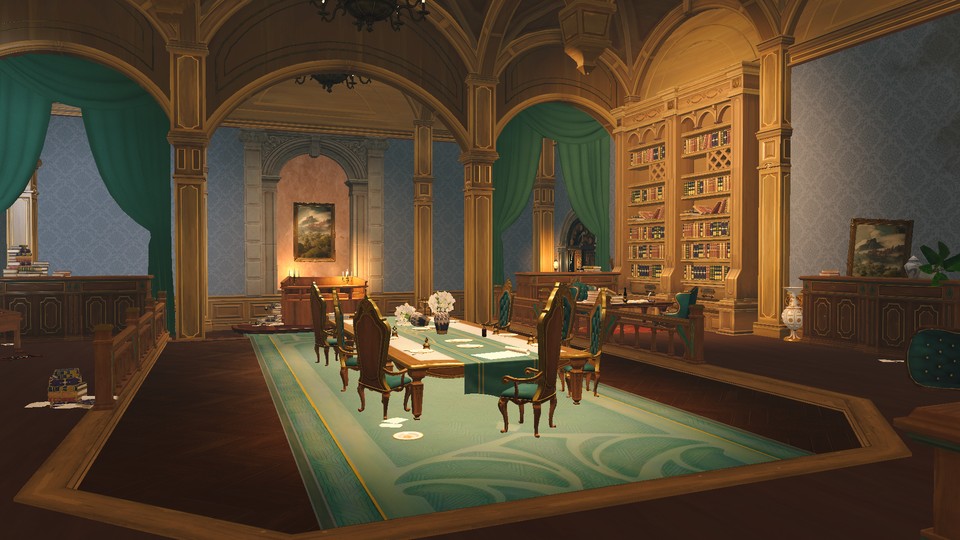}}{\footnotesize Palace 2} &
  \includegraphics[width=0.158\textwidth]{resources/gallery/palace_poi2_gt_target.jpg} &
  \includegraphics[width=0.158\textwidth]{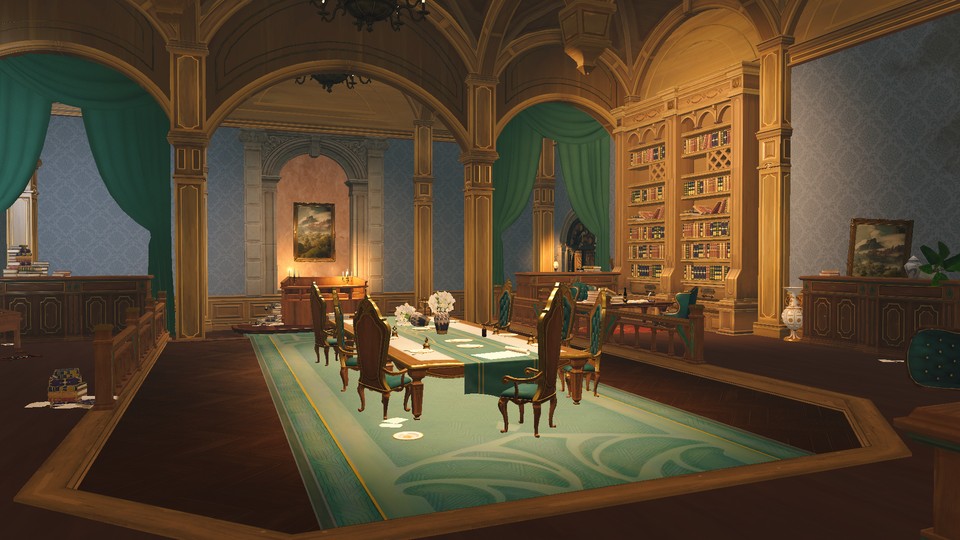} &
  \includegraphics[width=0.158\textwidth]{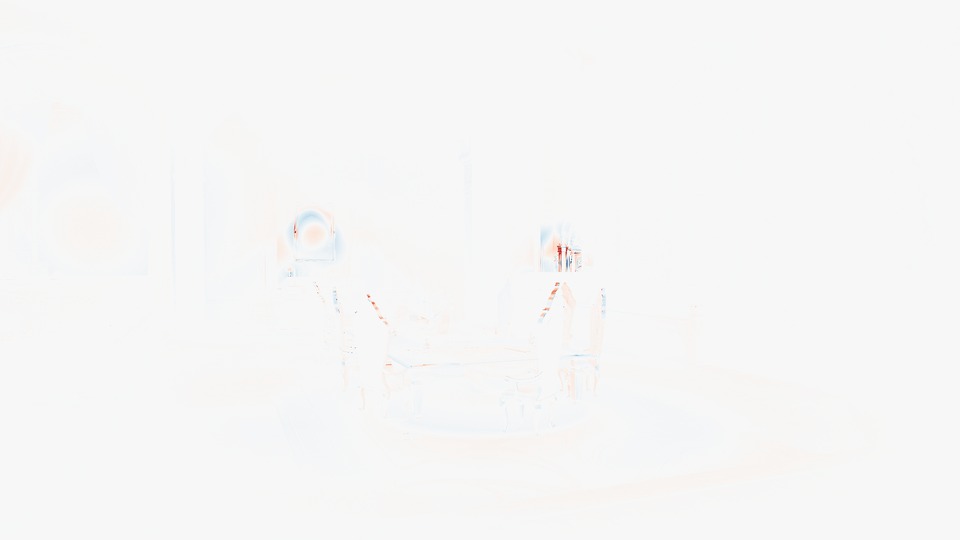} &
  \includegraphics[width=0.158\textwidth]{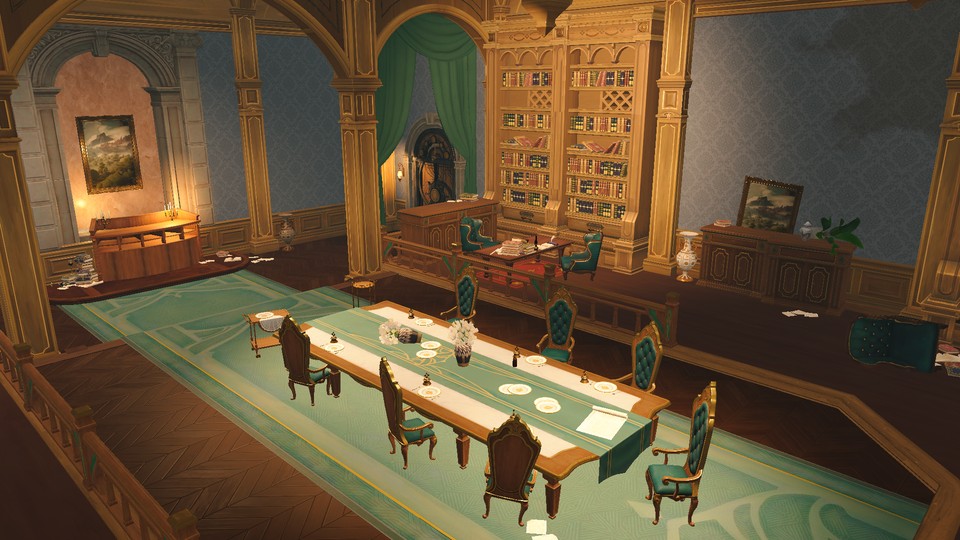} &
  \includegraphics[width=0.158\textwidth]{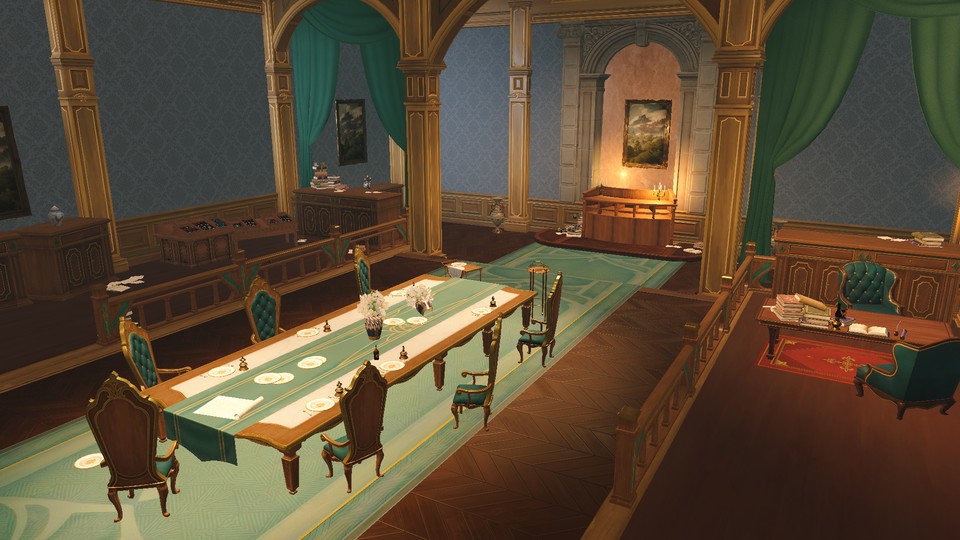} &
  \includegraphics[width=0.158\textwidth]{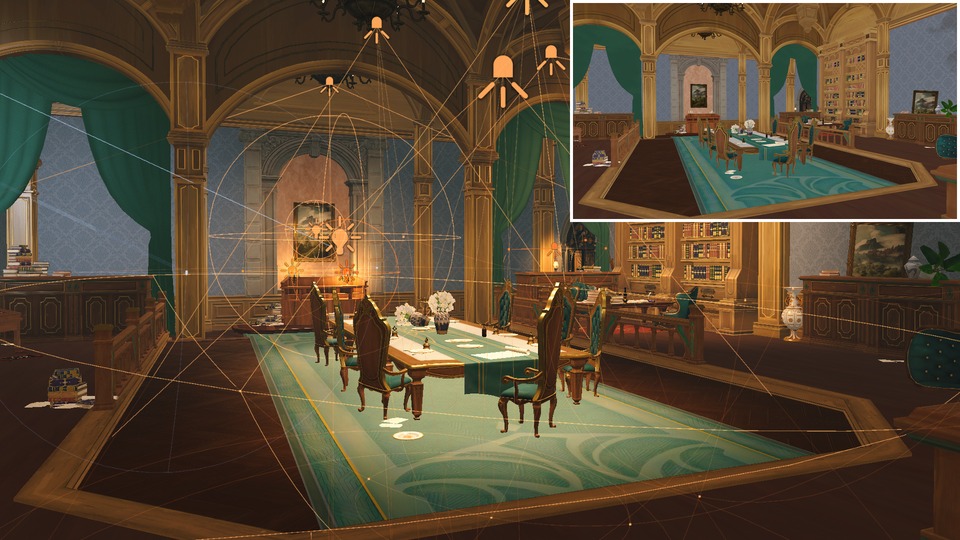}\\
  \rowlabel{\includegraphics[width=0.158\textwidth]{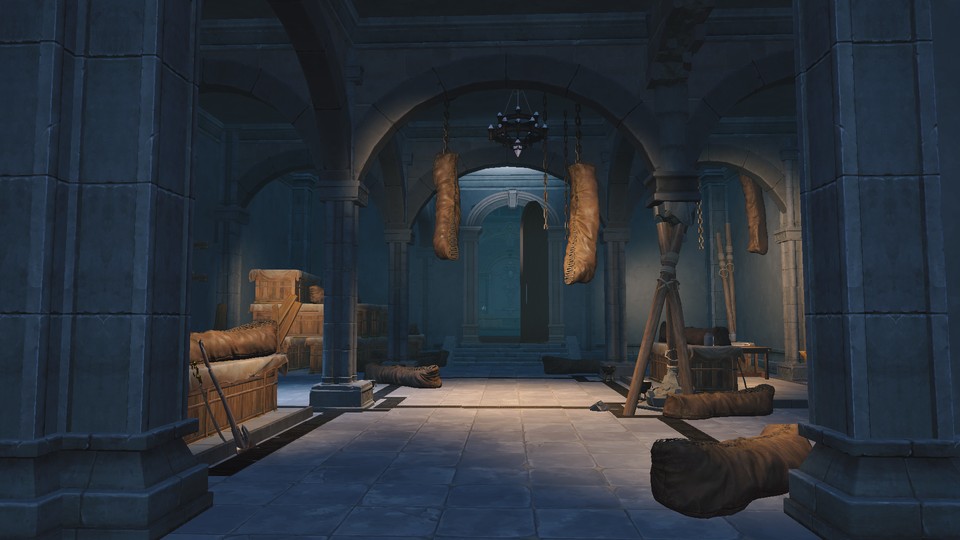}}{\footnotesize Palace 3} &
  \includegraphics[width=0.158\textwidth]{resources/gallery/palace_benchmark_gt_target.jpg} &
  \includegraphics[width=0.158\textwidth]{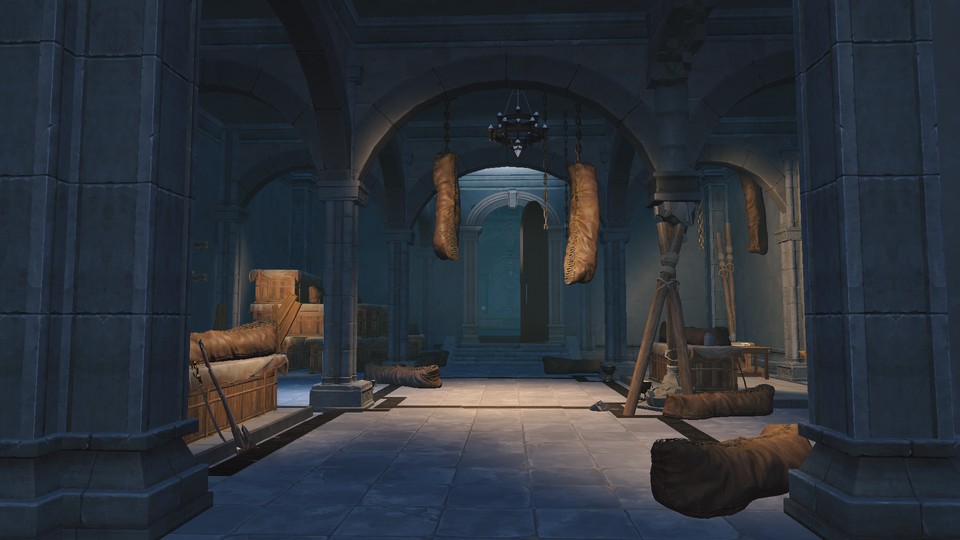} &
  \includegraphics[width=0.158\textwidth]{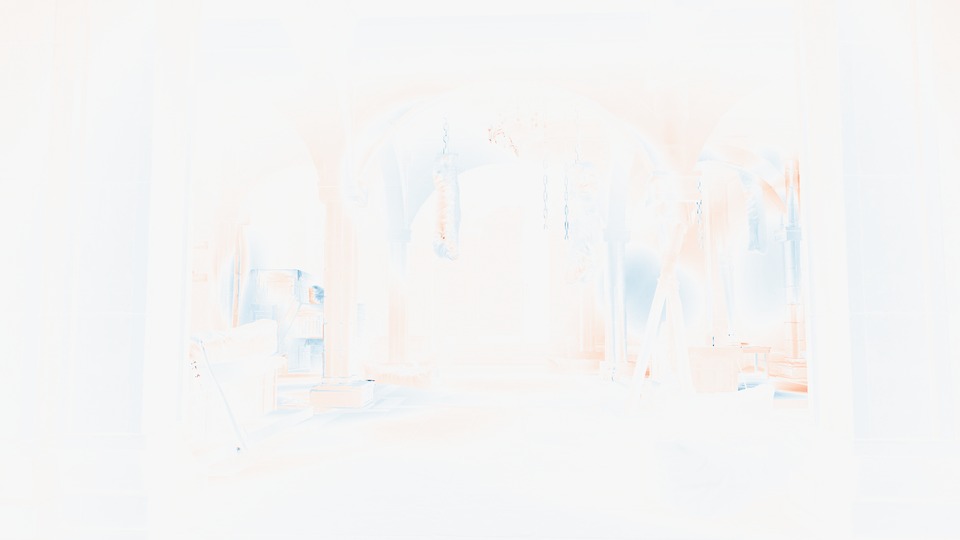} &
  \includegraphics[width=0.158\textwidth]{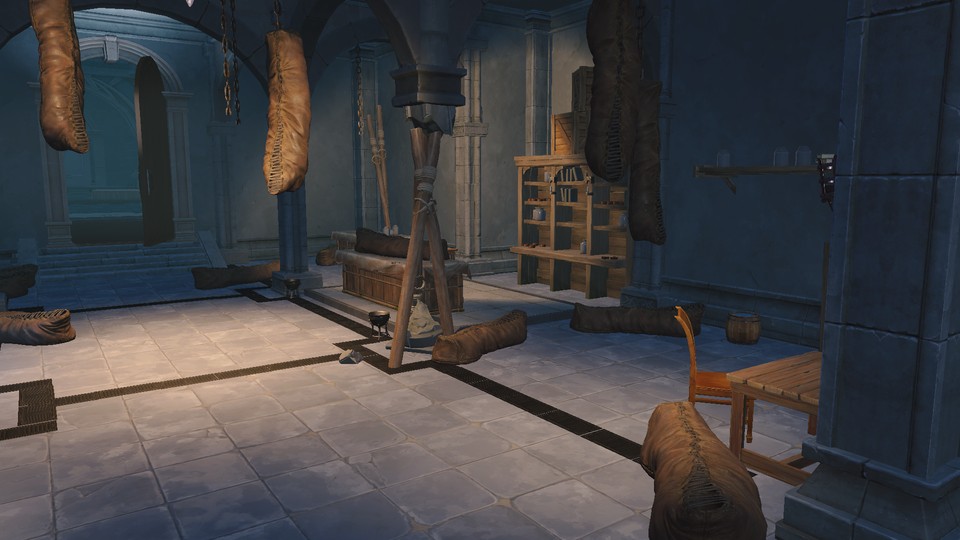} &
  \includegraphics[width=0.158\textwidth]{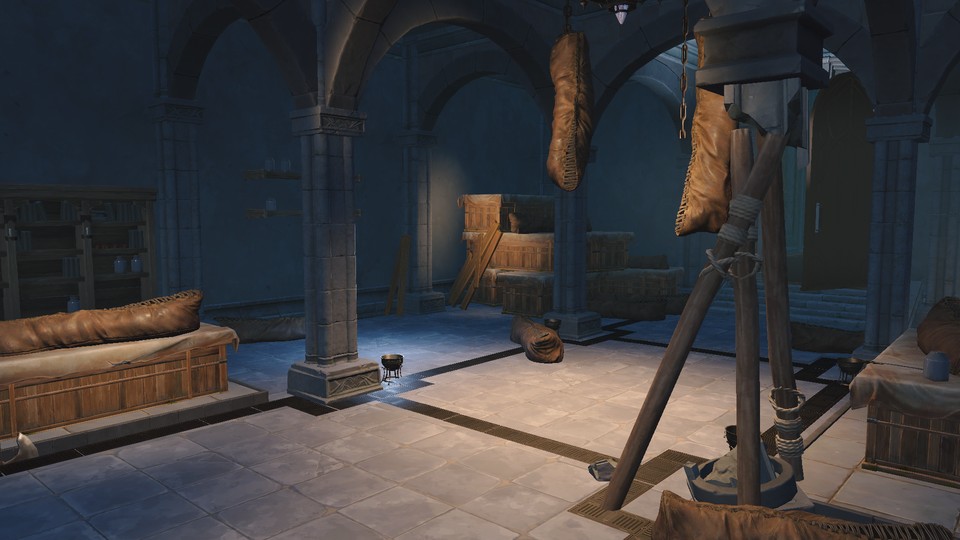} &
  \includegraphics[width=0.158\textwidth]{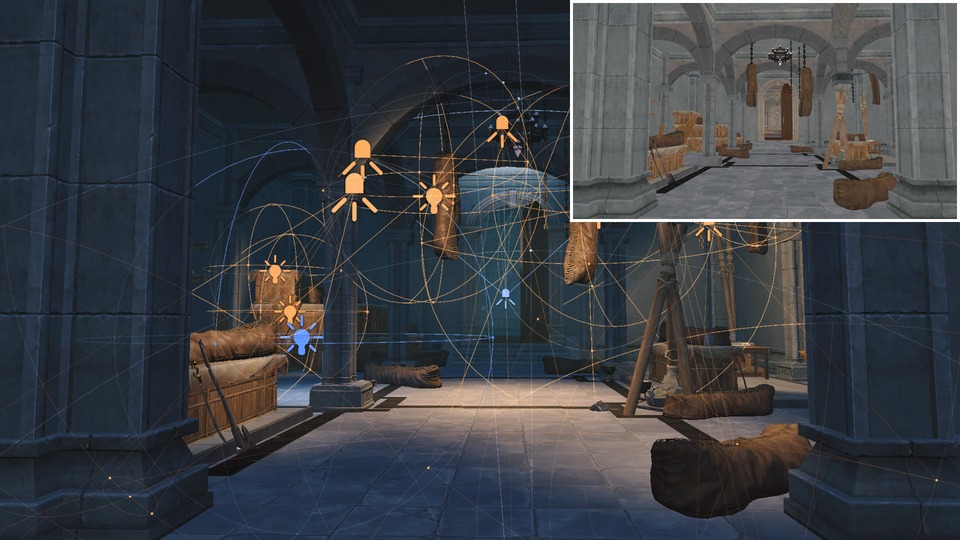}\\
  \rowlabel{\includegraphics[width=0.158\textwidth]{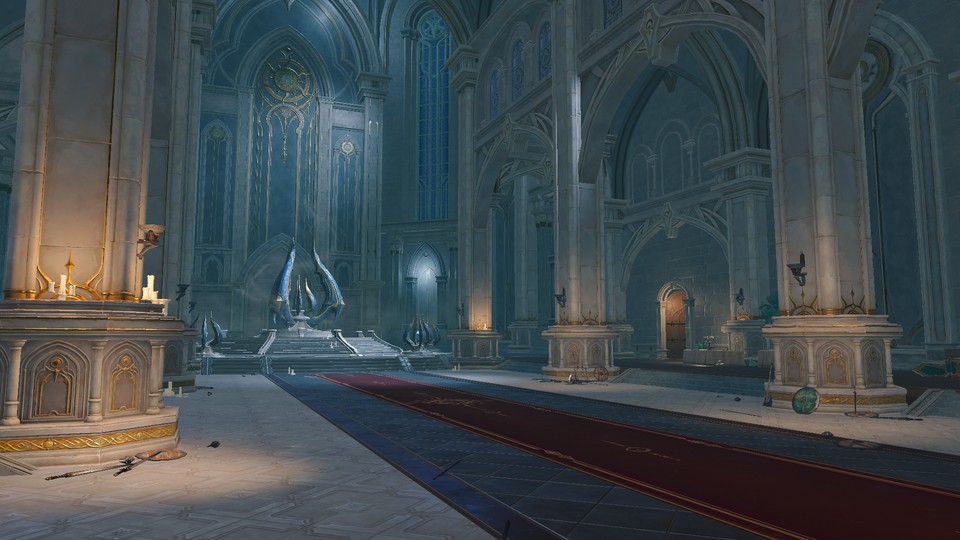}}{\footnotesize Palace 4} &
  \includegraphics[width=0.158\textwidth]{resources/gallery/palace4_gt_target.jpg} &
  \includegraphics[width=0.158\textwidth]{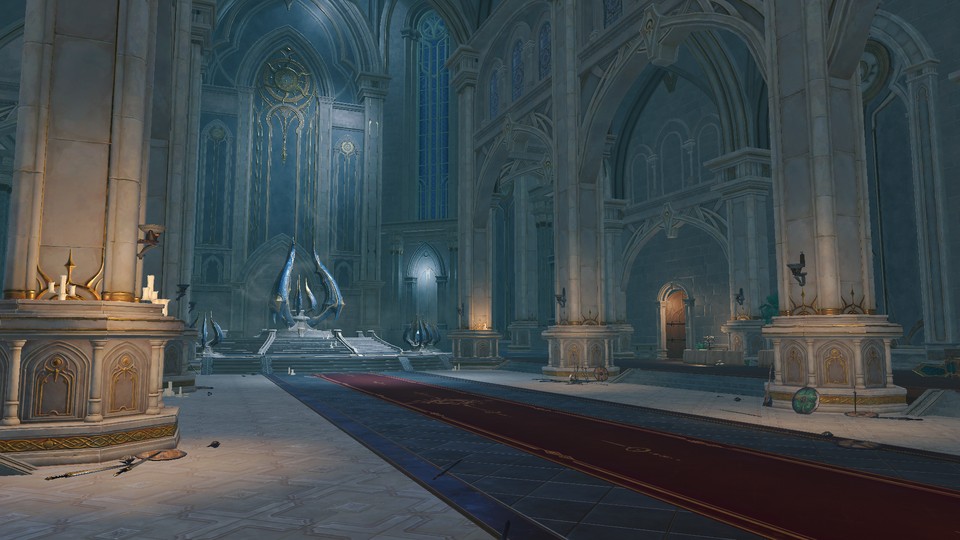} &
  \includegraphics[width=0.158\textwidth]{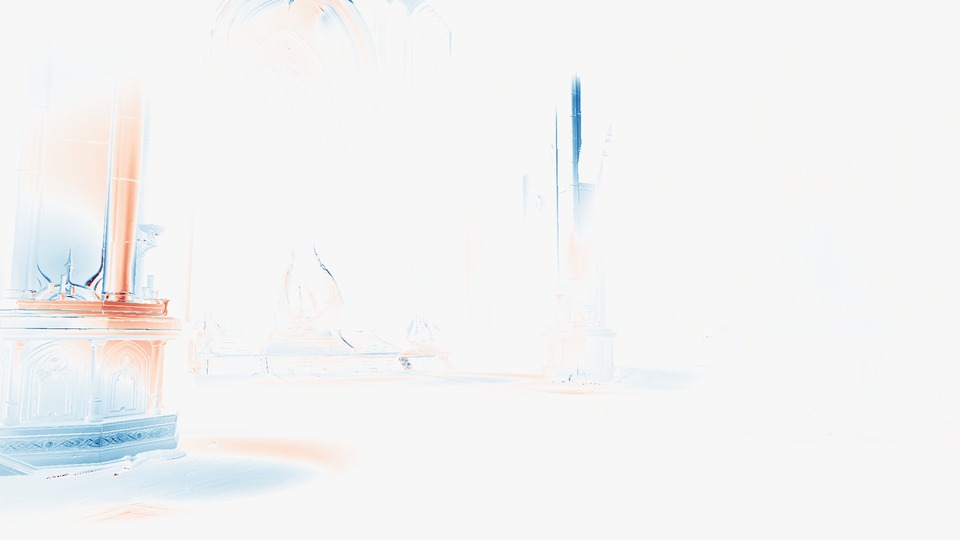} &
  \includegraphics[width=0.158\textwidth]{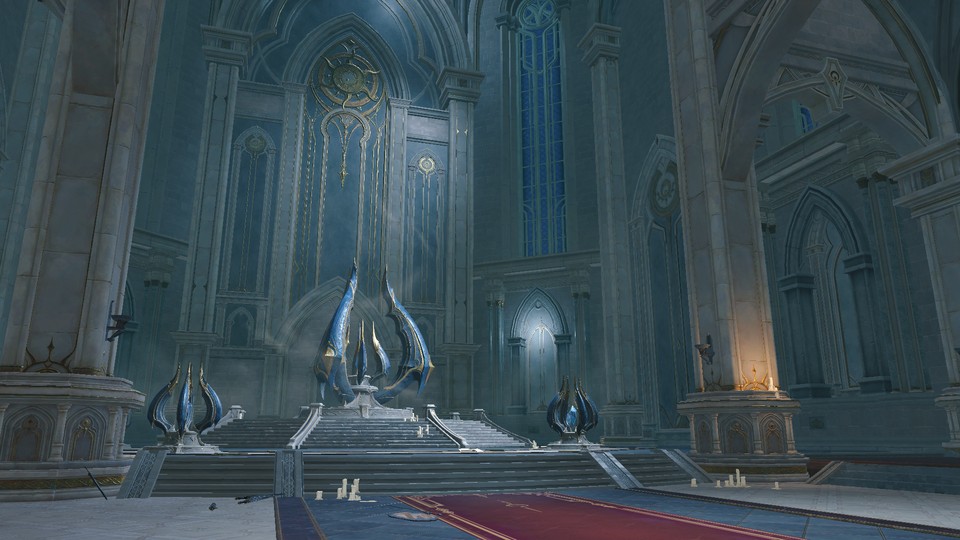} &
  \includegraphics[width=0.158\textwidth]{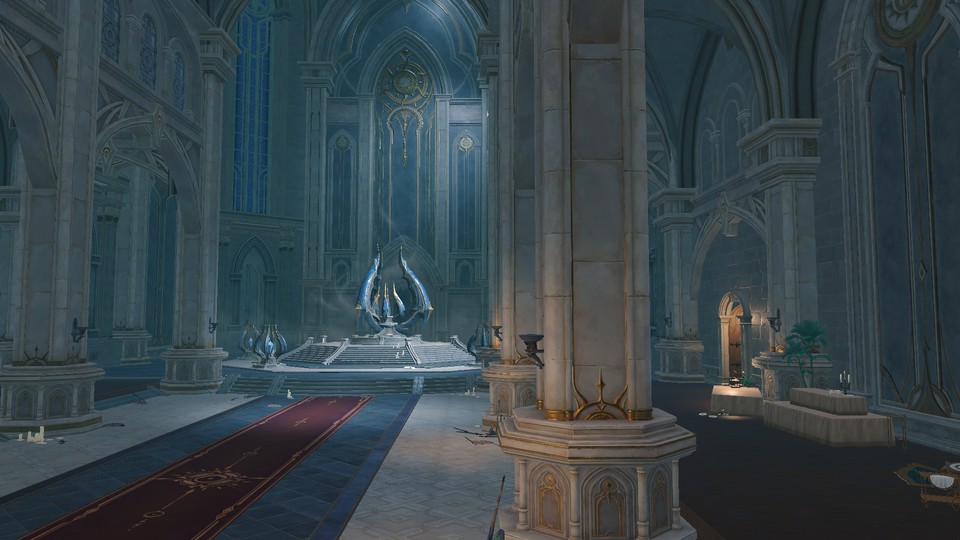} &
  \includegraphics[width=0.158\textwidth]{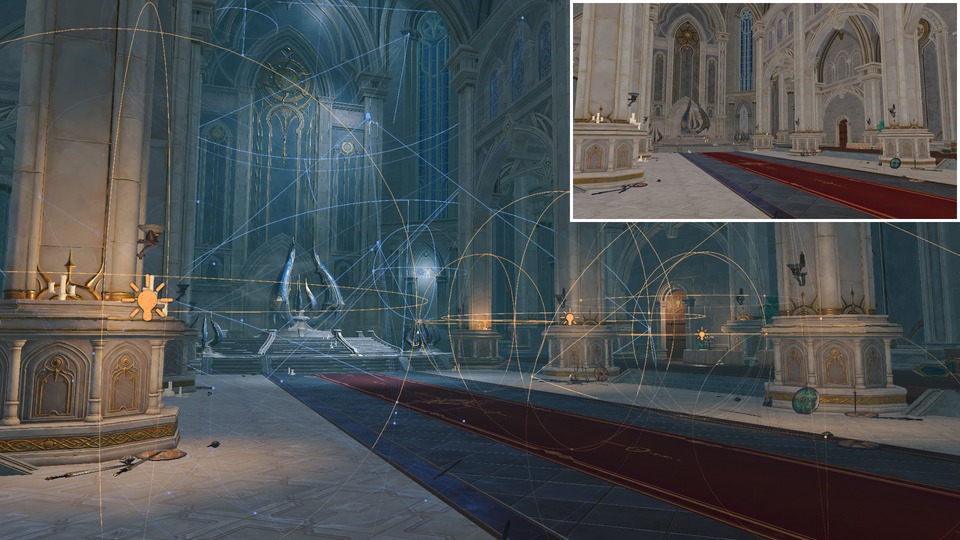}\\
  \rowlabel{\includegraphics[width=0.158\textwidth]{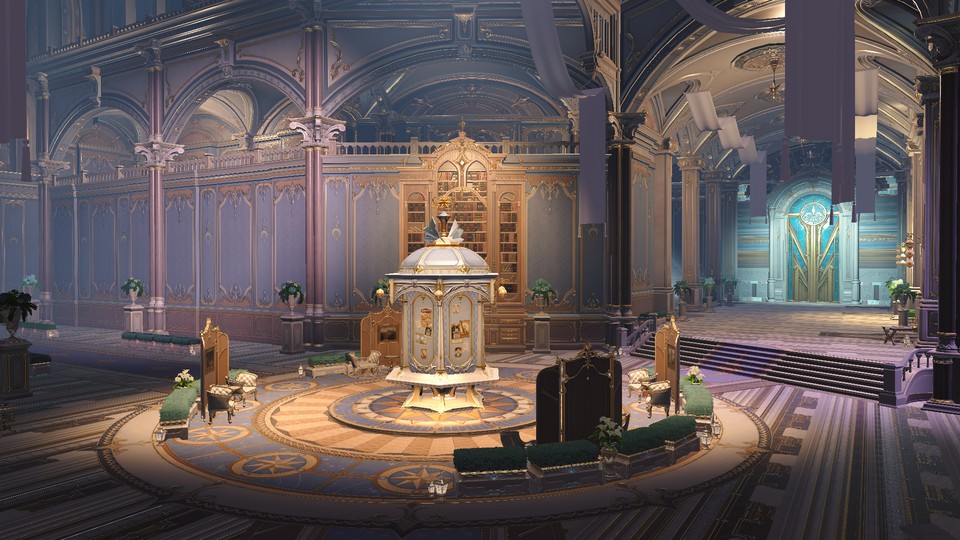}}{\footnotesize Madrigal 1} &
  \includegraphics[width=0.158\textwidth]{resources/gallery/madrigal_poi1_gt_target.jpg} &
  \includegraphics[width=0.158\textwidth]{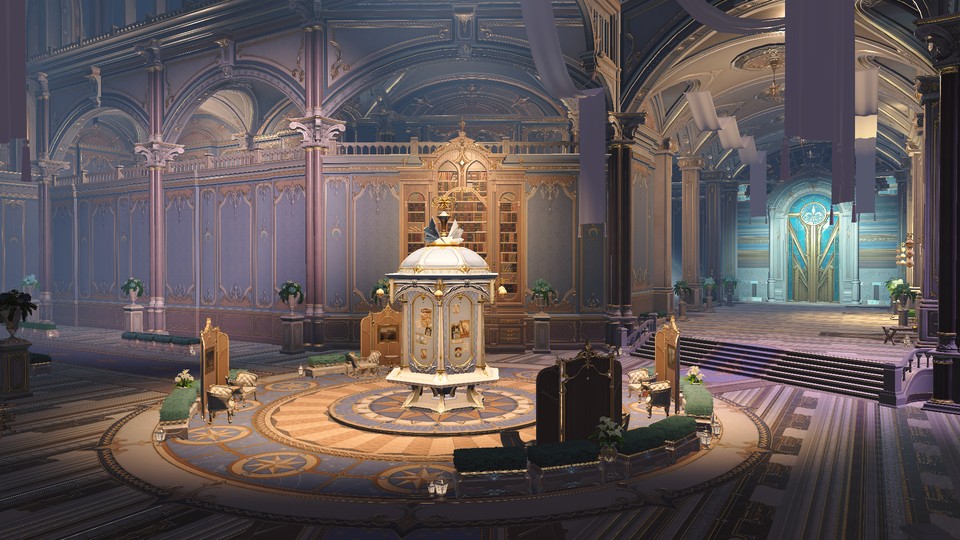} &
  \includegraphics[width=0.158\textwidth]{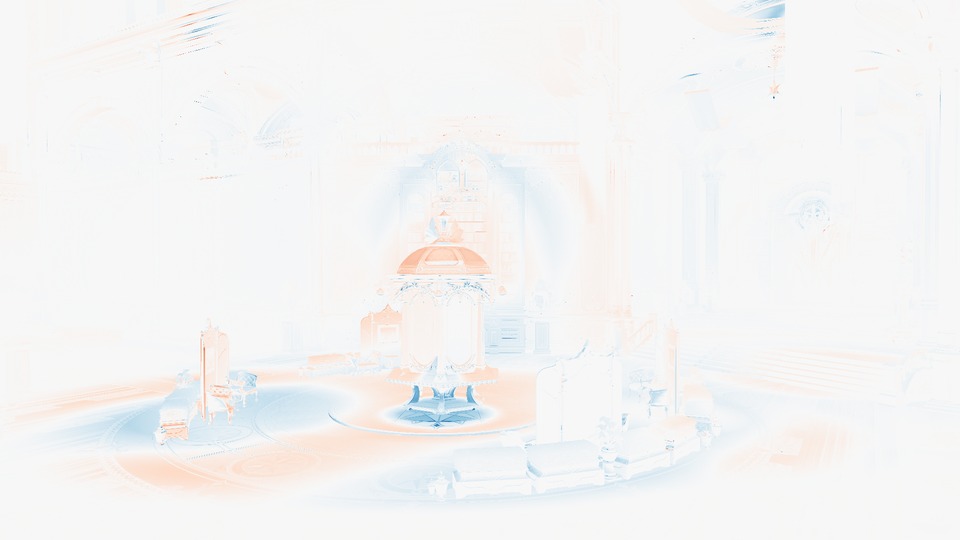} &
  \includegraphics[width=0.158\textwidth]{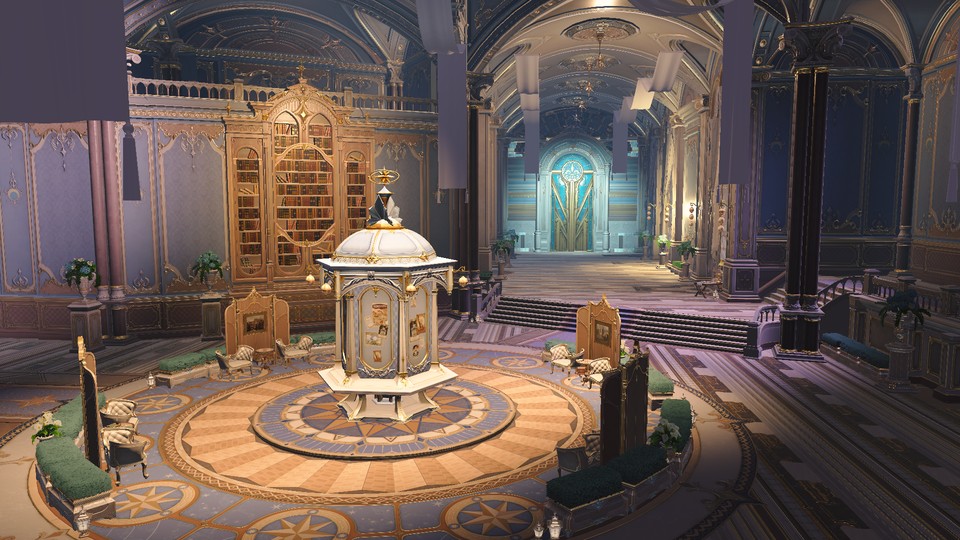} &
  \includegraphics[width=0.158\textwidth]{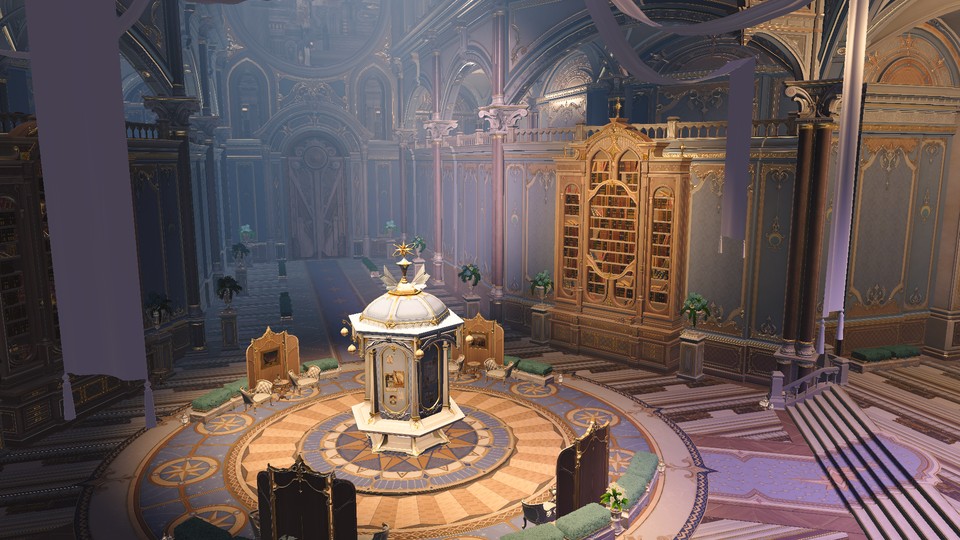} &
  \includegraphics[width=0.158\textwidth]{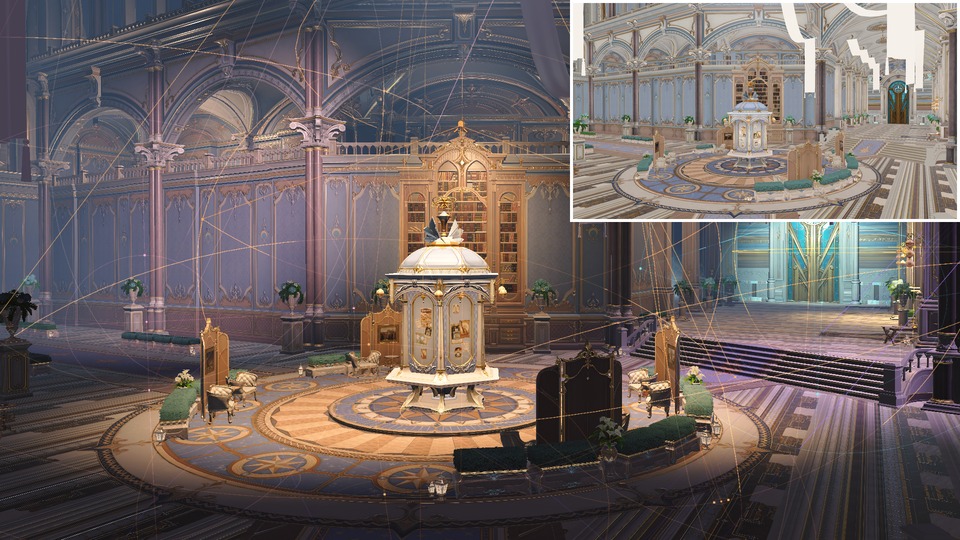}\\
  \rowlabel{\includegraphics[width=0.158\textwidth]{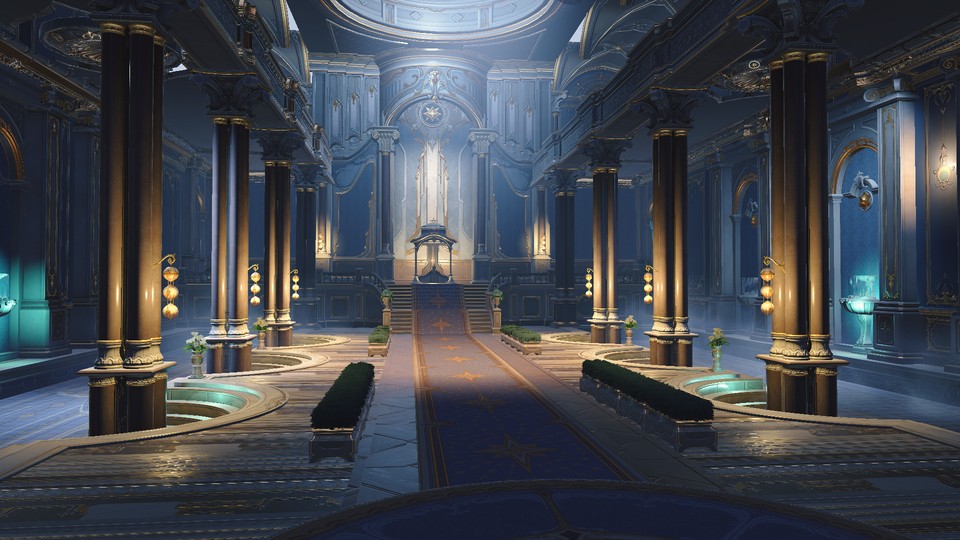}}{\footnotesize Madrigal 2} &
  \includegraphics[width=0.158\textwidth]{resources/gallery/madrigal_poi2_gt_target.jpg} &
  \includegraphics[width=0.158\textwidth]{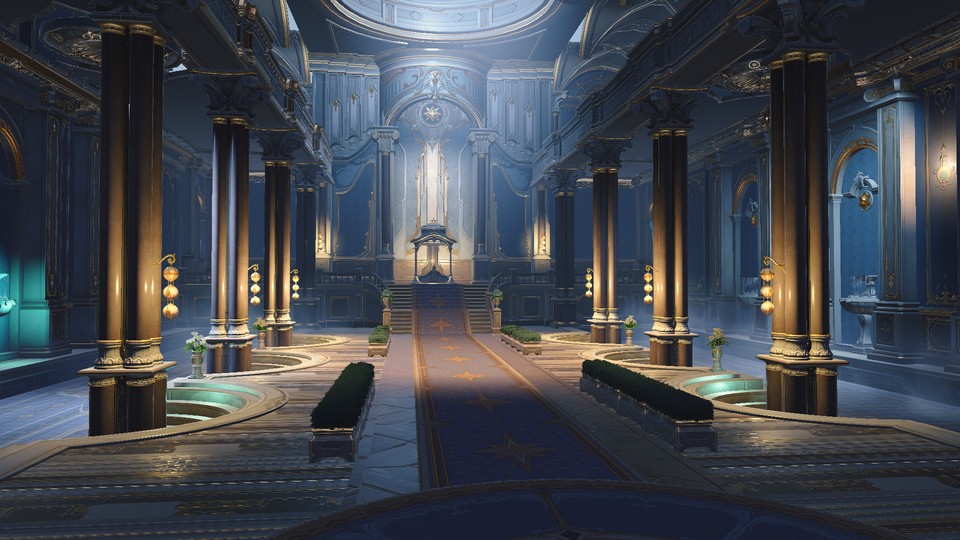} &
  \includegraphics[width=0.158\textwidth]{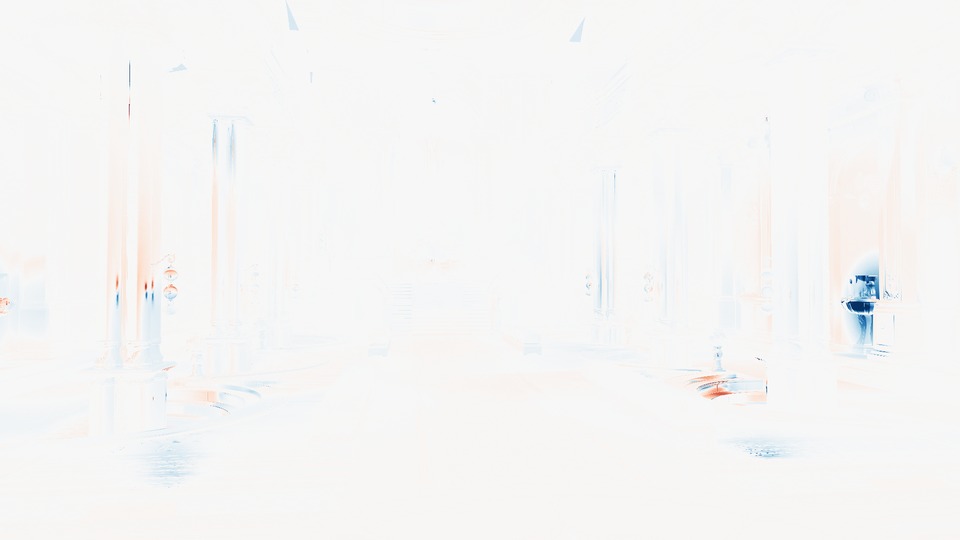} &
  \includegraphics[width=0.158\textwidth]{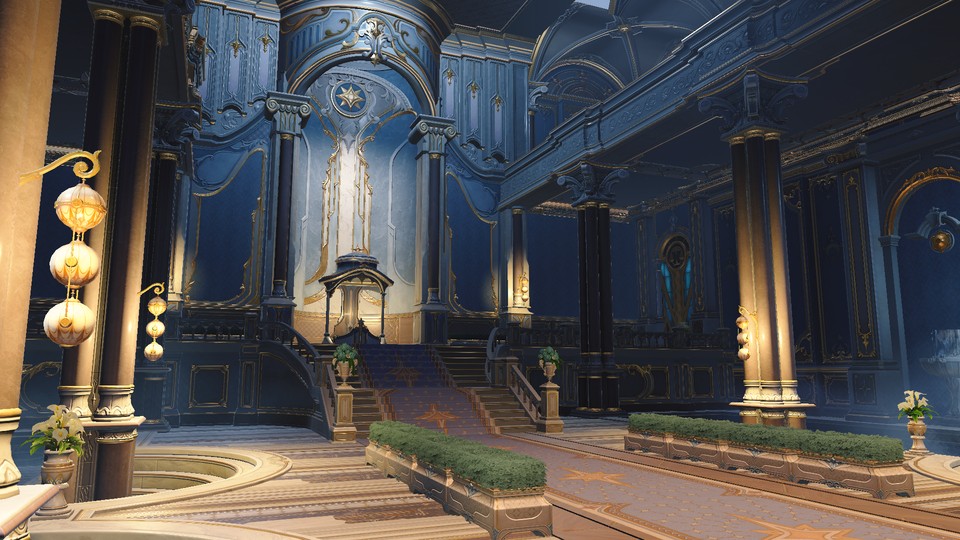} &
  \includegraphics[width=0.158\textwidth]{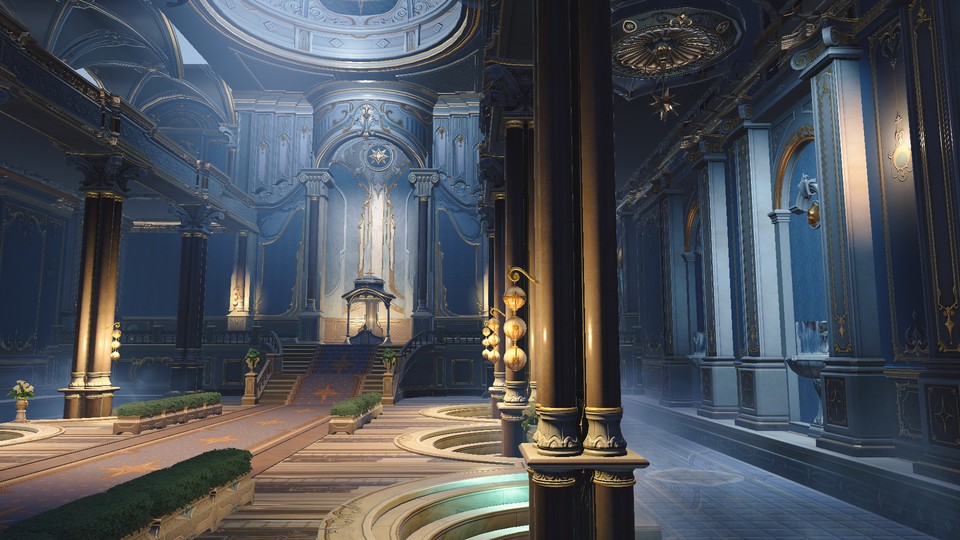} &
  \includegraphics[width=0.158\textwidth]{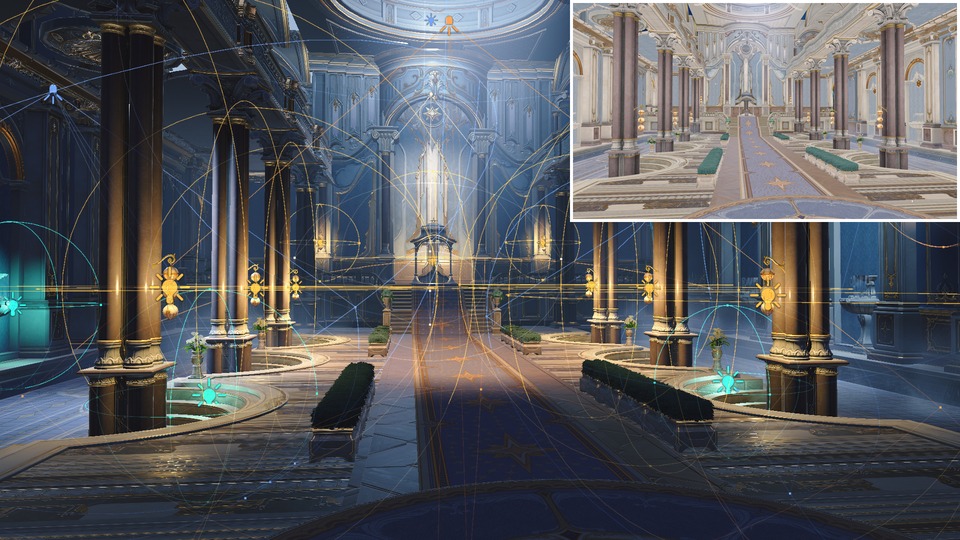}\\
  \rowlabel{\includegraphics[width=0.158\textwidth]{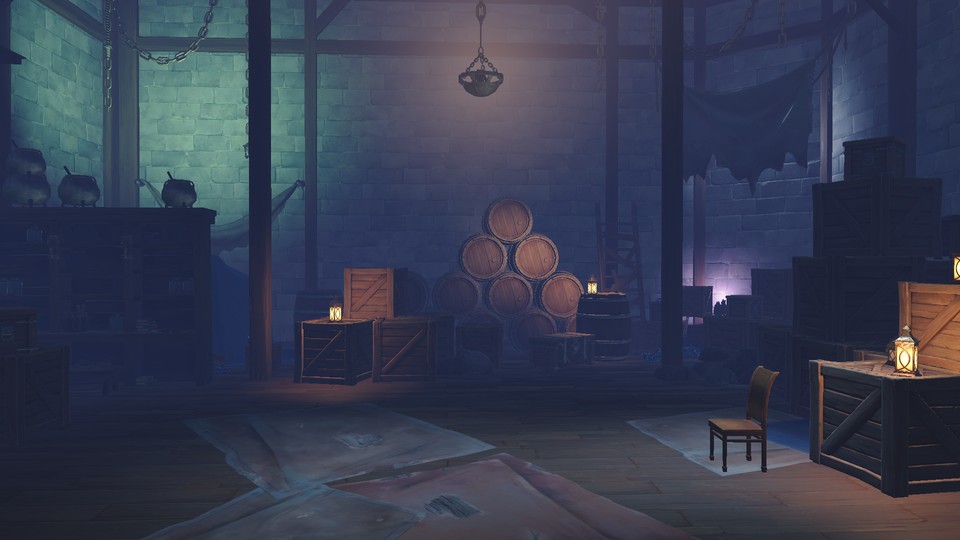}}{\footnotesize Storeroom} &
  \includegraphics[width=0.158\textwidth]{resources/gallery/storeroom_gt_target.jpg} &
  \includegraphics[width=0.158\textwidth]{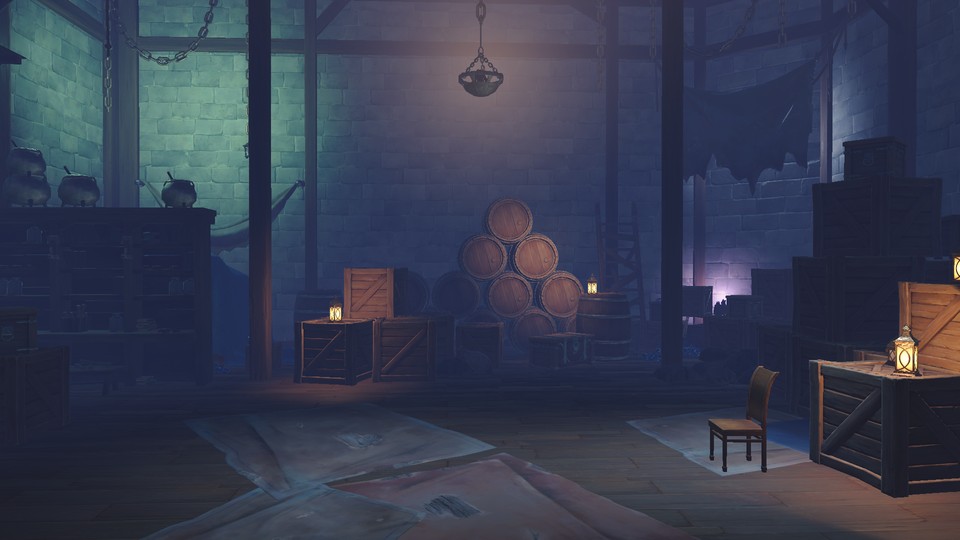} &
  \includegraphics[width=0.158\textwidth]{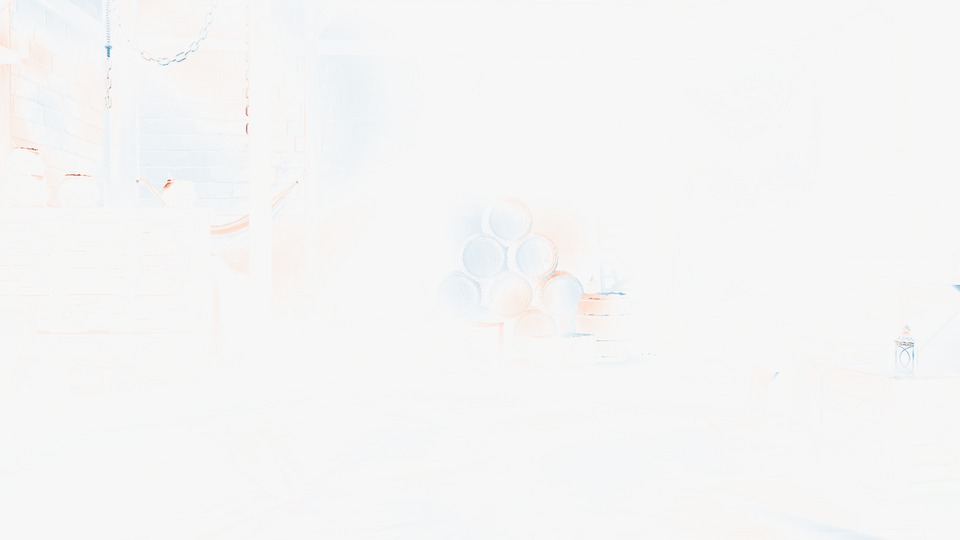} &
  \includegraphics[width=0.158\textwidth]{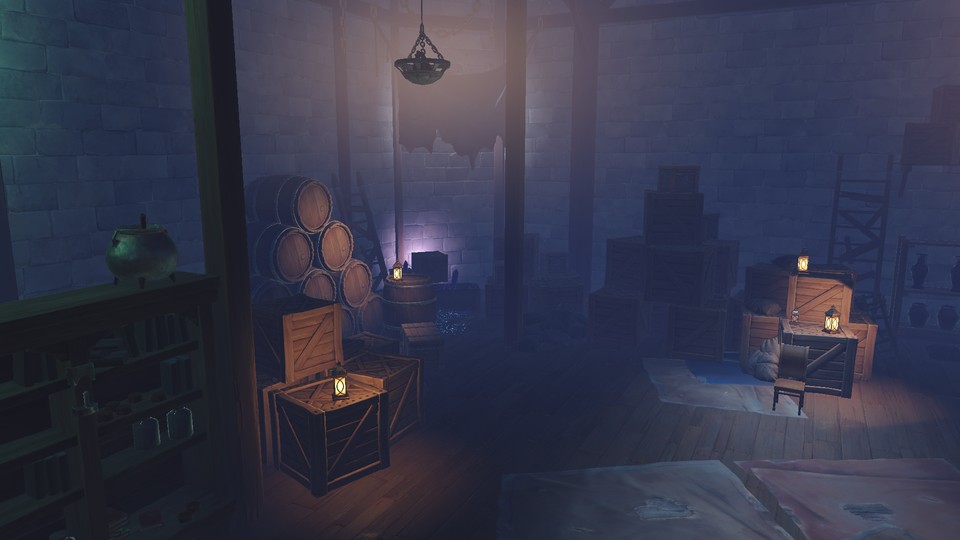} &
  \includegraphics[width=0.158\textwidth]{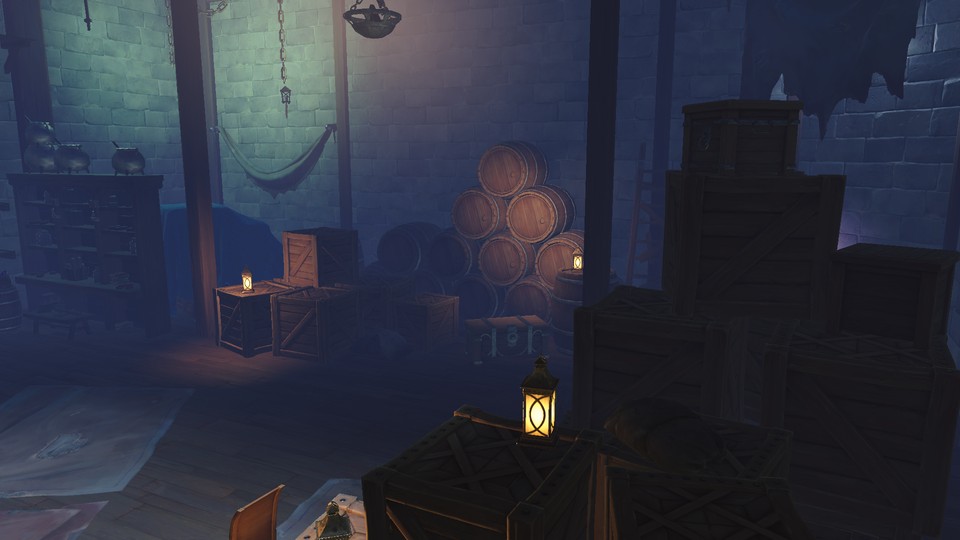} &
  \includegraphics[width=0.158\textwidth]{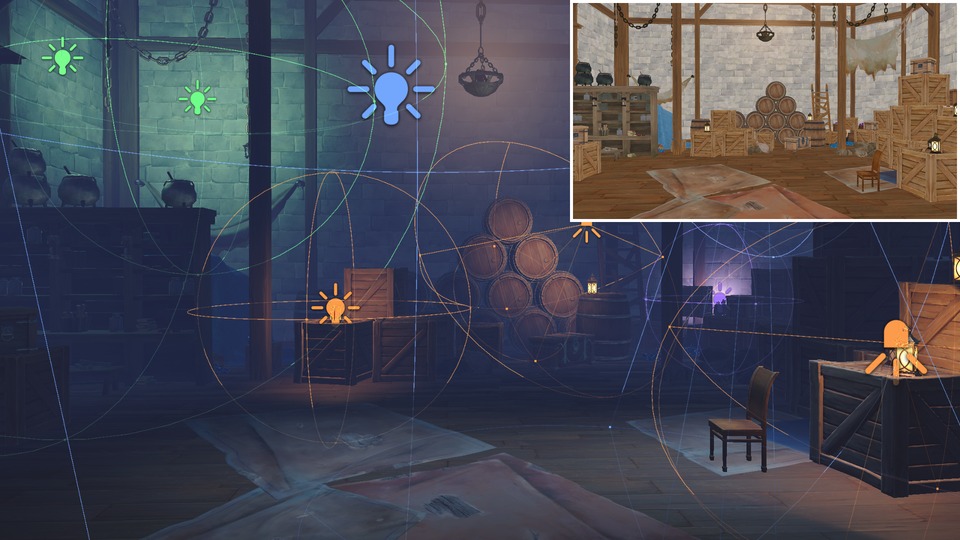}\\
  \rowlabel{\includegraphics[width=0.158\textwidth]{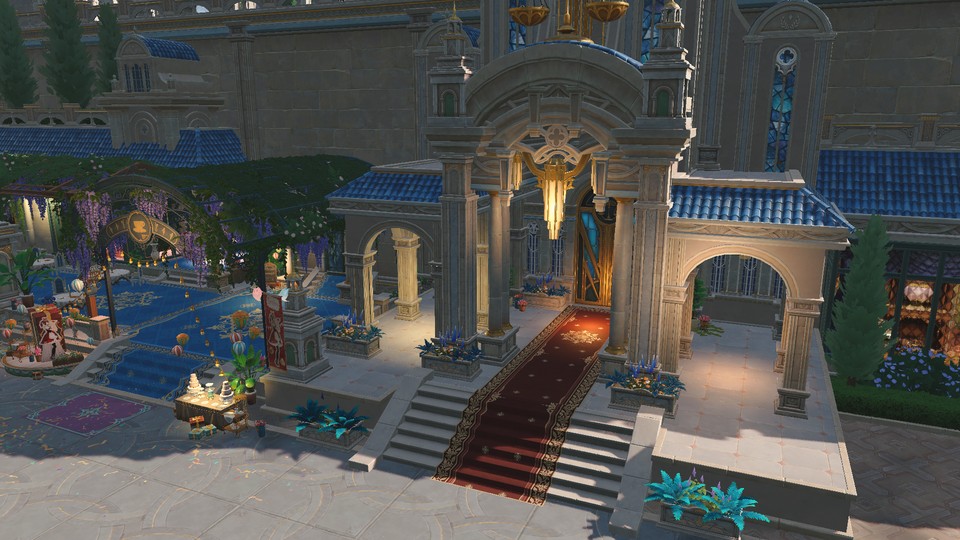}}{\footnotesize Courtyard} &
  \includegraphics[width=0.158\textwidth]{resources/gallery/courtyard_gt_target.jpg} &
  \includegraphics[width=0.158\textwidth]{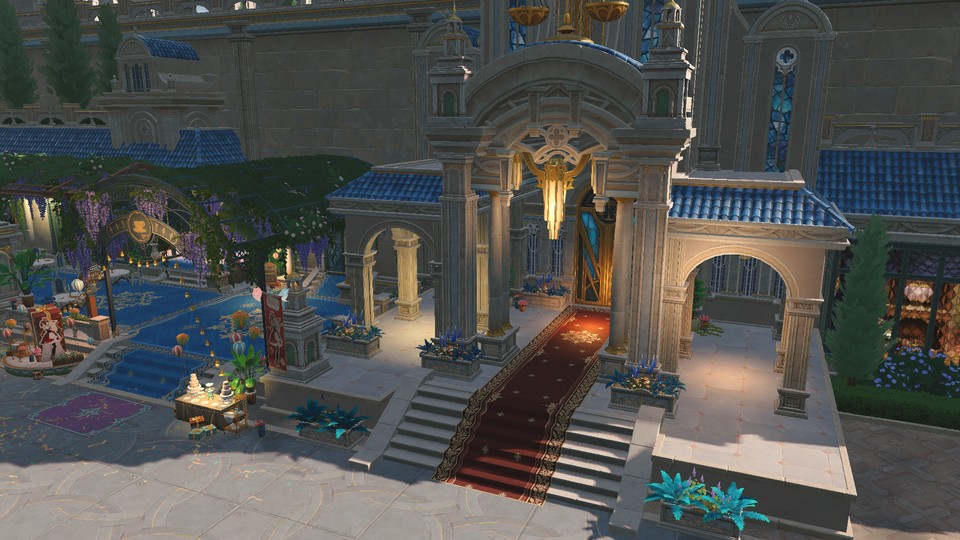} &
  \includegraphics[width=0.158\textwidth]{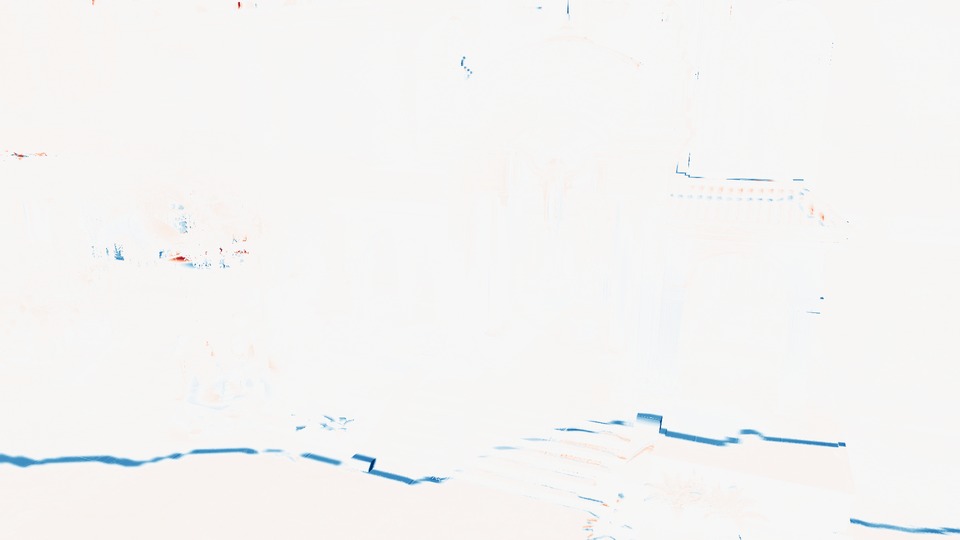} &
  \includegraphics[width=0.158\textwidth]{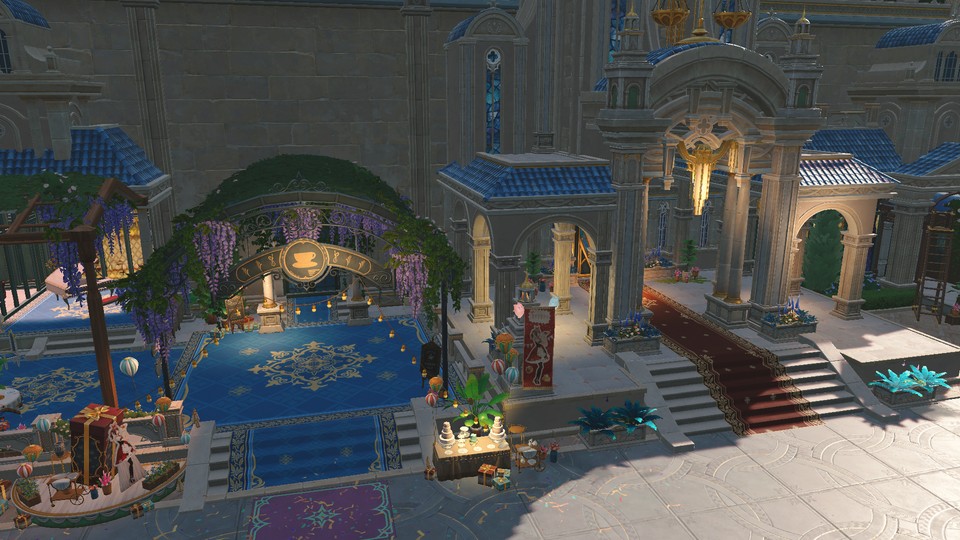} &
  \includegraphics[width=0.158\textwidth]{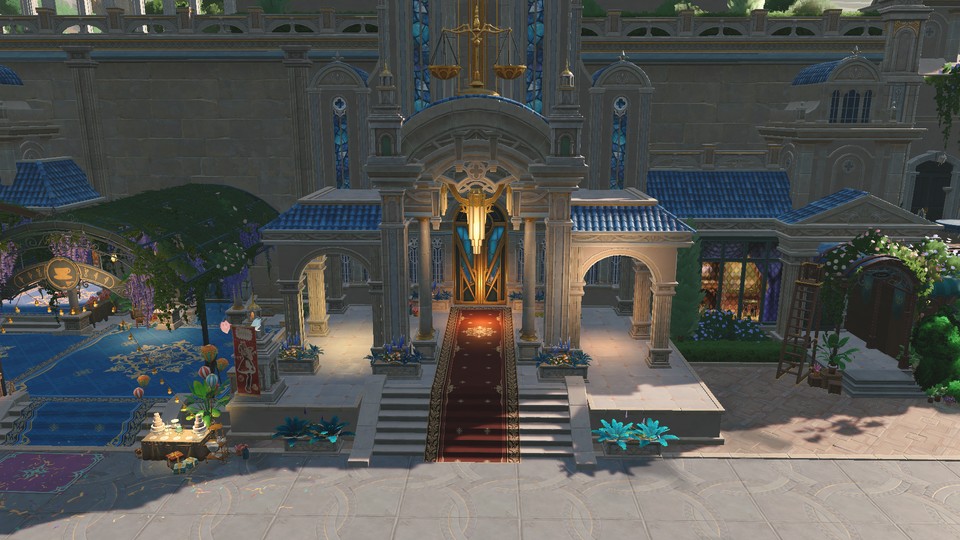} &
  \includegraphics[width=0.158\textwidth]{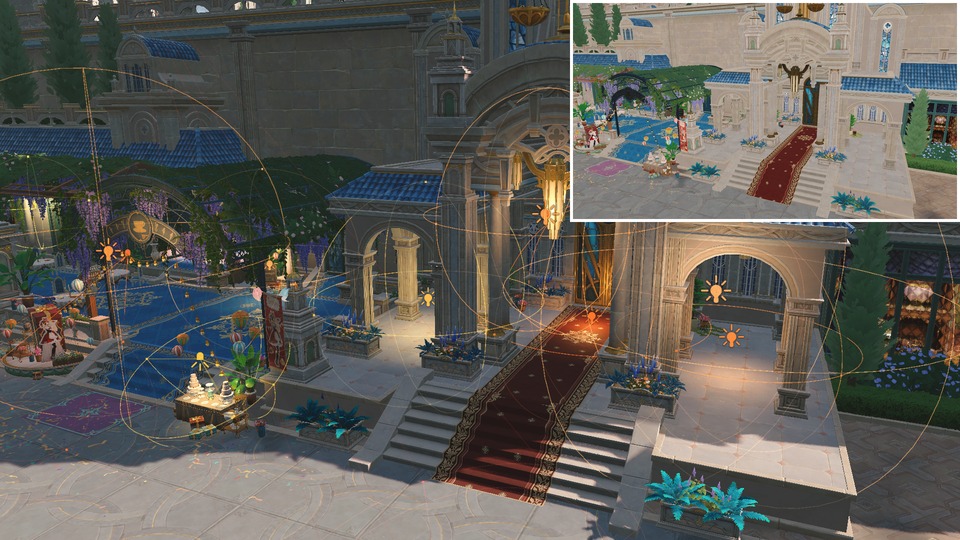}\\
    & \small (a) Target & \small (b) Ours & \small (c) Difference & \small (d) Other view 1 & \small (e) Other view 2 & \small (f) Visualization\\
 \end{tabular}
 \caption{Results on ground-truth lighting, on all eight views. (a)~The target: the rendering of the ground-truth lights. (b)~The lights that our method recovers, rendered by the renderer. (c)~The difference between (b) and the target, averaged over color channels: red where (b) is brighter and blue where it is darker, saturating at $\pm0.5$. (d), (e)~The recovered lights rendered from two other cameras in the scene. (f)~The recovered lights visualized in the scene: icons mark lights and outline their ranges; the inset is the unlit frame, rendered under white ambient light only.}
 \Description{Eight rows of six images of game scenes with ground-truth lighting: the target, the scene rendered with the recovered lights, a heat map of the difference between the two, the same lights rendered from two other camera positions, and the recovered lights visualized as light icons and range outlines with the unlit frame as an inset.}
 \label{fig:gt-gallery}
\end{figure*}

%% file: figures/fig_gallery_ai.tex
\begin{figure*}[p]
 \centering
 \setlength{\tabcolsep}{1pt}
  \begin{tabular}{rcccccc}
  \rowlabel{\includegraphics[width=0.158\textwidth]{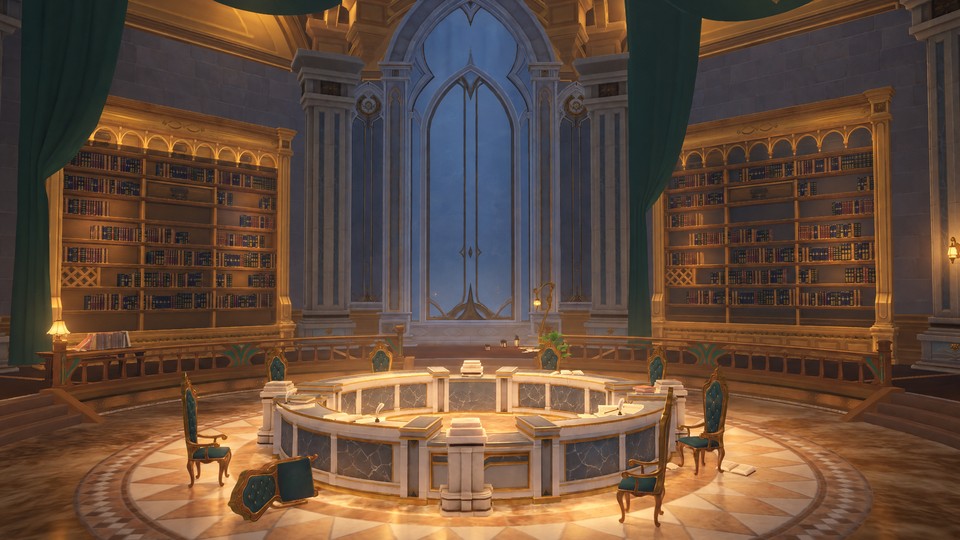}}{\footnotesize Palace 1} &
  \includegraphics[width=0.158\textwidth]{resources/gallery/palace_poi1_ai_target.jpg} &
  \includegraphics[width=0.158\textwidth]{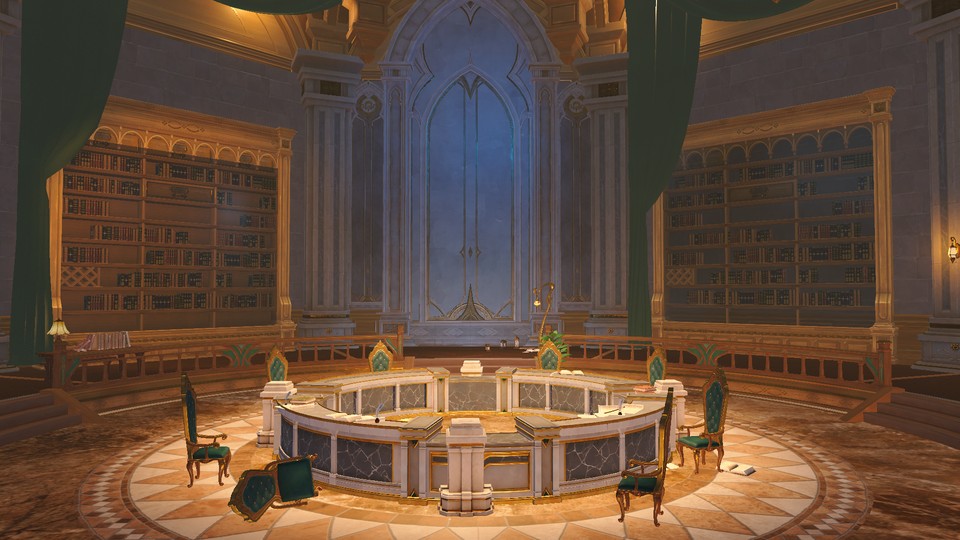} &
  \includegraphics[width=0.158\textwidth]{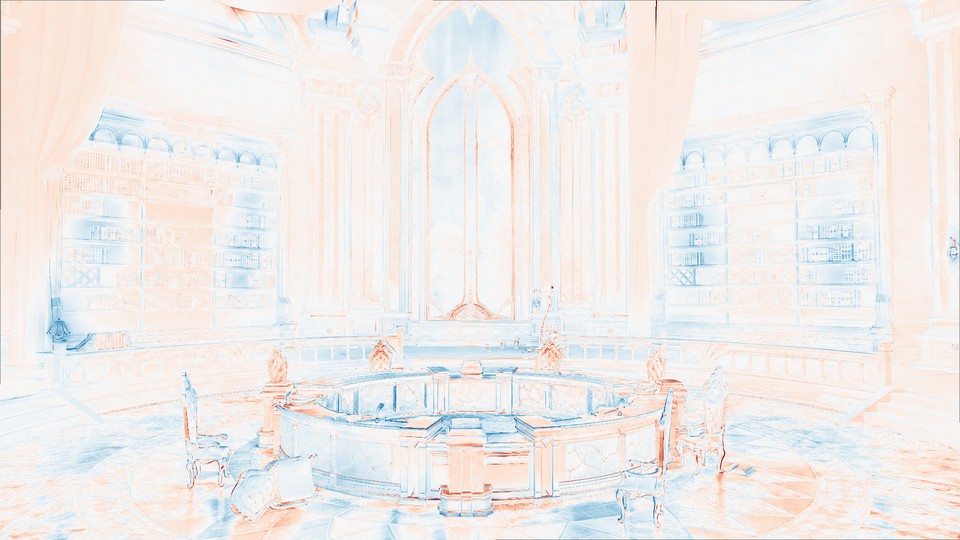} &
  \includegraphics[width=0.158\textwidth]{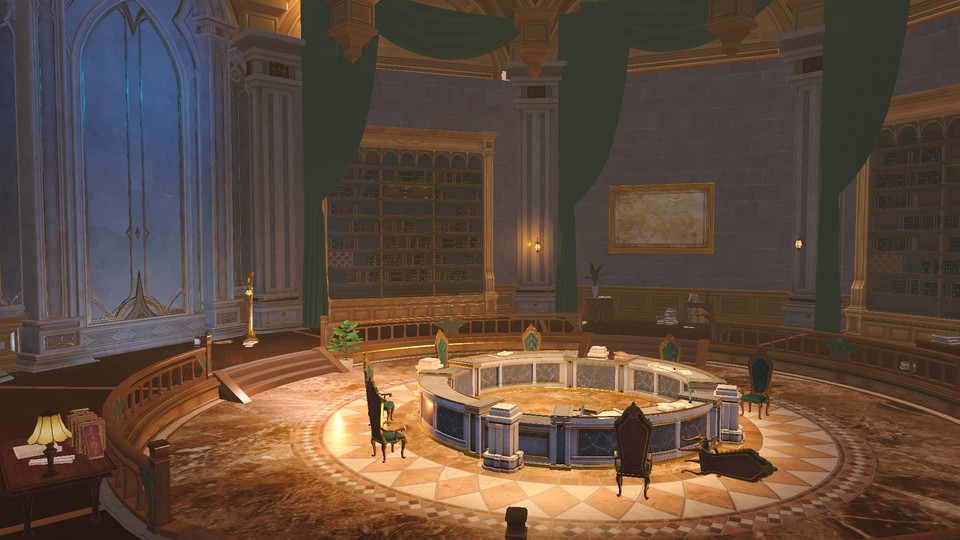} &
  \includegraphics[width=0.158\textwidth]{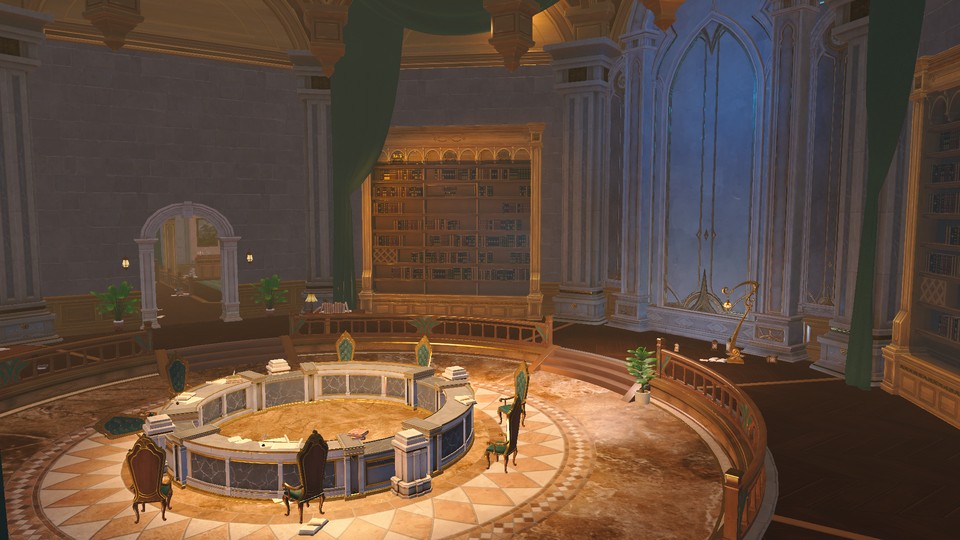} &
  \includegraphics[width=0.158\textwidth]{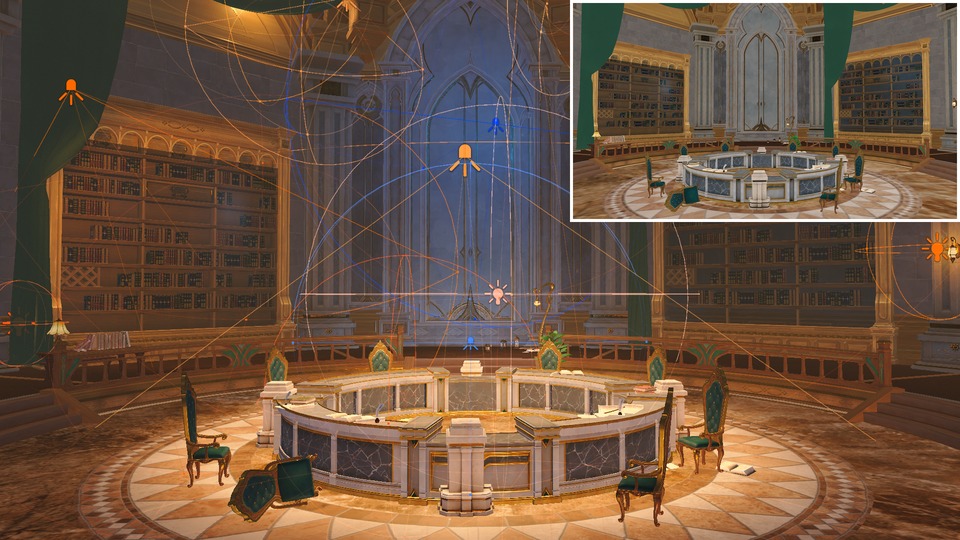}\\
  \rowlabel{\includegraphics[width=0.158\textwidth]{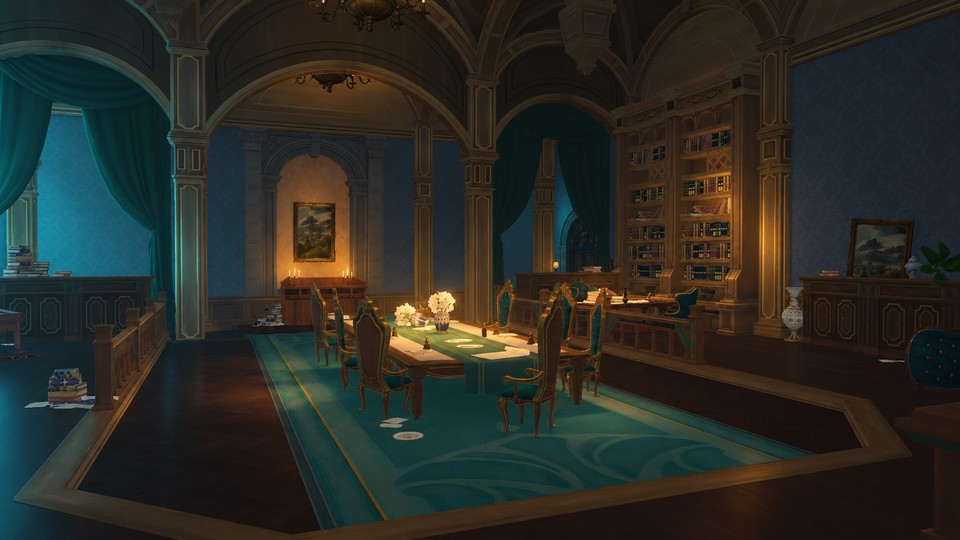}}{\footnotesize Palace 2} &
  \includegraphics[width=0.158\textwidth]{resources/gallery/palace_poi2_ai_target.jpg} &
  \includegraphics[width=0.158\textwidth]{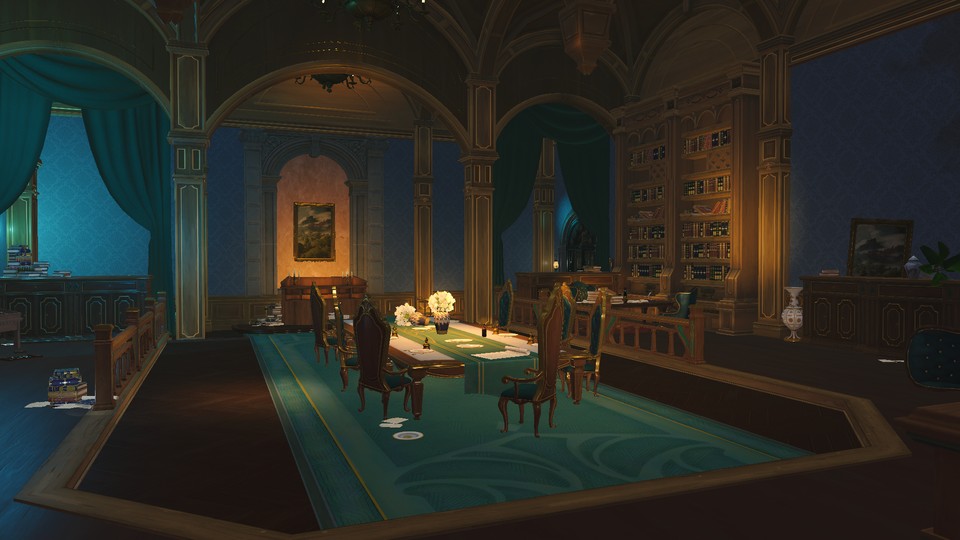} &
  \includegraphics[width=0.158\textwidth]{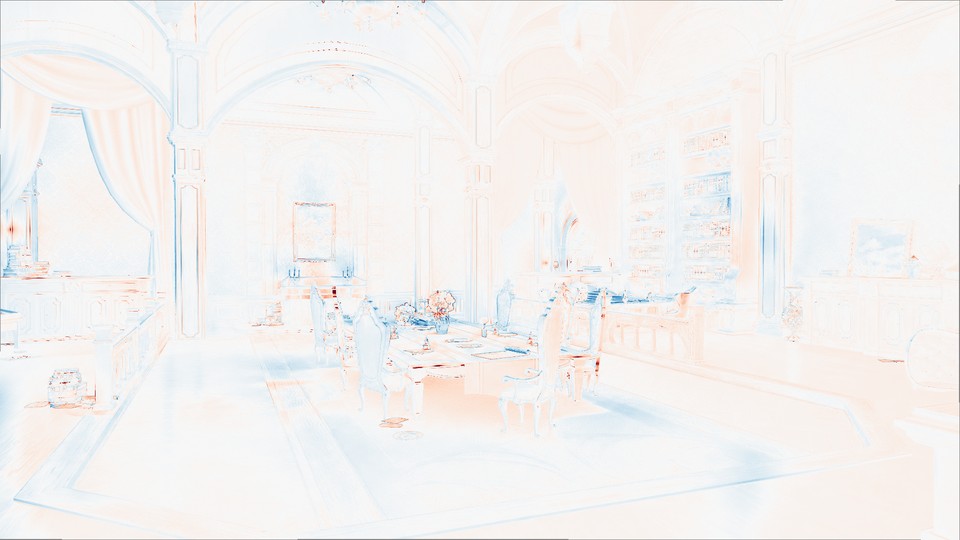} &
  \includegraphics[width=0.158\textwidth]{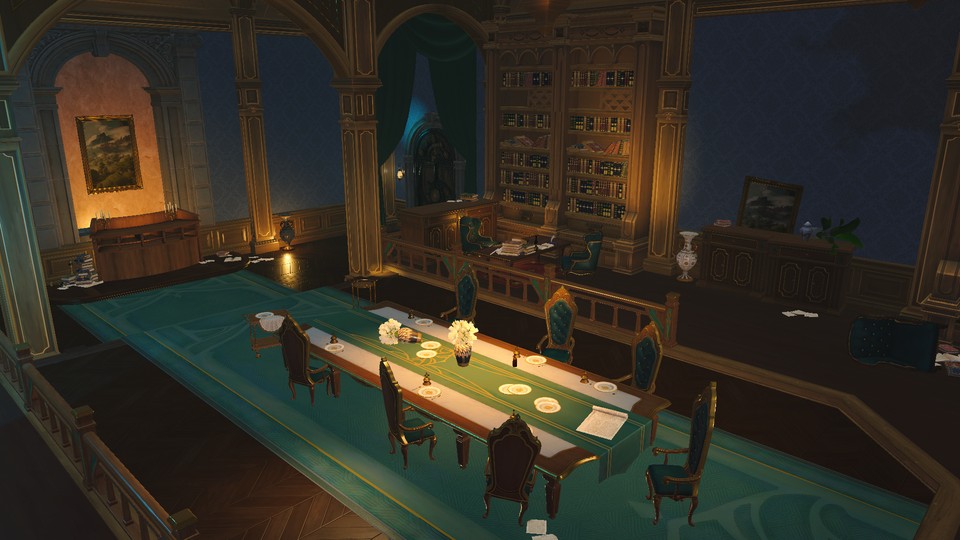} &
  \includegraphics[width=0.158\textwidth]{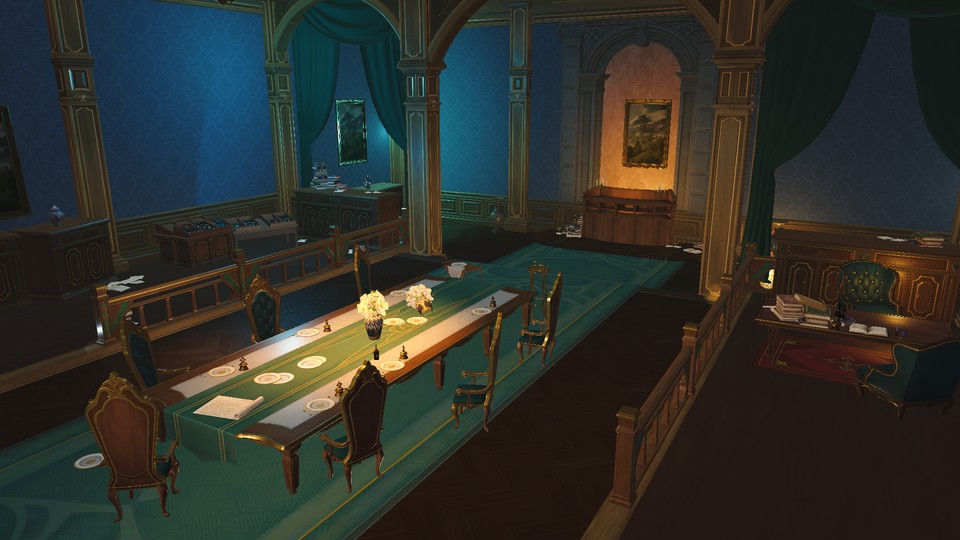} &
  \includegraphics[width=0.158\textwidth]{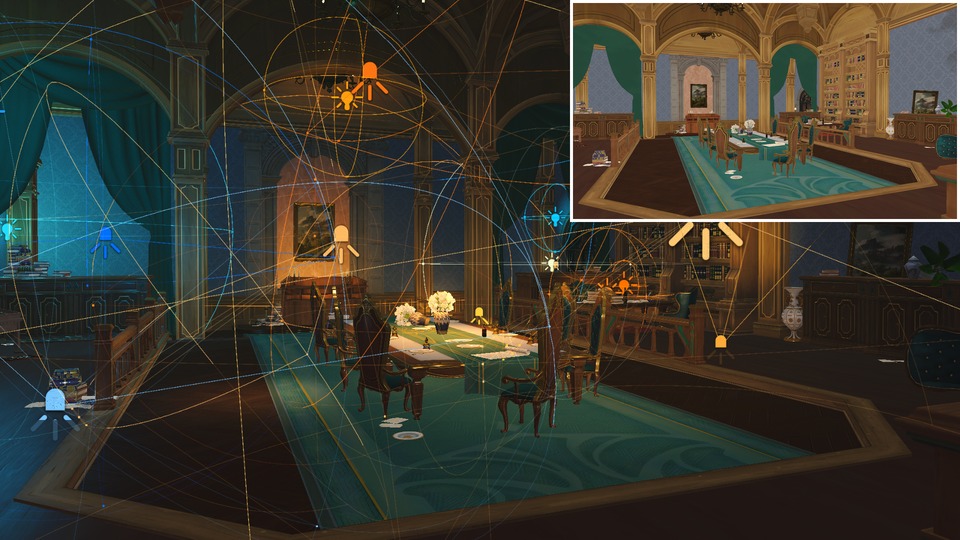}\\
  \rowlabel{\includegraphics[width=0.158\textwidth]{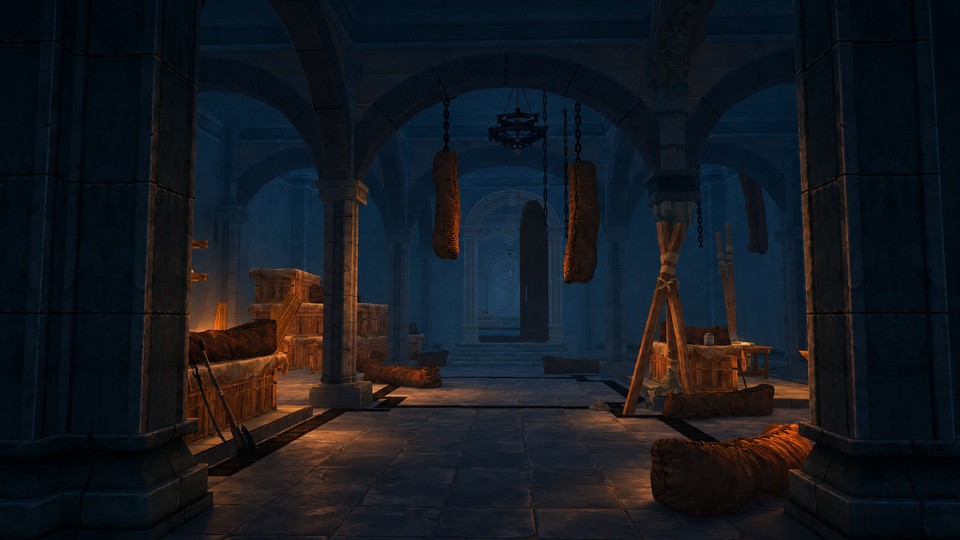}}{\footnotesize Palace 3} &
  \includegraphics[width=0.158\textwidth]{resources/gallery/palace_benchmark_ai_target.jpg} &
  \includegraphics[width=0.158\textwidth]{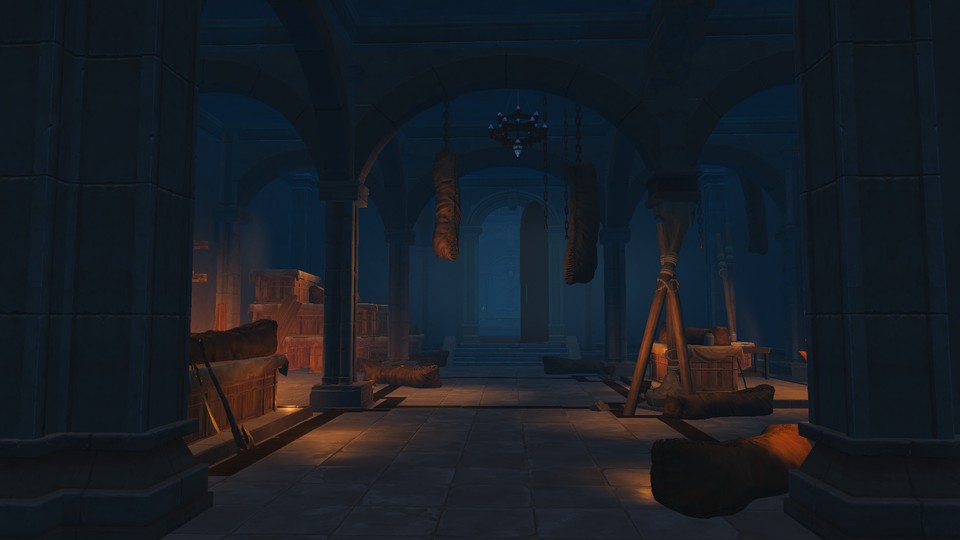} &
  \includegraphics[width=0.158\textwidth]{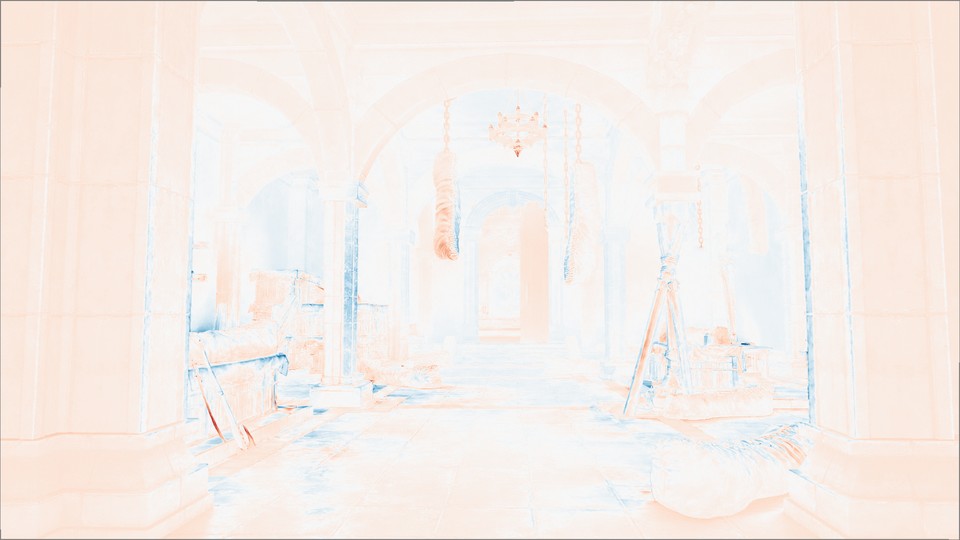} &
  \includegraphics[width=0.158\textwidth]{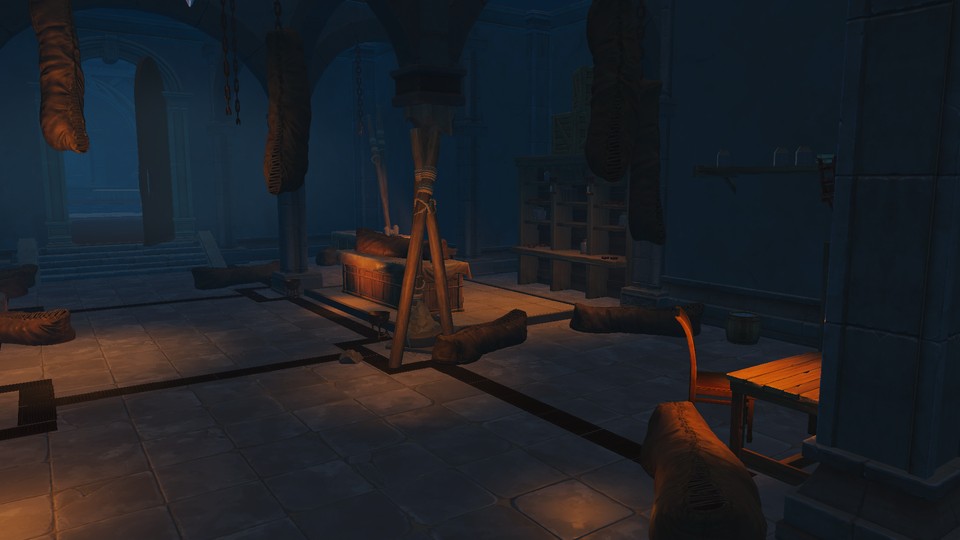} &
  \includegraphics[width=0.158\textwidth]{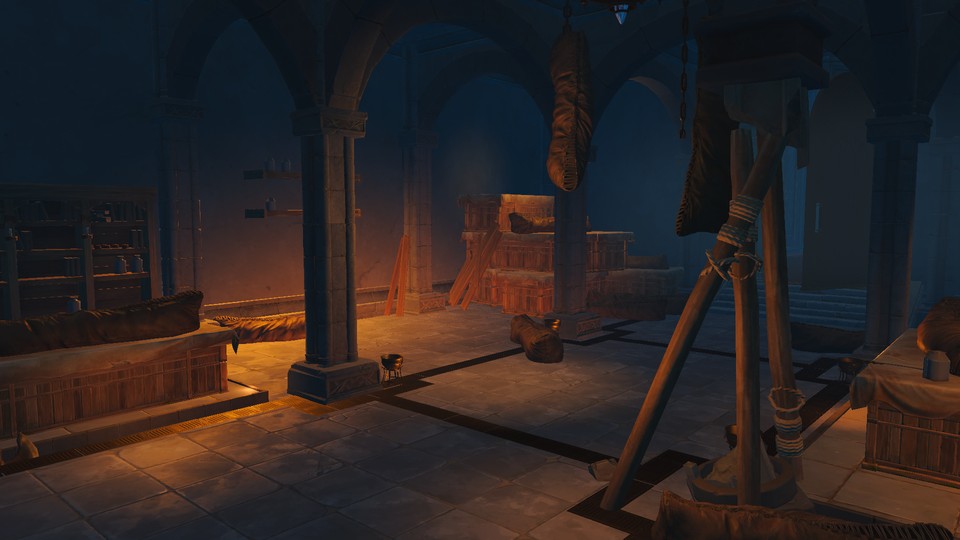} &
  \includegraphics[width=0.158\textwidth]{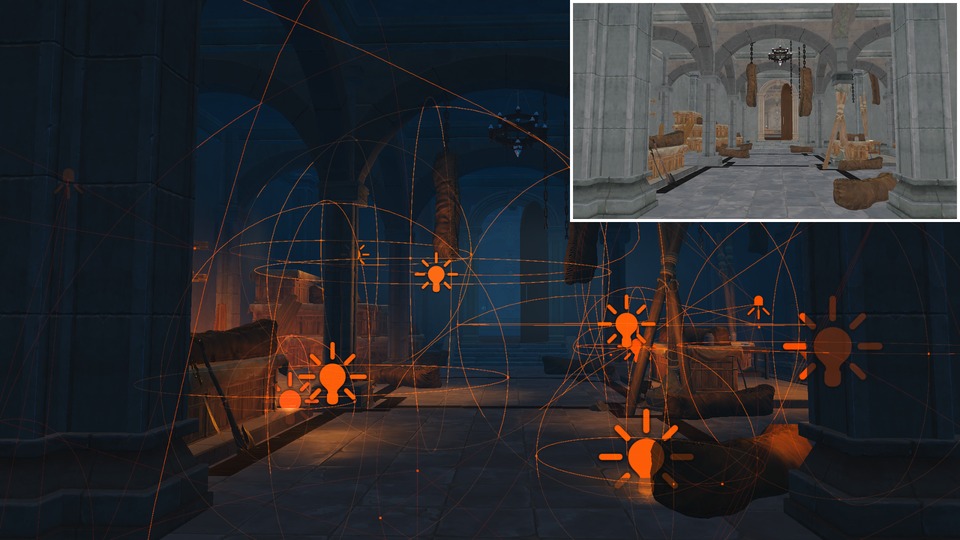}\\
  \rowlabel{\includegraphics[width=0.158\textwidth]{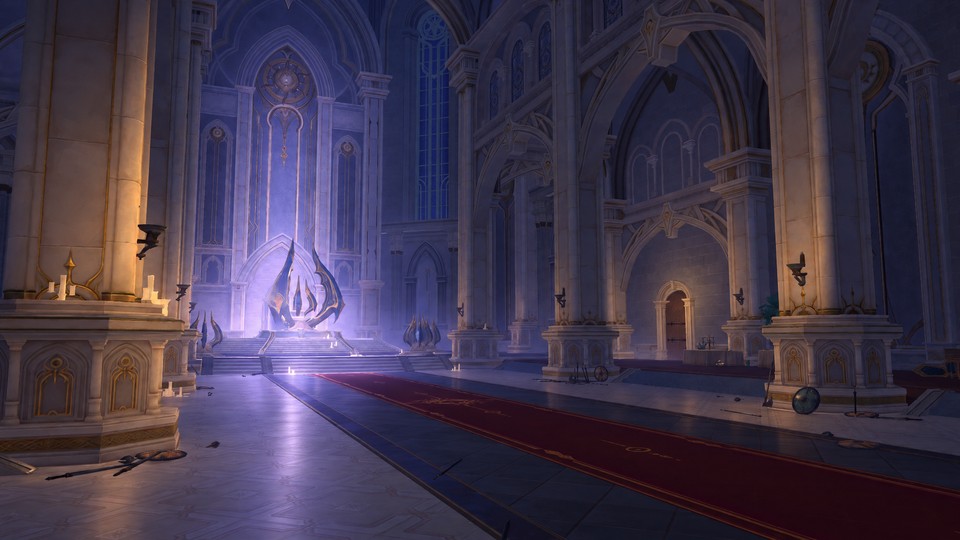}}{\footnotesize Palace 4} &
  \includegraphics[width=0.158\textwidth]{resources/gallery/palace4_ai_target.jpg} &
  \includegraphics[width=0.158\textwidth]{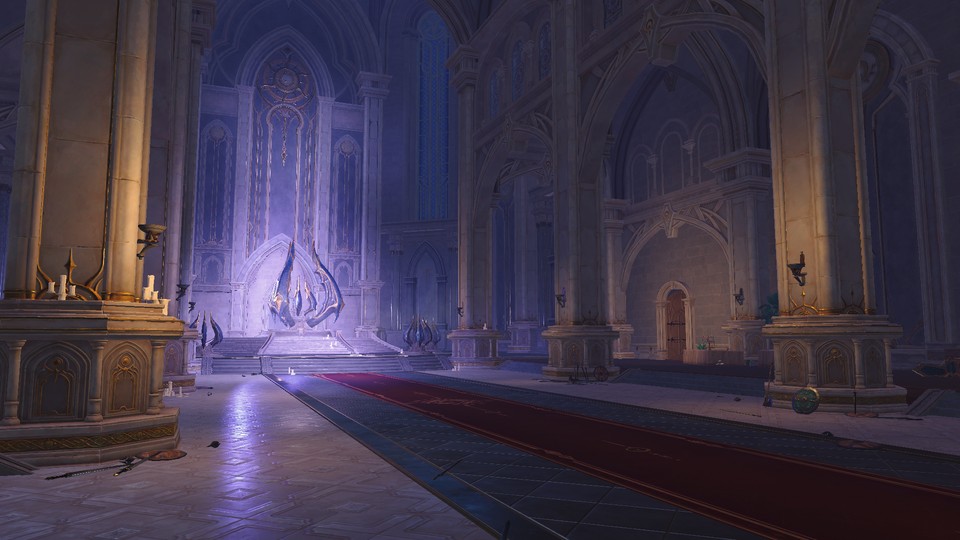} &
  \includegraphics[width=0.158\textwidth]{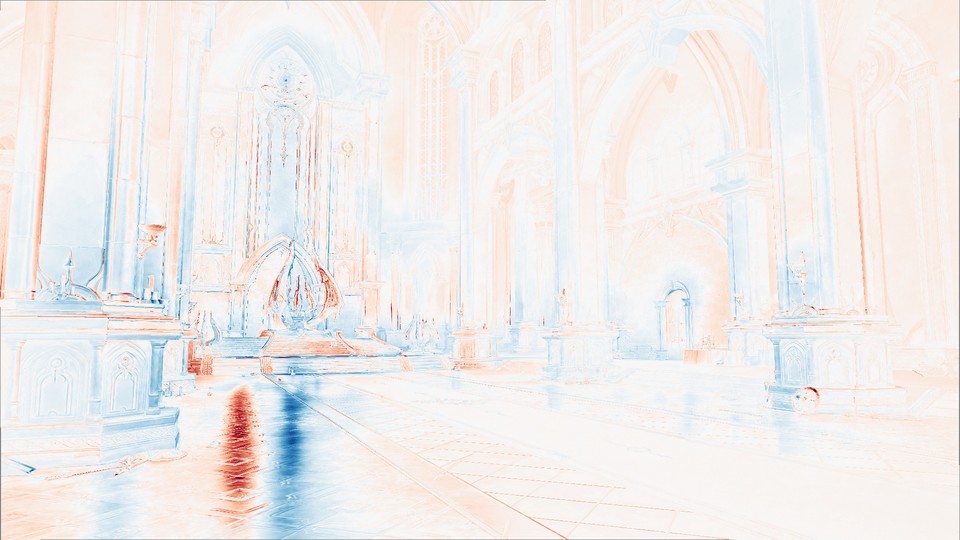} &
  \includegraphics[width=0.158\textwidth]{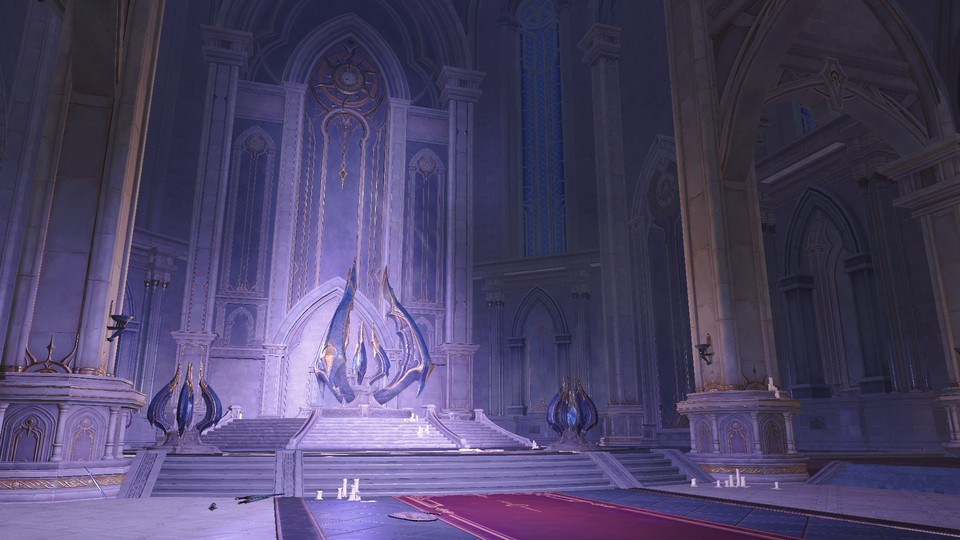} &
  \includegraphics[width=0.158\textwidth]{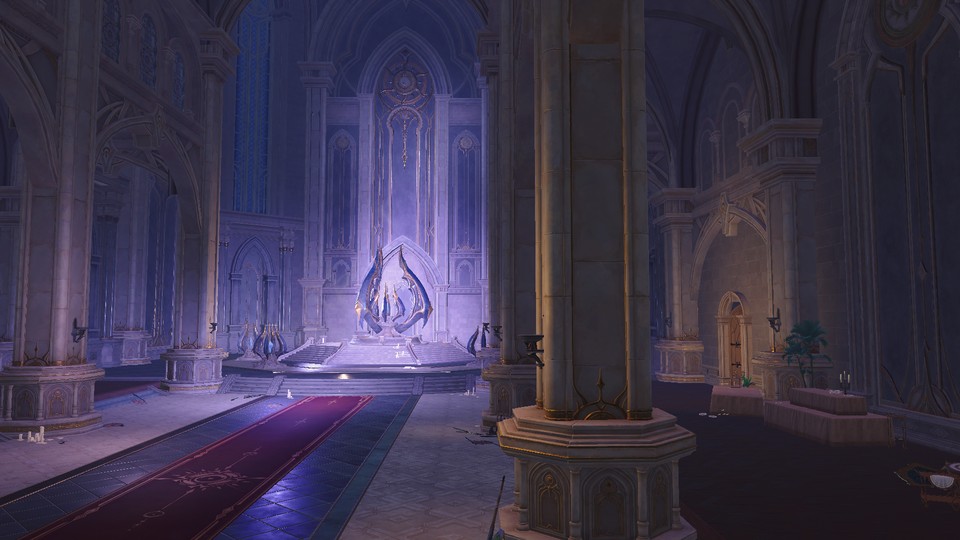} &
  \includegraphics[width=0.158\textwidth]{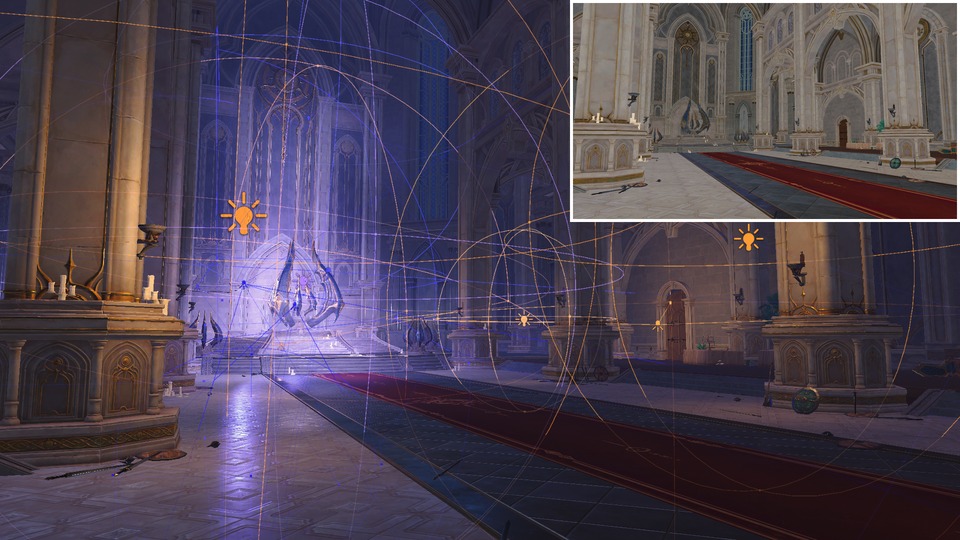}\\
  \rowlabel{\includegraphics[width=0.158\textwidth]{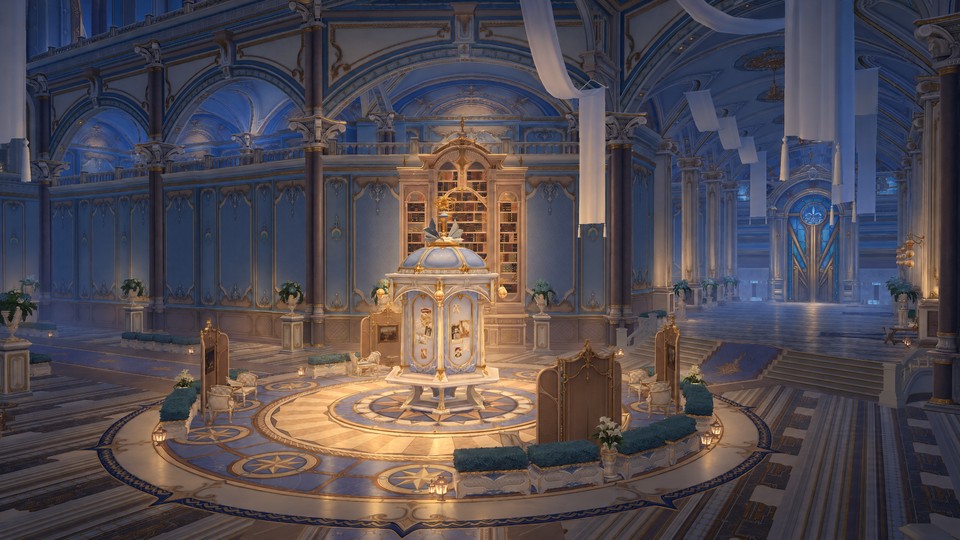}}{\footnotesize Madrigal 1} &
  \includegraphics[width=0.158\textwidth]{resources/gallery/madrigal_poi1_ai_target.jpg} &
  \includegraphics[width=0.158\textwidth]{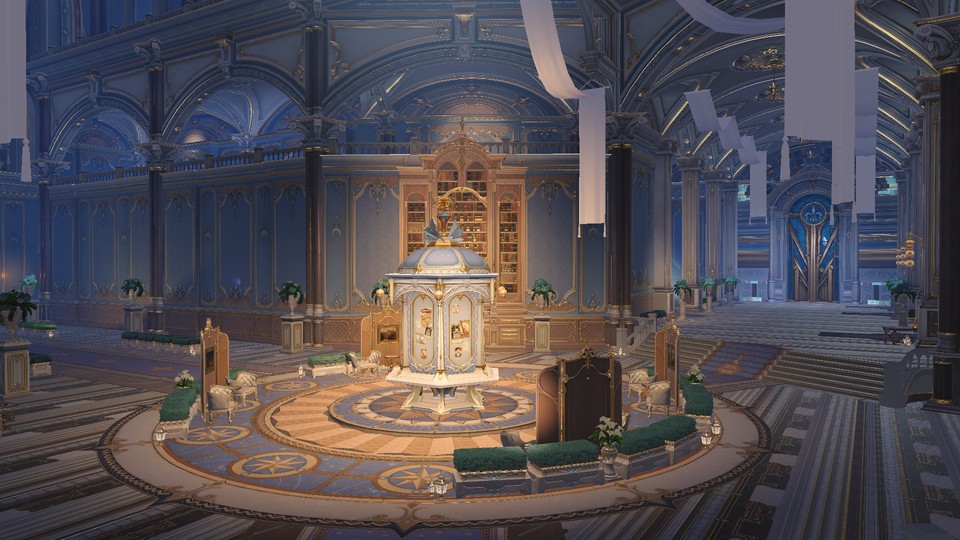} &
  \includegraphics[width=0.158\textwidth]{resources/gallery/madrigal_poi1_ai_diff.jpg} &
  \includegraphics[width=0.158\textwidth]{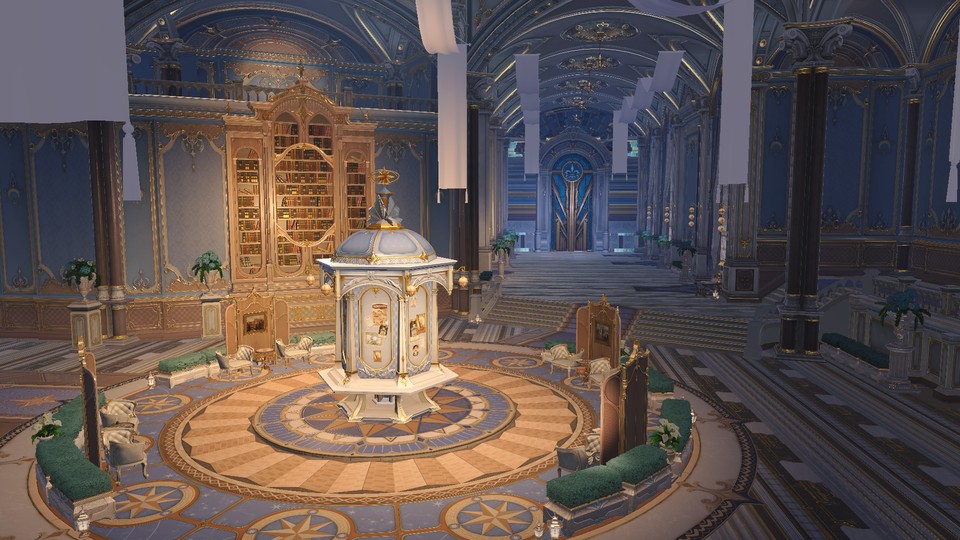} &
  \includegraphics[width=0.158\textwidth]{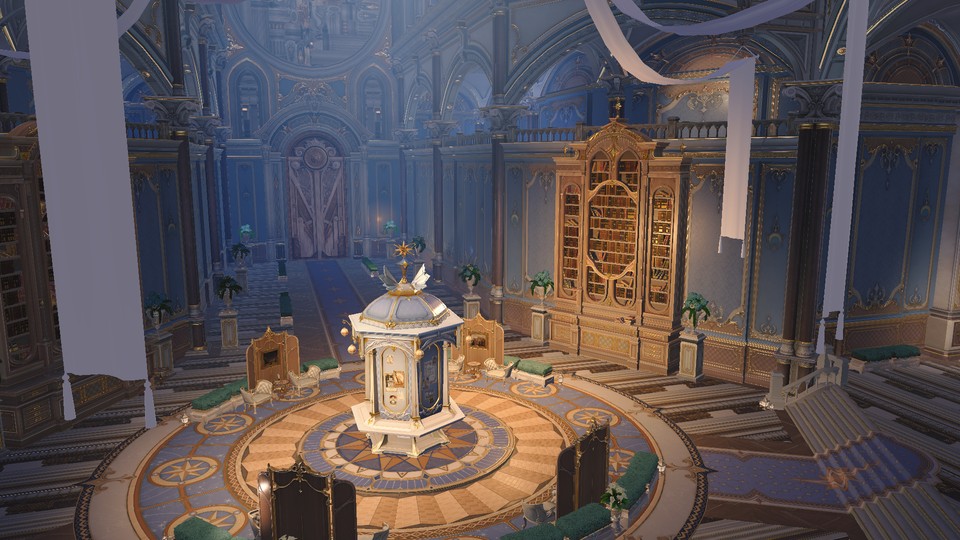} &
  \includegraphics[width=0.158\textwidth]{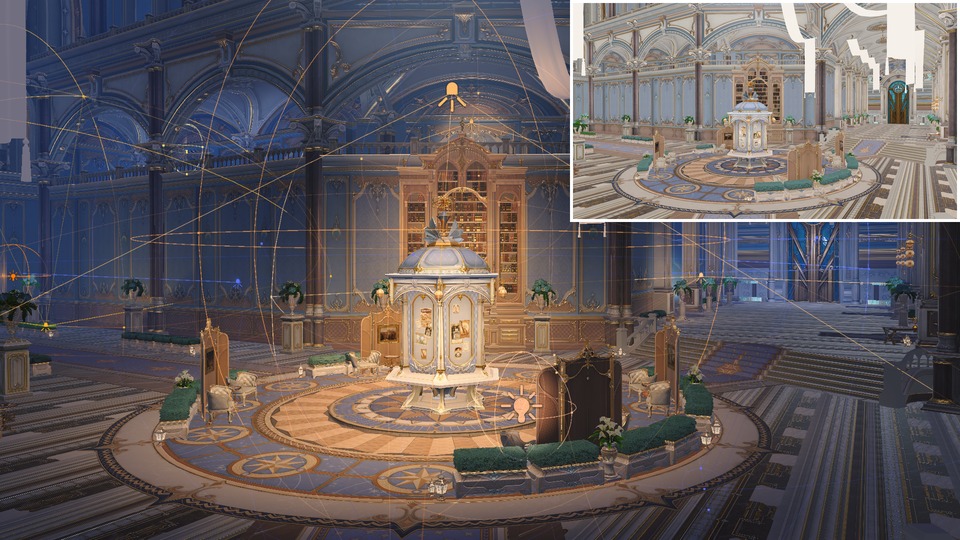}\\
  \rowlabel{\includegraphics[width=0.158\textwidth]{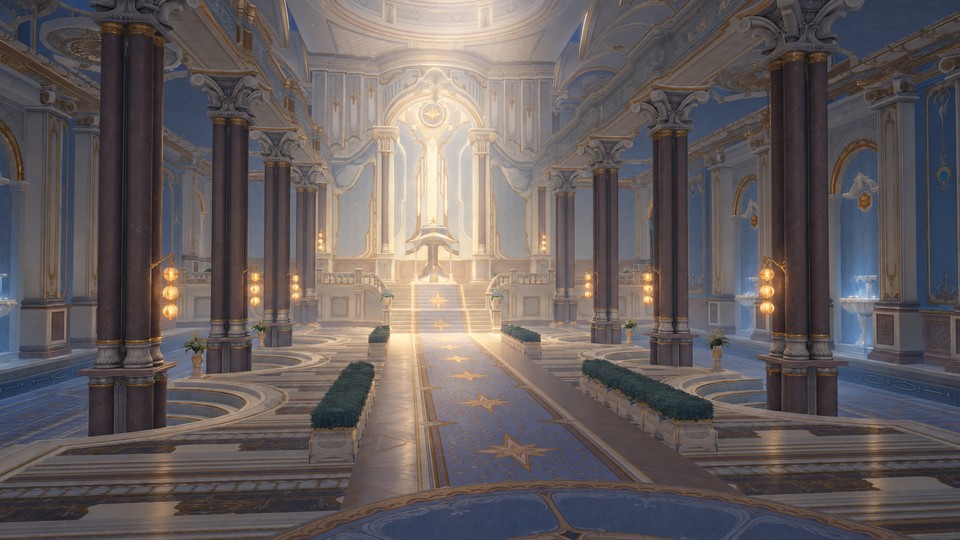}}{\footnotesize Madrigal 2} &
  \includegraphics[width=0.158\textwidth]{resources/gallery/madrigal_poi2_ai_target.jpg} &
  \includegraphics[width=0.158\textwidth]{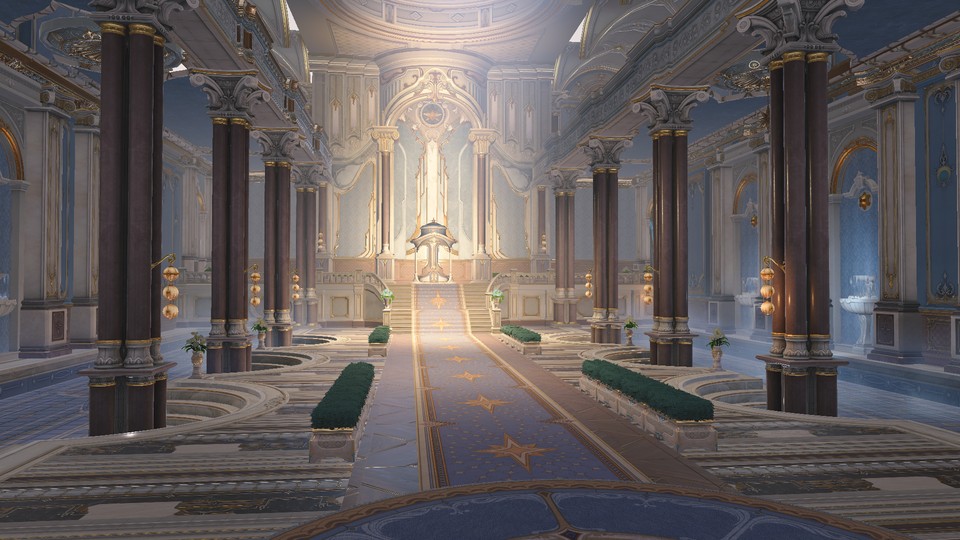} &
  \includegraphics[width=0.158\textwidth]{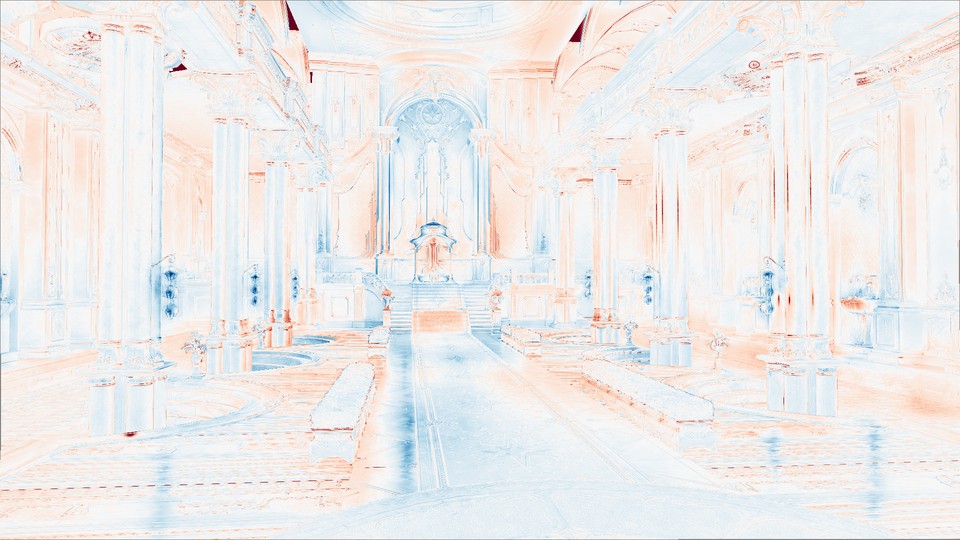} &
  \includegraphics[width=0.158\textwidth]{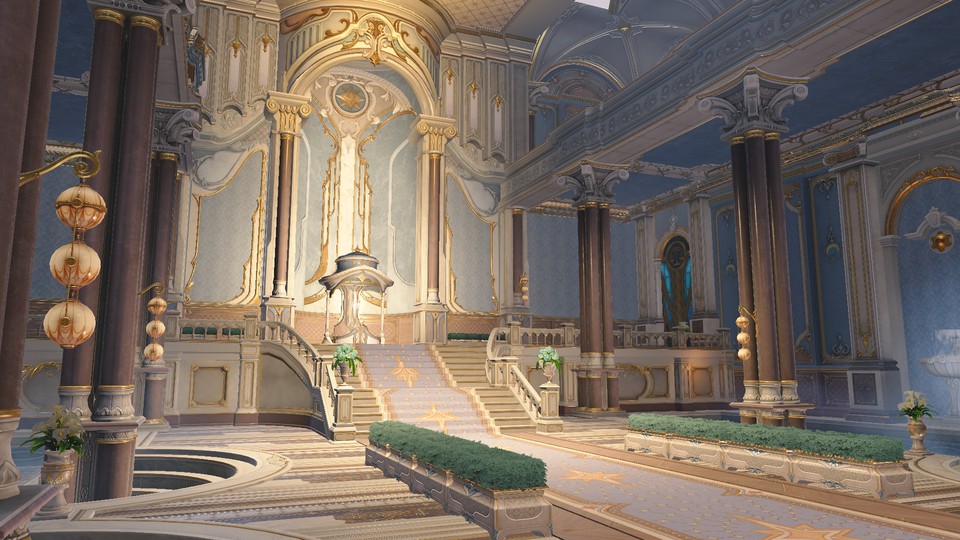} &
  \includegraphics[width=0.158\textwidth]{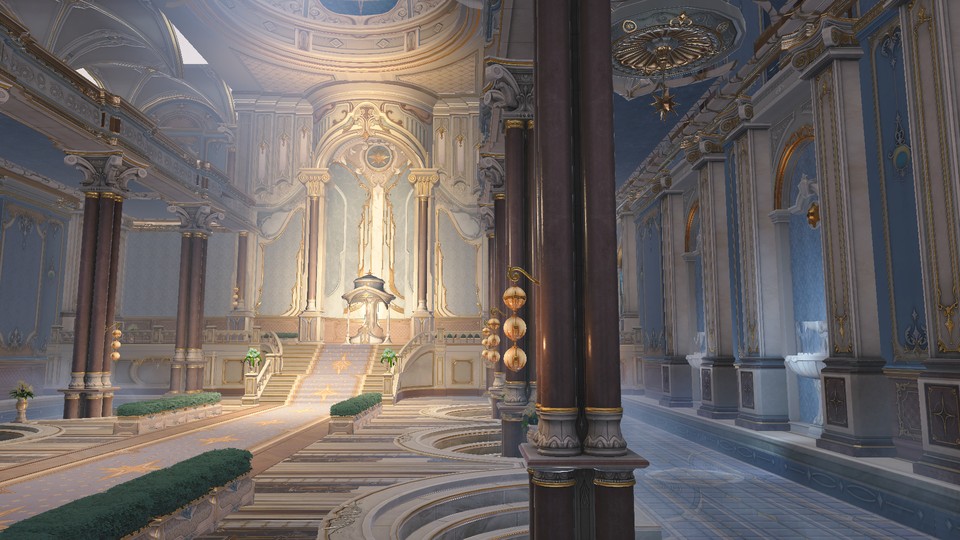} &
  \includegraphics[width=0.158\textwidth]{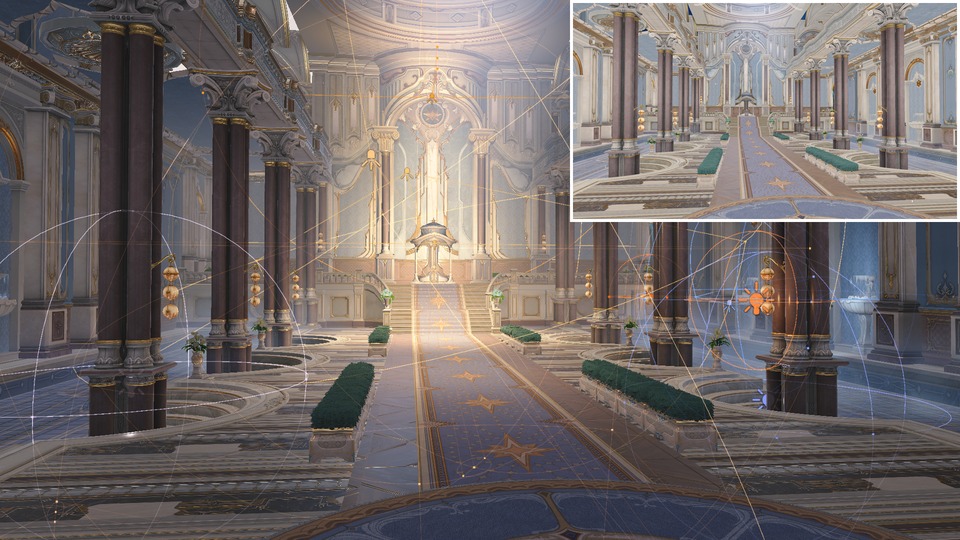}\\
  \rowlabel{\includegraphics[width=0.158\textwidth]{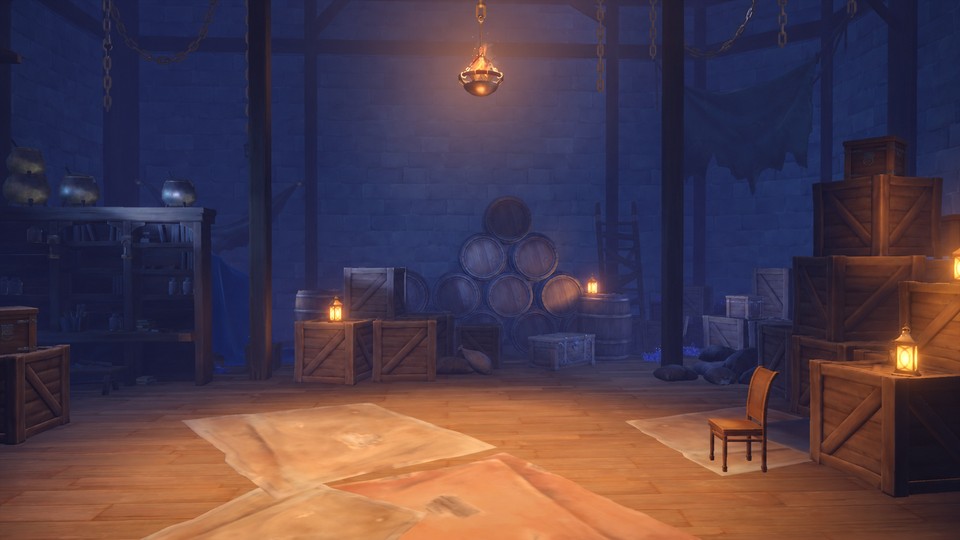}}{\footnotesize Storeroom} &
  \includegraphics[width=0.158\textwidth]{resources/gallery/storeroom_ai_target.jpg} &
  \includegraphics[width=0.158\textwidth]{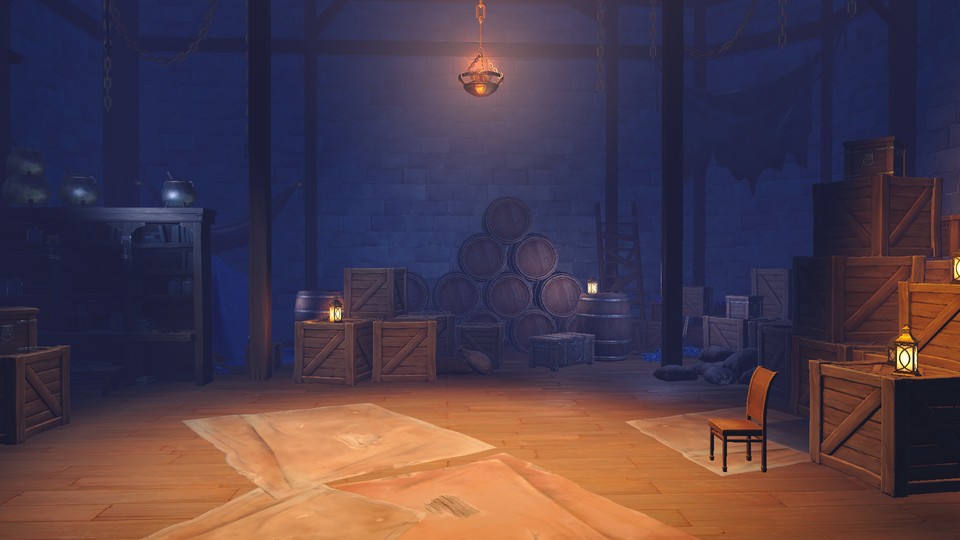} &
  \includegraphics[width=0.158\textwidth]{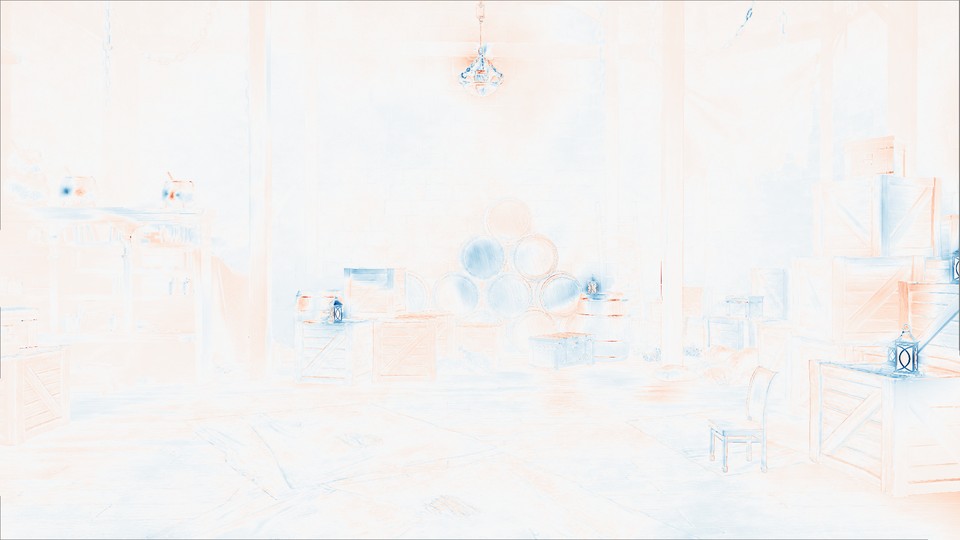} &
  \includegraphics[width=0.158\textwidth]{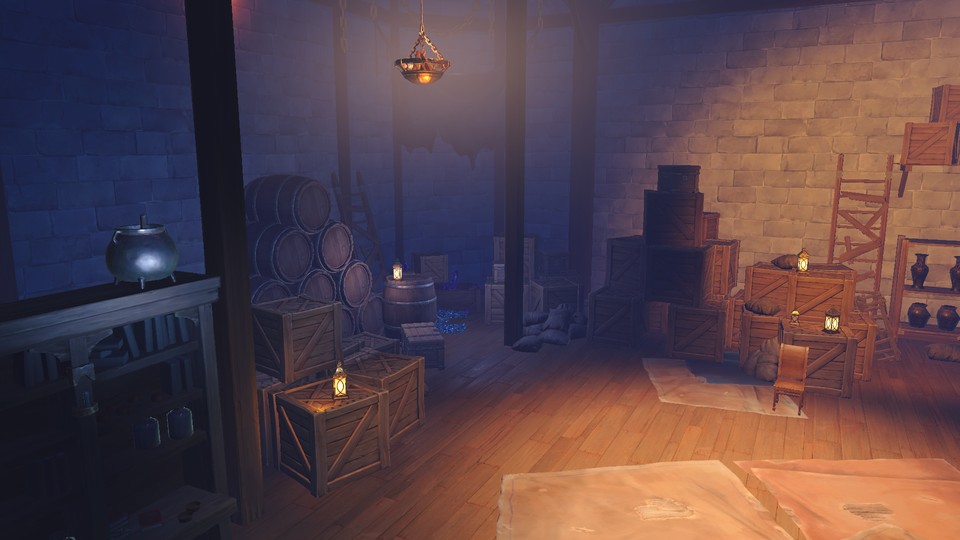} &
  \includegraphics[width=0.158\textwidth]{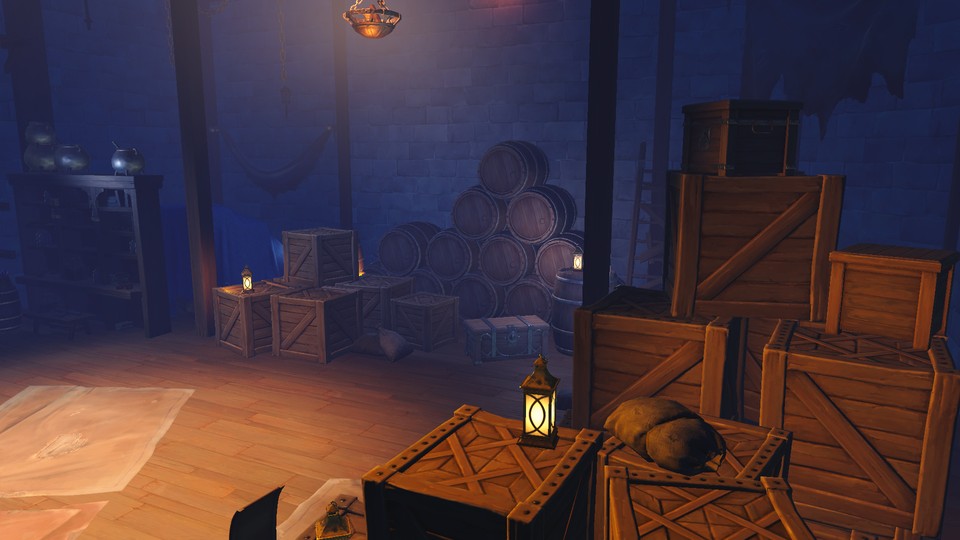} &
  \includegraphics[width=0.158\textwidth]{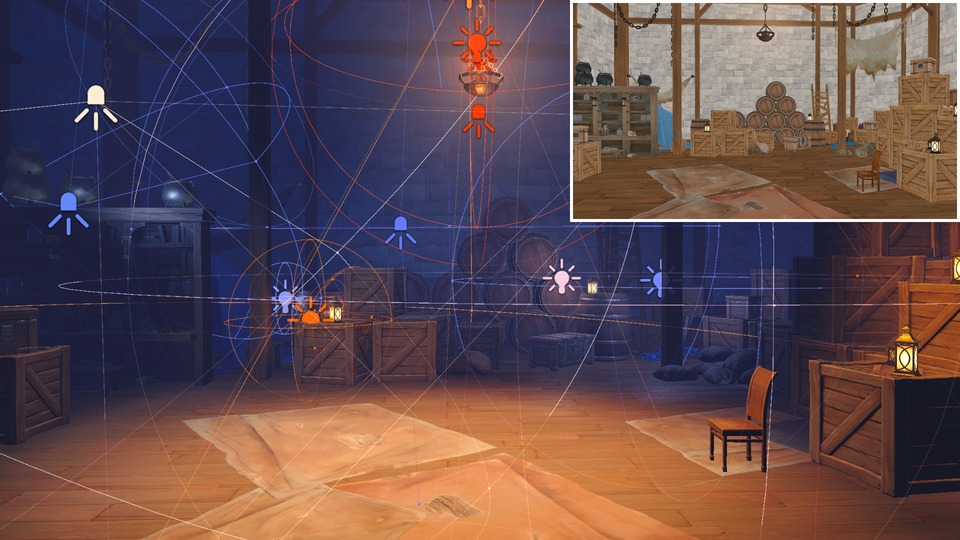}\\
  \rowlabel{\includegraphics[width=0.158\textwidth]{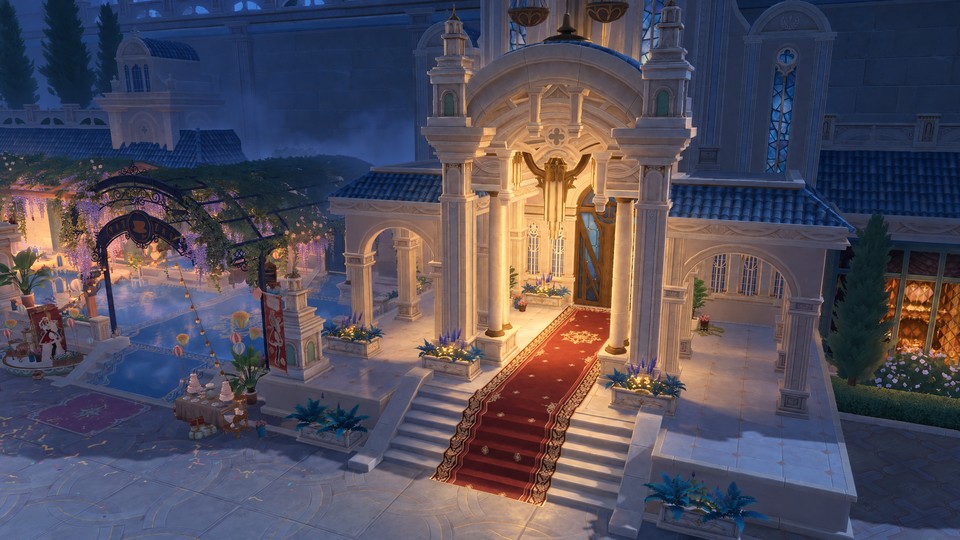}}{\footnotesize Courtyard} &
  \includegraphics[width=0.158\textwidth]{resources/gallery/courtyard_ai_target.jpg} &
  \includegraphics[width=0.158\textwidth]{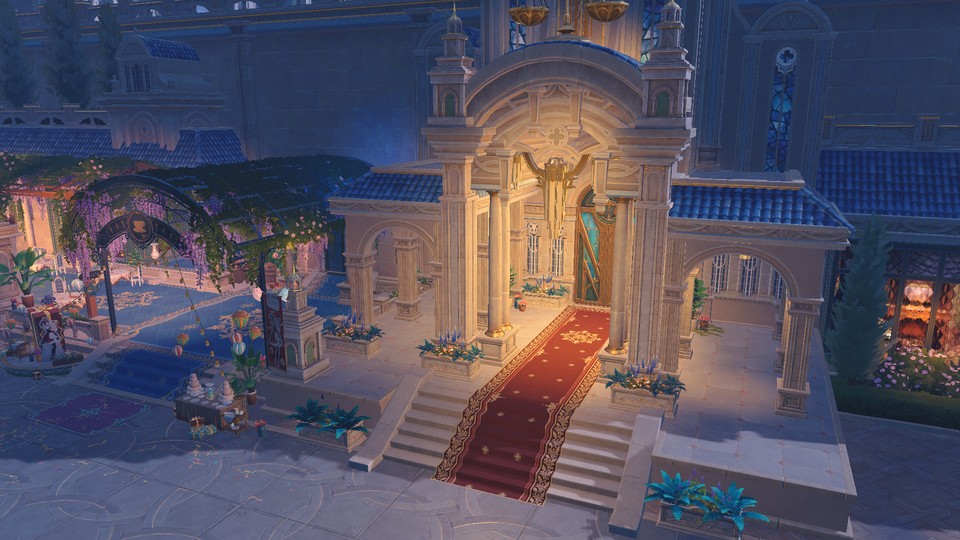} &
  \includegraphics[width=0.158\textwidth]{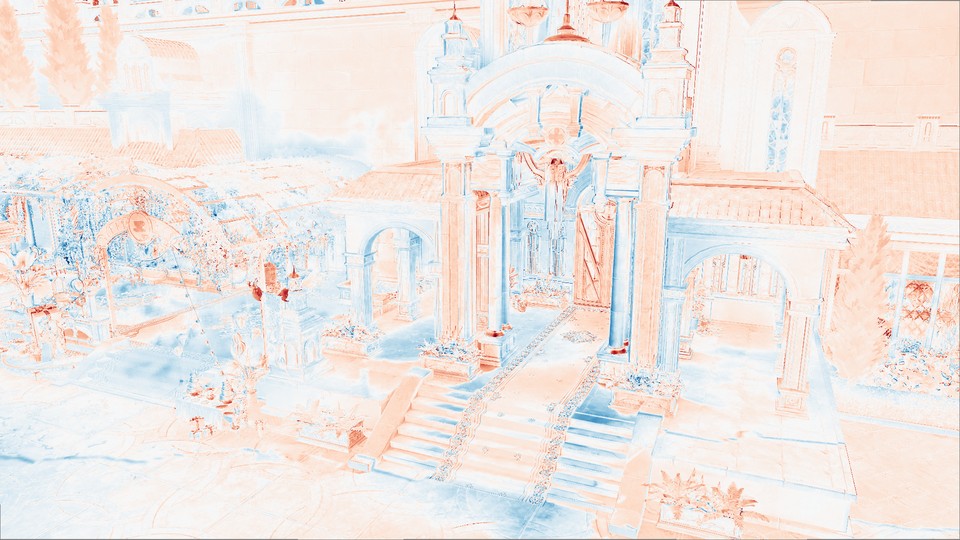} &
  \includegraphics[width=0.158\textwidth]{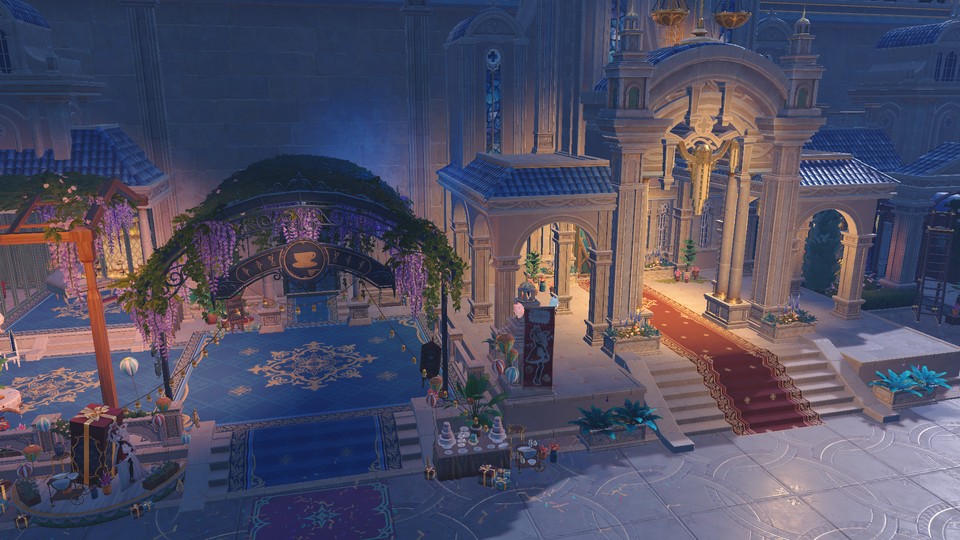} &
  \includegraphics[width=0.158\textwidth]{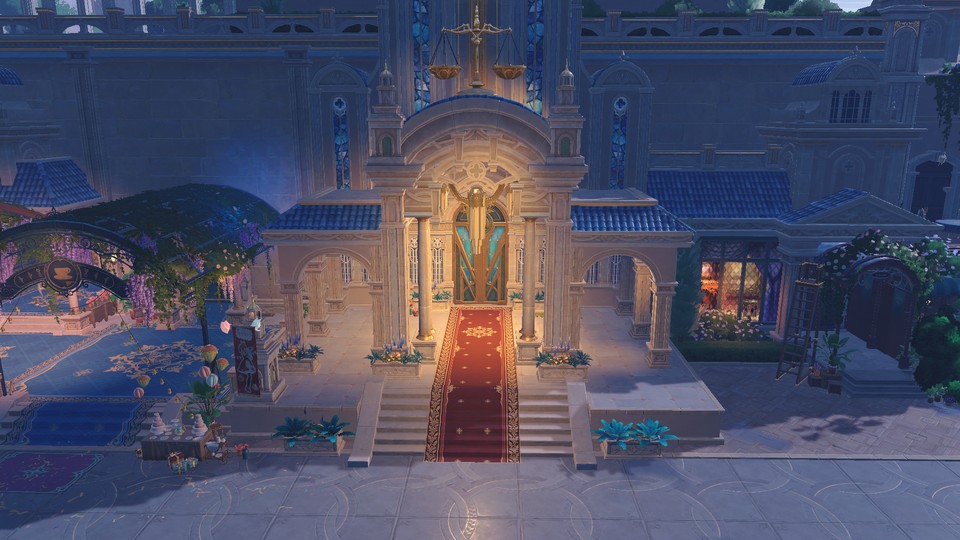} &
  \includegraphics[width=0.158\textwidth]{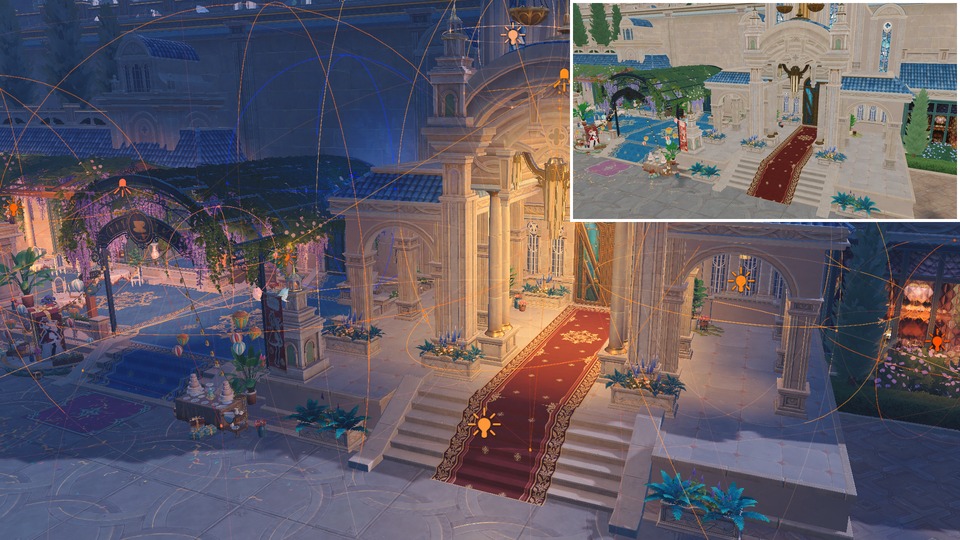}\\
  \multicolumn{7}{@{}l}{\footnotesize\textit{A second generated target, in another style}}\\
  \rowlabel{\includegraphics[width=0.158\textwidth]{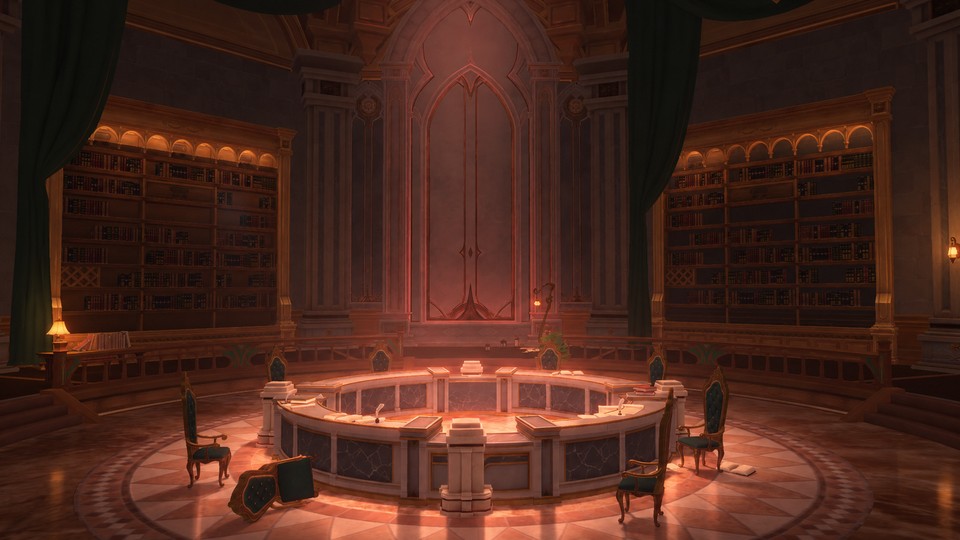}}{\footnotesize Palace 1} &
  \includegraphics[width=0.158\textwidth]{resources/gallery/palace_poi1_crimson_rose_target.jpg} &
  \includegraphics[width=0.158\textwidth]{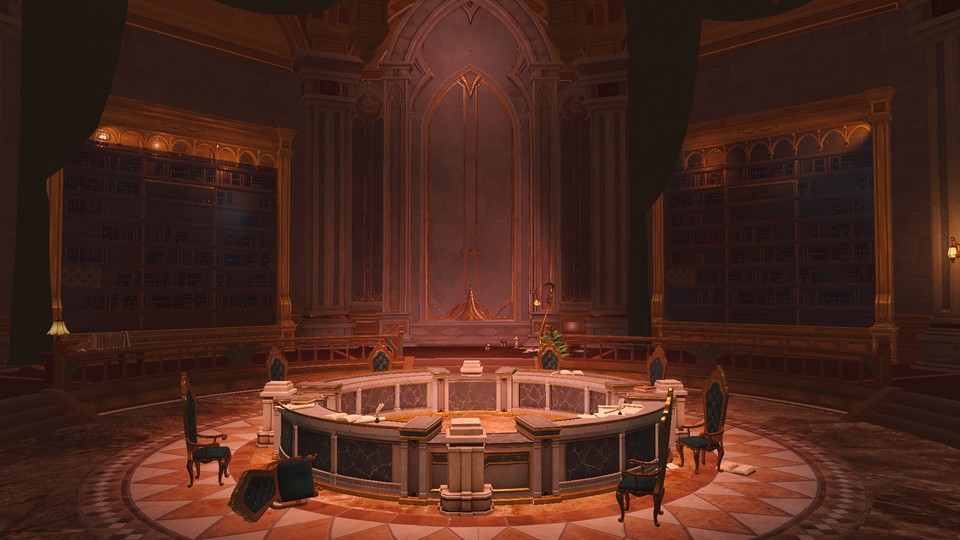} &
  \includegraphics[width=0.158\textwidth]{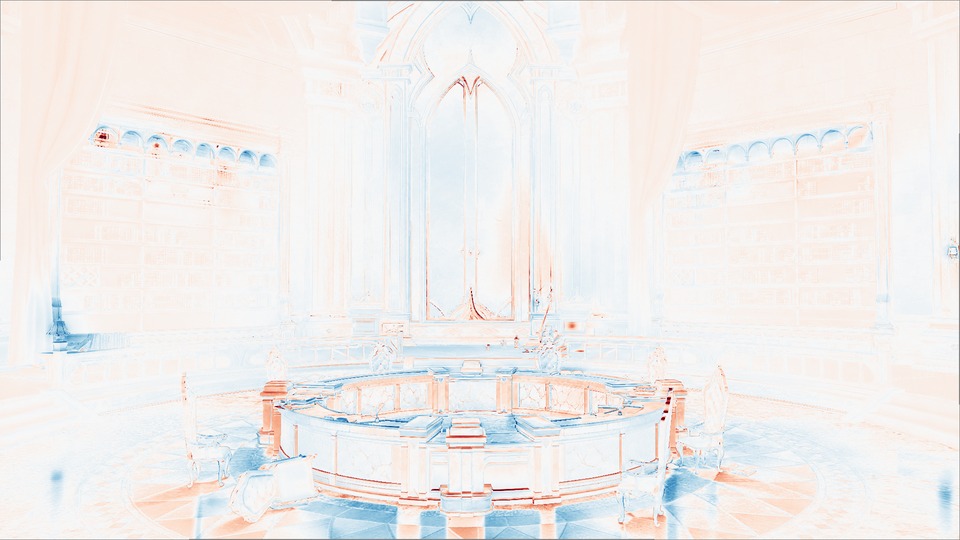} &
  \includegraphics[width=0.158\textwidth]{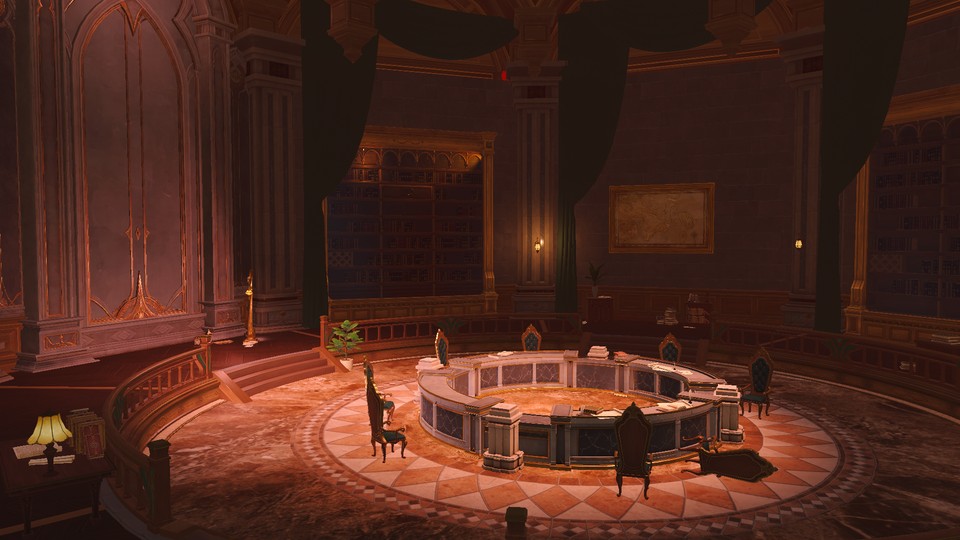} &
  \includegraphics[width=0.158\textwidth]{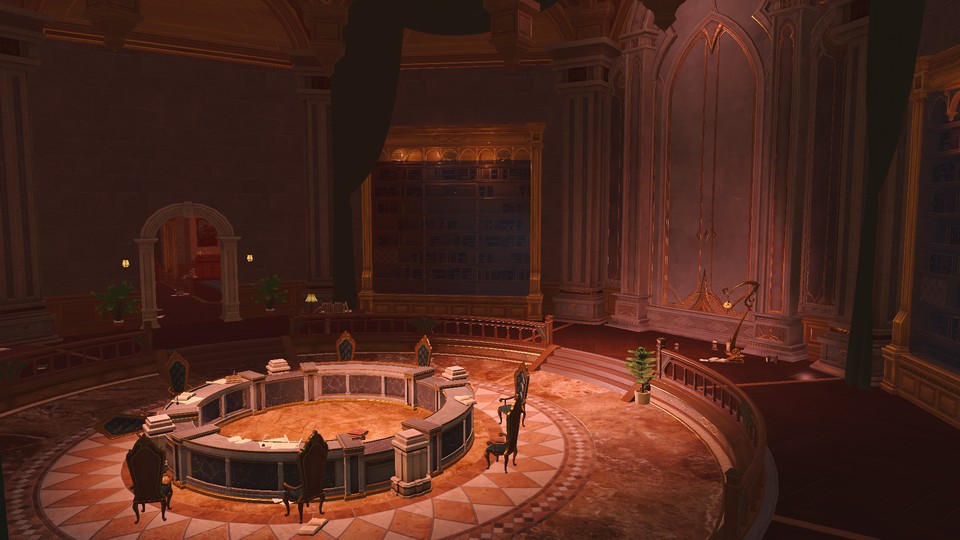} &
  \includegraphics[width=0.158\textwidth]{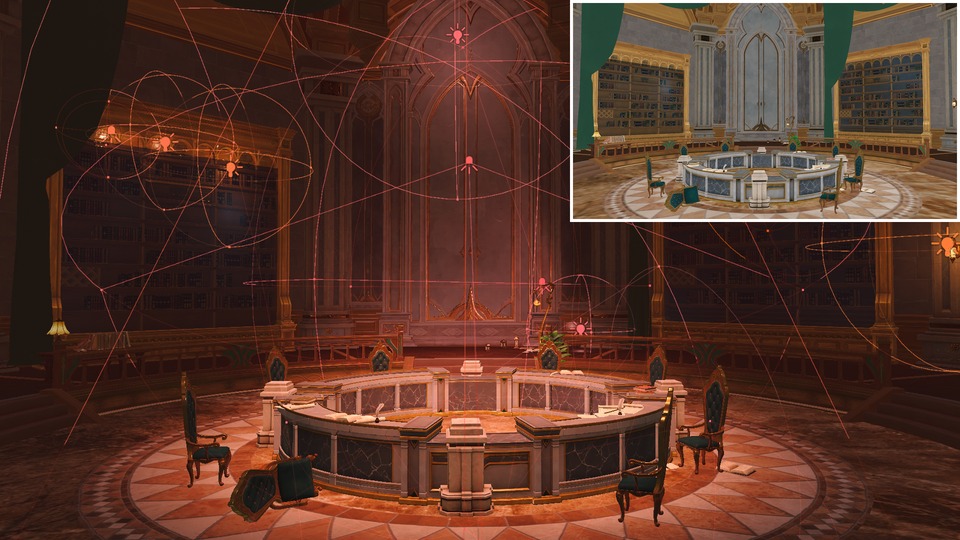}\\
  \rowlabel{\includegraphics[width=0.158\textwidth]{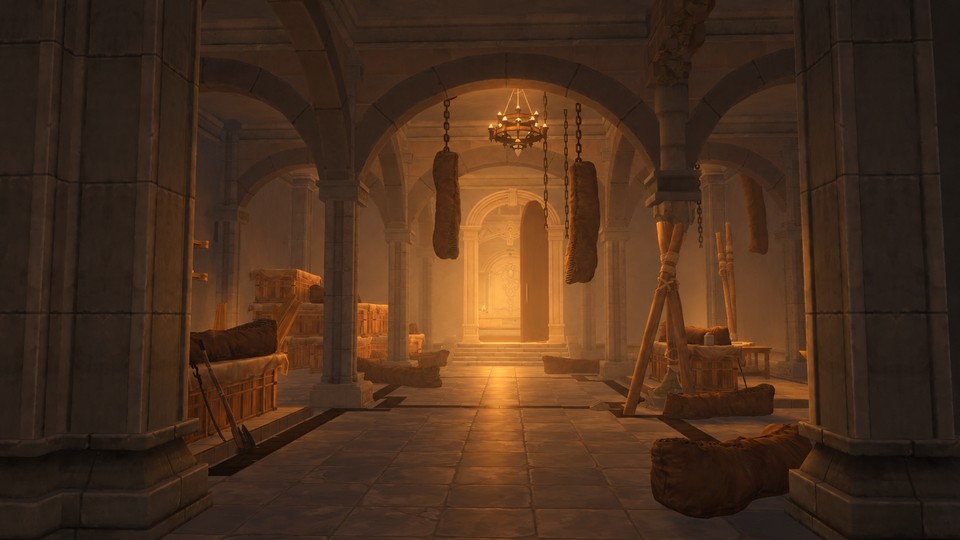}}{\footnotesize Palace 3} &
  \includegraphics[width=0.158\textwidth]{resources/gallery/palace_benchmark_amber_haze_target.jpg} &
  \includegraphics[width=0.158\textwidth]{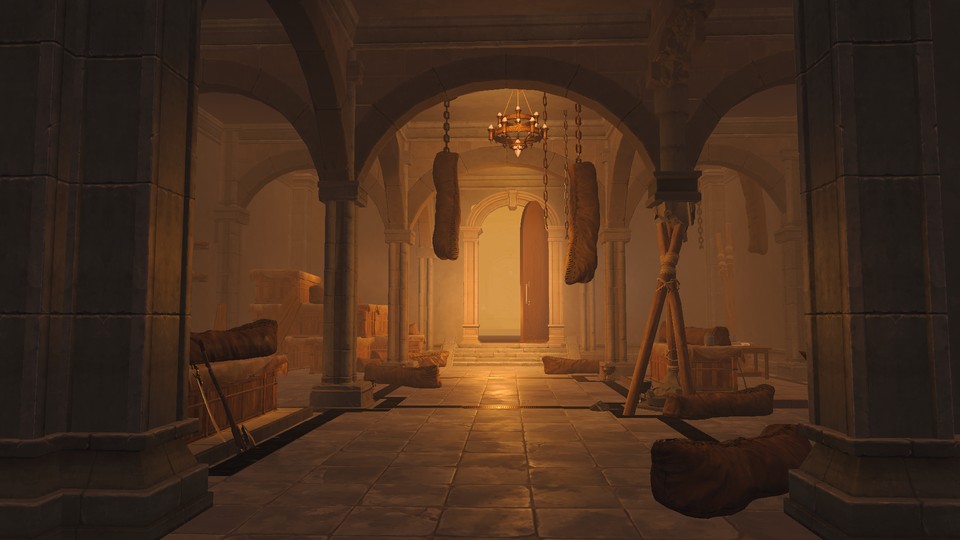} &
  \includegraphics[width=0.158\textwidth]{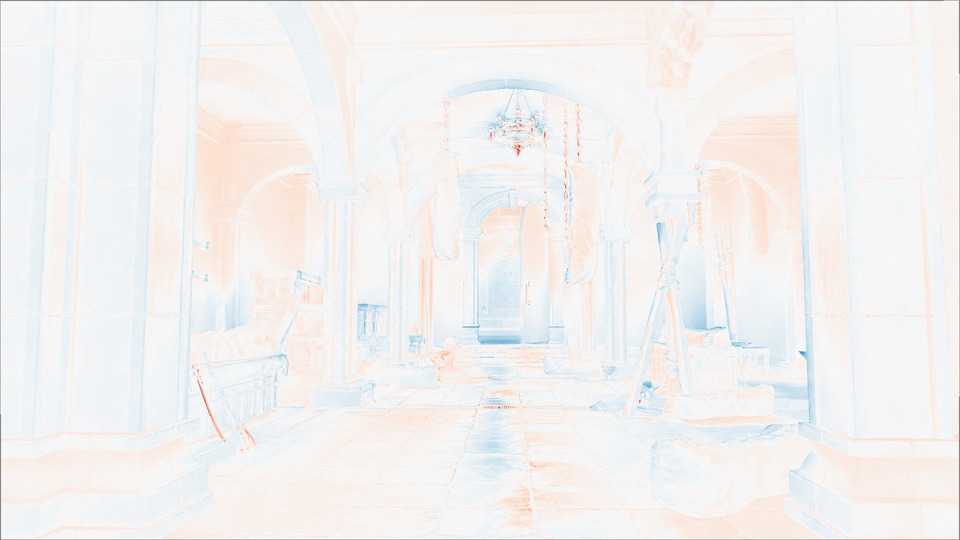} &
  \includegraphics[width=0.158\textwidth]{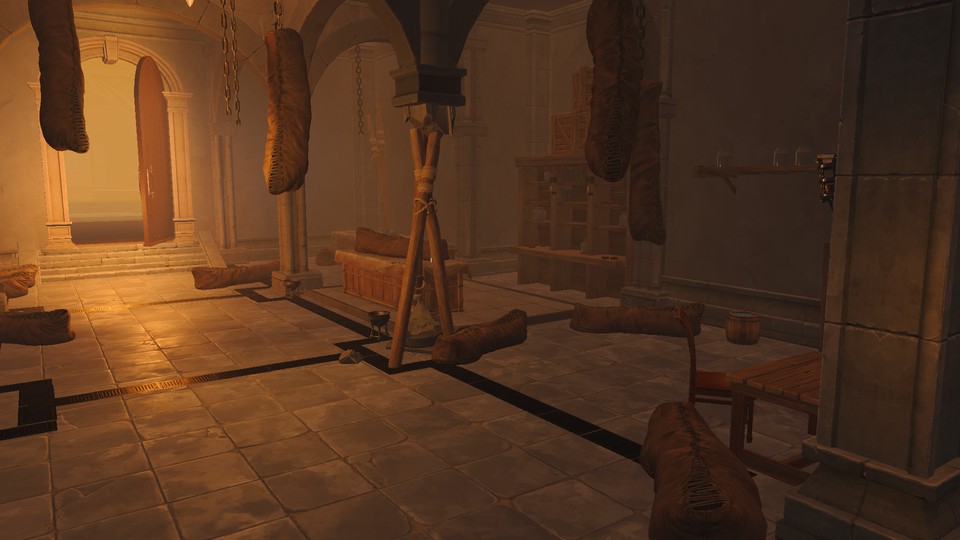} &
  \includegraphics[width=0.158\textwidth]{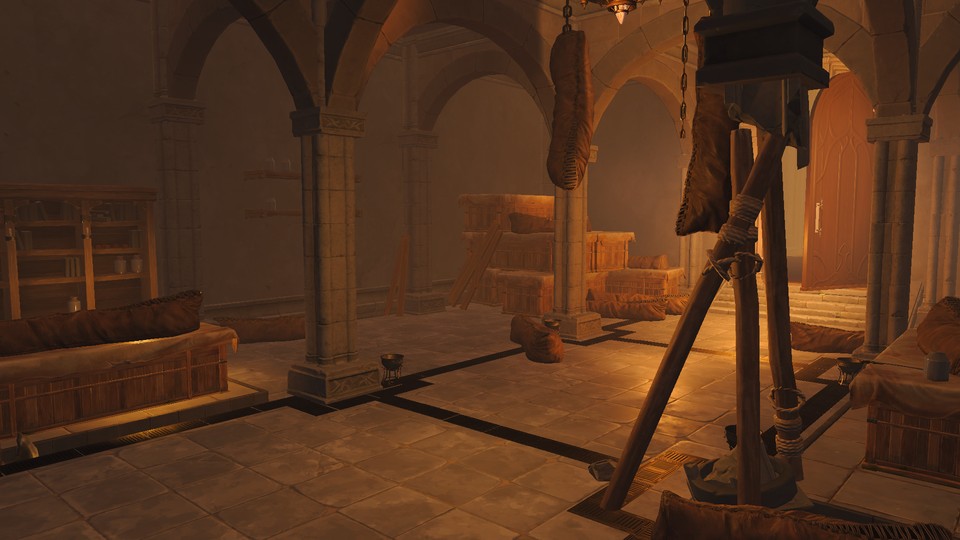} &
  \includegraphics[width=0.158\textwidth]{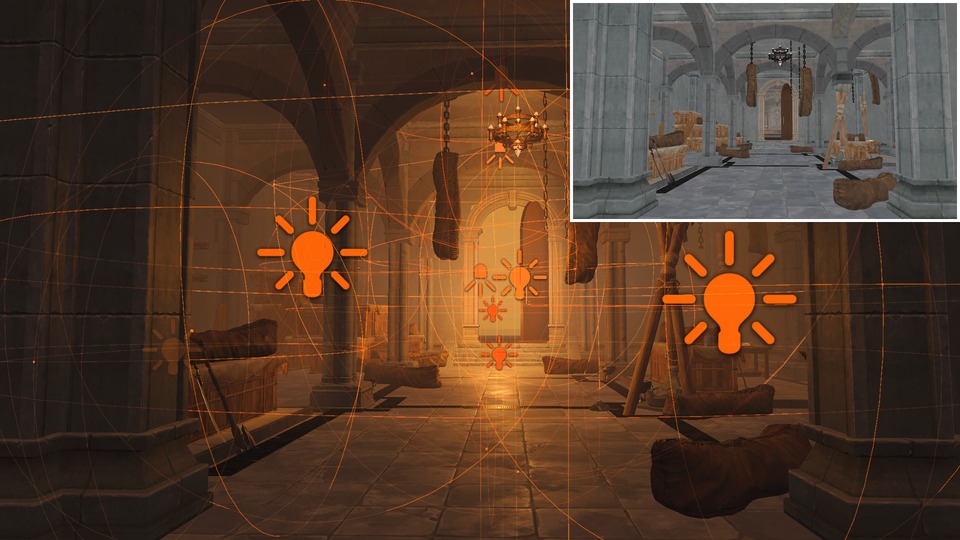}\\
    & \small (a) Target & \small (b) Ours & \small (c) Difference & \small (d) Other view 1 & \small (e) Other view 2 & \small (f) Visualization\\
 \end{tabular}
 \caption{Results on generated targets, on all eight views (top) and on a second target in another style for Palace~1 and Palace~3 (bottom), as in \autoref{fig:gt-gallery}. (a)~The target that a large image model generated from the unlit frame. (c)~The difference from the target, aligned first.}
 \Description{Ten rows of six images of game scenes with targets generated by a large image model, eight views and then two of them again with a target in another style: the target, the scene rendered with the recovered lights, a heat map of the difference between the two, the same lights rendered from two other camera positions, and the recovered lights visualized as light icons and range outlines with the unlit frame as an inset.}
 \label{fig:ai-gallery}
\end{figure*}

%% file: figures/fig_gen_target.tex
\begin{figure*}[p]
 \centering
 \setlength{\tabcolsep}{1pt}
 \begin{tabular}{cccc}
  \includegraphics[width=0.245\textwidth]{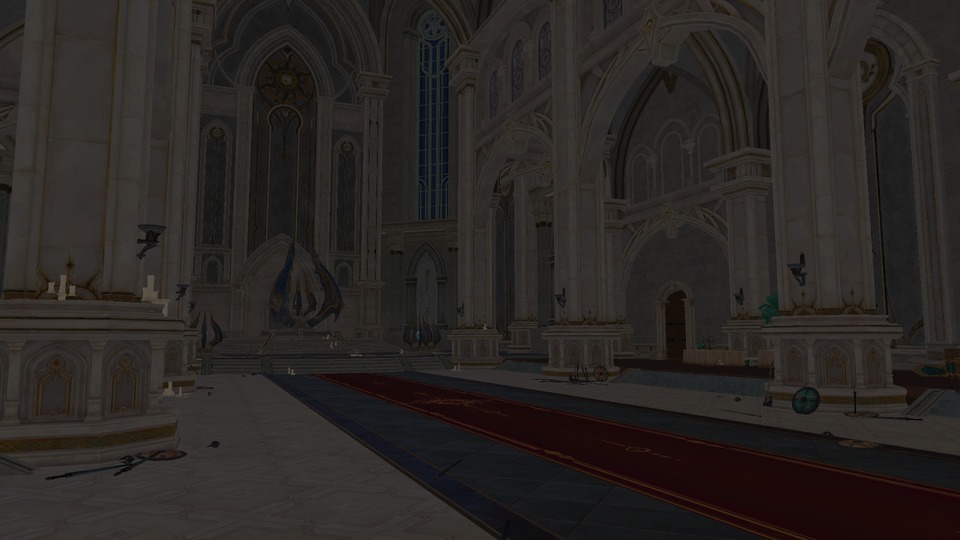} &
  \includegraphics[width=0.245\textwidth]{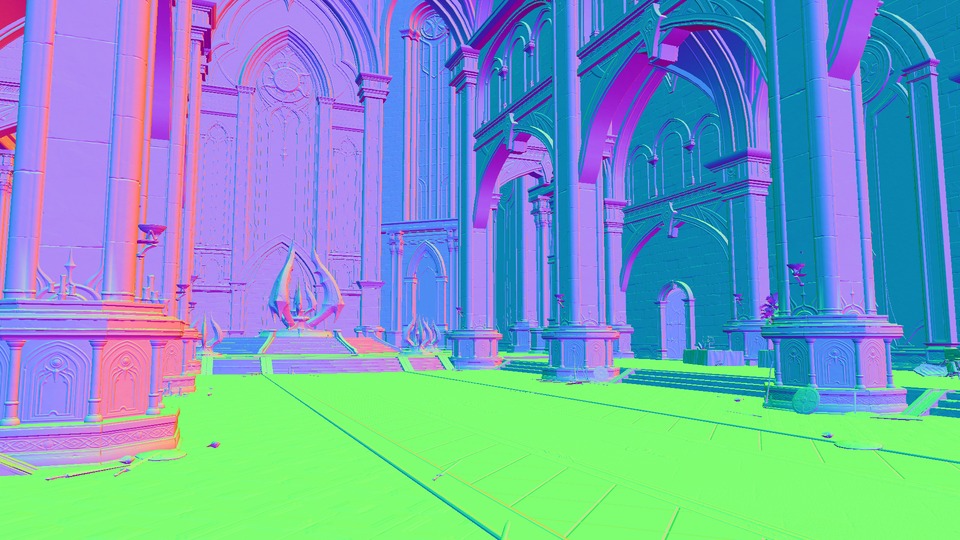} &
  \includegraphics[width=0.245\textwidth]{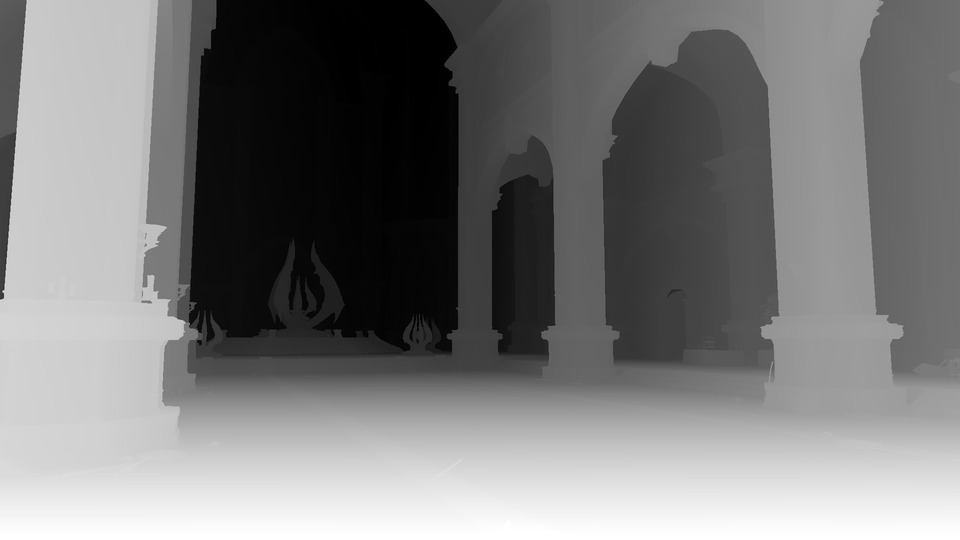} &
  \includegraphics[width=0.245\textwidth]{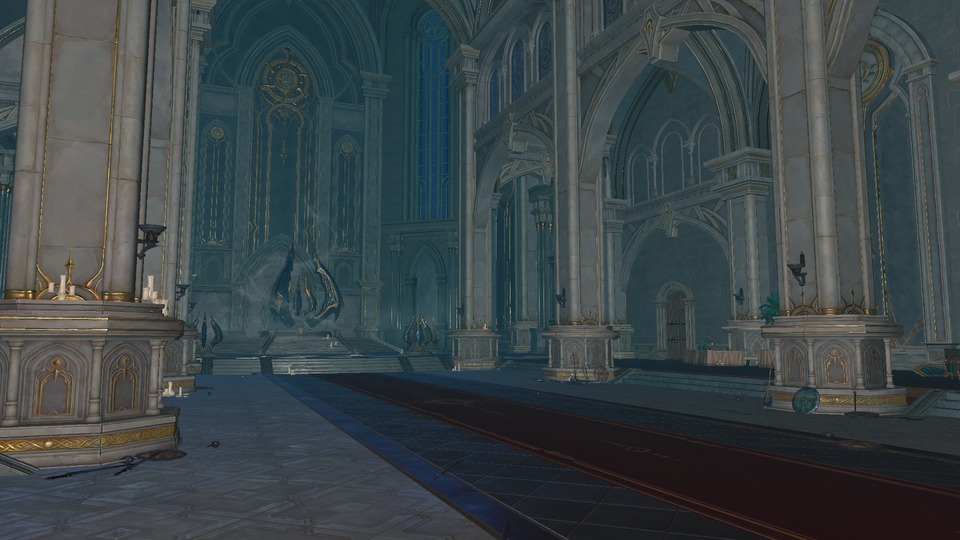}\\
  \small (a) Unlit frame & \small (b) Normals & \small (c) Depth & \small (d) Response to a white light\\
 \end{tabular}\\[3pt]
 \begin{tcolorbox}[colback=black!4, colframe=black!45, boxrule=0.4pt, arc=2pt, left=6pt, right=6pt, top=4pt, bottom=4pt,
  fontupper=\footnotesize, before upper={\setlength{\parskip}{0.45em}}]
 Image 1 is the scene with its surface colours only, as if unlit.
 Image 2 is its surface-normal map: the colour encodes which way each surface faces.
 Image 3 is its depth map: near is white, far is black.
 Image 4 is the same view under one plain white light, showing how its materials respond to light.
 Use the images after image 1 only to understand the shapes and materials.

 Relight this anime-style fantasy game scene so that it looks beautiful and natural at first glance, like an unforgettable moment in the game.
 Keep every object, material, texture and the camera exactly as in image 1; change only the lighting and the atmosphere.

 It is deep night in the cathedral, in a violet-blue palette.
 The one focal point, clearly the brightest, is the crystal throne and its dais, held in a soft pale violet-white light with a gentle luminous haze around it.

 The rest of the hall is lit too, more softly and in smaller areas, as the decoration of the scene:
 \begin{itemize}
  \setlength{\itemsep}{0pt}\setlength{\parskip}{0pt}
  \item[--] the tall back wall behind the throne carries a soft cool wash that frames it;
  \item[--] light reaches deep into the bays of the right arcade, so the space reads in layers behind the pillars, and the small door there is touched by a little warm light;
  \item[--] the face of the big pillar on the left and the stone around its candles hold a soft warm glow, balancing the right side;
  \item[--] small, gentle accents pick out the weapons and shields lying on the floor;
  \item[--] the vault and the upper walls stay dim but readable.
 \end{itemize}
 Warm light belongs to the nearby stone and objects, cool light to the walls and the distance.
 Shadows stay deep but never black, and they keep a rich violet-blue colour rather than turning grey: every part of the hall can still be read.
 A soft atmospheric fog fills the hall, thin near us and deepening with distance, so the light carries in it.

 The light does not need visible sources: it simply falls on the surfaces.
 Do not add any objects or light sources, and nothing in the scene emits light: no lit candles, torches, lamps, windows or crystals.
 A mild bloom, a soft glow around the brightest lit areas, is welcome.
 The floor is polished stone with a soft satin sheen: near the throne it holds a gentle, blurred reflection of its light, and elsewhere it shows no reflections; no small, scattered highlights.
 No light beams, god rays or lens flares.
 \end{tcolorbox}
 {\small (e) Prompt}\\[3pt]
 \begin{tabular}{cccc}
  \includegraphics[width=0.245\textwidth]{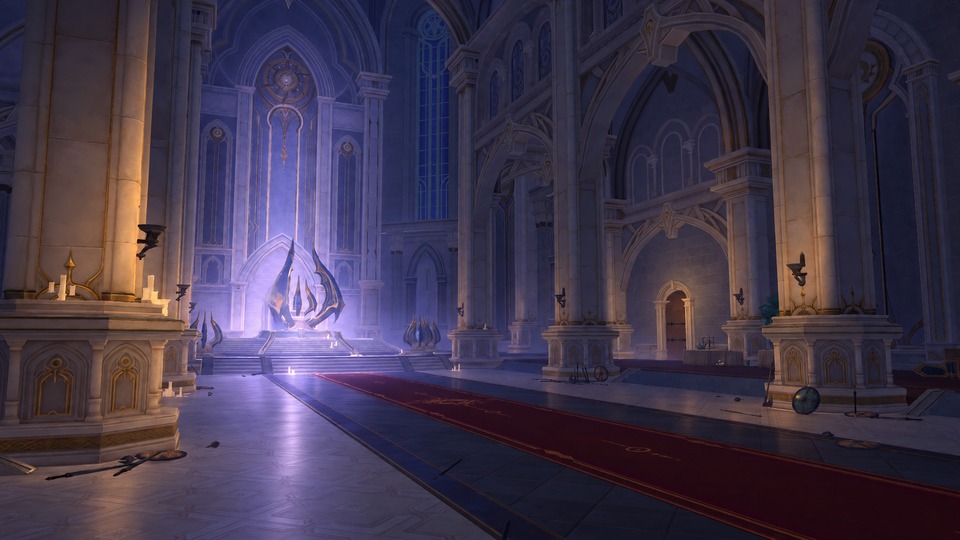} &
  \includegraphics[width=0.245\textwidth]{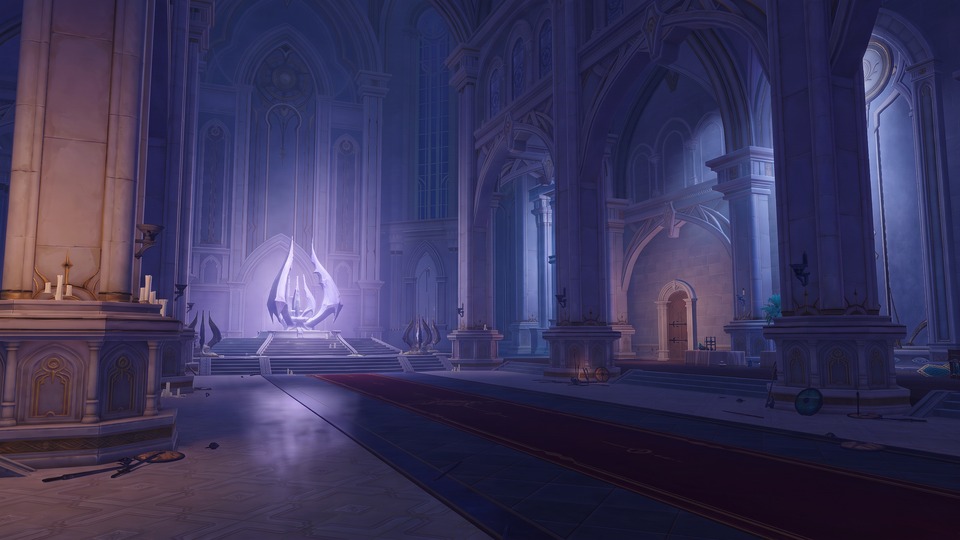} &
  \includegraphics[width=0.245\textwidth]{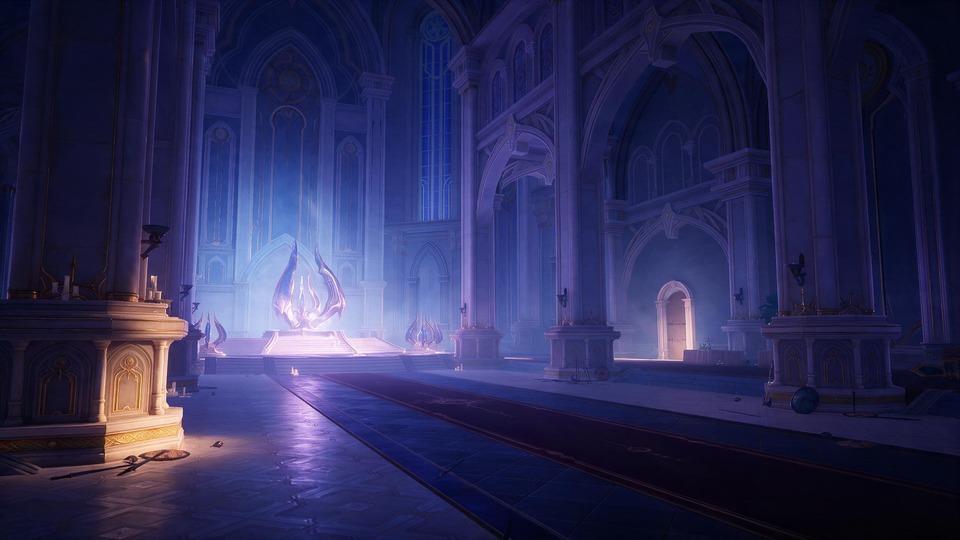} &
  \includegraphics[width=0.245\textwidth]{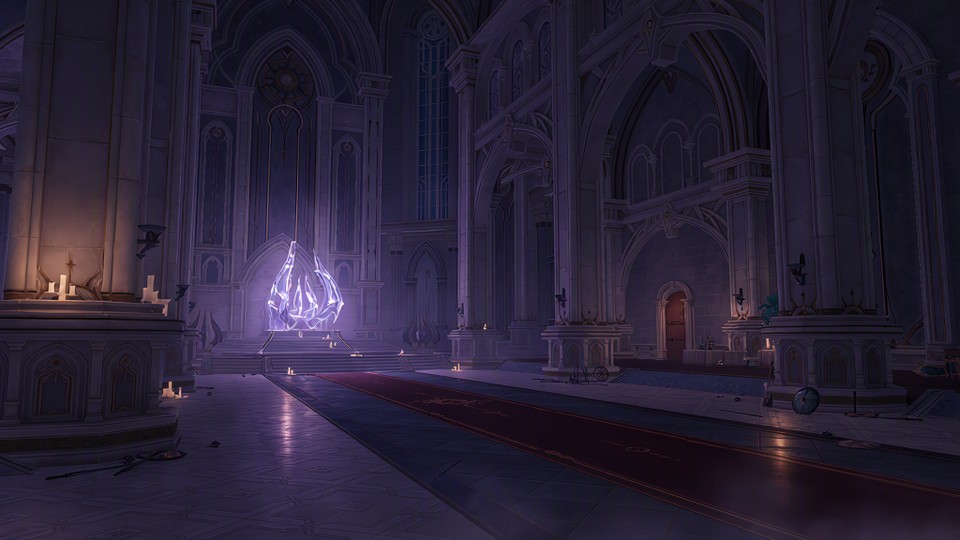}\\
  \small (f) GPT-Image-2.5 Sunburst & \small (g) Gemini Nano Banana 2.1 & \small (h) Seedream 5.0 Pro & \small (i) MAI-Image-2.6\\
 \end{tabular}
 \caption{Generated targets of Palace~4. (a)--(d)~The images given to the image model, all rendered from the view's camera: the unlit frame, the scene under white ambient light only with every scene light off, darkened so that it reads as unlit; its surface normals; its depth; and the scene under one white light near the camera, which shows how the materials respond to light. (e)~The prompt given with these images. (f)--(i)~The targets that four image models~\cite{openai2026gptimage25,google2026nanobanana21,bytedance2026seedream5pro,microsoft2026maiimage26} generate from these images and the prompt; we use (f).}
 \Description{Four input images of a cathedral hall: a dark unlit frame, a colorful normal map, a gray depth map, and the hall under one white light; below them, a gray box with the full text prompt, which describes the four images, asks to relight the scene while keeping every object, material and the camera, gives the lighting design of the night cathedral with a violet-white focal light on the crystal throne and softer accents as bullet points, and forbids added light sources, light beams and lens flares; at the bottom, four lit versions of the hall by different image models, each in a violet-blue night palette with a bright crystal throne.}
 \label{fig:gen-target}
\end{figure*}

%% file: figures/tab_agent.tex
\begin{table*}[p]
\caption{Every run of the LLM agent alongside ours, on the ground-truth lighting and the generated target of each view. Metrics are computed as in \autoref{tab:benchmark}. The agent's time runs from the start of its task to its completion message. $^\dagger$The agent was still working at the $30$-minute time limit, and we use the last lighting it rendered.}
\label{tab:agent}
\centering
\footnotesize
\setlength{\tabcolsep}{5pt}
\begin{tabular}{l r rr rr rr rr rr rr}
\toprule
 & \multicolumn{7}{c}{Ground-truth lighting} & \multicolumn{6}{c}{Generated target}\\
\cmidrule(lr){2-8}\cmidrule(lr){9-14}
 & & \multicolumn{2}{c}{$N^{\mathrm{light}}$} & \multicolumn{2}{c}{$\eta$} & \multicolumn{2}{c}{Time (s)} & \multicolumn{2}{c}{$N^{\mathrm{light}}$} & \multicolumn{2}{c}{Error ($\times10^{-3}$)} & \multicolumn{2}{c}{Time (s)}\\
\cmidrule(lr){3-4}\cmidrule(lr){5-6}\cmidrule(lr){7-8}\cmidrule(lr){9-10}\cmidrule(lr){11-12}\cmidrule(lr){13-14}
View & $N^{\mathrm{light}}_{\mathrm{GT}}$ & Agent & Ours & Agent & Ours & Agent & Ours & Agent & Ours & Agent & Ours & Agent & Ours\\
\midrule
Palace 1   & 9 & 11 & 7 & 0.689 & 0.856 & 1776 & 27 & 37 & 13 & 6.45 & 4.59 & 1730 & 100\\
Palace 2   & 9 & 18 & 11 & 0.742 & 0.896 & 1604 & 48 & 16 & 18 & 3.13 & 1.85 & 1797\rlap{$^\dagger$} & 123\\
Palace 3   & 12 & 14 & 14 & 0.746 & 0.940 & 1791\rlap{$^\dagger$} & 70 & 18 & 12 & 2.69 & 2.18 & 1763 & 70\\
Palace 4   & 14 & 14 & 13 & 0.625 & 0.891 & 1797\rlap{$^\dagger$} & 45 & 14 & 12 & 7.17 & 4.32 & 1782 & 100\\
Madrigal 1 & 11 & 27 & 9 & 0.668 & 0.914 & 1661 & 101 & 42 & 10 & 9.15 & 7.83 & 1793\rlap{$^\dagger$} & 72\\
Madrigal 2 & 19 & 32 & 18 & 0.630 & 0.913 & 1758 & 87 & 36 & 11 & 6.09 & 5.00 & 1790 & 59\\
Storeroom  & 9 & 10 & 9 & 0.830 & 0.962 & 1776 & 46 & 16 & 13 & 2.34 & 1.24 & 1755 & 56\\
Courtyard  & 12 & 12 & 11 & 0.604 & 0.951 & 1784 & 89 & 22 & 13 & 12.29 & 7.65 & 1622 & 152\\
\midrule
Mean       & 11.9 & 17.3 & 11.5 & 0.692 & 0.915 & 1743 & 64 & 25.1 & 12.8 & 6.16 & 4.33 & 1754 & 92\\
\bottomrule
\end{tabular}
\end{table*}

%% file: main_arxiv.bbl

\begin{thebibliography}{49}


\ifx \showCODEN    \undefined \def \showCODEN     #1{\unskip}     \fi
\ifx \showDOI      \undefined \def \showDOI       #1{#1}\fi
\ifx \showISBNx    \undefined \def \showISBNx     #1{\unskip}     \fi
\ifx \showISBNxiii \undefined \def \showISBNxiii  #1{\unskip}     \fi
\ifx \showISSN     \undefined \def \showISSN      #1{\unskip}     \fi
\ifx \showLCCN     \undefined \def \showLCCN      #1{\unskip}     \fi
\ifx \shownote     \undefined \def \shownote      #1{#1}          \fi
\ifx \showarticletitle \undefined \def \showarticletitle #1{#1}   \fi
\ifx \showURL      \undefined \def \showURL       {\relax}        \fi
\providecommand\bibfield[2]{#2}
\providecommand\bibinfo[2]{#2}
\providecommand\natexlab[1]{#1}
\providecommand\showeprint[2][]{arXiv:#2}

\bibitem[Annen et~al\mbox{.}(2004)]%
        {annen2004shgradients}
\bibfield{author}{\bibinfo{person}{Thomas Annen}, \bibinfo{person}{Jan Kautz},
  \bibinfo{person}{Fr{\'e}do Durand}, {and} \bibinfo{person}{Hans-Peter
  Seidel}.} \bibinfo{year}{2004}\natexlab{}.
\newblock \showarticletitle{Spherical Harmonic Gradients for Mid-Range
  Illumination}. In \bibinfo{booktitle}{\emph{Proceedings of the 15th
  Eurographics Symposium on Rendering}}. \bibinfo{publisher}{Eurographics
  Association}, \bibinfo{address}{Goslar, Germany}, \bibinfo{pages}{331--336}.
\newblock


\bibitem[Azinovi{\'c} et~al\mbox{.}(2019)]%
        {azinovic2019inverse}
\bibfield{author}{\bibinfo{person}{Dejan Azinovi{\'c}},
  \bibinfo{person}{Tzu-Mao Li}, \bibinfo{person}{Anton Kaplanyan}, {and}
  \bibinfo{person}{Matthias Nie{\ss}ner}.} \bibinfo{year}{2019}\natexlab{}.
\newblock \showarticletitle{Inverse Path Tracing for Joint Material and
  Lighting Estimation}. In \bibinfo{booktitle}{\emph{Proceedings of the
  IEEE/CVF Conference on Computer Vision and Pattern Recognition}}.
  \bibinfo{publisher}{IEEE}, \bibinfo{address}{Piscataway, NJ, USA},
  \bibinfo{pages}{2447--2456}.
\newblock


\bibitem[Brox et~al\mbox{.}(2004)]%
        {brox2004high}
\bibfield{author}{\bibinfo{person}{Thomas Brox}, \bibinfo{person}{Andr{\'e}s
  Bruhn}, \bibinfo{person}{Nils Papenberg}, {and} \bibinfo{person}{Joachim
  Weickert}.} \bibinfo{year}{2004}\natexlab{}.
\newblock \showarticletitle{High Accuracy Optical Flow Estimation Based on a
  Theory for Warping}. In \bibinfo{booktitle}{\emph{Proceedings of the European
  Conference on Computer Vision}}. \bibinfo{pages}{25--36}.
\newblock


\bibitem[{ByteDance Seed Team}(2026)]%
        {bytedance2026seedream5pro}
\bibfield{author}{\bibinfo{person}{{ByteDance Seed Team}}.}
  \bibinfo{year}{2026}\natexlab{}.
\newblock \bibinfo{title}{Beyond Generation, It Understands Design: Introducing
  {Seedream 5.0 Pro}}.
\newblock
  \bibinfo{howpublished}{\url{https://seed.bytedance.com/en/blog/beyond-generation-it-understands-design-introducing-seedream-5-0-pro}}.
\newblock


\bibitem[Careaga and Aksoy(2025)]%
        {careaga2025relighting}
\bibfield{author}{\bibinfo{person}{Chris Careaga} {and}
  \bibinfo{person}{Ya{\u{g}}{\i}z Aksoy}.} \bibinfo{year}{2025}\natexlab{}.
\newblock \showarticletitle{Physically Controllable Relighting of Photographs}.
  In \bibinfo{booktitle}{\emph{SIGGRAPH Conference Papers '25}}.
  \bibinfo{publisher}{Association for Computing Machinery},
  \bibinfo{address}{New York, NY, USA}, Article \bibinfo{articleno}{105},
  \bibinfo{numpages}{10}~pages.
\newblock


\bibitem[Carr et~al\mbox{.}(2001)]%
        {carr2001rbf}
\bibfield{author}{\bibinfo{person}{Jonathan~C. Carr},
  \bibinfo{person}{Richard~K. Beatson}, \bibinfo{person}{Jon~B. Cherrie},
  \bibinfo{person}{Tim~J. Mitchell}, \bibinfo{person}{W.~Richard Fright},
  \bibinfo{person}{Bruce~C. McCallum}, {and} \bibinfo{person}{Tim~R. Evans}.}
  \bibinfo{year}{2001}\natexlab{}.
\newblock \showarticletitle{Reconstruction and Representation of {3D} Objects
  with Radial Basis Functions}. In \bibinfo{booktitle}{\emph{Proceedings of the
  28th Annual Conference on Computer Graphics and Interactive Techniques}}.
  \bibinfo{publisher}{Association for Computing Machinery},
  \bibinfo{address}{New York, NY, USA}, \bibinfo{pages}{67--76}.
\newblock


\bibitem[Chen et~al\mbox{.}(2026)]%
        {chen2026lightopt}
\bibfield{author}{\bibinfo{person}{Tuo Chen}, \bibinfo{person}{Luyan Cao},
  \bibinfo{person}{Kui Wu}, {and} \bibinfo{person}{Shimin Hu}.}
  \bibinfo{year}{2026}\natexlab{}.
\newblock \showarticletitle{{LightOpt}: Lights Optimization for Real-time
  Rendering}. In \bibinfo{booktitle}{\emph{SIGGRAPH Conference Papers '26}}.
  \bibinfo{publisher}{Association for Computing Machinery},
  \bibinfo{address}{New York, NY, USA}, \bibinfo{numpages}{10}~pages.
\newblock


\bibitem[Debevec et~al\mbox{.}(2000)]%
        {debevec2000reflectance}
\bibfield{author}{\bibinfo{person}{Paul Debevec}, \bibinfo{person}{Tim
  Hawkins}, \bibinfo{person}{Chris Tchou}, \bibinfo{person}{Haarm-Pieter
  Duiker}, \bibinfo{person}{Westley Sarokin}, {and} \bibinfo{person}{Mark
  Sagar}.} \bibinfo{year}{2000}\natexlab{}.
\newblock \showarticletitle{Acquiring the Reflectance Field of a Human Face}.
  In \bibinfo{booktitle}{\emph{Proceedings of the 27th Annual Conference on
  Computer Graphics and Interactive Techniques}}.
  \bibinfo{publisher}{Association for Computing Machinery},
  \bibinfo{address}{New York, NY, USA}, \bibinfo{pages}{145--156}.
\newblock


\bibitem[Deliot et~al\mbox{.}(2024)]%
        {deliot2024stochastic}
\bibfield{author}{\bibinfo{person}{Thomas Deliot}, \bibinfo{person}{Eric
  Heitz}, {and} \bibinfo{person}{Laurent Belcour}.}
  \bibinfo{year}{2024}\natexlab{}.
\newblock \showarticletitle{Transforming a Non-Differentiable Rasterizer into a
  Differentiable One with Stochastic Gradient Estimation}.
\newblock \bibinfo{journal}{\emph{Proceedings of the ACM on Computer Graphics
  and Interactive Techniques}} \bibinfo{volume}{7}, \bibinfo{number}{1},
  Article \bibinfo{articleno}{3} (\bibinfo{year}{2024}),
  \bibinfo{numpages}{15}~pages.
\newblock


\bibitem[Edstedt et~al\mbox{.}(2024)]%
        {edstedt2024roma}
\bibfield{author}{\bibinfo{person}{Johan Edstedt}, \bibinfo{person}{Qiyu Sun},
  \bibinfo{person}{Georg B{\"o}kman}, \bibinfo{person}{M{\aa}rten
  Wadenb{\"a}ck}, {and} \bibinfo{person}{Michael Felsberg}.}
  \bibinfo{year}{2024}\natexlab{}.
\newblock \showarticletitle{{RoMa}: Robust Dense Feature Matching}. In
  \bibinfo{booktitle}{\emph{Proceedings of the IEEE/CVF Conference on Computer
  Vision and Pattern Recognition}}.
\newblock


\bibitem[Ester et~al\mbox{.}(1996)]%
        {ester1996dbscan}
\bibfield{author}{\bibinfo{person}{Martin Ester}, \bibinfo{person}{Hans-Peter
  Kriegel}, \bibinfo{person}{J{\"o}rg Sander}, {and} \bibinfo{person}{Xiaowei
  Xu}.} \bibinfo{year}{1996}\natexlab{}.
\newblock \showarticletitle{A Density-Based Algorithm for Discovering Clusters
  in Large Spatial Databases with Noise}. In
  \bibinfo{booktitle}{\emph{Proceedings of the Second International Conference
  on Knowledge Discovery and Data Mining}}. \bibinfo{publisher}{Association for
  Computing Machinery}, \bibinfo{address}{New York, NY, USA},
  \bibinfo{pages}{226--231}.
\newblock


\bibitem[Fischer and Ritschel(2024)]%
        {fischer2024zerograds}
\bibfield{author}{\bibinfo{person}{Michael Fischer} {and}
  \bibinfo{person}{Tobias Ritschel}.} \bibinfo{year}{2024}\natexlab{}.
\newblock \showarticletitle{{ZeroGrads}: Learning Local Surrogates for
  Non-Differentiable Graphics}.
\newblock \bibinfo{journal}{\emph{ACM Transactions on Graphics}}
  \bibinfo{volume}{43}, \bibinfo{number}{4}, Article \bibinfo{articleno}{49}
  (\bibinfo{year}{2024}), \bibinfo{numpages}{15}~pages.
\newblock


\bibitem[Gardner et~al\mbox{.}(2019)]%
        {gardner2019parametric}
\bibfield{author}{\bibinfo{person}{Marc-Andr{\'e} Gardner},
  \bibinfo{person}{Yannick Hold-Geoffroy}, \bibinfo{person}{Kalyan Sunkavalli},
  \bibinfo{person}{Christian Gagn{\'e}}, {and}
  \bibinfo{person}{Jean-Fran{\c{c}}ois Lalonde}.}
  \bibinfo{year}{2019}\natexlab{}.
\newblock \showarticletitle{Deep Parametric Indoor Lighting Estimation}. In
  \bibinfo{booktitle}{\emph{Proceedings of the IEEE/CVF International
  Conference on Computer Vision}}. \bibinfo{publisher}{IEEE},
  \bibinfo{address}{Piscataway, NJ, USA}, \bibinfo{pages}{7175--7183}.
\newblock


\bibitem[{Google}(2026)]%
        {google2026nanobanana21}
\bibfield{author}{\bibinfo{person}{{Google}}.} \bibinfo{year}{2026}\natexlab{}.
\newblock \bibinfo{title}{{Gemini Nano Banana 2.1}}.
\newblock
  \bibinfo{howpublished}{\url{https://ai.google.dev/gemini-api/docs/models/gemini-nano-banana-2.1}}.
\newblock


\bibitem[Hoerl and Kennard(1970)]%
        {hoerl1970ridge}
\bibfield{author}{\bibinfo{person}{Arthur~E. Hoerl} {and}
  \bibinfo{person}{Robert~W. Kennard}.} \bibinfo{year}{1970}\natexlab{}.
\newblock \showarticletitle{Ridge Regression: Biased Estimation for
  Nonorthogonal Problems}.
\newblock \bibinfo{journal}{\emph{Technometrics}} \bibinfo{volume}{12},
  \bibinfo{number}{1} (\bibinfo{year}{1970}), \bibinfo{pages}{55--67}.
\newblock


\bibitem[Kingma and Ba(2015)]%
        {kingma2015adam}
\bibfield{author}{\bibinfo{person}{Diederik~P. Kingma} {and}
  \bibinfo{person}{Jimmy Ba}.} \bibinfo{year}{2015}\natexlab{}.
\newblock \bibinfo{title}{Adam: A Method for Stochastic Optimization}.
\newblock \bibinfo{howpublished}{International Conference on Learning
  Representations}.
\newblock


\bibitem[Koenker and Bassett(1978)]%
        {koenker1978regression}
\bibfield{author}{\bibinfo{person}{Roger Koenker} {and}
  \bibinfo{person}{Gilbert Bassett, Jr.}} \bibinfo{year}{1978}\natexlab{}.
\newblock \showarticletitle{Regression Quantiles}.
\newblock \bibinfo{journal}{\emph{Econometrica}} \bibinfo{volume}{46},
  \bibinfo{number}{1} (\bibinfo{year}{1978}), \bibinfo{pages}{33--50}.
\newblock


\bibitem[Kristensen et~al\mbox{.}(2005)]%
        {kristensen2005local}
\bibfield{author}{\bibinfo{person}{Anders~Wang Kristensen},
  \bibinfo{person}{Tomas Akenine-M{\"o}ller}, {and}
  \bibinfo{person}{Henrik~Wann Jensen}.} \bibinfo{year}{2005}\natexlab{}.
\newblock \showarticletitle{Precomputed Local Radiance Transfer for Real-Time
  Lighting Design}.
\newblock \bibinfo{journal}{\emph{ACM Transactions on Graphics}}
  \bibinfo{volume}{24}, \bibinfo{number}{3} (\bibinfo{year}{2005}),
  \bibinfo{pages}{1208--1215}.
\newblock


\bibitem[Laine et~al\mbox{.}(2020)]%
        {laine2020nvdiffrast}
\bibfield{author}{\bibinfo{person}{Samuli Laine}, \bibinfo{person}{Janne
  Hellsten}, \bibinfo{person}{Tero Karras}, \bibinfo{person}{Yeongho Seol},
  \bibinfo{person}{Jaakko Lehtinen}, {and} \bibinfo{person}{Timo Aila}.}
  \bibinfo{year}{2020}\natexlab{}.
\newblock \showarticletitle{Modular Primitives for High-Performance
  Differentiable Rendering}.
\newblock \bibinfo{journal}{\emph{ACM Transactions on Graphics}}
  \bibinfo{volume}{39}, \bibinfo{number}{6}, Article \bibinfo{articleno}{194}
  (\bibinfo{year}{2020}).
\newblock
\urldef\tempurl%
\url{https://doi.org/10.1145/3414685.3417861}
\showDOI{\tempurl}


\bibitem[Li et~al\mbox{.}(2018)]%
        {li2018redner}
\bibfield{author}{\bibinfo{person}{Tzu-Mao Li}, \bibinfo{person}{Miika
  Aittala}, \bibinfo{person}{Fr{\'e}do Durand}, {and} \bibinfo{person}{Jaakko
  Lehtinen}.} \bibinfo{year}{2018}\natexlab{}.
\newblock \showarticletitle{Differentiable Monte Carlo Ray Tracing through Edge
  Sampling}.
\newblock \bibinfo{journal}{\emph{ACM Transactions on Graphics}}
  \bibinfo{volume}{37}, \bibinfo{number}{6}, Article \bibinfo{articleno}{222}
  (\bibinfo{year}{2018}), \bibinfo{numpages}{11}~pages.
\newblock


\bibitem[Li et~al\mbox{.}(2020)]%
        {li2020inverse}
\bibfield{author}{\bibinfo{person}{Zhengqin Li}, \bibinfo{person}{Mohammad
  Shafiei}, \bibinfo{person}{Ravi Ramamoorthi}, \bibinfo{person}{Kalyan
  Sunkavalli}, {and} \bibinfo{person}{Manmohan Chandraker}.}
  \bibinfo{year}{2020}\natexlab{}.
\newblock \showarticletitle{Inverse Rendering for Complex Indoor Scenes: Shape,
  Spatially-Varying Lighting and {SVBRDF} From a Single Image}. In
  \bibinfo{booktitle}{\emph{Proceedings of the IEEE/CVF Conference on Computer
  Vision and Pattern Recognition}}. \bibinfo{publisher}{IEEE},
  \bibinfo{address}{Piscataway, NJ, USA}, \bibinfo{pages}{2475--2484}.
\newblock


\bibitem[Li et~al\mbox{.}(2022)]%
        {li2022physicallybased}
\bibfield{author}{\bibinfo{person}{Zhengqin Li}, \bibinfo{person}{Jia Shi},
  \bibinfo{person}{Sai Bi}, \bibinfo{person}{Rui Zhu}, \bibinfo{person}{Kalyan
  Sunkavalli}, \bibinfo{person}{Milo{\v{s}} Ha{\v{s}}an},
  \bibinfo{person}{Zexiang Xu}, \bibinfo{person}{Ravi Ramamoorthi}, {and}
  \bibinfo{person}{Manmohan Chandraker}.} \bibinfo{year}{2022}\natexlab{}.
\newblock \showarticletitle{Physically-Based Editing of Indoor Scene Lighting
  from a Single Image}. In \bibinfo{booktitle}{\emph{Proceedings of the
  European Conference on Computer Vision}}. \bibinfo{publisher}{Springer},
  \bibinfo{address}{Cham, Switzerland}, \bibinfo{pages}{555--572}.
\newblock


\bibitem[Lin et~al\mbox{.}(2025)]%
        {lin2025iris}
\bibfield{author}{\bibinfo{person}{Chih-Hao Lin}, \bibinfo{person}{Jia-Bin
  Huang}, \bibinfo{person}{Zhengqin Li}, \bibinfo{person}{Zhao Dong},
  \bibinfo{person}{Christian Richardt}, \bibinfo{person}{Tuotuo Li},
  \bibinfo{person}{Michael Zollh{\"o}fer}, \bibinfo{person}{Johannes Kopf},
  \bibinfo{person}{Shenlong Wang}, {and} \bibinfo{person}{Changil Kim}.}
  \bibinfo{year}{2025}\natexlab{}.
\newblock \showarticletitle{{IRIS}: Inverse Rendering of Indoor Scenes from Low
  Dynamic Range Images}. In \bibinfo{booktitle}{\emph{Proceedings of the
  IEEE/CVF Conference on Computer Vision and Pattern Recognition}}.
  \bibinfo{publisher}{IEEE}, \bibinfo{address}{Piscataway, NJ, USA},
  \bibinfo{pages}{465--474}.
\newblock


\bibitem[Lipp et~al\mbox{.}(2024)]%
        {lipp2024adjoint}
\bibfield{author}{\bibinfo{person}{Lukas Lipp}, \bibinfo{person}{David Hahn},
  \bibinfo{person}{Pierre Ecormier-Nocca}, \bibinfo{person}{Florian Rist},
  {and} \bibinfo{person}{Michael Wimmer}.} \bibinfo{year}{2024}\natexlab{}.
\newblock \showarticletitle{View-Independent Adjoint Light Tracing for Lighting
  Design Optimization}.
\newblock \bibinfo{journal}{\emph{ACM Transactions on Graphics}}
  \bibinfo{volume}{43}, \bibinfo{number}{3}, Article \bibinfo{articleno}{35}
  (\bibinfo{year}{2024}), \bibinfo{numpages}{16}~pages.
\newblock


\bibitem[Liu et~al\mbox{.}(2019)]%
        {liu2019softras}
\bibfield{author}{\bibinfo{person}{Shichen Liu}, \bibinfo{person}{Tianye Li},
  \bibinfo{person}{Weikai Chen}, {and} \bibinfo{person}{Hao Li}.}
  \bibinfo{year}{2019}\natexlab{}.
\newblock \showarticletitle{Soft Rasterizer: A Differentiable Renderer for
  Image-based {3D} Reasoning}. In \bibinfo{booktitle}{\emph{Proceedings of the
  IEEE/CVF International Conference on Computer Vision}}.
  \bibinfo{publisher}{IEEE}, \bibinfo{address}{Piscataway, NJ, USA},
  \bibinfo{pages}{7708--7717}.
\newblock


\bibitem[Magar et~al\mbox{.}(2025)]%
        {magar2025lightlab}
\bibfield{author}{\bibinfo{person}{Nadav Magar}, \bibinfo{person}{Amir Hertz},
  \bibinfo{person}{Eric Tabellion}, \bibinfo{person}{Yael Pritch},
  \bibinfo{person}{Alex Rav-Acha}, \bibinfo{person}{Ariel Shamir}, {and}
  \bibinfo{person}{Yedid Hoshen}.} \bibinfo{year}{2025}\natexlab{}.
\newblock \showarticletitle{{LightLab}: Controlling Light Sources in Images
  with Diffusion Models}. In \bibinfo{booktitle}{\emph{SIGGRAPH Conference
  Papers '25}}. \bibinfo{publisher}{Association for Computing Machinery},
  \bibinfo{address}{New York, NY, USA}, \bibinfo{numpages}{11}~pages.
\newblock


\bibitem[Masselus et~al\mbox{.}(2004)]%
        {masselus2004smooth}
\bibfield{author}{\bibinfo{person}{Vincent Masselus}, \bibinfo{person}{Pieter
  Peers}, \bibinfo{person}{Philip Dutr{\'e}}, {and} \bibinfo{person}{Yves~D.
  Willems}.} \bibinfo{year}{2004}\natexlab{}.
\newblock \showarticletitle{Smooth Reconstruction and Compact Representation of
  Reflectance Functions for Image-based Relighting}. In
  \bibinfo{booktitle}{\emph{Rendering Techniques 2004 (Proceedings of the
  Eurographics Symposium on Rendering)}}. \bibinfo{publisher}{Eurographics
  Association}, \bibinfo{address}{Goslar, Germany}, \bibinfo{pages}{287--298}.
\newblock


\bibitem[McGuire et~al\mbox{.}(2017)]%
        {mcguire2017probes}
\bibfield{author}{\bibinfo{person}{Morgan McGuire}, \bibinfo{person}{Michael
  Mara}, \bibinfo{person}{Derek Nowrouzezahrai}, {and} \bibinfo{person}{David
  Luebke}.} \bibinfo{year}{2017}\natexlab{}.
\newblock \showarticletitle{Real-Time Global Illumination Using Precomputed
  Light Field Probes}. In \bibinfo{booktitle}{\emph{Proceedings of the 21st ACM
  SIGGRAPH Symposium on Interactive 3D Graphics and Games}}.
  \bibinfo{publisher}{Association for Computing Machinery},
  \bibinfo{address}{New York, NY, USA}, Article \bibinfo{articleno}{2},
  \bibinfo{numpages}{11}~pages.
\newblock


\bibitem[{Microsoft AI}(2026)]%
        {microsoft2026maiimage26}
\bibfield{author}{\bibinfo{person}{{Microsoft AI}}.}
  \bibinfo{year}{2026}\natexlab{}.
\newblock \bibinfo{title}{{MAI-Image-2.6}}.
\newblock
  \bibinfo{howpublished}{\url{https://ai.azure.com/catalog/models/MAI-Image-2.6}}.
\newblock


\bibitem[Ng et~al\mbox{.}(2003)]%
        {ng2003allfrequency}
\bibfield{author}{\bibinfo{person}{Ren Ng}, \bibinfo{person}{Ravi Ramamoorthi},
  {and} \bibinfo{person}{Pat Hanrahan}.} \bibinfo{year}{2003}\natexlab{}.
\newblock \showarticletitle{All-Frequency Shadows Using Non-Linear Wavelet
  Lighting Approximation}.
\newblock \bibinfo{journal}{\emph{ACM Transactions on Graphics}}
  \bibinfo{volume}{22}, \bibinfo{number}{3} (\bibinfo{year}{2003}),
  \bibinfo{pages}{376--381}.
\newblock


\bibitem[Nimier-David et~al\mbox{.}(2019)]%
        {nimierdavid2019mitsuba2}
\bibfield{author}{\bibinfo{person}{Merlin Nimier-David}, \bibinfo{person}{Delio
  Vicini}, \bibinfo{person}{Tizian Zeltner}, {and} \bibinfo{person}{Wenzel
  Jakob}.} \bibinfo{year}{2019}\natexlab{}.
\newblock \showarticletitle{Mitsuba 2: A Retargetable Forward and Inverse
  Renderer}.
\newblock \bibinfo{journal}{\emph{ACM Transactions on Graphics}}
  \bibinfo{volume}{38}, \bibinfo{number}{6}, Article \bibinfo{articleno}{203}
  (\bibinfo{year}{2019}), \bibinfo{numpages}{17}~pages.
\newblock


\bibitem[{OpenAI}(2026a)]%
        {openai2026astra}
\bibfield{author}{\bibinfo{person}{{OpenAI}}.}
  \bibinfo{year}{2026}\natexlab{a}.
\newblock \bibinfo{title}{{GPT-6 Astra}: A New Generation of Intelligence}.
\newblock \bibinfo{howpublished}{\url{https://openai.com/index/gpt-6-astra/}}.
\newblock


\bibitem[{OpenAI}(2026b)]%
        {openai2026gptimage25}
\bibfield{author}{\bibinfo{person}{{OpenAI}}.}
  \bibinfo{year}{2026}\natexlab{b}.
\newblock \bibinfo{title}{{GPT-Image-2.5 Sunburst}}.
\newblock
  \bibinfo{howpublished}{\url{https://developers.openai.com/api/docs/models/gpt-image-2.5-sunburst}}.
\newblock


\bibitem[Pellacini et~al\mbox{.}(2007)]%
        {pellacini2007paint}
\bibfield{author}{\bibinfo{person}{Fabio Pellacini}, \bibinfo{person}{Frank
  Battaglia}, \bibinfo{person}{R.~Keith Morley}, {and} \bibinfo{person}{Adam
  Finkelstein}.} \bibinfo{year}{2007}\natexlab{}.
\newblock \showarticletitle{Lighting with Paint}.
\newblock \bibinfo{journal}{\emph{ACM Transactions on Graphics}}
  \bibinfo{volume}{26}, \bibinfo{number}{2}, Article \bibinfo{articleno}{9}
  (\bibinfo{year}{2007}), \bibinfo{numpages}{14}~pages.
\newblock


\bibitem[Pellacini et~al\mbox{.}(2005)]%
        {pellacini2005lpics}
\bibfield{author}{\bibinfo{person}{Fabio Pellacini}, \bibinfo{person}{Kiril
  Vidim{\v{c}}e}, \bibinfo{person}{Aaron Lefohn}, \bibinfo{person}{Alex Mohr},
  \bibinfo{person}{Mark Leone}, {and} \bibinfo{person}{John Warren}.}
  \bibinfo{year}{2005}\natexlab{}.
\newblock \showarticletitle{{Lpics}: A Hybrid Hardware-Accelerated Relighting
  Engine for Computer Cinematography}.
\newblock \bibinfo{journal}{\emph{ACM Transactions on Graphics}}
  \bibinfo{volume}{24}, \bibinfo{number}{3} (\bibinfo{year}{2005}),
  \bibinfo{pages}{464--470}.
\newblock


\bibitem[Pfaff et~al\mbox{.}(2026)]%
        {pfaff2026scenesmith}
\bibfield{author}{\bibinfo{person}{Nicholas Pfaff}, \bibinfo{person}{Thomas
  Cohn}, \bibinfo{person}{Sergey Zakharov}, \bibinfo{person}{Rick Cory}, {and}
  \bibinfo{person}{Russ Tedrake}.} \bibinfo{year}{2026}\natexlab{}.
\newblock \showarticletitle{{SceneSmith}: Agentic Generation of
  Simulation-Ready Indoor Scenes}. In \bibinfo{booktitle}{\emph{Proceedings of
  the 43rd International Conference on Machine Learning}}
  \emph{(\bibinfo{series}{Proceedings of Machine Learning Research},
  Vol.~\bibinfo{volume}{306})}. \bibinfo{pages}{98499--98567}.
\newblock


\bibitem[Ragan-Kelley et~al\mbox{.}(2007)]%
        {ragankelley2007lightspeed}
\bibfield{author}{\bibinfo{person}{Jonathan Ragan-Kelley},
  \bibinfo{person}{Charlie Kilpatrick}, \bibinfo{person}{Brian~W. Smith},
  \bibinfo{person}{Doug Epps}, \bibinfo{person}{Paul Green},
  \bibinfo{person}{Christophe Hery}, {and} \bibinfo{person}{Fr{\'e}do Durand}.}
  \bibinfo{year}{2007}\natexlab{}.
\newblock \showarticletitle{The {Lightspeed} Automatic Interactive Lighting
  Preview System}.
\newblock \bibinfo{journal}{\emph{ACM Transactions on Graphics}}
  \bibinfo{volume}{26}, \bibinfo{number}{3}, Article \bibinfo{articleno}{25}
  (\bibinfo{year}{2007}), \bibinfo{numpages}{11}~pages.
\newblock


\bibitem[Rainer et~al\mbox{.}(2022)]%
        {rainer2022neuralprt}
\bibfield{author}{\bibinfo{person}{Gilles Rainer}, \bibinfo{person}{Adrien
  Bousseau}, \bibinfo{person}{Tobias Ritschel}, {and} \bibinfo{person}{George
  Drettakis}.} \bibinfo{year}{2022}\natexlab{}.
\newblock \showarticletitle{Neural Precomputed Radiance Transfer}.
\newblock \bibinfo{journal}{\emph{Computer Graphics Forum}}
  \bibinfo{volume}{41}, \bibinfo{number}{2} (\bibinfo{year}{2022}),
  \bibinfo{pages}{365--378}.
\newblock


\bibitem[Rousseeuw and Croux(1993)]%
        {rousseeuw1993alternatives}
\bibfield{author}{\bibinfo{person}{Peter~J. Rousseeuw} {and}
  \bibinfo{person}{Christophe Croux}.} \bibinfo{year}{1993}\natexlab{}.
\newblock \showarticletitle{Alternatives to the Median Absolute Deviation}.
\newblock \bibinfo{journal}{\emph{J. Amer. Statist. Assoc.}}
  \bibinfo{volume}{88}, \bibinfo{number}{424} (\bibinfo{year}{1993}),
  \bibinfo{pages}{1273--1283}.
\newblock


\bibitem[Sancho et~al\mbox{.}(2026)]%
        {disney2026neuralproxy}
\bibfield{author}{\bibinfo{person}{Sergio Sancho}, \bibinfo{person}{Alexander
  Rath}, \bibinfo{person}{Marco Manzi}, \bibinfo{person}{Pascal Chang},
  \bibinfo{person}{Amit~H. Bermano}, \bibinfo{person}{Derek Nowrouzezahrai},
  \bibinfo{person}{Markus Gross}, {and} \bibinfo{person}{Marios Papas}.}
  \bibinfo{year}{2026}\natexlab{}.
\newblock \showarticletitle{Neural Render Proxies for Interactive and
  Differentiable Lighting}.
\newblock \bibinfo{journal}{\emph{Computer Graphics Forum}}
  \bibinfo{volume}{45}, \bibinfo{number}{4}, Article
  \bibinfo{articleno}{e70533} (\bibinfo{year}{2026}),
  \bibinfo{numpages}{14}~pages.
\newblock


\bibitem[Schoeneman et~al\mbox{.}(1993)]%
        {schoeneman1993painting}
\bibfield{author}{\bibinfo{person}{Chris Schoeneman}, \bibinfo{person}{Julie
  Dorsey}, \bibinfo{person}{Brian Smits}, \bibinfo{person}{James Arvo}, {and}
  \bibinfo{person}{Donald Greenberg}.} \bibinfo{year}{1993}\natexlab{}.
\newblock \showarticletitle{Painting with Light}. In
  \bibinfo{booktitle}{\emph{Proceedings of the 20th Annual Conference on
  Computer Graphics and Interactive Techniques}}.
  \bibinfo{publisher}{Association for Computing Machinery},
  \bibinfo{address}{New York, NY, USA}, \bibinfo{pages}{143--146}.
\newblock


\bibitem[Shacked and Lischinski(2001)]%
        {shacked2001automatic}
\bibfield{author}{\bibinfo{person}{Ram Shacked} {and} \bibinfo{person}{Dani
  Lischinski}.} \bibinfo{year}{2001}\natexlab{}.
\newblock \showarticletitle{Automatic Lighting Design using a Perceptual
  Quality Metric}.
\newblock \bibinfo{journal}{\emph{Computer Graphics Forum}}
  \bibinfo{volume}{20}, \bibinfo{number}{3} (\bibinfo{year}{2001}),
  \bibinfo{pages}{215--227}.
\newblock


\bibitem[Sloan et~al\mbox{.}(2002)]%
        {sloan2002prt}
\bibfield{author}{\bibinfo{person}{Peter-Pike Sloan}, \bibinfo{person}{Jan
  Kautz}, {and} \bibinfo{person}{John Snyder}.}
  \bibinfo{year}{2002}\natexlab{}.
\newblock \showarticletitle{Precomputed Radiance Transfer for Real-Time
  Rendering in Dynamic, Low-Frequency Lighting Environments}. In
  \bibinfo{booktitle}{\emph{Proceedings of the 29th Annual Conference on
  Computer Graphics and Interactive Techniques}}.
  \bibinfo{publisher}{Association for Computing Machinery},
  \bibinfo{address}{New York, NY, USA}, \bibinfo{pages}{527--536}.
\newblock


\bibitem[Tsai and Shih(2006)]%
        {tsai2006srbf}
\bibfield{author}{\bibinfo{person}{Yu-Ting Tsai} {and}
  \bibinfo{person}{Zen-Chung Shih}.} \bibinfo{year}{2006}\natexlab{}.
\newblock \showarticletitle{All-Frequency Precomputed Radiance Transfer Using
  Spherical Radial Basis Functions and Clustered Tensor Approximation}.
\newblock \bibinfo{journal}{\emph{ACM Transactions on Graphics}}
  \bibinfo{volume}{25}, \bibinfo{number}{3} (\bibinfo{year}{2006}),
  \bibinfo{pages}{967--976}.
\newblock


\bibitem[Weber et~al\mbox{.}(2022)]%
        {weber2022editable}
\bibfield{author}{\bibinfo{person}{Henrique Weber}, \bibinfo{person}{Mathieu
  Garon}, {and} \bibinfo{person}{Jean-Fran{\c{c}}ois Lalonde}.}
  \bibinfo{year}{2022}\natexlab{}.
\newblock \showarticletitle{Editable Indoor Lighting Estimation}. In
  \bibinfo{booktitle}{\emph{Proceedings of the European Conference on Computer
  Vision}}. \bibinfo{publisher}{Springer}, \bibinfo{address}{Cham,
  Switzerland}, \bibinfo{pages}{677--692}.
\newblock


\bibitem[Wu et~al\mbox{.}(2023)]%
        {wu2023fipt}
\bibfield{author}{\bibinfo{person}{Liwen Wu}, \bibinfo{person}{Rui Zhu},
  \bibinfo{person}{Mustafa~B. Yaldiz}, \bibinfo{person}{Yinhao Zhu},
  \bibinfo{person}{Hong Cai}, \bibinfo{person}{Janarbek Matai},
  \bibinfo{person}{Fatih Porikli}, \bibinfo{person}{Tzu-Mao Li},
  \bibinfo{person}{Manmohan Chandraker}, {and} \bibinfo{person}{Ravi
  Ramamoorthi}.} \bibinfo{year}{2023}\natexlab{}.
\newblock \showarticletitle{Factorized Inverse Path Tracing for Efficient and
  Accurate Material-Lighting Estimation}. In
  \bibinfo{booktitle}{\emph{Proceedings of the IEEE/CVF International
  Conference on Computer Vision}}. \bibinfo{publisher}{IEEE},
  \bibinfo{address}{Piscataway, NJ, USA}, \bibinfo{pages}{3848--3858}.
\newblock


\bibitem[Xu et~al\mbox{.}(2018)]%
        {xu2018relighting}
\bibfield{author}{\bibinfo{person}{Zexiang Xu}, \bibinfo{person}{Kalyan
  Sunkavalli}, \bibinfo{person}{Sunil Hadap}, {and} \bibinfo{person}{Ravi
  Ramamoorthi}.} \bibinfo{year}{2018}\natexlab{}.
\newblock \showarticletitle{Deep Image-Based Relighting from Optimal Sparse
  Samples}.
\newblock \bibinfo{journal}{\emph{ACM Transactions on Graphics}}
  \bibinfo{volume}{37}, \bibinfo{number}{4}, Article \bibinfo{articleno}{126}
  (\bibinfo{year}{2018}), \bibinfo{numpages}{13}~pages.
\newblock


\bibitem[Yuksel(2015)]%
        {yuksel2015sample}
\bibfield{author}{\bibinfo{person}{Cem Yuksel}.}
  \bibinfo{year}{2015}\natexlab{}.
\newblock \showarticletitle{Sample Elimination for Generating {Poisson} Disk
  Sample Sets}.
\newblock \bibinfo{journal}{\emph{Computer Graphics Forum}}
  \bibinfo{volume}{34}, \bibinfo{number}{2} (\bibinfo{year}{2015}),
  \bibinfo{pages}{25--32}.
\newblock


\bibitem[Zhang et~al\mbox{.}(2020)]%
        {zhang2020psdr}
\bibfield{author}{\bibinfo{person}{Cheng Zhang}, \bibinfo{person}{Bailey
  Miller}, \bibinfo{person}{Kai Yan}, \bibinfo{person}{Ioannis Gkioulekas},
  {and} \bibinfo{person}{Shuang Zhao}.} \bibinfo{year}{2020}\natexlab{}.
\newblock \showarticletitle{Path-Space Differentiable Rendering}.
\newblock \bibinfo{journal}{\emph{ACM Transactions on Graphics}}
  \bibinfo{volume}{39}, \bibinfo{number}{4}, Article \bibinfo{articleno}{143}
  (\bibinfo{year}{2020}), \bibinfo{numpages}{19}~pages.
\newblock


\end{thebibliography}
